\documentclass[aps,prl,letterpaper,amsmath,amssymb,superscriptaddress,footinbib,twocolumn]{revtex4-2}

\usepackage{graphicx}
\usepackage[usenames]{color}
\usepackage[colorlinks=true,linkcolor=magenta,citecolor=magenta,anchorcolor=green,urlcolor=magenta]{hyperref}
\usepackage{mathrsfs}
\usepackage{verbatim}
\usepackage{tikz}
\usetikzlibrary{arrows.meta}
\usepackage{physics}
\usepackage{cleveref}
\crefname{appendix}{App.}{Apps.}
\crefname{equation}{Eq.}{Eqs.}
\crefname{figure}{Fig.}{Figs.}
\crefname{table}{Tab0.}{Tabs.}
\crefname{section}{Sec.}{Secs.}

\usepackage[percent]{overpic}
\usepackage{tabularx}
\usepackage{multirow}
\usepackage{orcidlink}
\usepackage{amsmath,amsthm}
\newtheorem{theorem}{Theorem}

\usepackage{CJK}

\newcommand{\normord}[1]{:\mathrel{#1}:}

\def\be{\begin{equation}}
\def\ee{\end{equation}}
\def\ba{\begin{aligned}}
\def\ea{\end{aligned}}
\def\bea{\begin{eqnarray}}
\def\eea{\end{eqnarray}}

\begin{document}
\begin{CJK*}{UTF8}{gbsn}
\title{Integrable Halperin fractional quantum Hall edges beyond free theory}
\author{Zihan Zhou \CJKfamily{gbsn}(周子涵)~}
\thanks{These authors contribute equally to this work.}
\affiliation{Department of Physics, Princeton University, Princeton, New Jersey 08544, USA}

\author{Chen Bai \CJKfamily{gbsn}(柏辰)~}
\thanks{These authors contribute equally to this work.}
\affiliation{Kavli Institute for Theoretical Sciences, University of Chinese Academy of Sciences, Beijing 100190, China}

\author{Yuqi Li \CJKfamily{gbsn}(李昱琪)~}
\affiliation{C.~N.~Yang Institute for Theoretical Physics, State University of New York, Stony Brook, NY 11794-3840}


\author{Biao Lian}
\altaffiliation{biao@princeton.edu}
\affiliation{Department of Physics, Princeton University, Princeton, New Jersey 08544, USA}

\author{Xiao Wang \CJKfamily{gbsn}(王骁)~\orcidlink{0000-0003-2898-3355}}
\altaffiliation{xw753@cornell.edu}
\affiliation{Department of Physics, Cornell University, Ithaca, NY, USA}

\begin{abstract}
We reveal the integrability of the interacting chiral edge field theories of two families of Halperin fractional quantum Hall states, which can be mapped to an affine Gaudin field theory. This establishes the first intrinsically interacting integrable theory of chiral topological edge states that is scaling invariant but not a conformal field theory. We prove the existence of infinitely many mutually commuting local conserved charges, and construct an algebraic Bethe ansatz solution for the field theory. Using Bethe ansatz, we further derive the dynamical structure factor for the charge density response, which is related to the bulk topological order via a sum rule. 
In the infinitely long edge limit, the structure factor admits an analytical expression as a function of the energy-to-momentum ratio, which is nonzero only in a finite interval of velocities. 
Using the $\nu=4/3$ fractional quantum Hall edge as a benchmark, we numerically verified the machine-precision agreement between the conformal-basis exact diagonalization and the Bethe ansatz. We further show that the Bethe ansatz allows high-efficiency approximate calculation of the structure factor using only a small number of Bethe eigenstates, which goes beyond the calculability of exact diagonalization. Possible probe of the structure factor via capacitive microwave spectroscopy is also briefly discussed.
\end{abstract}
\maketitle
\end{CJK*}

\textit{Introduction.}---
The fractional quantum Hall (FQH) states are known as topological phases hosting protected chiral edge states~\cite{Tsui1982,Laughlin1983,WenNiu1990,Arovas1984,dePicciotto1997,Saminadayar1997,Bartolomei2020,Nakamura2020,Spanton2018,Xie2021,Lu2024,Cai2023,Zeng2023,Park2023,Xu2023,Park2026,Ji2024,Redekop2024,Li2026,Haldane1983,Jain1989,Halperin1983,ZhangHanssonKivelson1989,BlokWen1990Generic,BlokWen1990Hierarchy,FrohlichZee1991,WenZee1992,LeinaasMyrheim1977,Wilczek1982,MooreRead1991,ReadRezayi1999}.
Understanding their edge correlation functions and dynamics is essential for connecting bulk topological order to measurable tunneling responses~\cite{Wen1990Edge,Wen1995Topological,KaneFisher1995Impurity,Chang1996}.
In the low energy limit, the FQH edges are conventionally described by conformal field theories (CFTs), often free bosons and free fermions~\cite{Wen1995Topological,MooreRead1991}, for which correlations can be calculated exactly. This includes the marginal chiral sine-Gordon model, which maps to two free Majorana modes with different velocities~\cite{NaudPryadkoSondhi2000,naud2001edge}. 
Exact results extend to free bosons (fermions) with nonlinear tunneling at a point contact, 
such as the integrable boundary sine-Gordon model~\cite{FendleyLudwigSaleur1995}.
However, for certain fully chiral FQH edges, there exist marginal interactions which make the edge theory intrinsically interacting and deviating from CFT \cite{HoColeman2000,Lian2019,Hu2022SY,HuLian2022,Lian2022Pairing}. This makes it much more difficult to calculate correlations exactly, except for some rare cases, such as the SO$(3)$-symmetric $4$-Majorana model~\cite{HoColeman2000}, and the chaotic chiral SYK model in large-$N$ limit \cite{Lian2019,Hu2022SY}, where two-point functions are calculated exactly (but not generic correlations). Numerical evidence suggests integrability in some of such interacting models~\cite{HuLian2022,Lian2022Pairing}. However, no intrinsically interacting marginal chiral models have been proved integrable yet. 

In this letter, for the first time, 
we construct and prove the integrability of an intrinsically interacting marginal chiral field theory, 
which describes the chiral edge of two families of two-component Halperin FQH states with tunneling.
We show that its Hamiltonian can be mapped to the two-site generalized affine $A_1^{(1)}$ Gaudin field theory at levels $(1,1)$.
We prove its integrability using conformal perturbation theory, 
which gives infinitely many mutually commuting local conserved charges.
For a finite circle edge, we construct an algebraic Bethe ansatz solution for the eigenstates and eigenenergies, and derive exact form factors for the total charge-density operator in terms of Slavnov determinant. This allows us to calculate the dynamical structure factor of charge densities, which is related to the bulk topological order $\mathcal{K}$ matrix via a sum rule. 
In the infinite-edge limit, where the momentum becomes continuous, we derive an analytical expression for the structure factor per unit length. For nonzero interaction and tunneling, this response contains a continuum supported on a finite velocity interval. Depending on the ordering of the velocities $v_{1},v_{2}$, and $v_{\rho}$, it can also carry an endpoint delta peak.
Using the $\nu=4/3$ FQH edge \cite{HuLian2022} as a benchmark, we find machine-precision agreement between the conformal-basis exact diagonalization (ED) and the Bethe ansatz. Particularly, we show that the Bethe ansatz allows a highly efficient approximate calculation of the dynamical structure factor in each momentum sector using a small number of Bethe eigenstates, which goes beyond the reach of ED calculations. Lastly, possible experimental probes of the dynamical structure factor are briefly discussed.


\textit{The integrable field theory.}---
We consider the chiral edge of a two-component Halperin FQH state of electrons, which is characterized by a positive-definite topological $\mathcal{K}$ matrix and a charge vector $t$:
\begin{equation}
\mathcal{K}=\begin{pmatrix}m_1&n\\n&m_2\end{pmatrix},~t=\begin{pmatrix}1\\1\end{pmatrix}\ ,
\label{eq:halperin-K}
\end{equation}
where $m_1,m_2$ are positive odd integers and $n$ is a non-negative integer. The total bulk electron filling is given by $\nu=t^T\mathcal{K}^{-1}t=(m_1+m_2-2n)/(m_1m_2-n^2)$.
On a clean edge of the FQH state, we consider the following Hamiltonian with an intermode tunneling vertex term:
\begin{equation}
\begin{aligned}
\mathscr{H}_{\mathrm{edge}}
=&\int \dd x
\left[\frac{1}{4\pi}\normord{(\partial_x\varphi)^T V(\partial_x\varphi)}+\frac{J}{2\pi^2}\normord{\cos(\ell_{\mathrm{tr}}^T\varphi)}\right],
\end{aligned}
\label{eq:halperin-edge-H}
\end{equation}
where $\varphi=(\varphi_1,\varphi_2)^T$ are two compact chiral boson fields satisfying the equal-time commutation relation $[\varphi_i(x),\varphi_j(x')]=i\pi(\mathcal{K}^{-1})_{ij}\operatorname{sgn}(x-x')$, $V$ is the symmetric positive-definite $2\times 2$ velocity matrix, $J$ is a real tunneling amplitude, and $\ell_{\mathrm{tr}}=\mathcal{K}\Lambda$ with $\Lambda$ being a two-component vector with integer entries to guarantee the locality. We use $\normord{O}$ to denote normal ordering of operator $O$.
The charge conservation requires the electrical charge created or annihilated by the vertex term $\normord{\cos(\ell_{\mathrm{tr}}^T\varphi)}$ to be zero, namely $t^T\Lambda=0$.
Such two-component edges can be realized in bilayers with interlayer tunneling~\cite{naud2001edge}, or in two Landau levels, e.g. carrying opposite spins, 
with tunneling between opposite-spin modes enabled by spin-orbit coupling~\cite{HuLian2022}.

Hereafter, we restrict ourselves to the minimal nonzero allowed vector $\Lambda=(1,-1)^T$. This is physically natural as a low-energy theory, since all higher nonzero $\Lambda$ vectors give irrelevant terms. 
We consider two families of Halperin FQH states labeled by an integer $p\ge0$, with
\begin{equation}
\begin{aligned}
&\text{(i)}\quad
\mathcal{K}_{\mathrm I}=\begin{pmatrix}2p+3&2p\\2p&2p+1\end{pmatrix},
&\nu_{\mathrm I}&=\frac{4}{8p+3},\\
&\text{(ii)}\quad
\mathcal{K}_{\mathrm {II}}=\begin{pmatrix}2p+3&2p+1\\2p+1&2p+3\end{pmatrix},
&\nu_{\mathrm{II}}&=\frac{1}{2p+2}.
\end{aligned}
\label{eq:halperin-families}
\end{equation}
Reference~\cite{naud2001edge} studied the second family for $V_{11}=V_{22}$. Here we allow a general symmetric positive-definite velocity matrix $V$. For both families, the edge Hamiltonian $\mathscr{H}_{\mathrm{edge}}$ in Eq.~\eqref{eq:halperin-edge-H} is equivalent to the local marginal fermion Hamiltonian below, which we will show is an affine Gaudin field theory:
\begin{equation}
\begin{aligned}
\mathscr{H}_{\mathrm{AGFT}}
=\frac{1}{2\pi}\int &\dd x\Biggl[
-\frac{i}{2}\sum_{a=1}^{2}v_a
\normord{\gamma_a\partial_x\gamma_a}\\
&-iv_\rho\normord{c_\rho^\dagger\partial_xc_\rho}
+iu\normord{\gamma_1\gamma_2c_\rho^\dagger c_\rho}
\Biggr].
\end{aligned}
\label{eq:halperin-AGFT-H}
\end{equation}
Here $\gamma_1,\gamma_2$ are neutral Majorana fields and $c_\rho$ is a charged complex fermion field, which satisfy the anticommutation relations $\{\gamma_a(x),\gamma_b(x')\}=2\pi\delta_{ab}\delta(x-x')$ and $\{c_\rho(x),c_\rho^\dagger(x')\}=2\pi\delta(x-x')$.
The parameters $v_a$, $v_\rho$, and $u$ are determined by $V$ and $J$.
To show this, 
we introduce two boson fields $(\phi_n,\phi_\rho)^T=S\varphi$, with
\begin{equation}
S=\begin{pmatrix}
(m_1-n)/2&-(m_2-n)/2\\
1/\sqrt{\nu}&1/\sqrt{\nu}
\end{pmatrix},
\label{eq:halperin-field-map}
\end{equation}
where $\nu=t^T\mathcal{K}^{-1}t$.
Since $S\mathcal{K}^{-1}S^T=I$, these fields are normalized and satisfy $[\phi_\alpha(x),\phi_\beta(x')]=i\pi\delta_{\alpha\beta}\operatorname{sgn}(x-x')$ for $\alpha,\beta=n,\rho$.
Only $\phi_\rho$ is charged, while $\phi_n$ is charge neutral.
For both families, the vertex term can be rewritten as $\normord{\cos(\ell_{\mathrm{tr}}^T\varphi)}=\normord{\cos(2\phi_n)}$.
Its scaling dimension is $\Lambda^T\mathcal{K}\Lambda/2=(m_1+m_2-2n)/2=2$, so the tunneling term in Eq.~\eqref{eq:halperin-edge-H} is marginal.
We then re-fermionize the normalized bosons through $\normord{e^{i\phi_n}}=(\gamma_1+i\gamma_2)/\sqrt{2}$ and $\normord{e^{i\phi_\rho}}=c_\rho$, up to Klein factors.
In the neutral sector, $\partial_x\phi_n=i\normord{\gamma_1\gamma_2}$ and $\normord{\cos(2\phi_n)}=-(i/2)(\normord{\gamma_1\partial_x\gamma_1}-\normord{\gamma_2\partial_x\gamma_2})$.
In the charged sector, $\partial_x\phi_\rho=\normord{c_\rho^\dagger c_\rho}$ and $\int\dd x \normord{(\partial_x\phi_\rho)^2}=-2i\int\dd x \normord{c_\rho^\dagger\partial_xc_\rho}$.
This maps $\mathscr{H}_{\mathrm{edge}}$ in Eq.~\eqref{eq:halperin-edge-H} to $\mathscr{H}_{\mathrm{AGFT}}$ in Eq.~\eqref{eq:halperin-AGFT-H}, with $v_{1,2}=v_n\pm J/\pi$, where
\begin{equation}
\begin{pmatrix}v_n&u\\u&v_\rho\end{pmatrix}
=(S^{-1})^TVS^{-1}.
\label{eq:halperin-coupling-map}
\end{equation}

Note that the intermode tunneling $\normord{\cos(\ell_{\mathrm{tr}}^T\varphi)}$ here is always marginal due to full chirality \cite{HuLian2022}. In literature, intermode tunnelings are studied more often in FQH edges with counterpropagating modes (e.g. the $\nu=2/3$ FQH \cite{KaneFisherPolchinski1994}), which are usually not marginal and renormalize the edge states when relevant \cite{lee2007,levin2007,tam2026}.

When $u=0$, $\mathscr{H}_{\mathrm{AGFT}}$ in Eq.~\eqref{eq:halperin-AGFT-H} is a free fermion theory \cite{naud2001edge}. For $v_\rho>0$ and $v_n>|J|/\pi$, the ground state is a Fermi sea $|\mathrm{FS}_n\rangle \otimes |{\rm FS}_\rho\rangle=(\prod_{p<0}c_{n,p}^\dagger )(\prod_{p<0}c_{\rho,p}^\dagger)|\text{vac}\rangle$ with momentum $p<0$ modes filled, where we have defined a complex neutral fermion $c_n=(\gamma_1+i\gamma_2)/\sqrt{2}$, and $|\text{vac}\rangle$ is the fermion vacuum 
satisfying $c_{\alpha,p}|\mathrm{vac}\rangle=0$ for all $p$ and $\alpha=n,\rho$. 
For $v_n<|J|/\pi$, the smaller Majorana velocity $v_2=v_n-|J|/\pi$ becomes negative, and the ground state is $|{\rm BCS}_n\rangle \otimes |{\rm FS}_\rho\rangle \equiv \left(\prod_{p>0}\left[(1+\operatorname{sgn}(J)c_{n,-p}^\dagger c_{n,p}^\dagger)/\sqrt{2}\right]\right)\left(\prod_{p<0}c_{\rho,p}^\dagger\right)|\text{vac}\rangle$.
In this work, we assume the chirality is preserved even with $u\neq 0$, for which the ground state (for normal ordering) is $|0\rangle=|\mathrm{FS}_n\rangle \otimes |{\rm FS}_\rho\rangle$ irrespective of $u$ (since it is a fully filled Fermi sea).

The generic Hamiltonian $\mathscr{H}_{\mathrm{AGFT}}$ in \cref{eq:halperin-AGFT-H} is a linear combination of the chiral local Hamiltonians from the two-site generalized affine $A_1^{(1)}$ Gaudin field theory at levels $(1,1)$ introduced in Ref.~\cite{KotousovLukyanov2021} (see Sec.~\ref{sec:sm-gaudin} of the Supplemental Material (SM)~\cite{SupplementalMaterial} for the explicit correspondence). The lattice model explored in Ref.~\cite{KotousovLukyanov2021} features a proposed scaling limit that includes both chiralities, rather than a chiral FQH edge we consider here. Nevertheless, the ODE/IQFT correspondence presented in Ref.~\cite{KotousovLukyanov2021} provides a spectral description and indicates the integrability of this chiral Gaudin theory. ED numerical evidence of integrability of the $\nu=4/3$ FQH edge theory (family I with $p=0$) was also presented in Ref.~\cite{HuLian2022}. The full hierarchy of mutually commuting local charges was, however, only conjectured ~\cite{Zamolodchikov1989CFT,KotousovLukyanov2021,Niedermaier1990QuantumIntegrability,Niedermaier1991InfiniteAbelian}.
In the following theorem, we prove that $\mathscr{H}_{\mathrm{AGFT}}$ has infinitely many mutually commuting local conserved charges.
\begin{theorem}
\label{thm:gaudin-integrability}
Consider the algebra of local integrals, with densities identified modulo total spatial derivatives.
For every positive odd integer $s$, the Hamiltonian $\mathscr{H}_{\mathrm{AGFT}}$ in \cref{eq:halperin-AGFT-H} admits a nonzero local conserved charge
\begin{equation}
Q_s=\frac{1}{2\pi}\int \dd x\mathcal{J}_{s+1}(x),
\label{eq:gaudin-local-charge}
\end{equation}
where $\mathcal{J}_{s+1}$ is a finite normal-ordered differential polynomial of $\gamma_1,\gamma_2$ and the charge current $\partial_x\phi_\rho=\normord{c_\rho^\dagger c_\rho}$.
In the underlying free-field theory, $Q_s$ has conformal spin $s$, and $\mathcal{J}_{s+1}$ has conformal weight $h=s+1$.
These charges are linearly independent and satisfy
\begin{equation}
\begin{aligned}
\left[\mathscr{H}_{\mathrm{AGFT}},Q_s\right]=0,\quad
\left[Q_s,Q_{s'}\right]=0,
\end{aligned}
\label{eq:gaudin-charge-commutators}
\end{equation}
for all positive odd spins $s,s'=1,3,5,7...$.
\end{theorem}

We remark that the spin-$1$ charge $Q_1$ is the total momentum $P=-(i/4\pi)\int\dd x[\sum_{a=1}^{2}\normord{\gamma_a\partial_x\gamma_a}+2\normord{c_\rho^\dagger\partial_xc_\rho}]$. End Matter Eq.~\eqref{eq:em-spin-three-charge} and Table~\ref{tab:em-spin-three} give the spin-$3$ charge. SM Sec.~\ref{sec:t2-finite}~\cite{SupplementalMaterial} gives the spin-$5$ charge (see also Ref.~\cite{KotousovLukyanov2021}).
In addition, the Hamiltonian $\mathscr{H}_{\mathrm{AGFT}}$ is a trivial conserved spin-$1$ charge, the charged fermion number $Q_\rho=(1/2\pi)\int \dd x\normord{c_\rho^\dagger c_\rho}$ is a local conserved spin-$0$ charge, and the neutral fermion parity, with eigenvalue $(-1)^\eta$, is conserved as a discrete $\mathbb{Z}_2$ symmetry. 
These additional conserved quantities are not included in the set $\{Q_s\}$ of Theorem~\ref{thm:gaudin-integrability}.

The proof of Theorem~\ref{thm:gaudin-integrability} is given in SM Sec.~\ref{sec:qMobius-CFT-derivation}~\cite{SupplementalMaterial}. Here we sketch the proof idea, which is based on conformal perturbation theory.
For pairwise distinct velocities $v_1$, $v_2$, and $v_\rho$, we construct the spin-$3$ and spin-$5$ charges $Q_3$ and $Q_5$ at generic $u$ by solving the conservation equations in the finite-dimensional spaces of local densities at the corresponding spins. We then verify directly that $[Q_3,Q_5]=0$.
To construct the higher charges $Q_s$, we start from the conserved charges at the free fermion point $u=0$, 
and treat $u$ as a perturbation. By imposing commutation with $\mathscr{H}_{\mathrm{AGFT}}$, $Q_3$, $Q_5$, we derive a set of joint conditions satisfied by $Q_s$ at all orders of $u$. These conditions allow an order-by-order construction of an infinite number of formal conserved charges at all odd spins. To obtain the exact charges, we write the joint conditions as a linear system with polynomial coefficients in the finite-dimensional space of local densities at each fixed spin. The nonzero formal solution guarantees a polynomial solution that can be chosen nonzero at every finite coupling $u$. Integrating the resulting densities $\mathcal{J}_{s+1}$ yields the charges $Q_s$. The same joint conditions also establish the mutual commutation of all $Q_s$. Taking normalized limits extends the result to coincident velocities $v_1$, $v_2$, and $v_\rho$.

For generic couplings, we can further construct algebraic Bethe ansatz solutions of $\mathscr{H}_{\mathrm{AGFT}}$ in Eq.~\eqref{eq:halperin-AGFT-H} on a circle of circumference $L$. 
The corresponding coupled Bethe equations have the two-color structure of the affine $A_1^{(1)}$ Gaudin Bethe ansatz. End Matter Eqs.~\eqref{eq:gaudin-bethe-equations}, \eqref{eq:gaudin-bethe-energy}, and~\eqref{eq:gaudin-bethe-vector} give the Bethe equations, excitation energies, and wavefunctions, respectively. See also SM Sec.~\ref{sec:sm-bethe-wavefunctions}~\cite{SupplementalMaterial}.
In the chirality preserving regime here, all excitations have momenta $P\geq0$ relative to the vacuum.
The Hamiltonian $\mathscr{H}_{\mathrm{AGFT}}$ preserves a scaling symmetry $(t,x)\rightarrow(\lambda t,\lambda x)$, thus all the eigenstate energies scale as $L^{-1}$, keeping the edge gapless throughout the stable regime. 
However, the theory has no full conformal symmetry due to the breaking of Lorentz invariance and therefore is not a CFT. 
The vertex interaction hybridizes the free boson basis states in each momentum $P$ sector, reorganizing the spectral weights. 
As a result (See SM Secs.~\ref{app-sec-crtb} and~\ref{sec:b3-density-thresholds} for details~\cite{SupplementalMaterial}), 
the eigenstate energies $E_\alpha$ with momentum $P$ are bounded within
\begin{equation}\label{eq:BA-Erange}
v_l P\le E_\alpha\le v_r P\ .
\end{equation}
For $v_2<v_\rho<v_1$, we find the bound velocities given by $v_r=f(v_1^+)/h(v_1^+)$ and $v_l=f(v_2^-)/h(v_2^-)$, where $f$ and $h$ are hypergeometric connection functions depending on parameters $v_n,v_\rho,J,u$ as defined in SM Eq.~\eqref{eq:sm-cont-connection-functions}~\cite{SupplementalMaterial}, while $v_1^+$ and $v_2^-$ denote approaching $v_1$ from above and $v_2$ from below, respectively.
Taking the $J\to0$ limit gives the free boson normal-mode velocities $v_{l,r}=[v_n+v_\rho\mp\sqrt{(v_\rho-v_n)^2+4u^2}]/2$.
SM Sec.~\ref{sec:b3-density-thresholds} gives the threshold velocities for the remaining velocity orderings, including $v_\rho=v_1$ and $v_\rho=v_2$~\cite{SupplementalMaterial}.

\begin{figure}
\includegraphics[width=\columnwidth]{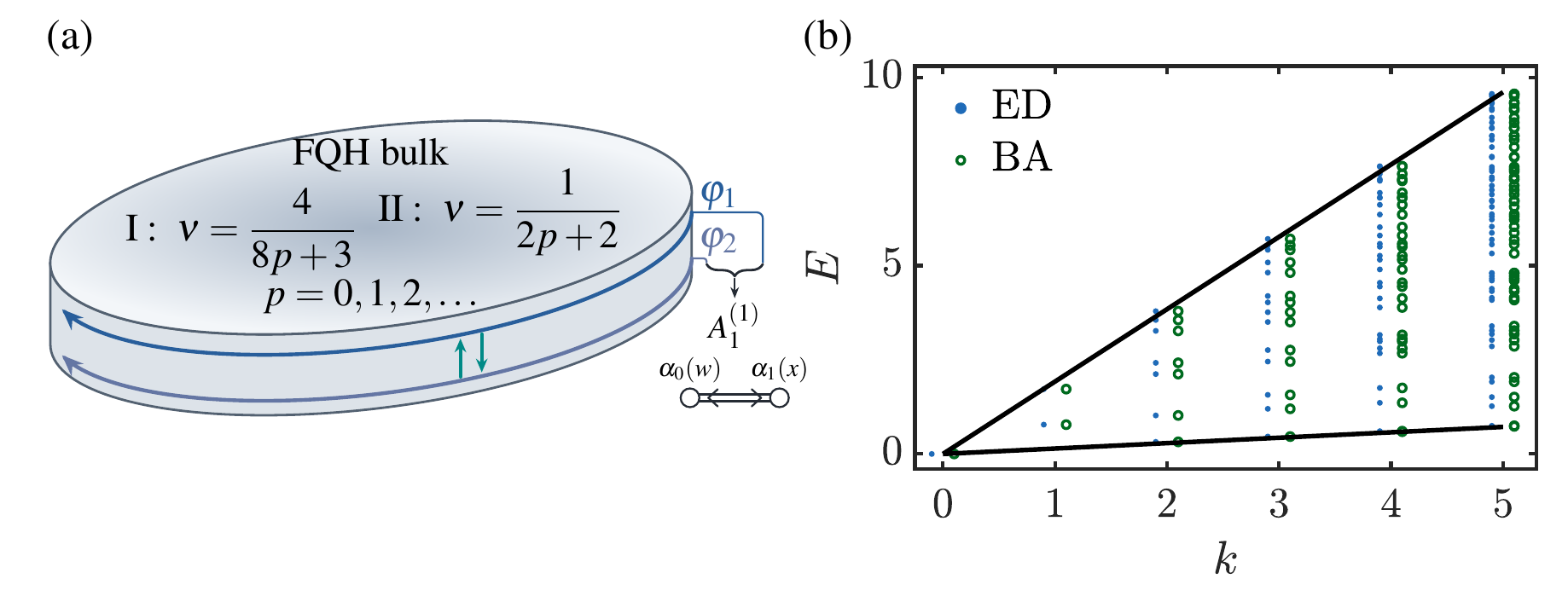}
\caption{
Halperin FQH edges and their affine Gaudin description.
(a) Schematic mapping of the two families in Eq.~\eqref{eq:halperin-families} to the two-site generalized affine $A_1^{(1)}$ Gaudin field theory at levels $(1,1)$.
The boundary arrows indicate two copropagating edge modes $\varphi_1$ and $\varphi_2$, and the teal arrows indicate intermode electron tunneling.
The Dynkin diagram represents the affine $A_1^{(1)}$ Lie algebra.
(b) Energy spectrum of the $\nu=4/3$ edge theory.
Filled blue points and open green circles show eigenenergies from conformal-basis ED and the Bethe ansatz, respectively, for $k=0,\ldots,5$.
Black solid lines are guides to the spectral boundaries at velocities $v_{r}$ and $v_{l}$.
The parameters in (b) are $v_n=1$, $v_\rho=3/2$, $J/\pi=4/5$, $u=2/5$, and $L=2\pi$.
}
\label{fig:edge-spectrum}
\end{figure}

\begin{figure*}
\includegraphics[width=\textwidth]{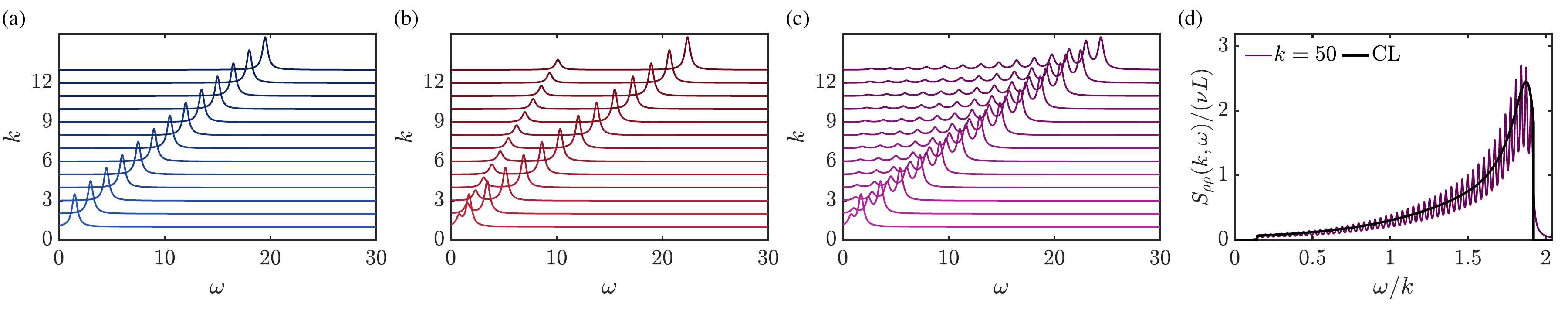}
\caption{
Total charge-density structure factor $S_{\rho\rho}(k,\omega)$ of the $\nu=4/3$ FQH edge in the free and interacting regimes. All panels use $v_n=1$, $v_\rho=1.5$, and $e=1$, with $L=2\pi$ for the finite-circle calculations. 
Panels (a), (b), and (c) show $S_{\rho\rho}(k,\omega)$ from conformal-basis ED in the free-fermion case $(J/\pi,u)=(0.8,0)$, the free-boson case $(J/\pi,u)=(0,0.4)$, and the interacting case $(J/\pi,u)=(0.8,0.4)$, respectively.
In (a)-(c), the functions at $P=k=1,\ldots,13$ consist of delta function peaks, which are plotted with a Lorentzian broadening of half-width $\sigma=0.5$ and vertically offset by $k$.
(d) The purple curve shows $S_{\rho\rho}(P,\omega)/(2\pi\nu)$ versus $\omega/k$ at $k=50$ for the same couplings as in (c), computed from the form factor expansion with $800$ Bethe eigenstates in total and a Lorentzian broadening of half-width $\sigma=0.5$ in $\omega$. 
It is compared with $S_{\rho\rho}/(\nu L)$ in the $L\rightarrow\infty$ continuum limit (CL, black line).
}
\label{fig:edge-density-limits}
\end{figure*}

Hereafter, we use the $\nu=4/3$ FQH edge theory (family I with $p=0$) studied in Ref.~\cite{HuLian2022} as a benchmark, which has a $\nu=1/3$ Laughlin mode and a $\nu=1$ integer mode  co-propagating. We set $L=2\pi$ unless stated otherwise. We impose antiperiodic
boundary conditions for the fermions, and perform numerical calculations in the charge $Q_\rho=0$ and even neutral fermion parity $(-1)^\eta=1$ sector, in which the total momentum $P=2\pi k/L=k$ is a nonnegative integer (since the fermion number is even and single fermion momenta are half-odd integers). 
For parameters in the caption of Fig.~\ref{fig:edge-spectrum}, for which $v_l\approx0.1435$ and $v_r\approx1.9213$, Fig.~\ref{fig:edge-spectrum}(b) verifies that the excitation eigenenergies from conformal-basis ED and the Bethe ansatz agree to machine precision in the common momentum sectors.

\textit{Electron dynamics on the edge.}---
We further examine the zero-temperature density-density response of the edge ground state $|0\rangle=|\mathrm{FS}_n\rangle\otimes|{\rm FS}_\rho\rangle$, which may be probed experimentally. With the normal-ordered charge densities $\rho_i(x)=(e/2\pi)\normord{\partial_x\varphi_i(x)}$ and its Fourier transform $\rho_{i,k}=\int_0^L \dd xe^{-ikx}\rho_i(x)$ for modes $i=1,2$ in \cref{eq:halperin-edge-H}, we define the dynamical structure factor for $k>0$
\begin{equation}
\begin{aligned}
S_{ij}(k,\omega)
&=\int_{-\infty}^{\infty}\dd t\langle0|\rho_{i,k}e^{i(\omega-\mathscr{H}_{\mathrm{edge}})t}\rho_{j,-k}|0\rangle\ .
\end{aligned}
\label{eq:edge-density-response}
\end{equation}
$S_{ij}/L$ gives a finite response density as $L\rightarrow\infty$. It satisfies a sum rule
\begin{equation}
\int_{-\infty}^{\infty}\frac{\dd\omega}{2\pi}
\mathbf S(k,\omega)=e^2k\mathcal K^{-1}\ ,
\label{eq:edge-density-matrix-sum-rule}
\end{equation}
which is proved by noting $[\rho_{i,k},\rho_{j,-k}]=e^2k(\mathcal K^{-1})_{ij}$ and $\rho_{i,k}|0\rangle=0$ for $k>0$. \cref{eq:edge-density-response} serves as a benchmark which is verified by our ED and Bethe ansatz \cite{CauxMaillet2005,Wang2018BetheStrings,YangWu2019,Bera2020BetheStrings,Yang2023Confinement,YangWu2024Truncated}.
In the following,
we focus on the dynamical structure factor $S_{\rho\rho}=\sum_{i,j}S_{ij}$ of the total electron charge density $\rho=\rho_1+\rho_2=(e\sqrt{\nu}/2\pi)\normord{c_\rho^\dagger c_\rho}$, which obeys $\int_{-\infty}^{\infty}\dd\omega S_{\rho\rho}(k,\omega)/(2\pi)=e^2k\nu$ by \cref{eq:edge-density-matrix-sum-rule}.

In the free-fermion limit $u=0$, the charge fermion $c_\rho$ decouples and has an energy dispersion $\omega_\rho=v_\rho k$, which yields $S_{\rho\rho}(k,\omega)=2\pi e^2k\nu\delta(\omega-v_\rho k)$ proportional to a delta function~(see also \cite{HuLian2022}).
In the free-boson limit $J=0$ with $u\neq0$, the theory gives two free normal boson modes with dispersions
$\omega_\pm=k\big[v_n+v_\rho\pm\sqrt{(v_\rho-v_n)^2+4u^2}\big]/2$, and $S_{\rho\rho}(k,\omega)=A_+\delta(\omega-\omega_+)+A_-\delta(\omega-\omega_-)$ with certain weights $A_\pm$. For the $\nu=4/3$ edge, Fig.~\ref{fig:edge-density-limits}(a)-(b) shows $S_{\rho\rho}$ for $k\le 13$ in the free-fermion and free-boson limits, respectively, where delta functions are broadened by a Lorentzian.

For generic interacting regime, $S_{\rho\rho}$ exhibits a broad range of peaks, as shown in Fig.~\ref{fig:edge-density-limits}(c). From the Bethe ansatz, we can derive an exact expression 
\begin{equation}\label{eq:structure-from-form-factor}
S_{\rho\rho}(k,\omega)
=2\pi\sum_\alpha
|F_{\rho,\alpha}(k)|^2\delta(\omega-E_\alpha)\ ,
\end{equation}
where $\alpha$ labels a complete set of Bethe eigenstates with energies $E_\alpha$ and momentum $k$. $F_{\rho,\alpha}(k)$ are normalized total charge-density form factors, the explicit expression of which  in terms of Slavnov determinants is given in the End Matter Eq.~\eqref{em:density-form-factor}, 
and derived in SM Sec.~\ref{sec:sm-density-slavnov}~\cite{SupplementalMaterial}.

As $L\rightarrow\infty$ and $k\rightarrow\infty$ with the physical momentum $P=2\pi k/L>0$ fixed, hereafter denoted as the continuum limit of $P$, an analytical expression for the response density $S_{\rho\rho}(P,\omega)/L$ can be obtained, which only depends on $\omega/P$ due to the scaling symmetry.
For $v_2<v_\rho<v_1$ and $4u^2>(J/\pi)^2-(v_\rho-v_n)^2$, the response is supported on $[v_lP,v_rP]$, with the threshold velocities in Eq.~\eqref{eq:BA-Erange}. SM Eq.~\eqref{eq:sm-cont-full-density} gives the explicit continuum profile for $\nu=4/3$, and SM Eq.~\eqref{eq:b3-full-spectrum} gives the normalization for either Halperin family~\cite{SupplementalMaterial}. Let $\epsilon_\omega=\omega-v_lP$ at the lower threshold and $\epsilon_\omega=v_rP-\omega$ at the upper threshold. As $\epsilon_\omega\to0^+$, the response density has the form
\begin{equation}
\frac{S_{\rho\rho}(P,\omega)}{\nu e^2L}
=F_{l,r}-2F_{l,r}^{2}\frac{\epsilon_\omega}{P}
\log\frac{\pi\epsilon_\omega}{2JP}+O(\epsilon_\omega/P),
\label{eq:density-threshold}
\end{equation}
where $F_{l,r}>0$ are constants. 
From \cref{eq:density-threshold}, 
the response density $S_{\rho\rho}(P,\omega)/L$ exhibits finite jumps and logarithmically divergent inward slopes at both thresholds $\omega=v_{l,r}P$.
In the free-fermion limit $u=0$ or the free-boson limit $J=0$ with $u\neq0$, the response density is reduced to a single delta peak at $\omega=v_\rho P$ or two delta peaks at $\omega=v_{l,r}P$, respectively, where $v_{l,r}$ are evaluated at $J=0$.
The spectral weight of these free-limit delta peaks is thus redistributed by interactions over a continuum with singular thresholds.
The black line in \cref{fig:edge-density-limits}(d) shows an example for $\nu=4/3$ and the parameters in the caption, 
with $F_l\approx0.06$ and $F_r\approx1.80$. 
For $uJ\ne0$ and $v_2<v_1$, the continuum carries all the spectral weight when $v_2<v_\rho<v_1$. A delta peak appears at the lower threshold when $v_\rho\leq v_2$ and at the upper threshold when $v_\rho\geq v_1$ (SM Sec.~\ref{sec:b3-density-thresholds} and Table~\ref{tab:b3-density-thresholds}~\cite{SupplementalMaterial}).

For $L=2\pi$, the structure factor $S_{\rho\rho}$ at large $k$ calculated from both ED and Bethe ansatz approaches the expression in the continuum limit of $P$. 
Remarkably, the algebraic Bethe ansatz allows a highly efficient approximate calculation of $S_{\rho\rho}$ from \cref{eq:structure-from-form-factor} using a small number of Bethe eigenstates 
(See SM Sec.~\ref{sec:sm-ba-numerics}~\cite{SupplementalMaterial} for details of solving the Bethe equations numerically and state selection).
For the parameters of Fig.~\ref{fig:edge-density-limits}, the Hilbert-space dimensions at $k=20$ and $22$ are approximately $5\times10^4$ and $10^5$, respectively. We recover over $95\%$ of the total density spectral weight from $60$ states at $k=20$ and $81$ states at $k=22$. At $k=50$, the Hilbert-space dimension is approximately $3\times10^8$. The $800$ Bethe eigenstates used in Fig.~\ref{fig:edge-density-limits}(d) recover $93.7\%$ of the total weight fixed by the sum rule.

\textit{Discussions and conclusion.}---
We have established the integrability of two families of two-component Halperin FQH chiral edge theories,
by mapping them to the two-site generalized affine $A_1^{(1)}$ Gaudin field theory. It is a scaling invariant theory, but is not a CFT. 
We proved the existence of infinitely many mutually commuting local conserved charges and constructed an algebraic Bethe ansatz solution. The Bethe roots determine the excitation energies, and the normalized total charge-density form factors determine the spectral weights in $S_{\rho\rho}$.
In the $L\rightarrow\infty$ limit, where the momentum $P$ is continuous, we derive an analytical expression for the total charge response per unit length, $S_{\rho\rho}(P,\omega)/L$.
For nonzero interaction and tunneling, this response contains a continuum supported on a finite velocity interval, and may contain an additional endpoint delta peak depending on the velocities $v_1,v_2$ and $v_{\rho}$.
Using the $\nu=4/3$ FQH edge as a benchmark, we demonstrate the numerical agreement between conformal-basis ED and the algebraic Bethe ansatz. Particularly, we show that $S_{\rho\rho}$ at momenta beyond the reach of ED can still be calculated approximately using only a small number of Bethe eigenstates. The Bethe ansatz solution may motivate future studies of the string hypothesis and thermodynamic Bethe ansatz of these integrable FQH edges.

The continuum limit $S_{\rho\rho}(P,\omega)/L$ may be probed experimentally via a patterned microwave gate that couples capacitively to a clean FQH edge, which responds equally to the charge densities of the edge modes~\cite{PhysRevB.55.R13397,PhysRevB.85.155424}. For a gate of length $\ell$ at microwave frequency $\omega$, the dissipative edge state contribution to the gate admittance is $Y\propto i\omega\ell \int_{-\infty}^{\infty} \dd P S_{\rho\rho}(P,\omega)\sin(P\ell)/P$, which collects the contribution of a momentum window of width around $2\pi/\ell$. To resolve the zero-temperature result predicted here, one requires $\omega\sim v_{r,l}/\ell\gg k_BT/\hbar$, where $T$ is the temperature. Taking $v_{r,l}\sim 10^4$m/s as typical FQH edge mode velocities, a reasonable parameter regime is $\omega\sim 10^{10}s^{-1}$, $\ell\sim 1\mu$m and $T\sim30$mK. For experiments allowing selective edge mode measurements~\cite{Maiti2021}, the full structure factor $S_{ij}$ may also be probed, which gives the $\mathcal K$ matrix via the sum rule in \cref{eq:edge-density-matrix-sum-rule}. Moreover, point contact current correlation measurements may allow the probe of two-point functions, which can be calculated exactly as well.

\textit{Acknowledgments.}---
We acknowledge the use of GPT-6 Astra to verify the analytical derivations, codes and to assist in polishing the manuscript text.
The authors have thoroughly checked all mathematical proofs and language suggestions, and remain fully responsible for the final version of this work. 
The authors thank Liangdong Hu, Shinsei Ryu for helpful discussions. B. Lian thanks Bo-Ting Chen and Heran Wang for early discussions on this model. X. Wang and Z. Zhou acknowledge support from the Simons Center for Geometry and Physics, Stony Brook University at which some of the research for this paper was performed. X. Wang is supported by the U.S. Department of Energy through Award Number DE-SC0023905. B. Lian is supported by the National Science Foundation under award DMR-2141966, and National Science Foundation through the Princeton University Materials Research Science and Engineering Center DMR-2614599. C. Bai is supported by the start-up grant of Masahiro Nozaki at the University of Chinese Academy of Sciences.

\bibliography{main}

\begingroup
\setcounter{equation}{0}
\renewcommand{\theequation}{A\arabic{equation}}
\renewcommand{\theHequation}{endmatter.\arabic{equation}}
\section*{End Matter}

\textit{Spin-$3$ conserved charge.}---
As an explicit example, we present the spin-$3$ conserved charge of density weight $h=4$.
For pairwise distinct velocities $v_1$, $v_2$, and $v_\rho$, the charge is
\begin{equation}
Q_3=\frac{1}{2\pi}\int_0^L \dd x\, q_{E_4}(-ix;g),
\label{eq:em-spin-three-charge}
\end{equation}
with density
\begin{equation}
q_{E_4}(z;g)
=\frac{1}{\tau^2(1-\tau)^2}
\sum_q\sum_{d=0}^{3}g^df_q^{(d)}(\tau)q(z).
\end{equation}
Here $\tau=(v_2-v_\rho)/(v_1-v_\rho)$, $g=iu/(v_1-v_\rho)$, $z=-ix$, and $j(-ix)=\partial_x\phi_\rho(x)=\normord{c_\rho^\dagger(x)c_\rho(x)}$.
Table~\ref{tab:em-spin-three} lists the eleven Wick-ordered monomials $q(z)$ and their coefficients $\sum_{d=0}^{3}g^df_q^{(d)}(\tau)$.
All fields are evaluated at $z$, and primes denote $\partial_z=i\partial_x$.
SM Sec.~II~\cite{SupplementalMaterial} gives the spin-$5$ conserved charge, the construction of both charges, and their exact conservation checks.
\begin{table}[t]
\caption{Coefficients of the spin-$3$ conserved charge in
Eq.~\eqref{eq:em-spin-three-charge}. Each row specifies the coefficient
of $q(z)$ in $\tau^2(1-\tau)^2q_{E_4}(z;g)$.} 
\label{tab:em-spin-three}
\centering
\small
\renewcommand{\arraystretch}{1.35}
\setlength{\tabcolsep}{4pt}
\begin{tabular}{@{}ll@{}}
\hline
$q(z)$ & $\displaystyle\sum_{d=0}^{3}g^df_q^{(d)}(\tau)$\\
\hline
$\gamma_1'\gamma_1''$
& $-(1-\tau)^2+\dfrac{g^2}{6}(\tau^2-2\tau+15)$\\
$\gamma_2'\gamma_2''$
& $-\tau^2(1-\tau)^2+\dfrac{g^2}{6}(15\tau^2-2\tau+1)$\\
$(j')^2$
& $\tau^2-\dfrac{g^2}{2}(\tau^2-6\tau+1)$\\
$\gamma_1''\gamma_2j$
& $g\bigl[2(2\tau-1)+5g^2(\tau+1)\bigr]$\\
$\gamma_1'\gamma_2'j$
& $2g(\tau+1)(\tau+2g^2)$\\
$\gamma_1\gamma_2''j$
& $g\bigl[2\tau^2(2-\tau)+5g^2(\tau+1)\bigr]$\\
$\gamma_1\gamma_1'\gamma_2\gamma_2'$
& $2g^2(\tau^2-\tau+1)$\\
$\gamma_1\gamma_1'j^2$
& $-g^2(\tau-1)(\tau-2)$\\
$\gamma_2\gamma_2'j^2$
& $-g^2(\tau-1)(2\tau-1)$\\
$j^4$ & $-\tau g^2$\\
$\gamma_1\gamma_2j^3$ & $2g^3(\tau+1)$\\
\hline
\end{tabular}
\end{table}

\textit{Algebraic Bethe ansatz solutions.}---
We present the algebraic Bethe ansatz solutions of $\mathscr{H}_{\mathrm{AGFT}}$ in Eq.~\eqref{eq:halperin-AGFT-H}, including their energies and wavefunctions.
We work on a circle of circumference $L$ in the auxiliary Neveu-Schwarz (NS) sector, where both the neutral Majorana fields $\gamma_{1,2}$ and the charged fermion $c_\rho$ obey antiperiodic boundary conditions.
Each sector is labeled by the integer eigenvalue $q_\rho$ of $Q_\rho$ and the neutral parity index $\eta=0,1$.
The total momentum is $P=2\pi k/L$, with $k=N+(\eta+q_\rho^2)/2$ and a nonnegative integer $N$.
Both energy and momentum are measured relative to the zero-charge even-parity vacuum.
The Bethe states are specified by two sets of rapidities, $\mathcal R_0=\{w_\alpha\}_{\alpha=1}^{N}$ and $\mathcal R_1=\{x_i\}_{i=1}^{N+\eta}$, associated with the two simple roots of $A_1^{(1)}$.
We use $\delta=J/\pi$ for half the Majorana velocity difference and $\Delta=v_\rho-v_n$ for the charge-neutral velocity difference.
The auxiliary parameters and site positions are determined by
\begin{equation}
\begin{aligned}
\Gamma^2&=\delta^2-\Delta^2,
&d&=\frac{i\Gamma}{u},\\
\frac{4}{d^2}&=(\kappa+2)(\kappa+4),
&z_{1,2}&=\frac{\Gamma}{\Delta\mp i\Gamma}.
\end{aligned}
\label{eq:gaudin-bethe-parameters}
\end{equation}
This parametrization applies for $\Gamma\neq0$ and allows complex auxiliary parameters, with square-root branches chosen consistently throughout the construction.
For $i=1,\ldots,N+\eta$ and $\alpha=1,\ldots,N$, the rapidities satisfy
\begin{equation}
\begin{aligned}
0=&\frac{b_x}{x_i}
+\eta\sum_{r=1}^{2}\frac{1}{x_i-z_r}
-2\sum_{j\neq i}\frac{1}{x_i-x_j}
+2\sum_{\alpha=1}^{N}\frac{1}{x_i-w_\alpha},\\
0=&\frac{b_w}{w_\alpha}
+(1-\eta)\sum_{r=1}^{2}\frac{1}{w_\alpha-z_r}\\
&-2\sum_{\beta\neq\alpha}\frac{1}{w_\alpha-w_\beta}
+2\sum_{i=1}^{N+\eta}\frac{1}{w_\alpha-x_i},
\end{aligned}
\label{eq:gaudin-bethe-equations}
\end{equation}
where $b_x=-1-2q_\rho/d$ and $b_w=\kappa-b_x$ are auxiliary highest-weight coefficients.
The corresponding excitation energy is
\begin{equation}
E=\frac{2\pi}{L}\Biggl[
v_\rho k-\frac{i\Gamma}{2}
\sum_{\zeta\in\mathcal R_\eta}
\left(
\frac{z_1}{z_1-\zeta}
-\frac{z_2}{z_2-\zeta}
\right)
\Biggr].
\label{eq:gaudin-bethe-energy}
\end{equation}
To construct the corresponding Bethe wavefunctions, we introduce an auxiliary site at $z_0=0$ with level $\kappa$, together with the two level-one sites $z_1,z_2$.
Their tensor-product highest-weight state $|\Omega\rangle$ has horizontal $\mathfrak{sl}(2)$ weights $(b_x/2,\eta/2,\eta/2)$.
At each site $r=0,1,2$, the operators $F_1^{(r)}$ and $F_0^{(r)}$ are the Chevalley lowering generators for the finite and affine simple roots, respectively.
Let $\boldsymbol\zeta$ collect distinct rapidities away from the sites, with color $c_i=1$ for an $x$ root and $c_i=0$ for a $w$ root.
For an ordered list of root labels $I=(i_1,\ldots,i_\ell)$, we define
\begin{equation}
\mathcal W_r(I)=
\frac{F_{c_{i_1}}^{(r)}\cdots F_{c_{i_\ell}}^{(r)}}
{(\zeta_{i_\ell}-z_r)\prod_{m=1}^{\ell-1}(\zeta_{i_m}-\zeta_{i_{m+1}})},
\label{eq:gaudin-bethe-word}
\end{equation}
with $\mathcal W_r(\varnothing)=1$.
The affine Gaudin weight function~\cite{FeiginFrenkel2011} and its on-shell physical image then follow
\begin{equation}
\begin{aligned}
|\Phi(\boldsymbol\zeta)\rangle
&=\sum_{I_0\sqcup I_1\sqcup I_2}\prod_{r=0}^2\mathcal W_r(I_r)|\Omega\rangle,
~|\Psi(\boldsymbol\zeta)\rangle
=\mathcal U|\Phi(\boldsymbol\zeta)\rangle,
\end{aligned}
\label{eq:gaudin-bethe-vector}
\end{equation}
where the sum runs over all ordered partitions of the root labels.
The physical image considered here lies in the density sector $q_\rho=\eta=0$.
For real physical couplings with $\Gamma^2>0$ and $u\ne0$, 
the map $\mathcal U$ identifies the diagonal affine highest-weight space of horizontal weight $-1/2$ with the physical Fock space in this sector.
This identification preserves the Hamiltonian action, as established in SM Sec.~IV A~\cite{SupplementalMaterial}.
When the roots satisfy Eq.~\eqref{eq:gaudin-bethe-equations}, a nonzero $|\Psi(\boldsymbol\zeta)\rangle$ is therefore an eigenstate of $\mathscr{H}_{\mathrm{AGFT}}$ with excitation energy given by Eq.~\eqref{eq:gaudin-bethe-energy}.

\textit{Gaudin overlaps.}---
We evaluate overlaps of the auxiliary vectors with the contravariant bilinear dual ${}_{\mathrm{Sh}}\langle\Phi|$, normalized by ${}_{\mathrm{Sh}}\langle\Omega|\Omega\rangle=1$.
This dual reverses the generator order and exchanges raising and lowering generators without conjugating scalar coefficients.
At fixed sector and momentum, two root sets $\boldsymbol\zeta$ and $\widetilde{\boldsymbol\zeta}$ define the mixed Gaudin matrix
\begin{equation}
G(\boldsymbol\zeta,\widetilde{\boldsymbol\zeta})
=\begin{pmatrix}
G^{xx}&G^{xw}\\
(G^{xw})^T&G^{ww}
\end{pmatrix}.
\label{em:mixed-gaudin-blocks}
\end{equation}
Its off-diagonal entries are
\begin{equation}
\begin{aligned}
G^{xx}_{ij}&=\frac{2}{(x_i-x_j)(\widetilde x_i-\widetilde x_j)},~
G^{ww}_{\alpha\beta}=\frac{2}{(w_\alpha-w_\beta)(\widetilde w_\alpha-\widetilde w_\beta)},\\
G^{xw}_{i\alpha}&=-\frac{2}{(x_i-w_\alpha)(\widetilde x_i-\widetilde w_\alpha)},
\end{aligned}
\label{em:mixed-gaudin-offdiagonal}
\end{equation}
and the diagonal entries are
\begin{equation}
\begin{aligned}
G^{xx}_{ii}
&=\frac{b_x}{x_i\widetilde x_i}
+\eta\sum_{r=1}^2\frac{1}{(x_i-z_r)(\widetilde x_i-z_r)}\\
&\phantom{=}-\sum_{j\ne i}G^{xx}_{ij}-\sum_{\alpha=1}^N G^{xw}_{i\alpha},\\
G^{ww}_{\alpha\alpha}
&=\frac{b_w}{w_\alpha\widetilde w_\alpha}
+(1-\eta)\sum_{r=1}^2\frac{1}{(w_\alpha-z_r)(\widetilde w_\alpha-z_r)}\\
&\phantom{=}-\sum_{\beta\ne\alpha}G^{ww}_{\alpha\beta}-\sum_{i=1}^{N+\eta}G^{xw}_{i\alpha}.
\end{aligned}
\label{em:mixed-gaudin}
\end{equation}
At equal root sets, $G$ is the negative Jacobian of Eq.~\eqref{eq:gaudin-bethe-equations}, with all rapidities differentiated independently before imposing the Bethe equations.
The off-shell overlap is
\begin{equation}
{}_{\mathrm{Sh}}\langle\Phi(\boldsymbol\zeta)|\Phi(\widetilde{\boldsymbol\zeta})\rangle
=\sum_{\sigma_x,\sigma_w}
\det G(\boldsymbol\zeta,\widetilde{\boldsymbol\zeta}_{\sigma_x,\sigma_w}),
\label{em:gaudin-overlap}
\end{equation}
where $\sigma_x$ and $\sigma_w$ independently permute roots within each type.
If both root sets are on shell, $G(\boldsymbol\zeta,\widetilde{\boldsymbol\zeta})$ annihilates $\boldsymbol\zeta-\widetilde{\boldsymbol\zeta}$.
For an on-shell root set $\boldsymbol\zeta_\alpha$, every nonidentity alignment in the self-pairing therefore has zero determinant, leaving the Gaudin norm~\cite{Varchenko2006},
\begin{equation}
{}_{\mathrm{Sh}}\langle\Phi(\boldsymbol\zeta_\alpha)|\Phi(\boldsymbol\zeta_\alpha)\rangle
=\det G(\boldsymbol\zeta_\alpha,\boldsymbol\zeta_\alpha).
\label{em:gaudin-norm}
\end{equation}

In the density sector $q_\rho=\eta=0$, we have $N=k\ge1$.
For real physical couplings, the Hamiltonian is invariant under the antiunitary operation that conjugates Fock coefficients and reverses the sign of each charge oscillator.
The map $\mathcal U$ identifies the contravariant form with the charge-parity-weighted bilinear Fock pairing.
For a nonzero Bethe state $|\Psi_\alpha\rangle=|\Psi(\boldsymbol\zeta_\alpha)\rangle$ invariant under this anti-unitary operation up to a phase, 
the physical squared norm is given by
\begin{equation}
\langle\Psi_\alpha|\Psi_\alpha\rangle
=|\det G(\boldsymbol\zeta_\alpha,\boldsymbol\zeta_\alpha)|.
\label{em:physical-norm}
\end{equation}

\begin{figure}[t]
\centering
\includegraphics[width=0.6\columnwidth]{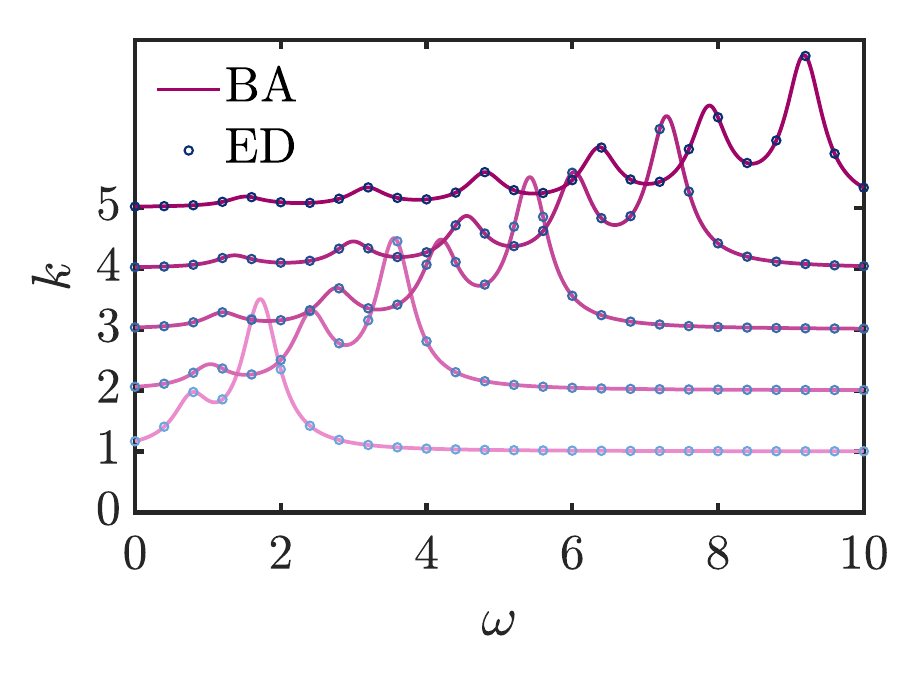}
\caption{
Total charge-density spectra $S_{\rho\rho}(k,\omega)$ of the interacting $\nu=4/3$ edge for $k=1,\ldots,5$.
Solid curves and open circles show the Bethe ansatz and conformal-basis ED results, respectively.
The parameters and Lorentzian broadening are the same as in Fig.~\ref{fig:edge-density-limits}(c).
Each spectrum is normalized to a peak height of $2.5$ and shifted vertically by $k$.
The ED points are displayed at frequency intervals of $d\omega=0.4$.
}
\label{fig:end-density-verification}
\end{figure}

\textit{Density form factors.}---
Based on the results above, 
we further express the total charge-density form factors in terms of a single $k\times k$ Slavnov determinant.
The total density mode is $\rho_P=\rho_{1,P}+\rho_{2,P}$.
The normalized density source is defined by $\rho_{-P}|0\rangle=e\sqrt{\nu k}|\rho;k\rangle$.
At fixed $w_\beta$, the $x$ equations in Eq.~\eqref{eq:gaudin-bethe-equations} define a finite $\mathfrak{sl}(2)$ Gaudin problem, with residues $-1$ at zero and $2$ at each $w_\beta$.
We normalize its highest-weight vector to unit bilinear norm.
The finite Bethe vectors have the bilinear Slavnov overlap $\det\mathsf H/\det\mathsf C$~\cite{Slavnov1989,Claeys2017} for on-shell $x$ roots and generic off-shell variables $y_1,\ldots,y_k$, with
\begin{equation}
\begin{aligned}
\mathsf H_{ij}
&=\frac{-y_j^{-1}+2\sum_{\beta=1}^k(y_j-w_\beta)^{-1}-2\sum_{l\ne i}(y_j-x_l)^{-1}}{(x_i-y_j)^2},\\
\mathsf C_{ij}&=\frac{1}{x_i-y_j}.
\end{aligned}
\label{em:finite-slavnov}
\end{equation}
Each Slavnov column becomes polynomial in $y$ after multiplication by $y\prod_{\beta=1}^k(y-w_\beta)\prod_{j=1}^k(x_j-y)$.
The density source acts on these columns through value and first-derivative functionals at $y=w_\beta$.
We further reduce the resulting confluent sum to a single $k\times k$ determinant with kernel and replacement column
\begin{equation}
\begin{aligned}
\mathsf A_{i\beta}
&=\frac{(x_i+w_\beta)\prod_{j=1}^k(x_j-w_\beta)}{(x_i-w_\beta)^3\prod_{\gamma\ne\beta}(w_\beta-w_\gamma)},\\
\mathsf b_i
&=-\frac{2\prod_{j\ne i}(x_j-x_i)}{\prod_{\gamma=1}^k(x_i-w_\gamma)}.
\end{aligned}
\label{em:density-kernel}
\end{equation}
Here $x_i,w_\beta$ are the roots of $|\Psi_\alpha\rangle$, and $\mathsf A^{[1]}$ is obtained from $\mathsf A$ by replacing its first column with $\mathsf b$.
The remaining prefactor follows by weighting each Bethe equation with its rapidity and summing,
\begin{equation}
2k-\sum_{\beta=1}^k\sum_{r=1}^2\frac{w_\beta}{w_\beta-z_r}
=k(\kappa+4).
\label{em:density-source-prefactor}
\end{equation}
With the physical normalization in Eq.~\eqref{em:physical-norm}, the total charge-density form factor is
\begin{equation}
\begin{aligned}
F_{\rho,\alpha}(P)
&=\frac{\langle0|\rho_P|\Psi_\alpha\rangle}{\sqrt{|\det G|}}
=\frac{e\sqrt{\nu k}\langle\rho;k|\Psi_\alpha\rangle}{\sqrt{|\det G|}}\\
&=\frac{e\sqrt{\nu}k\prod_{\beta<\gamma}(w_\gamma-w_\beta)}
{d\sqrt{|\det G|}\prod_{\beta=1}^k w_\beta\prod_{i<j}(x_j-x_i)}
\det\mathsf A^{[1]},
\end{aligned}
\label{em:density-form-factor}
\end{equation}
where $G=G(\boldsymbol\zeta_\alpha,\boldsymbol\zeta_\alpha)$ is the full $2k\times2k$ Gaudin matrix.
For a complete orthonormal set of physical Bethe states at $P=2\pi k/L$, Eq.~\eqref{eq:edge-density-response} becomes
\begin{equation}
S_{\rho\rho}(P,\omega)
=2\pi\sum_\alpha|F_{\rho,\alpha}(P)|^2\delta(\omega-E_\alpha),
\label{em:density-spectrum}
\end{equation}
where $E_\alpha$ is given by Eq.~\eqref{eq:gaudin-bethe-energy}.
The Bethe-ansatz spectra in Fig.~\ref{fig:end-density-verification} are evaluated using Eqs.~\eqref{em:density-form-factor} and~\eqref{em:density-spectrum}.
Their peak positions and normalized line shapes agree with conformal-basis ED for $k=1,\ldots,5$.

\endgroup


\clearpage


\begin{widetext}

\begin{center}
\textbf{Supplemental Material for ``Integrable Halperin fractional quantum Hall edges beyond free theory''}
\end{center}

\setcounter{table}{0}
\renewcommand{\thetable}{S\arabic{table}}
\setcounter{figure}{0}
\renewcommand{\thefigure}{S\arabic{figure}}
\setcounter{equation}{0}
\renewcommand{\theequation}{S\arabic{equation}}

\setcounter{section}{0}
\setcounter{secnumdepth}{2}
\renewcommand{\thesection}{\Roman{section}}

This Supplemental Material provides the technical derivations and extended results supporting the main text. We map the edge Hamiltonians of the two Halperin families to the two-site generalized affine $A_1^{(1)}$ Gaudin model at levels $(1,1)$. We explicitly construct the spin-$3$ and spin-$5$ charges to prove the existence of mutually commuting local conserved charges at every positive odd spin. On a circle, we derive Gaudin-determinant formulas for Bethe-state norms and a confluent Slavnov determinant for total charge-density form factors in the $q_\rho=\eta=0$ sector. We use these formulas to compute the density response of the $\nu=4/3$ edge. In the infinite-edge limit, we determine the continuum thresholds for nonzero interaction and tunneling. The continuum carries all spectral weight for $v_2<v_\rho<v_1$. By contrast, an additional delta peak appears at the lower threshold for $v_\rho\leq v_2$ and at the upper threshold for $v_\rho\geq v_1$.

\tableofcontents


\section{Two-site generalized affine Gaudin model}
\label{sec:sm-gaudin}
This section establishes the correspondence between the two-site generalized affine $A_1^{(1)}$ Gaudin model at levels $(1,1)$ and the physical edge Hamiltonian.
Starting from a brief review of the Gaudin limit of the XXX chain, we construct the affine current realization.
Building on this framework, we show that the affine transfer matrix commutes with the generalized Gaudin Hamiltonians and derive the explicit map to the edge couplings.
The structure of this section is summarized in Fig.~\ref{fig:sm-gaudin-flowchart}.
The construction follows Refs.~\cite{Faddeev:1996iy,Bazhanov:1998dq,KotousovLukyanov2021}.
Throughout this section, $\lambda,\mu$ denote spectral parameters, $\bar{x},\bar{y}$ denote angular coordinates of period $2\pi$, and $z_a$ denote fixed Gaudin site parameters.
The plane coordinates $z,w$ are independent of the site parameters.
The tunneling amplitude $J$ carries no indices, unlike the currents $J^{A(a)}$.

\begin{figure*}
\centering
\begingroup
\definecolor{gaudinInk}{HTML}{262E3A}
\definecolor{gaudinGray}{HTML}{707884}
\definecolor{gaudinDashed}{HTML}{78808C}
\definecolor{gaudinLattice}{HTML}{F2F3F5}
\definecolor{gaudinField}{HTML}{E5EFFA}
\definecolor{gaudinBlue}{HTML}{24548C}
\definecolor{gaudinGold}{HTML}{C4800C}
\definecolor{gaudinEdge}{HTML}{FFF1D6}
\resizebox{\textwidth}{!}{%
\begin{tikzpicture}[
  >=stealth, x=1cm, y=1cm, text=gaudinInk,
  font=\fontsize{10.95pt}{13.6pt}\selectfont,
  box/.style={draw=gaudinInk, fill=white, line width=.6pt, rounded corners=3pt,
    inner sep=3pt, minimum height=1.70cm, align=center},
  heading/.style={anchor=west, inner sep=0pt,
    font=\fontsize{10.95pt}{13.6pt}\selectfont\bfseries},
  note/.style={font=\fontsize{10pt}{12pt}\selectfont, inner sep=2pt},
  tag/.style={circle, text=white, inner sep=0pt, minimum size=.54cm,
    font=\fontsize{10pt}{12pt}\selectfont\bfseries},
  construction/.style={->, draw=gaudinInk, line width=1pt},
  analogy/.style={->, draw=gaudinDashed, line width=.9pt,
    dash pattern=on 3pt off 2.2pt}
]
\path[use as bounding box] (-.105,-.12) rectangle (18.205,9.805);
\fill[gaudinLattice,rounded corners=5pt] (0,6.80) rectangle (18.10,9.70);
\fill[gaudinField,rounded corners=5pt] (0,2.60) rectangle (18.10,5.50);
\node[heading,text=gaudinGray] at (.33,9.34)
  {Lattice: spins $\mathbf S_i$ at sites $z_i$};
\node[heading,text=gaudinBlue] at (.33,3.05)
  {Field theory: currents $J^{A(a)}(\bar{x})$ at two sites};

\node[box,minimum width=3.70cm] (lax) at (2.15,7.95)
  {$R$-matrix,\\[2pt]local $L_{Ai}(\lambda)$};
\node[box,minimum width=5.50cm] (latticeTransfer) at (7.75,7.95)
  {Transfer matrix\\[2pt]$\tau(\lambda)=\operatorname{tr}_A\prod_i L_{Ai}(\lambda)$};
\node[box,minimum width=4.70cm] (magnet) at (15.55,7.95)
  {Gaudin magnet\\[2pt]$H_i=\sum_{j\ne i}\dfrac{\mathbf S_i\cdot\mathbf S_j}{z_i-z_j}$};
\node[box,minimum width=3.70cm] (vertices) at (2.15,4.35)
  {Dressed vertices\\[2pt]$V_\pm(\bar{x})$, twist $D$};
\node[box,minimum width=5.50cm] (affineTransfer) at (7.75,4.35)
  {Transfer matrix\\[2pt]$\tau(\lambda)=\operatorname{tr}\bigl[D^2\mathcal P\exp\int K_\lambda\bigr]$};
\node[box,minimum width=4.70cm] (generalized) at (15.55,4.35)
  {Generalized Gaudin\\[2pt]$H_{\rm gen}^{(1)},\ H_{\rm gen}^{(2)}$};
\node[box,minimum width=7.50cm,draw=gaudinGold,fill=gaudinEdge,line width=.9pt]
  (edge) at (14.15,.85)
  {Edge Hamiltonian\\[2pt]$\mathscr H_{\rm AGFT}=\frac{2\pi}{L}
  \bigl(c_1\widetilde H_{\rm gen}^{(1)}+c_2\widetilde H_{\rm gen}^{(2)}\bigr)$};

\draw[construction] (lax.east) -- (latticeTransfer.west);
\draw[construction] (latticeTransfer.east) --
  node[note,above] {Gaudin limit} node[note,below] {$\eta\to0$} (magnet.west);
\draw[construction] (vertices.east) -- (affineTransfer.west);
\draw[construction,<->] (affineTransfer.east) --
  node[note,above] {$[H_{\rm gen}^{(a)},\tau(\lambda)]=0$} (generalized.west);
\draw[construction] (generalized.south) --
  node[pos=.72,note,left=5pt] {$(c_1,c_2,\beta,z_2/z_1)\leftrightarrow(v_\rho,v_n,u,J)$}
  (generalized.south |- edge.north);
\draw[analogy] (lax.south) -- (vertices.north);
\draw[analogy] (latticeTransfer.south) --
  node[note,right=5pt] {sites $\to$ circle} (affineTransfer.north);
\draw[analogy] (magnet.south) --
  node[note,left=5pt] {spins $\to$ currents} (generalized.north);

\foreach \target/\letter in {lax/B,latticeTransfer/B,magnet/A}
  \node[tag,fill=gaudinGray] at ([xshift=.4mm,yshift=-.4mm]\target.north west) {\letter};
\foreach \target/\letter in {vertices/D,affineTransfer/E,generalized/C}
  \node[tag,fill=gaudinBlue] at ([xshift=.4mm,yshift=-.4mm]\target.north west) {\letter};
\node[tag,fill=gaudinGold] at ([xshift=.4mm,yshift=-.4mm]edge.north west) {F};

\draw[construction] (.30,1.18) -- (1.60,1.18) node[note,right] {construction};
\draw[analogy] (.30,.52) -- (1.60,.52) node[note,right] {analogy};
\end{tikzpicture}%
}%
\endgroup
\caption{Structure of Sec.~\ref{sec:sm-gaudin}.
The letters refer to its subsections.
Top row: the lattice Gaudin magnet, whose Hamiltonians are obtained by expanding the transfer matrix.
Bottom row: the field theory, where the transfer matrix and the Hamiltonians are constructed separately and shown to commute.
Solid arrows denote constructions and dashed arrows denote analogies.}
\label{fig:sm-gaudin-flowchart}
\end{figure*}
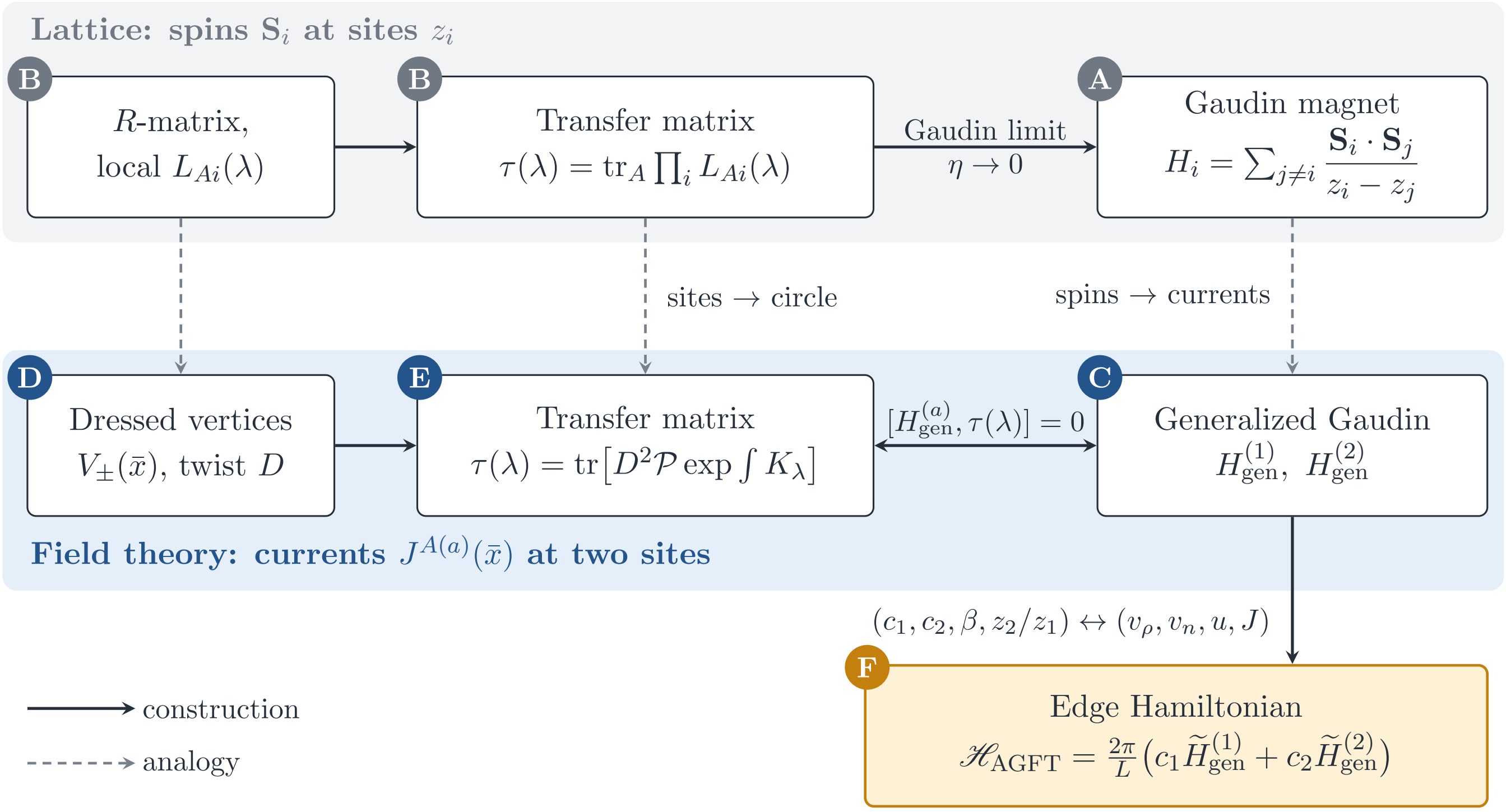

\subsection{Gaudin magnet}
We begin with the lattice version of the model, the Gaudin magnet~\cite{Gaudin1976}.
It consists of $N$ quantum spins $\mathbf S_i$ attached to sites labeled by distinct complex numbers $z_i$, with couplings that depend only on the differences $z_i-z_j$.
It has three features that guide the field-theory construction below.
First, there is one Hamiltonian $H_i$ per site, and all of them commute with one another.
Second, the $H_i$ belong to a commuting family that depends on a spectral parameter $\lambda$; in the lattice model they are its residues at the sites $z_i$.
Third, their common eigenstates are given by a Bethe ansatz.
In the field theory, each spin is replaced by a level-one $\widehat{\mathfrak{sl}}(2)$ current algebra, only two sites are kept, and the model is deformed by one further parameter $\beta$; the two site Hamiltonians then become the two commuting local Hamiltonians $H_{\rm gen}^{(1,2)}$ of Eq.~\eqref{eq:sm-generalized-hamiltonians}, whose linear combination is $\mathscr H_{\mathrm{AGFT}}$.

Consider $N$ spins with
\begin{equation}
[S_i^a,S_j^b]=i\delta_{ij}\epsilon^{abc}S_i^c,
\quad
H_i=\sum_{j\ne i}\frac{\mathbf S_i\cdot\mathbf S_j}{z_i-z_j},
\quad z_i\ne z_j.
\label{eq:sm-finite-gaudin}
\end{equation}
The commutator $[H_i,H_j]$ reduces to terms involving three distinct sites.
Using $[\mathbf S_i\cdot\mathbf S_j,\mathbf S_j\cdot\mathbf S_k]=-i \mathbf S_i\cdot(\mathbf S_j\times\mathbf S_k)$ for distinct $i,j,k$, these terms combine into
\begin{equation}
[H_i,H_j]=-i\sum_{k\ne i,j}\mathbf S_i\cdot(\mathbf S_j\times\mathbf S_k)
\left[\frac{1}{(z_i-z_j)(z_j-z_k)}
+\frac{1}{(z_j-z_k)(z_k-z_i)}
+\frac{1}{(z_k-z_i)(z_i-z_j)}\right].
\end{equation}
Their coefficients vanish by
\begin{equation}
\frac{1}{(z_i-z_j)(z_j-z_k)}
+\frac{1}{(z_j-z_k)(z_k-z_i)}
+\frac{1}{(z_k-z_i)(z_i-z_j)}=0.
\end{equation}
Consequently,
\begin{equation}
[H_i,H_j]=0,
\quad [H_i,\mathbf S_{\rm tot}]=0,
\quad \sum_{i=1}^{N}H_i=0,
\quad \mathbf S_{\rm tot}=\sum_i\mathbf S_i.
\label{eq:sm-finite-gaudin-commute}
\end{equation}
The last relation leaves at most $N-1$ independent $H_i$.
A Hamiltonian for time evolution may be chosen as a linear combination $\sum_i c_iH_i$.

The $H_i$ can be collected into a single generating function.
With $\mathbf L(\lambda)=\sum_i\mathbf S_i/(\lambda-z_i)$, partial fractions give
\begin{equation}
\frac12 \mathbf L(\lambda)\cdot\mathbf L(\lambda)
=\sum_i\left[\frac{s_i(s_i+1)/2}{(\lambda-z_i)^2}+\frac{H_i}{\lambda-z_i}\right],
\label{eq:sm-finite-gaudin-generating}
\end{equation}
where $s_i$ is the spin at site $i$.
Since the Casimirs $\mathbf S_i^2$ are constants and the $H_i$ commute, these operators commute for all values of $\lambda$, and each $H_i$ is the residue of this commuting family at $\lambda=z_i$.
The direct check above does not, however, construct the common eigenstates.
In the next subsection, the same family is obtained as a limit of the transfer matrix of an inhomogeneous XXX chain, which also provides the algebraic Bethe ansatz for its eigenstates.

\subsection{Algebraic Bethe ansatz and the Gaudin limit}
The algebraic Bethe ansatz~\cite{Faddeev:1996iy} constructs both the commuting family and its common eigenstates from the following ingredients.
\begin{enumerate}
\item An $R$-matrix $R_{AB}(\lambda)$ acting on two copies $A,B$ of an auxiliary space and satisfying the Yang-Baxter equation.
\item A local operator $L_{Ai}(\lambda)$ for each site $i$, acting on the auxiliary space and on site $i$, which satisfies the exchange relation $R_{AB}(\lambda-\mu)L_{Ai}(\lambda)L_{Bi}(\mu)=L_{Bi}(\mu)L_{Ai}(\lambda)R_{AB}(\lambda-\mu)$.
For the spin-$1/2$ chain below, $L_{Ai}(\lambda)=R_{Ai}(\lambda-z_i)$, and this relation is the Yang-Baxter equation itself.
\item The monodromy matrix $M_A(\lambda)$, the ordered product of the $L_{Ai}(\lambda)$ over all sites.
It is a matrix in the auxiliary space whose entries $A(\lambda),B(\lambda),C(\lambda),D(\lambda)$ are operators on the physical spins.
Since operators at different sites commute, $M_A(\lambda)$ satisfies the same exchange relation as each $L_{Ai}(\lambda)$, which gives the exchange relations among its entries; we refer to it as the RMM relation.
\item The transfer matrix $\tau(\lambda)=\operatorname{tr}_AM_A(\lambda)$.
The exchange relation implies $[\tau(\lambda),\tau(\mu)]=0$, so $\tau(\lambda)$ generates a family of mutually commuting operators.
They are conserved charges of any Hamiltonian that belongs to this family.
\item A reference state $|\Omega\rangle$ that is annihilated by $C(\lambda)$ and is an eigenstate of $A(\lambda)$ and $D(\lambda)$.
\item Bethe states, obtained by acting on $|\Omega\rangle$ with the creation operators $B(\lambda_\alpha)$.
Moving $A$ and $D$ through the $B$'s with the exchange relations of item~3 produces an eigenvalue term and unwanted terms.
The unwanted terms cancel when the roots $\lambda_\alpha$ satisfy the Bethe equations.
\end{enumerate}
We carry out these steps for the spin-$1/2$ XXX chain with inhomogeneities $z_i$, which play the role of the Gaudin sites, and then take the limit in which the chain reduces to the Gaudin magnet.

For the spin-$1/2$ XXX chain, let
\begin{equation}
R_{AB}(\lambda)=\lambda I+\eta P_{AB}
=\begin{pmatrix}
\lambda+\eta&0&0&0\\
0&\lambda&\eta&0\\
0&\eta&\lambda&0\\
0&0&0&\lambda+\eta
\end{pmatrix}_{AB}.
\label{eq:aba-R-abc}
\end{equation}
Here $P_{AB}$ exchanges two copies of $\mathbb C^2$.
The parameter $\eta$ in this subsection is the rational deformation parameter, independent of the neutral-parity label used elsewhere in the paper.
It remains variable because the Gaudin limit is $\eta\to0$.
The Yang-Baxter equation is
\begin{equation}
R_{AB}(\lambda-\mu)R_{AC}(\lambda)R_{BC}(\mu)
=R_{BC}(\mu)R_{AC}(\lambda)R_{AB}(\lambda-\mu).
\label{eq:aba-YBE}
\end{equation}
We use the ascending site order
\begin{equation}
M_A(\lambda)
=R_{A1}(\lambda-z_1)\cdots R_{AN}(\lambda-z_N)
=\begin{pmatrix}
A(\lambda)&B(\lambda)\\C(\lambda)&D(\lambda)
\end{pmatrix}_A,
\quad
\tau(\lambda)=\operatorname{tr}_A M_A(\lambda).
\label{eq:sm-xxx-monodromy}
\end{equation}
The local Yang-Baxter equations imply
\begin{equation}
R_{AB}(\lambda-\mu)M_A(\lambda)M_B(\mu)
=M_B(\mu)M_A(\lambda)R_{AB}(\lambda-\mu),
\quad [\tau(\lambda),\tau(\mu)]=0  ~,
\label{eq:sm-xxx-rmm}
\end{equation}
which is known as the RMM relation.
The trace is over the auxiliary space only.

On the reference state $|\Omega\rangle=|\uparrow\cdots\uparrow\rangle$,
\begin{equation}
\begin{aligned}
A(\lambda)|\Omega\rangle&=A_0(\lambda)|\Omega\rangle,
& A_0(\lambda)&=\prod_j(\lambda-z_j+\eta),\\
D(\lambda)|\Omega\rangle&=D_0(\lambda)|\Omega\rangle,
& D_0(\lambda)&=\prod_j(\lambda-z_j),\\
C(\lambda)|\Omega\rangle&=0.
\end{aligned}
\label{eq:sm-xxx-vacuum}
\end{equation}
Multiplying the triangular local matrices in the order of Eq.~\eqref{eq:sm-xxx-monodromy} gives
\begin{equation}
B(\lambda)|\Omega\rangle
=\eta\sum_j
\left[\prod_{i<j}(\lambda-z_i+\eta)\right]
\left[\prod_{i>j}(\lambda-z_i)\right]S_j^-|\Omega\rangle.
\label{eq:sm-xxx-one-magnon}
\end{equation}
For the homogeneous chain, the coefficient is
$\eta(\lambda+\eta)^{j-1}\lambda^{N-j}$.
Reversing the monodromy order reverses these two exponents.
The Heisenberg Hamiltonian is the familiar example of a Hamiltonian that belongs to the commuting family.
For the homogeneous periodic chain with $N\ge2$, regularity $R(0)=\eta P$ gives
\begin{equation}
H_{\rm XXX}
=\sum_{j=1}^{N}\mathbf S_j\cdot\mathbf S_{j+1}
=\frac{\eta}{2}\tau(0)^{-1}\tau'(0)-\frac{N}{4}I,
\quad \mathbf S_{N+1}=\mathbf S_1,
\quad \eta\ne0.
\label{eq:sm-xxx-hamiltonian}
\end{equation}

Written out in components, the RMM relation in Eq.~\eqref{eq:sm-xxx-rmm} contains
\begin{equation}
\begin{aligned}
[B(\lambda),B(\mu)]&=0,\\
A(\mu)B(\lambda)&=\frac{\mu-\lambda-\eta}{\mu-\lambda} B(\lambda)A(\mu)+\frac{\eta}{\mu-\lambda} B(\mu)A(\lambda),\\
D(\mu)B(\lambda)&=\frac{\mu-\lambda+\eta}{\mu-\lambda} B(\lambda)D(\mu)-\frac{\eta}{\mu-\lambda} B(\mu)D(\lambda).
\end{aligned}
\label{eq:sm-xxx-exchange}
\end{equation}
In the last two relations, the first term keeps the arguments of the two operators, and the second term exchanges them.
Since $[B(\lambda),B(\mu)]=0$, consider
$|\Psi\rangle=\prod_{\alpha=1}^{r}B(\lambda_\alpha)|\Omega\rangle$.
The RMM algebra gives the off-shell action
\begin{equation}
\tau(\mu)|\Psi\rangle
=\Lambda(\mu)|\Psi\rangle
+\sum_{\alpha=1}^{r}\frac{\eta\mathcal F_\alpha}{\mu-\lambda_\alpha}
B(\mu)\prod_{\gamma\ne\alpha}B(\lambda_\gamma)|\Omega\rangle,
\label{eq:trans_action_Bethe}
\end{equation}
where
\begin{equation}
\begin{aligned}
\Lambda(\mu)
&=A_0(\mu)\prod_\alpha
\frac{\mu-\lambda_\alpha-\eta}{\mu-\lambda_\alpha}
+D_0(\mu)\prod_\alpha
\frac{\mu-\lambda_\alpha+\eta}{\mu-\lambda_\alpha},\\
\mathcal F_\alpha
&=A_0(\lambda_\alpha)\prod_{\gamma\ne\alpha}
\frac{\lambda_\alpha-\lambda_\gamma-\eta}{\lambda_\alpha-\lambda_\gamma}
-D_0(\lambda_\alpha)\prod_{\gamma\ne\alpha}
\frac{\lambda_\alpha-\lambda_\gamma+\eta}{\lambda_\alpha-\lambda_\gamma}.
\end{aligned}
\label{eq:sm-xxx-off-shell}
\end{equation}
The eigenvalue $\Lambda(\mu)$ comes from moving $A(\mu)$ and $D(\mu)$ through every $B(\lambda_\alpha)$ with the first term of Eq.~\eqref{eq:sm-xxx-exchange}.
All other terms contain $B(\mu)$ in place of one $B(\lambda_\alpha)$; these are the unwanted terms.
For distinct nonsingular roots, the unwanted terms vanish when
\begin{equation}
\prod_j\frac{\lambda_\alpha-z_j+\eta}{\lambda_\alpha-z_j}
=\prod_{\gamma\ne\alpha}
\frac{\lambda_\alpha-\lambda_\gamma+\eta}
{\lambda_\alpha-\lambda_\gamma-\eta}.
\label{eq:sm-xxx-bethe}
\end{equation}
A nonzero vector satisfying these equations is a transfer-matrix eigenvector.

The Gaudin magnet is the limit $\eta\to0$ at fixed $z_i$.
Since $R_{Ai}(\lambda-z_i)=(\lambda-z_i)\big[I+\eta P_{Ai}/(\lambda-z_i)\big]$, each ingredient above becomes a power series in $\eta$, and its first nontrivial order reproduces the corresponding Gaudin object.
Remove the scalar factor $D_0(\lambda)$ before taking the Gaudin limit,
\begin{equation}
\widehat M_A(\lambda)=\frac{M_A(\lambda)}{D_0(\lambda)}
=I+\eta\sum_i\frac{P_{Ai}}{\lambda-z_i}
+\eta^2\sum_{i<j}\frac{P_{Ai}P_{Aj}}
{(\lambda-z_i)(\lambda-z_j)}+O(\eta^3).
\label{eq:sm-gaudin-monodromy-limit}
\end{equation}
Taking the auxiliary trace is essential.
Before the trace, the term of order $\eta$ is an operator on the auxiliary space; after it, the terms of order $\eta^0$ and $\eta^1$ are scalars, so the first nontrivial operator appears at order $\eta^2$.
Using $\operatorname{tr}_A P_{Ai}=I$ and
$\operatorname{tr}_A(P_{Ai}P_{Aj})=P_{ij}$ yields
\begin{equation}
\begin{aligned}
\widehat\tau(\lambda)
&=2I+\eta\sum_i\frac{I}{\lambda-z_i}
+\eta^2\tau^{(2)}(\lambda)+O(\eta^3),\\
\tau^{(2)}(\lambda)
&=\sum_{i<j}\frac{P_{ij}}{(\lambda-z_i)(\lambda-z_j)}
=2\sum_i\frac{H_i}{\lambda-z_i}
+\frac12\sum_{i<j}\frac{I}{(\lambda-z_i)(\lambda-z_j)}.
\end{aligned}
\label{eq:sm-gaudin-transfer-residues}
\end{equation}
The last equality follows from $P_{ij}=2\mathbf S_i\cdot\mathbf S_j+\tfrac12I$ and partial fractions.
Thus the Gaudin Hamiltonians are residues of the $\eta^2$ coefficient after subtracting its scalar part.
Up to a scalar function of $\lambda$, $\tau^{(2)}(\lambda)$ is $\mathbf L(\lambda)\cdot\mathbf L(\lambda)$ of Eq.~\eqref{eq:sm-finite-gaudin-generating}.
The lower coefficients are scalar, so the $\eta^4$ term in
$[\widehat\tau(\lambda),\widehat\tau(\mu)]=0$ gives
$[\tau^{(2)}(\lambda),\tau^{(2)}(\mu)]=0$.

The creation operator has a different leading order,
\begin{equation}
B_{\rm G}(\lambda)
=\lim_{\eta\to0}\frac{B(\lambda)}{\eta D_0(\lambda)}
=\sum_j\frac{S_j^-}{\lambda-z_j}.
\label{eq:sm-gaudin-B}
\end{equation}
For a nonsingular branch of roots with finite limits, the normalized product of $r$ XXX creation operators tends to
$|\Psi_{\rm G}\rangle=\prod_{\alpha=1}^{r}B_{\rm G}(\lambda_\alpha)|\Omega\rangle$.
Expanding Eq.~\eqref{eq:sm-xxx-bethe} to first order in $\eta$ gives
\begin{equation}
\sum_j\frac{1}{\lambda_\alpha-z_j}
-2\sum_{\gamma\ne\alpha}\frac{1}{\lambda_\alpha-\lambda_\gamma}=0.
\label{eq:sm-gaudin-bethe}
\end{equation}
The transfer eigenvalue at order $\eta^2$ is
\begin{equation}
\Lambda^{(2)}(\mu)
=\sum_{i<j}\frac{1}{(\mu-z_i)(\mu-z_j)}
-\sum_{i,\alpha}\frac{1}{(\mu-z_i)(\mu-\lambda_\alpha)}
+2\sum_{\alpha<\gamma}
\frac{1}{(\mu-\lambda_\alpha)(\mu-\lambda_\gamma)}.
\end{equation}
The Bethe equations cancel its poles at the roots.
Comparing site residues with Eq.~\eqref{eq:sm-gaudin-transfer-residues} gives
\begin{equation}
H_i|\Psi_{\rm G}\rangle=E_i|\Psi_{\rm G}\rangle,
\quad
E_i=\frac14\sum_{j\ne i}\frac{1}{z_i-z_j}
-\frac12\sum_\alpha\frac{1}{z_i-\lambda_\alpha}.
\label{eq:sm-gaudin-energies}
\end{equation}
The orders $\eta$ in $B$ and $\eta^2$ in the transfer matrix describe different operator expansions and are consistent with one another.

As an example, take two sites, $N=2$, as in the field theory below.
Without Bethe roots, $|\Psi_{\rm G}\rangle=|\uparrow\uparrow\rangle$ belongs to the triplet, and Eq.~\eqref{eq:sm-gaudin-energies} gives $E_1=\tfrac14/(z_1-z_2)$.
With one root, Eq.~\eqref{eq:sm-gaudin-bethe} gives $\lambda=(z_1+z_2)/2$, so that $B_{\rm G}(\lambda)|\uparrow\uparrow\rangle\propto(S_1^--S_2^-)|\uparrow\uparrow\rangle$ is the singlet, with $E_1=-\tfrac34/(z_1-z_2)$.
Both agree with $H_1=\mathbf S_1\cdot\mathbf S_2/(z_1-z_2)$, since $\mathbf S_1\cdot\mathbf S_2$ equals $\tfrac14$ on the triplet and $-\tfrac34$ on the singlet.

The field theory below follows the same pattern, with two differences.
The spins are replaced by level-one currents, and the monodromy matrix becomes an ordered exponential of vertex operators along the spatial circle, which satisfies the exchange relation with the trigonometric $R$-matrix in Eq.~\eqref{eq:sm-trigonometric-R}.
Its trace gives mutually commuting transfer matrices, but their conservation under the local Hamiltonians is not automatic and is shown separately (Sec.~\ref{sec:sm-gaudin} E).
The Bethe states of the edge theory (Sec.~\ref{sec:sm-aba-results}) are not built from the entries of this monodromy matrix.
They generalize the Gaudin vector $\prod_\alpha B_{\rm G}(\lambda_\alpha)|\Omega\rangle$ above: since the affine algebra has two lowering generators, they carry two kinds of Bethe roots.

\subsection{Level-one current modules and affine Hamiltonians}
In the field theory, each site $a=1,2$ carries currents $J^{A(a)}(\bar{x})$ on a circle in place of a single spin.
Their zero modes still form a spin algebra, and the remaining modes extend it to the current algebra below.
At level one, each current algebra is realized by a single chiral boson $\phi_a$.
The two sites thus provide two bosons, which will be identified with the two edge modes through $\phi_\rho=(\phi_1+\phi_2)/\sqrt2$ and $\phi_n=(\phi_1-\phi_2)/\sqrt2$, as in Eq.~\eqref{eq:sm-edge-field-map}.

Concretely, we replace each finite spin algebra by a commuting copy of
$\widehat{\mathfrak{sl}}(2)_1$,
\begin{equation}
\begin{aligned}\relax
[J_m^{3(a)},J_n^{3(b)}]&=\frac{m}{2}\delta_{ab}\delta_{m+n,0}I,\\
[J_m^{3(a)},J_n^{\pm(b)}]&=\pm\delta_{ab}J_{m+n}^{\pm(a)},\\
[J_m^{+(a)},J_n^{-(b)}]&=\delta_{ab}
\left(2J_{m+n}^{3(a)}+m\delta_{m+n,0}I\right),\\
[J_m^{\pm(a)},J_n^{\pm(b)}]&=0,
\quad a,b=1,2.
\end{aligned}
\label{eq:sm-affine-algebra}
\end{equation}
The plane currents have the Laurent expansion
$J^{A(a)}(z)=\sum_nJ_n^{A(a)}z^{-n-1}$.
Two bosons normalized by
$\phi_a(w)\phi_b(z)\sim-\delta_{ab}\log(w-z)$ realize these currents as
\begin{equation}
J^{3(a)}(z)=\frac{i}{\sqrt2}\partial_z\phi_a(z),
\quad
J^{\pm(a)}(z)=\normord{e^{\pm i\sqrt2\phi_a(z)}}.
\label{eq:sm-g-currents}
\end{equation}
For example, Wick contraction gives
\begin{equation}
J^{+(a)}(w)J^{-(a)}(z)
=\frac{1}{(w-z)^2}
+\frac{i\sqrt2\partial_z\phi_a(z)}{w-z}+O(1)
=\frac{1}{(w-z)^2}+\frac{2J^{3(a)}(z)}{w-z}+O(1).
\end{equation}
The Sugawara field is
\begin{equation}
T^{(a)}(z)
=\frac13\left[
\normord{J^{3(a)}J^{3(a)}}
+\frac12\normord{J^{+(a)}J^{-(a)}}
+\frac12\normord{J^{-(a)}J^{+(a)}}
\right]
=-\frac12\normord{(\partial_z\phi_a)^2}.
\label{eq:sm-g-sugawara-current}
\end{equation}

On the circle with $z=e^{i\bar{x}}$, the chiral bosons admit the mode expansion
\begin{equation}
\phi_a(\bar{x})=\phi_{a0}+p_a \bar{x}
+i\sum_{n\ne0}\frac{a_n^{(a)}}{n}e^{-in\bar{x}},
\quad
[\phi_{a0},p_b]=i\delta_{ab},
\quad
[a_n^{(a)},a_m^{(b)}]=n\delta_{ab}\delta_{n+m,0}.
\label{eq:sm-circle-bosons}
\end{equation}
The currents on the circle are related to the currents on the plane by $J^{A(a)}(\bar{x})=zJ^{A(a)}(z)$ with $z=e^{i\bar{x}}$. Therefore, in circle normal ordering,
\begin{equation}
J^{3(a)}(\bar{x})=\frac{\partial_{\bar{x}}\phi_a(\bar{x})}{\sqrt2},
\quad
J^{\pm(a)}(\bar{x})=\normord{e^{\pm i\sqrt2\phi_a(\bar{x})}},
\quad
p_a=\sqrt2J_0^{3(a)}.
\label{eq:sm-circle-currents}
\end{equation}
We use the vacuum-subtracted cylinder density
$T^{(a)}(\bar{x})=\normord{(J^{3(a)}(\bar{x}))^2}
=\tfrac12\normord{(\partial_{\bar{x}}\phi_a)^2}$ in the Hamiltonians below.
Restoring cylinder Casimir constants only adds scalar terms.

We next fix the space of states.
This is needed because the vertex operators of the next subsection change the Cartan charges and map between different Fock modules.
Let $\mathcal F_p$ denote the oscillator Fock module with momentum $p$, rather than Cartan charge $p$.
The two integrable level-one modules are
\begin{equation}
\mathcal H_j=\bigoplus_{m\in j+\mathbb Z}\mathcal F_{\sqrt2m},
\quad j=0,\tfrac12.
\label{eq:sm-level-one-modules}
\end{equation}
Their basis states can be written as
\begin{equation}
\begin{aligned}
|j,m;\{N_n\}\rangle
&=\prod_{n>0}\frac{(a_{-n})^{N_n}}{\sqrt{n^{N_n}N_n!}}
|\sqrt2m\rangle,\\
J_0^3|j,m;\{N_n\}\rangle
&=m|j,m;\{N_n\}\rangle,\\
L_0|j,m;\{N_n\}\rangle
&=\left(m^2+\sum_{n>0}nN_n\right)|j,m;\{N_n\}\rangle.
\end{aligned}
\label{eq:sm-level-one-basis}
\end{equation}
The affine highest-weight state has $m=j$ and all $N_n=0$.
It is annihilated by $J_{n>0}^{A}$ and $J_0^+$.
The label $j$ specifies the affine module, while $m$ specifies the Cartan charge of a state within it.
For the untwisted current theory, retain all four tensor sectors,
\begin{equation}
\mathcal H
=\bigoplus_{j_1,j_2\in\{0,1/2\}}\mathcal H_{j_1,j_2},
\quad
\mathcal H_{j_1,j_2}=\mathcal H_{j_1}^{(1)}\otimes\mathcal H_{j_2}^{(2)}.
\label{eq:sm-two-site-space}
\end{equation}

The two-site affine Gaudin Hamiltonians, the analog of Eq.~\eqref{eq:sm-finite-gaudin}, are
\begin{equation}
\begin{aligned}
H_{\rm G}^{(1)}
&=\frac{1}{2(z_1-z_2)}
\int_0^{2\pi}\frac{\mathrm d\bar{x}}{2\pi}
\left[T^{(1)}+T^{(2)}-2\mathbf J^{(1)}\cdot\mathbf J^{(2)}\right]\\
&=\frac{1}{z_1-z_2}
\int_0^{2\pi}\frac{\mathrm d\bar{x}}{2\pi}
\left[\frac14\normord{(\partial_{\bar{x}}\phi_1-\partial_{\bar{x}}\phi_2)^2}
-\normord{\cos\left(\sqrt2(\phi_1-\phi_2)\right)}\right],
\quad H_{\rm G}^{(2)}=-H_{\rm G}^{(1)}.
\end{aligned}
\label{eq:sm-affine-gaudin}
\end{equation}
The invariant product means
$\mathbf J^{(1)}\cdot\mathbf J^{(2)}
=J^{3(1)}J^{3(2)}+\tfrac12(J^{+(1)}J^{-(2)}+J^{-(1)}J^{+(2)})$.
The opposite signs follow from the symmetric numerator and antisymmetric site denominator.
This pair is too restrictive for our purpose.
It contains only the combination $\phi_1-\phi_2$, so the charge mode does not appear, and since $H_{\rm G}^{(2)}=-H_{\rm G}^{(1)}$ there is only one independent Hamiltonian.

The generalized model depends additionally on $\beta$.
This parameter removes both restrictions.
For $(a,b)=(1,2)$ or $(2,1)$, its level-one Hamiltonians have the compact current form
\begin{equation}
\begin{aligned}
H_{\rm gen}^{(a)}
=\int_0^{2\pi}\frac{\mathrm d\bar{x}}{2\pi}\bigg[
&\frac{\normord{\big[(\beta+1)J^{3(a)}+(\beta-1)J^{3(b)}\big]^2}}
{2(1-\beta^2)}
+\frac{z_b}{z_a-z_b}\normord{(J^{3(a)}-J^{3(b)})^2}\\
&-\frac{z_aJ^{-(a)}J^{+(b)}+z_bJ^{+(a)}J^{-(b)}}{z_a-z_b}
\bigg].
\end{aligned}
\label{eq:sm-generalized-hamiltonians}
\end{equation}
This is $H_{\rm gen}^{(a)}=-\tfrac12 I_1^{(a)}$ in the normalization of Ref.~\cite{KotousovLukyanov2021}, up to scalar vacuum energies.
We assume $\beta\ne0$, $\beta^2\ne1$, and $z_1\ne z_2$.
The usual real deformation range is $0<\beta<1$, with other nonsingular parameters accessible by analytic continuation.
Since $(\beta+1)J^{3(a)}+(\beta-1)J^{3(b)}=\beta(J^{3(1)}+J^{3(2)})\pm(J^{3(1)}-J^{3(2)})$, with the upper sign for $a=1$, the parameter $\beta$ brings in the charge combination $\phi_1+\phi_2$ and couples it to $\phi_1-\phi_2$.
This coupling becomes the interaction $u$ of the edge Hamiltonian.
The two Hamiltonians are now independent, and a linear combination $c_1H_{\rm gen}^{(1)}+c_2H_{\rm gen}^{(2)}$ has four parameters, $c_1$, $c_2$, $\beta$ and $z_2/z_1$, matching the four couplings $v_\rho$, $v_n$, $u$ and $J$ of the edge, as given in Eq.~\eqref{eq:sm-edge-coupling-map}.
Adding the two densities gives
\begin{equation}
H_{\rm gen}^{(1)}+H_{\rm gen}^{(2)}
=\frac{2\beta^2}{1-\beta^2}P,
\quad
P=\int_0^{2\pi}\frac{\mathrm d\bar{x}}{2\pi}\left[T^{(1)}+T^{(2)}\right].
\label{eq:sm-generalized-sum}
\end{equation}
As $P$ generates circle translations, it commutes with the integral of either periodic density.
Equation~\eqref{eq:sm-generalized-sum} therefore also proves
$[H_{\rm gen}^{(1)},H_{\rm gen}^{(2)}]=0$.
The affine Gaudin relation $H_{\rm G}^{(2)}=-H_{\rm G}^{(1)}$ does not extend to this generalized pair.
The affine Gaudin limit requires the isotropic rescaling and subsequent scaling of site parameters described in Ref.~\cite{KotousovLukyanov2021}, rather than substitution of a regular value of $\beta$ in Eq.~\eqref{eq:sm-generalized-hamiltonians}.

\subsection{Dressed vertices, charge shifts, and exchange}
The monodromy matrix of the next subsection, Eq.~\eqref{eq:sm-affine-monodromy-transfer}, is an ordered exponential of vertex operators, which take the place of the local operators $L_{Ai}$ of the lattice.
This subsection defines these vertices and records the two properties used there: how they shift the Cartan charges, and the phase they acquire when two of them are exchanged.

Define the charge vectors and dressed vertices by
\begin{equation}
\begin{aligned}
\boldsymbol\alpha_1&=\frac1{\sqrt2}(\beta+1,\beta-1),
&V_\sigma^{(1)}&=\normord{e^{i\sigma\boldsymbol\alpha_1\cdot\boldsymbol\phi}},\\
\boldsymbol\alpha_2&=\frac1{\sqrt2}(\beta-1,\beta+1),
&V_\sigma^{(2)}&=\normord{e^{i\sigma\boldsymbol\alpha_2\cdot\boldsymbol\phi}},
\quad \sigma=\pm1.
\end{aligned}
\label{eq:sm-gaudin-vertices}
\end{equation}
Equivalently, each vertex is the jointly normal-ordered product of
$J^{\sigma(a)}$ and
$\exp[i\sigma(\beta-1)(\phi_1+\phi_2)/\sqrt2]$.
The circle normal ordering includes the Weyl-ordered zero-mode factor
$\exp[i\sigma\boldsymbol\alpha_a\cdot(\boldsymbol\phi_0+\mathbf p\bar{x})]$.

Since $[J_0^{3(b)},\phi_a]=-i\delta_{ab}/\sqrt2$,
\begin{equation}
[J_0^{3(b)},V_\sigma^{(a)}]
=\frac{\sigma}{2}(\beta-1+2\delta_{ab})V_\sigma^{(a)}.
\label{eq:sm-vertex-charges}
\end{equation}
For example,
\begin{equation}
\begin{aligned}
V_+^{(1)}:\quad
\mathcal F_{\sqrt2m_1}\otimes\mathcal F_{\sqrt2m_2}
&\longrightarrow
\mathcal F_{\sqrt2m_1+(\beta+1)/\sqrt2}
\otimes\mathcal F_{\sqrt2m_2+(\beta-1)/\sqrt2},\\
V_+^{(2)}:\quad
\mathcal F_{\sqrt2m_1}\otimes\mathcal F_{\sqrt2m_2}
&\longrightarrow
\mathcal F_{\sqrt2m_1+(\beta-1)/\sqrt2}
\otimes\mathcal F_{\sqrt2m_2+(\beta+1)/\sqrt2}.
\end{aligned}
\label{eq:sm-vertex-fock-maps}
\end{equation}
The opposite vertices reverse these momentum shifts.
The quantities $m_a$ are Cartan eigenvalues, while the Fock labels $\sqrt2m_a$ are momenta.
For generic $\beta$, a single dressed vertex is an intertwiner between Fock modules and does not preserve Eq.~\eqref{eq:sm-two-site-space}.
Intermediate modules must therefore be retained when multiplying vertices.
The charges are brought back by a vertex of the opposite sign.
The product $V_+^{(a)}V_-^{(b)}$ leaves both charges unchanged for $a=b$, and shifts $(m_1,m_2)$ by $(1,-1)$ for $(a,b)=(1,2)$ and by $(-1,1)$ for $(a,b)=(2,1)$, so it maps each $\mathcal H_{j_1,j_2}$ to itself.
In the transfer matrix the two signs always appear in equal numbers, as shown in Eq.~\eqref{eq:sm-transfer-charge-closure}.

We now turn to the exchange of two vertices.
On the plane, the contraction is a scalar factor multiplying a normal-ordered operator,
\begin{equation}
V_\sigma^{(a)}(w)V_{\sigma'}^{(b)}(z)
=(w-z)^{\sigma\sigma'(\beta^2-1+2\delta_{ab})}
\normord{\exp\left[
i\sigma\boldsymbol\alpha_a\cdot\boldsymbol\phi(w)
+i\sigma'\boldsymbol\alpha_b\cdot\boldsymbol\phi(z)\right]}.
\label{eq:sm-vertex-contraction}
\end{equation}
This follows from
$\boldsymbol\alpha_a\cdot\boldsymbol\alpha_b=\beta^2-1+2\delta_{ab}$.
On the circle, Eq.~\eqref{eq:sm-circle-bosons} gives
$[\phi_a(\bar{x}),\phi_b(\bar{y})]=-i\pi\delta_{ab}$ for $0<\bar{x}-\bar{y}<2\pi$.
The exchange relation is therefore
\begin{equation}
V_\sigma^{(a)}(\bar{x})V_{\sigma'}^{(b)}(\bar{y})
=q^{2\sigma\sigma'}V_{\sigma'}^{(b)}(\bar{y})V_\sigma^{(a)}(\bar{x}),
\quad
q=-e^{i\pi(\beta^2-1)/2}=e^{i\pi(\beta^2+1)/2}.
\label{eq:sm-vertex-exchange}
\end{equation}
The equal-site and unequal-site exponents differ by an even integer, so their exchange phases coincide.
Consequently, the combinations
\begin{equation}
V_+(\bar{x})=V_+^{(1)}(\bar{x})+V_+^{(2)}(\bar{x}),
\quad
V_-(\bar{x})=z_1V_-^{(1)}(\bar{x})+z_2V_-^{(2)}(\bar{x})
\label{eq:sm-screening-vertices}
\end{equation}
satisfy the same exchange relation for all four sign choices.
Only these two combinations of vertices enter the monodromy matrix of the next subsection.

\subsection{Zero modes, monodromy, and conserved transfer matrices}
We now construct the analog of the lattice transfer matrix and show that it is conserved.
There are three steps.
First, the vertices are not periodic around the circle, because of their zero-mode factor $\exp[i\sigma\boldsymbol\alpha_a\cdot(\boldsymbol\phi_0+\mathbf p\bar{x})]$.
They satisfy $V_\pm(\bar{x}+2\pi)=q^{-2}\Xi^{\pm1}V_\pm(\bar{x})$ with a zero-mode operator $\Xi$ given in Eq.~\eqref{eq:sm-quasiperiodicity}, and we define a twist that compensates for this.
Second, we define the monodromy matrix and the transfer matrix $\tau(\lambda)$, and obtain $[\tau(\lambda),\tau(\mu)]=0$ from an RMM relation, as on the lattice.
Third, we show that $[H_{\rm gen}^{(a)},\tau(\lambda)]=0$.
On the lattice, the Gaudin Hamiltonians are obtained by expanding the transfer matrix in Eq.~\eqref{eq:sm-gaudin-transfer-residues}, so they commute with it automatically.
Here $H_{\rm gen}^{(a)}$ is not obtained in this way, and the third step is a separate calculation.

\paragraph{Step 1: zero-mode twist.}
The monodromy matrix below contains the fourth root $\Xi^{1/4}$, and the transfer matrix contains its square.
The fourth root of the quasiperiodicity operator must be specified on the intermediate modules.
Fix a tensor sector $(j_1,j_2)$ and a total Cartan eigenvalue
$m_{\rm tot}=m_1+m_2$.
Choose one reference pair $(m_1^{(0)},m_2^{(0)})\in(j_1+\mathbb Z)\times(j_2+\mathbb Z)$ with this sum.
The intermediate charge lattice is
\begin{equation}
\begin{aligned}
m_1&=m_1^{(0)}
+\frac{(\beta+1)n_1+(\beta-1)n_2}{2},\\
m_2&=m_2^{(0)}
+\frac{(\beta-1)n_1+(\beta+1)n_2}{2},
\quad n_1,n_2\in\mathbb Z.
\end{aligned}
\label{eq:sm-intermediate-lattice}
\end{equation}
By Eq.~\eqref{eq:sm-vertex-fock-maps}, $n_a$ is the number of vertices $V_+^{(a)}$ minus the number of vertices $V_-^{(a)}$ that have acted on a state of the physical block.
Let $\widehat{\mathcal H}_{j_1,j_2,m_{\rm tot}}$ be the direct sum of the Fock modules
$\mathcal F_{\sqrt2m_1}\otimes\mathcal F_{\sqrt2m_2}$ over this lattice.
The physical block of total charge $m_{\rm tot}$ is the subspace $n_1+n_2=0$.
This construction is repeated for every $m_{\rm tot}$, and the operators defined below carry the label $m_{\rm tot}$ of the physical block.

On this space define
\begin{equation}
d_{m_{\rm tot}}
=\exp\left\{
\frac{i\pi}{2\beta}
\left[(\beta^2+1)(J_0^{3(1)}+J_0^{3(2)})
-(\beta+1)m_{\rm tot}\right]\right\}.
\label{eq:sm-twist-definition}
\end{equation}
Its action on the lattice is
\begin{equation}
d_{m_{\rm tot}}
=e^{i\pi(\beta-1)m_{\rm tot}/2}q^{n_1+n_2},
\quad
d_{m_{\rm tot}}V_\sigma^{(a)}d_{m_{\rm tot}}^{-1}
=q^\sigma V_\sigma^{(a)}.
\label{eq:sm-twist-action}
\end{equation}
The specified zero-mode ordering also gives
\begin{equation}
V_\sigma^{(a)}(\bar{x}+2\pi)
=q^{-2}
e^{2\pi i\sigma[(\beta-1)(J_0^{3(1)}+J_0^{3(2)})+2J_0^{3(a)}]}
V_\sigma^{(a)}(\bar{x}).
\end{equation}
On Eq.~\eqref{eq:sm-intermediate-lattice}, both site-dependent exponentials coincide with
$d_{m_{\rm tot}}^{4\sigma}$.
Thus, with the intermediate block understood,
\begin{equation}
\Xi=d_{m_{\rm tot}}^4
=e^{2\pi i[(\beta+1)J_0^{3(1)}+(\beta-1)J_0^{3(2)}]},
\quad
V_\pm(\bar{x}+2\pi)=q^{-2}\Xi^{\pm1}V_\pm(\bar{x}).
\label{eq:sm-quasiperiodicity}
\end{equation}
Equation~\eqref{eq:sm-twist-definition} fixes the branch of $\Xi^{1/4}$.
Simply dividing the exponent in the last expression for $\Xi$ by four conjugates
$V_+^{(1)}$ by $q$ but $V_+^{(2)}$ by $-q$, and is therefore insufficient.
The properties of $d_{m_{\rm tot}}$ used below are Eq.~\eqref{eq:sm-twist-action} and $\Xi=d_{m_{\rm tot}}^4$.

\paragraph{Step 2: monodromy and transfer matrices.}
On the lattice, the monodromy matrix is the ordered product of the local operators $L_{Ai}$.
Here the product over sites becomes an ordered exponential along the circle, multiplied by the twist.
For the fundamental auxiliary representation, put
\begin{equation}
\begin{aligned}
h&=\begin{pmatrix}1&0\\0&-1\end{pmatrix},
\quad
E=\begin{pmatrix}0&1\\0&0\end{pmatrix},
\quad
F=\begin{pmatrix}0&0\\1&0\end{pmatrix},
\quad \quad D=d_{m_{\rm tot}}^h,\\
K_\lambda(\bar{x})&=\lambda q^{1/2}\big[V_-(\bar{x})E+V_+(\bar{x})F\big].
\end{aligned}
\label{eq:sm-auxiliary-matrices}
\end{equation}
where $q^{1/2}=e^{i\pi(\beta^2+1)/4}$.
The ordered exponential, monodromy, and transfer matrix are
\begin{equation}
\begin{aligned}
U(\lambda)
&=\overleftarrow{\mathcal P}_{\rm reg}
\exp\left[\int_0^{2\pi}\mathrm d\bar{x}K_\lambda(\bar{x})\right],\\
M(\lambda)&=DU(\lambda),
\quad
\tau(\lambda)=\operatorname{tr}_{\rm aux}[DM(\lambda)]
=\operatorname{tr}_{\rm aux}[D^2U(\lambda)].
\end{aligned}
\label{eq:sm-affine-monodromy-transfer}
\end{equation}
Larger angular coordinates stand to the left.
The twist appears once in $M(\lambda)$, which is needed for the RMM relation below, and once more in the trace, which is needed for the conservation shown in Step 3.
The regularization subscript is essential.
Opposite vertices at the same site have a short-distance factor
$(\bar{x}-\bar{y})^{-1-\beta^2}$, so the real ordered integrals diverge for $0<\beta<1$.
For the alternating words in the fundamental $U$, one may first define the integrals in
$-1<\operatorname{Re}\beta^2<0$ and continue each coefficient meromorphically.
Products of these operators require a compatible contour prescription as well.
The formal transport equation $\partial_{\bar{x}_2}U(\bar{x}_2,\bar{x}_1)=K_\lambda(\bar{x}_2)U(\bar{x}_2,\bar{x}_1)$ for the ordered exponential over $[\bar{x}_1,\bar{x}_2]$ is understood with this prescription.

As on the lattice, the commutativity of the transfer matrices follows from an RMM relation, which we take from the literature.
In the quantum-group construction of Bazhanov, Lukyanov, and Zamolodchikov (BLZ)~\cite{Bazhanov:1998dq}, the regulated screening integrals
$\mathsf S_\pm=(q-q^{-1})^{-1}\int_0^{2\pi}\mathrm d\bar{x}V_\pm(\bar{x})$ must realize the quantum Borel algebra.
In particular, for distinct signs they must satisfy
\begin{equation}
\mathsf S_\sigma^3\mathsf S_{\sigma'}
-[3]_q\mathsf S_\sigma^2\mathsf S_{\sigma'}\mathsf S_\sigma
+[3]_q\mathsf S_\sigma\mathsf S_{\sigma'}\mathsf S_\sigma^2
-\mathsf S_{\sigma'}\mathsf S_\sigma^3=0,
\quad [3]_q=q^2+1+q^{-2}.
\label{eq:sm-serre}
\end{equation}
With this realization and the compatible ordered-integral representation, the universal $R$-matrix implies
\begin{equation}
R_{AB}(\lambda/\mu)M_A(\lambda)M_B(\mu)
=M_B(\mu)M_A(\lambda)R_{AB}(\lambda/\mu),
\label{eq:sm-affine-rmm}
\end{equation}
where a convenient scalar normalization is
\begin{equation}
R(\xi)=
\begin{pmatrix}
q-q^{-1}\xi^2&0&0&0\\
0&1-\xi^2&\xi(q-q^{-1})&0\\
0&\xi(q-q^{-1})&1-\xi^2&0\\
0&0&0&q-q^{-1}\xi^2
\end{pmatrix},
\quad \xi=\lambda/\mu.
\label{eq:sm-trigonometric-R}
\end{equation}
The separated-point algebra behind RMM can be checked directly.
Moving $D_B$ through $U_A$ changes the coefficient of $V_\sigma$ by $q^{-\sigma h_B}$.
This auxiliary factor cancels the phase acquired when two vertices are exchanged.
The resulting coefficients obey
\begin{equation}
\begin{aligned}
R(\lambda E_Aq^{h_B}+\mu E_B)
&=(\lambda E_A+\mu q^{h_A}E_B)R,\\
R(\lambda F_Aq^{-h_B}+\mu F_B)
&=(\lambda F_A+\mu q^{-h_A}F_B)R.
\end{aligned}
\label{eq:sm-rmm-intertwining}
\end{equation}
These finite-dimensional identities determine the displayed $R$-matrix.
They do not by themselves establish the required identities at coincident integration points.
We use Eq.~\eqref{eq:sm-affine-rmm} in the regulated BLZ construction of Ref.~\cite{KotousovLukyanov2021}, without treating the separated-point exchange relation as an independent proof of the screening realization.

The trace preserves the physical modules.
Its first terms, restricted to total charge $m_{\rm tot}$, are
\begin{equation}
\begin{aligned}
\tau_{m_{\rm tot}}(\lambda)
={}&2\cos\left[\pi(\beta-1)m_{\rm tot}\right]\\
&+\lambda^2q\int_{2\pi>\bar{x}>\bar{y}>0}^{\rm reg}\mathrm d\bar{x}\mathrm d\bar{y}
\left[
e^{i\pi(\beta-1)m_{\rm tot}}V_-(\bar{x})V_+(\bar{y})
+e^{-i\pi(\beta-1)m_{\rm tot}}V_+(\bar{x})V_-(\bar{y})
\right]+O(\lambda^4).
\end{aligned}
\label{eq:sm-transfer-expansion}
\end{equation}
At order $\lambda^{2r}$, a diagonal auxiliary matrix element contains $r$ positive and $r$ negative vertices.
If $n_a$ counts positive minus negative vertices at site $a$, then $n_1+n_2=0$ and
\begin{equation}
(\Delta m_1,\Delta m_2)=(n_1,-n_1).
\label{eq:sm-transfer-charge-closure}
\end{equation}
Thus $\tau$ preserves each $\mathcal H_{j_1,j_2}$ and each total-charge block.
This is an order-by-order charge-lattice statement, with the analytic prescription still understood.
One must compose the intertwiners before restricting to the physical space.

On a fixed total-charge block, the extra factor in the trace can be replaced by the numerical matrix
$D_{m_{\rm tot}}=\operatorname{diag}(e^{i\pi(\beta-1)m_{\rm tot}/2},
e^{-i\pi(\beta-1)m_{\rm tot}/2})$.
Since $[R,D_{m_{\rm tot}}\otimes D_{m_{\rm tot}}]=0$, the auxiliary traces of Eq.~\eqref{eq:sm-affine-rmm} give
\begin{equation}
[\tau_{m_{\rm tot}}(\lambda),\tau_{m_{\rm tot}}(\mu)]=0.
\label{eq:sm-affine-transfer-commute}
\end{equation}
Only numerical auxiliary matrices are moved cyclically through the trace.
The operator $d_{m_{\rm tot}}$ must retain its charge-dependent action on intermediate states.

\paragraph{Step 3: conservation.}
Conservation under $H_{\rm gen}^{(a)}$ requires a separate calculation.
We first show that its commutator with each combination $V_\pm$ is a spatial derivative.
Integration by parts in the ordered series then produces endpoint terms and terms where adjacent insertions coincide.
The latter vanish with the prescribed regularization, while the zero-mode twist cancels the two endpoints.

Both Hamiltonians in Eq.~\eqref{eq:sm-generalized-hamiltonians} preserve
$J_0^{3(1)}+J_0^{3(2)}$.
The quadratic current terms carry no Cartan charge, and each interaction vertex transfers one unit of charge between the two sites.
Since $d_{m_{\rm tot}}$ is a function of this total charge and the fixed reference number $m_{\rm tot}$, it commutes with both Hamiltonians.
The vertex commutators to be established are
\begin{equation}
[H_{\rm gen}^{(a)},V_\pm(\bar{x})]=-i\partial_{\bar{x}}W_\pm^{(a)}(\bar{x}),
\quad [H_{\rm gen}^{(a)},d_{m_{\rm tot}}]=0,
\label{eq:sm-H-vertex}
\end{equation}
where the combinations on the right are
\begin{equation}
\begin{aligned}
W_+^{(1)}&=\frac{1+\beta^2}{1-\beta^2}V_+^{(1)}-V_+^{(2)},
&W_-^{(1)}&=\frac{1+\beta^2}{1-\beta^2}z_1V_-^{(1)}-z_2V_-^{(2)},\\
W_+^{(2)}&=-V_+^{(1)}+\frac{1+\beta^2}{1-\beta^2}V_+^{(2)},
&W_-^{(2)}&=-z_1V_-^{(1)}+\frac{1+\beta^2}{1-\beta^2}z_2V_-^{(2)}.
\end{aligned}
\label{eq:sm-H-vertex-descendants}
\end{equation}
We derive these formulas directly from the two parts of the Hamiltonian, keeping the charge vectors defined in Eq.~\eqref{eq:sm-gaudin-vertices}.

For $a=1$, the quadratic part of the density in Eq.~\eqref{eq:sm-generalized-hamiltonians} is
\begin{equation}
\frac{\normord{(\boldsymbol\alpha_1\cdot\partial_{\bar{x}}\boldsymbol\phi)^2}}
{2(1-\beta^2)}
+\frac{z_2}{4(z_1-z_2)}
\normord{\big[(\boldsymbol\alpha_1-\boldsymbol\alpha_2)
\cdot\partial_{\bar{x}}\boldsymbol\phi\big]^2}.
\end{equation}
The circle contraction and the charge products needed below are
\begin{equation}
\partial_{\bar{y}}\phi_b(\bar{y})V_\sigma^{(a)}(\bar{x})
\sim-\frac{i\sigma(\boldsymbol\alpha_a)_b}{\bar{y}-\bar{x}}V_\sigma^{(a)}(\bar{x}),
\quad
\boldsymbol\alpha_1^2=\boldsymbol\alpha_2^2=1+\beta^2,
\quad
\boldsymbol\alpha_1\cdot\boldsymbol\alpha_2=\beta^2-1.
\end{equation}
With the circle convention of Eq.~\eqref{eq:sm-circle-bosons}, integrating the equal-time commutator with measure $\mathrm d\bar{y}/(2\pi)$ gives $i$ times the simple-pole coefficient in the density-vertex OPE.
For the quadratic density, each single contraction leaves one factor of $\partial_{\bar{x}}\boldsymbol\phi$.
The double contractions give double poles with no simple-pole contribution.
The resulting quadratic contribution to $[H_{\rm gen}^{(1)},V_+]$ is
\begin{equation}
\begin{aligned}
\frac{1+\beta^2}{1-\beta^2}
\normord{(\boldsymbol\alpha_1\cdot\partial_{\bar{x}}\boldsymbol\phi)V_+^{(1)}}
-\normord{(\boldsymbol\alpha_1\cdot\partial_{\bar{x}}\boldsymbol\phi)V_+^{(2)}}+\frac{z_2}{z_1-z_2}
\normord{\big[(\boldsymbol\alpha_1-\boldsymbol\alpha_2)
\cdot\partial_{\bar{x}}\boldsymbol\phi\big]
\big(V_+^{(1)}-V_+^{(2)}\big)}.
\end{aligned}
\end{equation}

The exponential interactions mix the two vertices.
Their charges obey
$(\boldsymbol\alpha_1-\boldsymbol\alpha_2)\cdot\boldsymbol\alpha_1=2$
and
$(\boldsymbol\alpha_1-\boldsymbol\alpha_2)\cdot\boldsymbol\alpha_2=-2$.
Their singular OPEs are therefore
\begin{equation}
\begin{aligned}
\normord{e^{-i(\boldsymbol\alpha_1-\boldsymbol\alpha_2)\cdot\boldsymbol\phi(\bar{y})}}
V_+^{(1)}(\bar{x})
&\sim-\frac{V_+^{(2)}(\bar{x})}{(\bar{y}-\bar{x})^2}
+\frac{i}{\bar{y}-\bar{x}}
\normord{\big[(\boldsymbol\alpha_1-\boldsymbol\alpha_2)
\cdot\partial_{\bar{x}}\boldsymbol\phi\big]V_+^{(2)}(\bar{x})},\\
\normord{e^{i(\boldsymbol\alpha_1-\boldsymbol\alpha_2)\cdot\boldsymbol\phi(\bar{y})}}
V_+^{(2)}(\bar{x})
&\sim-\frac{V_+^{(1)}(\bar{x})}{(\bar{y}-\bar{x})^2}
-\frac{i}{\bar{y}-\bar{x}}
\normord{\big[(\boldsymbol\alpha_1-\boldsymbol\alpha_2)
\cdot\partial_{\bar{x}}\boldsymbol\phi\big]V_+^{(1)}(\bar{x})}.
\end{aligned}
\end{equation}
The negative double-pole coefficient follows from
$(2i\sin[(\bar{y}-\bar{x})/2])^{-2}\sim-(\bar{y}-\bar{x})^{-2}$.
The other two exponential-vertex OPEs are regular.
Multiplying the displayed residues by $i$ and by the interaction coefficients in Eq.~\eqref{eq:sm-generalized-hamiltonians} gives
\begin{equation}
-\frac{z_2}{z_1-z_2}
\normord{\big[(\boldsymbol\alpha_1-\boldsymbol\alpha_2)
\cdot\partial_{\bar{x}}\boldsymbol\phi\big]V_+^{(1)}}
+\frac{z_1}{z_1-z_2}
\normord{\big[(\boldsymbol\alpha_1-\boldsymbol\alpha_2)
\cdot\partial_{\bar{x}}\boldsymbol\phi\big]V_+^{(2)}}.
\end{equation}
Adding this expression to the quadratic contribution cancels the extra term multiplying $V_+^{(1)}$.
For $V_+^{(2)}$, the coefficient becomes
$-\boldsymbol\alpha_1+(z_1-z_2)(\boldsymbol\alpha_1-\boldsymbol\alpha_2)/(z_1-z_2)
=-\boldsymbol\alpha_2$.
Using
$\partial_{\bar{x}}V_\sigma^{(b)}
=i\sigma\normord{(\boldsymbol\alpha_b\cdot\partial_{\bar{x}}\boldsymbol\phi)V_\sigma^{(b)}}$,
we obtain
\begin{equation}
\begin{aligned}\relax
[H_{\rm gen}^{(1)},V_+]
&=\frac{1+\beta^2}{1-\beta^2}
\normord{(\boldsymbol\alpha_1\cdot\partial_{\bar{x}}\boldsymbol\phi)V_+^{(1)}}
-\normord{(\boldsymbol\alpha_2\cdot\partial_{\bar{x}}\boldsymbol\phi)V_+^{(2)}}\\
&=-i\partial_{\bar{x}}
\left(\frac{1+\beta^2}{1-\beta^2}V_+^{(1)}-V_+^{(2)}\right)
=-i\partial_{\bar{x}}W_+^{(1)}.
\end{aligned}
\end{equation}
Replacing the vertex charges by $-\boldsymbol\alpha_b$ and retaining the weights in
$V_-=z_1V_-^{(1)}+z_2V_-^{(2)}$ gives
\begin{equation}
\begin{aligned}\relax
[H_{\rm gen}^{(1)},V_-]
&=-\frac{1+\beta^2}{1-\beta^2}z_1
\normord{(\boldsymbol\alpha_1\cdot\partial_{\bar{x}}\boldsymbol\phi)V_-^{(1)}}
+z_2\normord{(\boldsymbol\alpha_2\cdot\partial_{\bar{x}}\boldsymbol\phi)V_-^{(2)}}\\
&=-i\partial_{\bar{x}}
\left(\frac{1+\beta^2}{1-\beta^2}z_1V_-^{(1)}-z_2V_-^{(2)}\right)
=-i\partial_{\bar{x}}W_-^{(1)}.
\end{aligned}
\end{equation}
Exchanging sites $1$ and $2$ in the Hamiltonian gives the two formulas for
$W_\pm^{(2)}$ in Eq.~\eqref{eq:sm-H-vertex-descendants}.

We illustrate the boundary cancellation with the term containing two insertions in $U_{11}(\lambda)$,
\begin{equation}
\lambda^2q\int_0^{2\pi}\mathrm d\bar{x}\int_0^{\bar{x}}\mathrm d\bar{y}
V_-(\bar{x})V_+(\bar{y}).
\end{equation}
We first take $-1<\operatorname{Re}\beta^2<0$, where this ordered integral converges.
For $H_{\rm gen}^{(1)}$, Eq.~\eqref{eq:sm-H-vertex} gives
\begin{equation}
[H_{\rm gen}^{(1)},V_-(\bar{x})V_+(\bar{y})]
=-i\bigl(\partial_{\bar{x}}W_-^{(1)}(\bar{x})\bigr)V_+(\bar{y})
-iV_-(\bar{x})\partial_{\bar{y}}W_+^{(1)}(\bar{y}).
\end{equation}
The $\bar{x}$ derivative is integrated from $\bar{y}$ to $2\pi$, and the $\bar{y}$ derivative from $0$ to $\bar{x}$.
Thus, omitting the common factor $\lambda^2q$, integration by parts gives
\begin{equation}
\begin{aligned}
\left[H_{\rm gen}^{(1)},
\int_0^{2\pi}\mathrm d\bar{x}\int_0^{\bar{x}}\mathrm d\bar{y}V_-(\bar{x})V_+(\bar{y})\right]=&\underbrace{-i\int_0^{2\pi}\mathrm d\bar{y}
W_-^{(1)}(2\pi)V_+(\bar{y})}_{\bar{x}=2\pi}
+\underbrace{i\int_0^{2\pi}\mathrm d\bar{x}
V_-(\bar{x})W_+^{(1)}(0)}_{\bar{y}=0}\\
&\quad-i\int_0^{2\pi}\mathrm d\bar{y}
\underbrace{\lim_{\bar{x}\to \bar{y}}
\left[V_-(\bar{x})W_+^{(1)}(\bar{y})-W_-^{(1)}(\bar{x})V_+(\bar{y})\right]}_{\bar{x}=\bar{y}}.
\end{aligned}
\end{equation}
The last line comes from $\bar{x}=\bar{y}$, which is the lower limit of the $\bar{x}$ integration and the upper limit of the $\bar{y}$ integration.
This is the boundary where the two insertion points coincide.
We subtract the two products before taking the limit.
Substituting Eq.~\eqref{eq:sm-H-vertex-descendants} gives
\begin{equation}
V_-(\bar{x})W_+^{(1)}(\bar{y})-W_-^{(1)}(\bar{x})V_+(\bar{y})
=\frac{2}{1-\beta^2}
\left[
z_2V_-^{(2)}(\bar{x})V_+^{(1)}(\bar{y})
-z_1V_-^{(1)}(\bar{x})V_+^{(2)}(\bar{y})
\right].
\end{equation}
The products from the same site cancel exactly.
Both remaining products have the contraction factor
$(\bar{x}-\bar{y})^{-\boldsymbol\alpha_1\cdot\boldsymbol\alpha_2}
=(\bar{x}-\bar{y})^{1-\beta^2}$, which tends to zero as $\bar{x}\to \bar{y}$.
The $\bar{x}=\bar{y}$ boundary therefore contributes zero, leaving only the first two terms at $\bar{x}=2\pi$ and $\bar{y}=0$.
The other diagonal entry and $H_{\rm gen}^{(2)}$ give the same cancellation.
With the prescribed regularization, the endpoint relation for the full ordered exponential is
\begin{equation}
\begin{aligned}\relax
[H_{\rm gen}^{(a)},U(\lambda)]
=-i\lambda q^{1/2}\bigg[
&\begin{pmatrix}
0&W_-^{(a)}(2\pi)\\
W_+^{(a)}(2\pi)&0
\end{pmatrix}U(\lambda)-U(\lambda)
\begin{pmatrix}
0&W_-^{(a)}(0)\\
W_+^{(a)}(0)&0
\end{pmatrix}
\bigg].
\end{aligned}
\label{eq:sm-H-monodromy-boundary}
\end{equation}
This identity is understood coefficient by coefficient in $\lambda$ and continued meromorphically with the same prescription as $U$.
At physical $0<\beta<1$, the unregulated real ordered integrals are divergent, so the prescription cannot be omitted.

It remains to show how the twist cancels these endpoints.
The transfer matrix is
\begin{equation}
\tau(\lambda)
=d_{m_{\rm tot}}^2U_{11}(\lambda)
+d_{m_{\rm tot}}^{-2}U_{22}(\lambda).
\end{equation}
Each $W_\pm^{(a)}$ is a linear combination of the two $V_\pm^{(b)}$, which obey the common exchange and quasiperiodicity relations established above.
The same relations therefore hold for $W_\pm^{(a)}$.
In particular,
\begin{equation}
W_-^{(a)}(2\pi)=q^{-2}d_{m_{\rm tot}}^{-4}W_-^{(a)}(0),
\quad
W_+^{(a)}(2\pi)=q^{-2}d_{m_{\rm tot}}^4W_+^{(a)}(0).
\end{equation}
Every ordered word in $U_{21}$ contains one more positive vertex than negative vertex, while every word in $U_{12}$ contains one more negative vertex.
Moving $W_-^{(a)}(0)$ to the right through a word in $U_{21}$ therefore gives the net phase $q^2$.
Moving $W_+^{(a)}(0)$ through a word in $U_{12}$ gives the same phase.
Consequently,
\begin{equation}
W_-^{(a)}(0)U_{21}=q^2U_{21}W_-^{(a)}(0),
\quad
W_+^{(a)}(0)U_{12}=q^2U_{12}W_+^{(a)}(0).
\end{equation}
Combining these relations gives the two endpoint identities
\begin{equation}
\begin{aligned}
d_{m_{\rm tot}}^2W_-^{(a)}(2\pi)U_{21}
&=q^{-2}d_{m_{\rm tot}}^{-2}W_-^{(a)}(0)U_{21}
=d_{m_{\rm tot}}^{-2}U_{21}W_-^{(a)}(0),\\
d_{m_{\rm tot}}^{-2}W_+^{(a)}(2\pi)U_{12}
&=q^{-2}d_{m_{\rm tot}}^2W_+^{(a)}(0)U_{12}
=d_{m_{\rm tot}}^2U_{12}W_+^{(a)}(0).
\end{aligned}
\end{equation}
Since $[H_{\rm gen}^{(a)},d_{m_{\rm tot}}]=0$, the diagonal entries of Eq.~\eqref{eq:sm-H-monodromy-boundary} give
\begin{equation}
\begin{aligned}
[H_{\rm gen}^{(a)},\tau(\lambda)]
=-i\lambda q^{1/2}\big[
d_{m_{\rm tot}}^2W_-^{(a)}(2\pi)U_{21}
-d_{m_{\rm tot}}^2U_{12}W_+^{(a)}(0)+d_{m_{\rm tot}}^{-2}W_+^{(a)}(2\pi)U_{12}
-d_{m_{\rm tot}}^{-2}U_{21}W_-^{(a)}(0)
\big]=0.
\end{aligned}
\label{eq:sm-H-transfer}
\end{equation}
The first term cancels the fourth, and the third cancels the second.
The factors $d_{m_{\rm tot}}^{\pm2}$ compensate the quasiperiodicity, while the exchange phase cancels the remaining $q^{-2}$.
The calculation retains the displayed operator order throughout.

In summary, RMM establishes mutual commutativity of the transfer family, while Eq.~\eqref{eq:sm-H-vertex} and the twist establish conservation under the specified local Hamiltonians.
Small-$\lambda$ coefficients such as Eq.~\eqref{eq:sm-transfer-expansion} are nonlocal charges.
Neither relation alone proves completeness, or that every local conserved charge is generated by a Taylor expansion.
The mutually commuting local hierarchy stated in Theorem~\ref{thm:gaudin-integrability} is proven separately in Sec.~\ref{sec:qMobius-CFT-derivation}.

\subsection{Correspondence with the edge Hamiltonian}
We now show that the edge Hamiltonian of Eq.~\eqref{eq:halperin-AGFT-H} is a linear combination of the two generalized Gaudin Hamiltonians, Eq.~\eqref{eq:sm-edge-matched-H}, and give the dictionary between the couplings, Eq.~\eqref{eq:sm-edge-coupling-map}.
The derivation has three parts.
We first write the linear combination in terms of the physical fields, then match the three derivative terms, and finally match the tunneling term, which requires a constant rescaling of the ladder currents, equivalent to a constant shift of $\phi_n$.
After the same rescaling, the transfer matrices of the previous subsection commute with the edge Hamiltonian.

We begin with the generalized Gaudin Hamiltonians defined in Eq.~\eqref{eq:sm-generalized-hamiltonians}, formulated in terms of standard currents quantized on a spatial circle, $J^{3(a)}=\partial_{\bar{x}}\phi_a/\sqrt2$ and
$J^{\pm(a)}=\normord{e^{\pm i\sqrt2\phi_a}}$.
In the original unitary realization, $(J^{+(a)}(\bar{x}))^\dagger=J^{-(a)}(\bar{x})$.
We consider the linear combination
\begin{equation}
\frac{2\pi}{L}\left(c_1H_{\rm gen}^{(1)}+c_2H_{\rm gen}^{(2)}\right),
\label{eq:sm-edge-original-combination}
\end{equation}
where $c_1,c_2$ have units of velocity.
We assume $z_1z_2\ne0$, $z_1\ne z_2$, $\beta\ne0$, and $\beta^2\ne1$.

The target is the Hamiltonian of Eq.~\eqref{eq:halperin-AGFT-H}, written in the bosonization conventions of the main text as
\begin{equation}
\begin{aligned}
\mathscr H_{\mathrm{AGFT}}=\int_0^L\frac{\mathrm dx}{2\pi}\bigg[
&\frac{v_\rho}{2}\normord{(\partial_x\phi_\rho)^2}
+\frac{v_n}{2}\normord{(\partial_x\phi_n)^2}
+u\normord{\partial_x\phi_\rho\partial_x\phi_n}+\frac{J}{2\pi}\left(\normord{e^{-2i\phi_n}}+\normord{e^{2i\phi_n}}\right)
\bigg].
\end{aligned}
\label{eq:sm-edge-bosonic-H}
\end{equation}
The four real couplings $v_\rho,v_n,u,J$ are prescribed.
The two physical bosons remain Hermitian.
We use the unshifted field correspondence
\begin{equation}
\phi_\rho(x)=\frac{\phi_1(\bar{x})+\phi_2(\bar{x})}{\sqrt2},
\quad
\phi_n(x)=\frac{\phi_1(\bar{x})-\phi_2(\bar{x})}{\sqrt2},
\quad \bar{x}=-\frac{2\pi x}{L}.
\label{eq:sm-edge-field-map}
\end{equation}
The reversed angular orientation gives the local commutator convention of the main text,
$[\phi_r(x),\phi_s(y)]=i\pi\delta_{rs}\operatorname{sgn}(x-y)$ for $r,s\in\{\rho,n\}$.
The Cartan currents therefore become
\begin{equation}
\begin{aligned}
J^{3(1)}(\bar{x})&=-\frac{L}{4\pi}\left(\partial_x\phi_\rho+\partial_x\phi_n\right),\\
J^{3(2)}(\bar{x})&=-\frac{L}{4\pi}\left(\partial_x\phi_\rho-\partial_x\phi_n\right).
\end{aligned}
\label{eq:sm-edge-cartan-map}
\end{equation}
In particular,
\begin{equation}
\begin{aligned}
(\beta+1)J^{3(1)}+(\beta-1)J^{3(2)}
&=-\frac{L}{2\pi}\left(\beta\partial_x\phi_\rho+\partial_x\phi_n\right),\\
(\beta+1)J^{3(2)}+(\beta-1)J^{3(1)}
&=-\frac{L}{2\pi}\left(\beta\partial_x\phi_\rho-\partial_x\phi_n\right),\\
J^{3(1)}-J^{3(2)}&=-\frac{L}{2\pi}\partial_x\phi_n.
\end{aligned}
\end{equation}
The ladder-current products give the two neutral vertices.
With physical-coordinate normal ordering, their dimension-two normalization is
\begin{equation}
\begin{aligned}
J^{-(1)}(\bar{x})J^{+(2)}(\bar{x})
&=\normord{e^{-i\sqrt2(\phi_1(\bar{x})-\phi_2(\bar{x}))}}_{\bar{x}}
=\left(\frac{L}{2\pi}\right)^2\normord{e^{-2i\phi_n(x)}}_x,\\
J^{+(1)}(\bar{x})J^{-(2)}(\bar{x})
&=\normord{e^{i\sqrt2(\phi_1(\bar{x})-\phi_2(\bar{x}))}}_{\bar{x}}
=\left(\frac{L}{2\pi}\right)^2\normord{e^{2i\phi_n(x)}}_x.
\end{aligned}
\label{eq:sm-edge-root-vertices}
\end{equation}
Every quadratic density carries the same factor $(L/2\pi)^2$.
For a periodic density, integrating over one physical period replaces the angular measure by $\mathrm dx/L$.
Together with the prefactor $2\pi/L$ in Eq.~\eqref{eq:sm-edge-original-combination}, these factors give the physical measure $\mathrm dx/(2\pi)$.
Thus the original linear combination is
\begin{equation}
\begin{aligned}
&\frac{2\pi}{L}\left(c_1H_{\rm gen}^{(1)}+c_2H_{\rm gen}^{(2)}\right)\\
&=\int_0^L\frac{\mathrm dx}{2\pi}\bigg[
\frac{c_1}{2(1-\beta^2)}\normord{\left(\beta\partial_x\phi_\rho+\partial_x\phi_n\right)^2}
+\frac{c_2}{2(1-\beta^2)}\normord{\left(\beta\partial_x\phi_\rho-\partial_x\phi_n\right)^2}\\
&\hspace{23mm}
+\frac{c_1z_2-c_2z_1}{z_1-z_2}\normord{(\partial_x\phi_n)^2}
-\frac{c_1-c_2}{z_1-z_2}\left(z_1\normord{e^{-2i\phi_n}}+z_2\normord{e^{2i\phi_n}}\right)
\bigg].
\end{aligned}
\label{eq:sm-edge-original-density}
\end{equation}
All fields and normal-ordered products on the right-hand side are now in the physical coordinate $x$.

Expanding the two squares in Eq.~\eqref{eq:sm-edge-original-density} fixes the three derivative terms by comparison with Eq.~\eqref{eq:sm-edge-bosonic-H}.
The charge kinetic term requires
\begin{equation}
\frac{\beta^2(c_1+c_2)}{2(1-\beta^2)}=\frac{v_\rho}{2},
\end{equation}
and the mixed term requires
\begin{equation}
\frac{2\beta c_1-2\beta c_2}{2(1-\beta^2)}=u.
\end{equation}
The neutral kinetic term receives two contributions,
\begin{equation}
\frac{c_1+c_2}{2(1-\beta^2)}
+\frac{c_1z_2-c_2z_1}{z_1-z_2}
=\frac{v_n}{2}.
\end{equation}
Subtracting the charge coefficient gives
\begin{equation}
\begin{aligned}
v_n-v_\rho
&=c_1+c_2+2\frac{c_1z_2-c_2z_1}{z_1-z_2}\\
&=\frac{(c_1+c_2)(z_1-z_2)+2c_1z_2-2c_2z_1}{z_1-z_2}\\
&=(c_1-c_2)\frac{z_1+z_2}{z_1-z_2}.
\end{aligned}
\label{eq:sm-edge-neutral-matching}
\end{equation}
The three derivative terms therefore agree when
\begin{equation}
v_\rho=\frac{\beta^2}{1-\beta^2}(c_1+c_2),
\quad
u=\frac{\beta}{1-\beta^2}(c_1-c_2),
\quad
v_n-v_\rho=(c_1-c_2)\frac{z_1+z_2}{z_1-z_2}.
\label{eq:sm-edge-kinetic-matching}
\end{equation}
The original vertex coefficients have not yet been matched.
Indeed, the last term in Eq.~\eqref{eq:sm-edge-original-density} is
\begin{equation}
\begin{aligned}
&-\frac{c_1-c_2}{z_1-z_2}
\left(z_1\normord{e^{-2i\phi_n}}+z_2\normord{e^{2i\phi_n}}\right)\\
&\quad=-(v_n-v_\rho)\normord{\cos(2\phi_n)}
+i(c_1-c_2)\normord{\sin(2\phi_n)}.
\end{aligned}
\label{eq:sm-edge-original-potential}
\end{equation}
With the currents still fixed as above, matching the two exponentials separately would require
\begin{equation}
-\frac{c_1-c_2}{z_1-z_2}z_1
=-\frac{c_1-c_2}{z_1-z_2}z_2
=\frac{J}{2\pi}.
\end{equation}
For nonzero $J$, these equalities force $z_1=z_2$, where the displayed Gaudin operators are singular.
Thus the unshifted field correspondence with the original current normalization does not match the nonzero tunneling term at regular, distinct sites.

The mismatch is only a constant shift of $\phi_n$.
With $e^{4i\vartheta}=z_2/z_1$, one has $z_1\normord{e^{-2i\phi_n}}+z_2\normord{e^{2i\phi_n}}\propto\normord{\cos(2\phi_n+2\vartheta)}$, whereas the edge Hamiltonian contains $\normord{\cos(2\phi_n)}$.
We absorb this shift into the normalization of the ladder currents, which keeps the physical bosons in Eq.~\eqref{eq:sm-edge-field-map} unchanged and Hermitian even when $\vartheta$ is complex.
To match the vertices, we choose the following constant normalization of the auxiliary ladder currents,
\begin{equation}
\widetilde J^{\pm(1)}=e^{\mp i\vartheta}J^{\pm(1)},
\quad
\widetilde J^{\pm(2)}=e^{\pm i\vartheta}J^{\pm(2)},
\quad
\widetilde J^{3(a)}=J^{3(a)}.
\label{eq:sm-edge-rescaled-currents}
\end{equation}
Here $\vartheta$ is fixed by matching the physical couplings below.
The new currents satisfy the same algebra, Eq.~\eqref{eq:sm-affine-algebra}, as the original ones.
At site $1$,
\begin{equation}
\begin{aligned}\relax
[\widetilde J_m^{3(1)},\widetilde J_n^{\pm(1)}]
&=e^{\mp i\vartheta}[J_m^{3(1)},J_n^{\pm(1)}]
=\pm\widetilde J_{m+n}^{\pm(1)},\\
[\widetilde J_m^{+(1)},\widetilde J_n^{-(1)}]
&=e^{-i\vartheta}e^{i\vartheta}[J_m^{+(1)},J_n^{-(1)}]
=2\widetilde J_{m+n}^{3(1)}+m\delta_{m+n,0}I,
\end{aligned}
\label{eq:sm-edge-rescaled-algebra}
\end{equation}
and the same holds at site $2$ with $\vartheta\to-\vartheta$.
The remaining relations in Eq.~\eqref{eq:sm-affine-algebra} either do not involve the ladder currents or vanish on both sides.
The constant factors thus cancel, so the affine algebra and its level are unchanged, for real as well as complex $\vartheta$.
Multiplication by nonzero constants also preserves the highest-weight annihilation conditions.
We denote by $\widetilde H_{\rm gen}^{(a)}$ the operator obtained by substituting Eq.~\eqref{eq:sm-edge-rescaled-currents} into the original Gaudin formula.
This is a new auxiliary current realization with the physical bosons in Eq.~\eqref{eq:sm-edge-field-map} unchanged.
Equivalently, $\widetilde J^{A(a)}=S^{-1}J^{A(a)}S$ and $\widetilde H_{\rm gen}^{(a)}=S^{-1}H_{\rm gen}^{(a)}S$ with $S=\exp[i\vartheta(J_0^{3(1)}-J_0^{3(2)})]$.
Since the Cartan currents are unchanged, the derivative matching in Eq.~\eqref{eq:sm-edge-kinetic-matching} still holds.
The cross-site products instead become
\begin{equation}
\widetilde J^{-(1)}\widetilde J^{+(2)}
=e^{2i\vartheta}J^{-(1)}J^{+(2)},
\quad
\widetilde J^{+(1)}\widetilde J^{-(2)}
=e^{-2i\vartheta}J^{+(1)}J^{-(2)}.
\end{equation}
Consequently, the interaction density of the new linear combination is
\begin{equation}
-\frac{c_1-c_2}{z_1-z_2}
\left(z_1e^{2i\vartheta}\normord{e^{-2i\phi_n}}
+z_2e^{-2i\vartheta}\normord{e^{2i\phi_n}}\right).
\end{equation}
Matching its two coefficients to Eq.~\eqref{eq:sm-edge-bosonic-H} requires
\begin{equation}
-\frac{c_1-c_2}{z_1-z_2}z_1e^{2i\vartheta}
=-\frac{c_1-c_2}{z_1-z_2}z_2e^{-2i\vartheta}
=\frac{J}{2\pi}.
\label{eq:sm-edge-vertex-matching}
\end{equation}
Equality of the two coefficients first gives
\begin{equation}
z_1e^{2i\vartheta}=z_2e^{-2i\vartheta},
\quad
e^{4i\vartheta}=\frac{z_2}{z_1}.
\end{equation}
Their common value squares to $z_1z_2$ because
$(z_1e^{2i\vartheta})^2=z_1^2e^{4i\vartheta}=z_1z_2$.
Choosing the square-root branch consistently with $\vartheta$ therefore gives
\begin{equation}
z_1e^{2i\vartheta}=z_2e^{-2i\vartheta}=\sqrt{z_1z_2},
\quad
\frac{J}{\pi}=-2(c_1-c_2)\frac{\sqrt{z_1z_2}}{z_1-z_2}.
\label{eq:sm-edge-root-matching}
\end{equation}
The square-root sign is fixed together with $\vartheta$, rather than chosen independently.
Combining the derivative and vertex conditions gives the coupling dictionary
\begin{equation}
\begin{aligned}
v_\rho&=\frac{\beta^2}{1-\beta^2}(c_1+c_2),
&v_n-v_\rho&=(c_1-c_2)\frac{z_1+z_2}{z_1-z_2},\\
u&=\frac{\beta}{1-\beta^2}(c_1-c_2),
&\frac{J}{\pi}&=-2(c_1-c_2)\frac{\sqrt{z_1z_2}}{z_1-z_2}.
\end{aligned}
\label{eq:sm-edge-coupling-map}
\end{equation}

To determine the parameters from the prescribed physical couplings, rewrite Eq.~\eqref{eq:sm-edge-vertex-matching} as
\begin{equation}
-\frac{c_1-c_2}{z_1-z_2}z_1=\frac{J}{2\pi}e^{-2i\vartheta},
\quad
-\frac{c_1-c_2}{z_1-z_2}z_2=\frac{J}{2\pi}e^{2i\vartheta}.
\end{equation}
Adding the equations and subtracting the second from the first gives, respectively,
\begin{equation}
\begin{aligned}
-(v_n-v_\rho)
&=\frac{J}{2\pi}\left(e^{-2i\vartheta}+e^{2i\vartheta}\right)
=\frac{J}{\pi}\cos(2\vartheta),\\
-(c_1-c_2)
&=\frac{J}{2\pi}\left(e^{-2i\vartheta}-e^{2i\vartheta}\right)
=-i\frac{J}{\pi}\sin(2\vartheta).
\end{aligned}
\label{eq:sm-edge-theta-matching}
\end{equation}
Hence
\begin{equation}
\cos(2\vartheta)=-\frac{v_n-v_\rho}{J/\pi},
\quad
\sin(2\vartheta)=-\frac{i(c_1-c_2)}{J/\pi}.
\end{equation}
The identity $\cos^2(2\vartheta)+\sin^2(2\vartheta)=1$ remains valid for complex $\vartheta$ and yields
\begin{equation}
1=\frac{(v_n-v_\rho)^2+(-i)^2(c_1-c_2)^2}{(J/\pi)^2},
\quad
(c_1-c_2)^2=(v_n-v_\rho)^2-(J/\pi)^2.
\label{eq:sm-edge-discriminant}
\end{equation}
These are ordinary squares, not absolute squares.
For $Ju\ne0$ and $c_1-c_2\ne0$, choose one square-root branch for $c_1-c_2$ in Eq.~\eqref{eq:sm-edge-discriminant}.
The remaining parameters are then fixed successively by
\begin{equation}
\begin{aligned}
&\beta^{-1}-\beta=\frac{c_1-c_2}{u},&
&c_1+c_2=\frac{1-\beta^2}{\beta^2}v_\rho,\\
&\frac{z_2}{z_1}
=\frac{v_n-v_\rho-(c_1-c_2)}{v_n-v_\rho+(c_1-c_2)},&
&e^{2i\vartheta}=\frac{-(v_n-v_\rho)+(c_1-c_2)}{J/\pi}.
\end{aligned}
\label{eq:sm-edge-inverse-map}
\end{equation}
The chosen sum and difference determine $c_1,c_2$.
Only the ratio $z_2/z_1$ matters because a common nonzero rescaling of the site parameters leaves the Gaudin operators unchanged.
All branch choices must satisfy both equations in Eq.~\eqref{eq:sm-edge-vertex-matching}.
The limits $J=0$, $u=0$, or $c_1-c_2=0$ require a separate parametrization or a correlated limit.
In particular, at $c_1-c_2\to0$ with $v_n-v_\rho\ne0$, Eq.~\eqref{eq:sm-edge-inverse-map} sends $z_2/z_1$ to one, so the singular site denominators cannot be evaluated by direct substitution.

These parameters are related to those of the Bethe ansatz in Sec.~\ref{sec:sm-aba-results} as follows.
With $\delta=J/\pi$, $\Delta=v_\rho-v_n$, and $\Gamma^2=\delta^2-\Delta^2$ as in Eq.~\eqref{eq:sm-ba-parameters}, Eq.~\eqref{eq:sm-edge-discriminant} reads $(c_1-c_2)^2=-\Gamma^2$.
For the branch $c_1-c_2=-i\Gamma$, Eq.~\eqref{eq:sm-edge-inverse-map} gives
\begin{equation}
\frac{z_2}{z_1}=\frac{\Delta-i\Gamma}{\Delta+i\Gamma},
\quad
\beta-\beta^{-1}=\frac{i\Gamma}{u}=d,
\label{eq:sm-edge-ba-link}
\end{equation}
where the first expression is the ratio of the sites $z_{1,2}$ in Eq.~\eqref{eq:sm-ba-parameters}.
The relation $4/d^2=(\kappa+2)(\kappa+4)$ is then solved by $\kappa+2=2\beta^2/(1-\beta^2)$.

With these choices, every coefficient agrees with Eq.~\eqref{eq:sm-edge-bosonic-H}, and the local Hamiltonian identity is
\begin{equation}
\mathscr H_{\mathrm{AGFT}}=\frac{2\pi}{L}
\left(c_1\widetilde H_{\rm gen}^{(1)}+c_2\widetilde H_{\rm gen}^{(2)}\right).
\label{eq:sm-edge-matched-H}
\end{equation}
The tildes distinguish the new realization from the original operators in Eq.~\eqref{eq:sm-edge-original-combination}.
The physical inner product and the adjoint operation are unchanged.
Taking the adjoint of the currents defined in Eq.~\eqref{eq:sm-edge-rescaled-currents} gives
\begin{equation}
\begin{aligned}
(\widetilde J^{+(1)})^\dagger
=e^{i\vartheta^*}J^{-(1)}
=e^{2\operatorname{Im}\vartheta}\widetilde J^{-(1)},\quad(\widetilde J^{+(2)})^\dagger=e^{-i\vartheta^*}J^{-(2)}
=e^{-2\operatorname{Im}\vartheta}\widetilde J^{-(2)}.
\end{aligned}
\label{eq:sm-edge-rescaled-adjoints}
\end{equation}
For real physical couplings with $|v_n-v_\rho|<|J|/\pi$, Eq.~\eqref{eq:sm-edge-theta-matching} allows real $\vartheta$, and the standard current adjoints are preserved.
For $|v_n-v_\rho|>|J|/\pi$, this realization requires complex $\vartheta$ and is not a unitary change of the original currents.
The equality case is the degenerate limit $c_1-c_2=0$ discussed above.
The matched physical Hamiltonian is nevertheless Hermitian because its derivative coefficients are real and its two physical vertices are adjoints with the same real coefficient $J/(2\pi)$.
The separate auxiliary operators $\widetilde H_{\rm gen}^{(a)}$ need not each be Hermitian.
Any transfer matrix or conserved operator used with Eq.~\eqref{eq:sm-edge-matched-H} must undergo the same current substitution, including the induced constant factors in the dressed vertices.
The algebraic commutation identities then carry over with the same regularization prescription.

Using the fermionization conventions of the main text gives the following identities.
Here $\equiv$ denotes equality up to a total $x$-derivative, which integrates to zero in the periodic Hamiltonian,
\begin{equation}
\begin{aligned}
&\partial_x\phi_n=i\normord{\gamma_1\gamma_2},\quad\normord{(\partial_x\phi_n)^2}=-i\sum_{a=1}^{2}\normord{\gamma_a\partial_x\gamma_a},\\
&\partial_x\phi_\rho=\normord{c_\rho^\dagger c_\rho},\quad \normord{(\partial_x\phi_\rho)^2}\equiv-2i\normord{c_\rho^\dagger\partial_xc_\rho},\\
&\normord{\cos(2\phi_n)}
=-\frac{i}{2}\left(
\normord{\gamma_1\partial_x\gamma_1}
-\normord{\gamma_2\partial_x\gamma_2}\right).
\end{aligned}
\end{equation}
Since $(\normord{e^{2i\phi_n}}+\normord{e^{-2i\phi_n}})/2=\normord{\cos(2\phi_n)}$, Eq.~\eqref{eq:sm-edge-bosonic-H} becomes
\begin{equation}
\mathscr H_{\mathrm{AGFT}}
=\frac{1}{2\pi}\int_0^L\mathrm dx\left[
-\frac{i}{2}\sum_{a=1}^{2}v_a\normord{\gamma_a\partial_x\gamma_a}
-iv_\rho\normord{c_\rho^\dagger\partial_xc_\rho}
+iu\normord{\gamma_1\gamma_2c_\rho^\dagger c_\rho}
\right],
\quad v_{1,2}=v_n\pm J/\pi.
\end{equation}
This reproduces Eq.~\eqref{eq:halperin-AGFT-H} at the level of the local Hamiltonian.
The global Hilbert space additionally depends on the Halperin charge lattice and boundary conditions.
The constant current factors do not change the charges of the composite vertices or the winding of the physical bosons.
The four untwisted modules in Eq.~\eqref{eq:sm-two-site-space} specify the auxiliary current theory, and are not automatically the full physical Hilbert space for every Halperin compactification.
Physical sector restrictions must be imposed when using this correspondence for spectra, transfer matrices, or matrix elements.

\section{Exact conserved charges}
\label{sec:t2-finite}

In this section, we construct the spin-$3$ and spin-$5$ charges for pairwise distinct velocities $v_1,v_2,v_\rho$ (Fig.~\ref{fig:exact-charges-construction}).
At weight $h=4$, the finite conservation equations give the density in End Matter Table~I.
At weight $h=6$, these equations give the density in Tables~\ref{tab:finite-even} and~\ref{tab:finite-odd}.
A separate residue calculation gives the mutual bracket of the two charges and completes the three commutator identities used in Sec.~\ref{sec:qMobius-CFT-derivation}.

\par\medskip
\noindent\begin{minipage}{\linewidth}
\centering
\begingroup
\definecolor{ink}{HTML}{273448}
\definecolor{grayband}{HTML}{F1F2F4}
\definecolor{blueband}{HTML}{E6EFF9}
\definecolor{goldline}{HTML}{B67916}
\definecolor{goldfill}{HTML}{FFF2DA}
\resizebox{.92\linewidth}{!}{%
\begin{tikzpicture}[
  >=stealth, x=1cm,y=1cm,text=ink,
  box/.style={draw=ink,fill=white,rounded corners=2pt,line width=.55pt,
    align=center,inner sep=3.2pt,minimum height=.9cm},
  title/.style={inner sep=0pt,font=\small\bfseries,anchor=west},
  arrow/.style={->,draw=ink,line width=.65pt,shorten >=.7pt,shorten <=.7pt}
]
\fill[grayband,rounded corners=3pt] (0,0) rectangle (8.35,3.55);
\fill[blueband,rounded corners=3pt] (8.55,0) rectangle (12.55,3.55);
\fill[goldfill,rounded corners=3pt] (12.75,0) rectangle (17.15,3.55);
\node[title] at (.28,3.28) {Pairwise distinct velocities};
\node[title] at (8.83,3.28) {Polynomial classes};
\node[title] at (13.03,3.28) {Input to Theorem 1};
\node[box,minimum width=4.00cm] (free) at (2.18,2.44)
  {\textbf{Free bilinears}\\[1.5pt]$E_4^{(0)},\ E_6^{(0)}$};
\node[box,minimum width=4.00cm] (wick) at (2.18,.73)
  {\textbf{Wick residues}\\[1.5pt]Modulo total derivatives};
\node[box,minimum width=3.55cm] (solve) at (6.28,1.60)
  {\textbf{Finite linear system}\\[1.5pt]$[H(g),E_h(g)]=0$};
\draw[arrow] (free.east) -- ([yshift=4.8pt]solve.west);
\draw[arrow] (wick.east) -- ([yshift=-4.8pt]solve.west);
\node[box,minimum width=3.15cm] (three) at (10.55,2.44)
  {\textbf{Spin 3}\\[1.5pt]$E_4(g)$, degree $\le3$};
\node[box,minimum width=3.15cm] (five) at (10.55,.73)
  {\textbf{Spin 5}\\[1.5pt]$E_6(g)$, degree $\le5$};
\draw[arrow] ([yshift=4.8pt]solve.east) -- (three.west);
\draw[arrow] ([yshift=-4.8pt]solve.east) -- (five.west);
\node[box,draw=goldline,minimum width=3.00cm,minimum height=.59cm] (h4) at (15,2.62)
  {$[H,E_4]=0$};
\node[box,draw=goldline,minimum width=3.00cm,minimum height=.59cm] (e46) at (15,1.60)
  {$[E_4,E_6]=0$};
\node[box,draw=goldline,minimum width=3.00cm,minimum height=.59cm] (h6) at (15,.58)
  {$[H,E_6]=0$};
\draw[arrow] ([yshift=2.5pt]three.east) -- (h4.west);
\draw[arrow] ([yshift=-4pt]three.east) -- ([yshift=3.5pt]e46.west);
\draw[arrow] ([yshift=4pt]five.east) -- ([yshift=-3.5pt]e46.west);
\draw[arrow] ([yshift=-2.5pt]five.east) -- (h6.west);
\end{tikzpicture}%
}
\endgroup
\par\smallskip
\refstepcounter{figure}\label{fig:exact-charges-construction}
{\small\raggedright FIG.~\thefigure.\ Construction of the spin-$3$ and spin-$5$ charges.
For each specified free term, the conservation equations determine a unique class in the stated ansatz over $\mathbb Q(\tau)$. A separate Wick residue calculation gives the bracket of the two classes.\par}
\end{minipage}\par\medskip

We use the vacuum of the main text for Wick ordering and mark Wick-ordered products with colons.
We write primes for $\partial$ and set
\begin{equation}
z=-ix,\quad \partial=\partial_z=i\partial_x,\quad
j(-ix)=\partial_x\phi_\rho(x)=\normord{c_\rho^\dagger(x)c_\rho(x)},\quad
\operatorname{wt}(\gamma_a)=\tfrac12,\quad \operatorname{wt}(j)=\operatorname{wt}(\partial)=1 .
\end{equation}
The reduced Hamiltonian $H(g)=[q_H]=H_0+gH_1$ has free and interaction classes
\begin{equation}
H_0=\left[-\tfrac12:\gamma_1\partial\gamma_1:
            -\tfrac{\tau}{2}:\gamma_2\partial\gamma_2:\right],\quad
H_1=[:\gamma_1\gamma_2j:],\quad
\tau=\frac{v_2-v_\rho}{v_1-v_\rho}\ne0,1,\quad
g=\frac{iu}{v_1-v_\rho}.
\end{equation}
The weight-$h$ monomials invariant under $(\gamma_a,j)\mapsto(-\gamma_a,-j)$ for $a=1,2$ span $\mathcal V_h$.
These monomials have field counts $p_1$ for $\gamma_1$, $p_2$ for $\gamma_2$, and $p_\rho$ for $j$, with $p_1\equiv p_2\equiv p_\rho\pmod2$.
Modulo total derivatives, the residue bracket and conservation condition are
\begin{equation}
\mathcal I_h=\mathcal V_h/\partial\mathcal V_{h-1},\quad
[[a],[b]]=[\operatorname*{Res}_{z=w}a(z)b(w)],\quad
[H(g),[q_h(g)]]=0,\quad [q_h(g)]\in\mathcal I_h[g].
\label{eq:exact-charge-definition}
\end{equation}
The translation term in $\mathscr H_{\mathrm{AGFT}}$ differentiates densities, so each nonzero conserved class gives a charge of spin $h-1$,
\begin{equation}
Q_{h-1}(g)=\frac{1}{2\pi}\int_0^L\dd x q_h(-ix;g),
\quad [\mathscr H_{\mathrm{AGFT}},Q_{h-1}(g)]=0 .
\label{eq:exact-charge-circle}
\end{equation}
Section~\ref{sec:qMobius-CFT-derivation} proves this operator identity on the finite-excitation domain $\mathcal D$ of the $q_\rho=\eta=0$ sector.

For $m=h-1=3,5$, we look for a polynomial class in $g$ over $\mathbb Q(\tau)$ with free coefficients $A,B,C$,
\begin{equation}
\begin{aligned}
&E_h(g)=[q_{E_h}(z;g)]=\sum_{d=0}^{m}g^dE_h^{(d)},\quad E_h^{(d)}=[q_{E_h}^{(d)}],\\
&E_h^{(0)}=\bigl[A:\gamma_1\partial^m\gamma_1:+B:\gamma_2\partial^m\gamma_2:+C:j\partial^{m-1}j:\bigr].
\end{aligned}
\label{eq:t2-finite-density-notation}
\end{equation}
In the sector with one field of each species, integration by parts gives the polynomial representation
\begin{equation}
:(\partial^a\gamma_1)(\partial^b\gamma_2)(\partial^c j):\ \longmapsto\ x_1^a y_1^b z_1^c,\quad z_1=-x_1-y_1.
\end{equation}
Single contractions in $[E_h^{(0)},H_1]$ give the equation for the polynomial $P_m$ that represents $E_h^{(1)}$ in this sector,
\begin{equation}
(x_1+\tau y_1)P_m(x_1,y_1)=-2\bigl[A x_1^m+B y_1^m-C(-x_1-y_1)^m\bigr].
\end{equation}
At $x_1=-\tau y_1$, this equation requires $B-\tau^m A-(\tau-1)^m C=0$.
We choose $A=\tau^{1-m}$ and $B=1$ to fix the free class
\begin{equation}
E_{m+1}^{(0)}=\left[\frac{:\gamma_1\partial^m\gamma_1:}{\tau^{m-1}}
       +:\gamma_2\partial^m\gamma_2:-\frac{:j\partial^{m-1}j:}{(1-\tau)^{m-1}}\right].
\label{eq:t2-finite-input}
\end{equation}
Integration by parts gives the free terms in the tables from
\begin{equation}
\bigl[:(\partial^k\gamma_a)(\partial^{k+1}\gamma_a):\bigr]
=(-1)^k\bigl[:\gamma_a\partial^{2k+1}\gamma_a:\bigr],\quad
\bigl[:(\partial^k j)^2:\bigr]=(-1)^k\bigl[:j\partial^{2k}j:\bigr],\quad a,k=1,2.
\label{eq:t2-finite-free-ibp}
\end{equation}
Polynomial division at $y_1=0$ gives the cleared first-order coefficient of $:(\partial^{m-1}\gamma_1)\gamma_2 j:$ at each weight,
\begin{equation}
\tau^{m-1}(1-\tau)^{m-1}P_m(x_1,0)
=2\bigl[\tau^{m-1}-(1-\tau)^{m-1}\bigr]x_1^{m-1}
=\begin{cases}
2(2\tau-1)x_1^2,&m=3,\\
2(2\tau-1)(2\tau^2-2\tau+1)x_1^4,&m=5.
\end{cases}
\end{equation}

We order all allowed monomials by species $\gamma_1,\gamma_2,j$.
Derivative orders strictly increase in each Majorana species and do not decrease for the current $j$.
Row reduction modulo total derivatives gives bases of $\mathcal I_h$ and $\mathcal I_{h+1}$.
At order $g^d$, we use $p_\rho\equiv d\pmod 2$ because $H_0$ preserves the parity of $p_\rho$ and $H_1$ reverses it.
To calculate the residue, we apply Wick's theorem and sum over nonempty disjoint pairings of the monomials, with fermionic signs and contractions
\begin{equation}
\begin{aligned}
&\partial_z^k\gamma_a(z) \partial_w^\ell\gamma_b(w)
 =\frac{\delta_{ab}(-1)^k(k+\ell)!}{(z-w)^{k+\ell+1}}+\text{regular},\\
&\partial_z^k j(z) \partial_w^\ell j(w)
 =\frac{(-1)^k(k+\ell+1)!}{(z-w)^{k+\ell+2}}+\text{regular},\\
&\partial_z^k\gamma_a(z) \partial_w^\ell j(w)=\text{regular},\quad k,\ell\ge0 .
\end{aligned}
\label{eq:t2-finite-contractions}
\end{equation}
For a pole of order $r$, we expand the unpaired fields at $z$ about $w$ and keep total order $r-1$, with Taylor factorials.
We restore the field order and reduce each residue in $\mathcal I_{h+1}$.
This reduction gives the coefficient equations
\begin{equation}
\begin{aligned}
[H_0,E_h^{(0)}]&=0,[H_0,E_h^{(d)}]+[H_1,E_h^{(d-1)}]=0,\quad 1\le d\le h-1,\\
[H_1,E_h^{(h-1)}]&=0 .
\end{aligned}
\label{eq:exact-finite-recursion}
\end{equation}
The left array below gives the dimensions of the quotient.
For a specified free term, the matrices in Eq.~\eqref{eq:exact-finite-recursion} have the sizes and ranks in the right array:
\begin{equation}
\begin{array}{c|rrrr}
h & 4&5&6&7\\ \hline
\dim\mathcal I_h\ (p_\rho\text{ even})&7&3&17&14\\
\dim\mathcal I_h\ (p_\rho\text{ odd})&4&6&12&19
\end{array}
\quad
\begin{array}{c|cc}
h & 4&6\\ \hline
\text{rows}\times\text{columns}&18\times15&99\times70\\
\text{rank over }\mathbb F_{101}\ (\tau=2)&15&70
\end{array}
\end{equation}
These ranks give nonzero full-column minors over $\mathbb Q(\tau)$.
Therefore, at most one solution exists for the specified free term, parity, and degree bound.
The accompanying script interpolates the cleared coefficients from exact rational solutions and verifies the resulting identities in $\mathbb Q[\tau,g]$.
At $h=6$, the $30$ tabulated monomials span the $29$-dimensional quotient and satisfy one integration-by-parts relation,
\begin{equation}
U_a=:\gamma_a\gamma_a':,\quad U_a''=:\gamma_a'\gamma_a'':+ :\gamma_a\gamma_a''':,\quad
[:U_1''U_2:]=[:U_1U_2''] .
\end{equation}
To fix the representative at each coupling order, we assign equal coefficients to $:\gamma_1\gamma_1'\gamma_2\gamma_2''':$ and $:\gamma_1\gamma_1'''\gamma_2\gamma_2':$.

End Matter Table~I lists the $11$ monomials of $q_{E_4}$.
Tables~\ref{tab:finite-even} and~\ref{tab:finite-odd} list the $30$ Wick monomials of
\begin{equation}
q_{E_6}(z;g)=\frac{1}{\tau^4(1-\tau)^4}
\sum_q\sum_{d=0}^{5}g^df_q^{(d)}(\tau)q(z).
\label{eq:finite-E6-table-def}
\end{equation}
On fields, primes and superscripts $(k)$ denote $z$ derivatives.
Each row gives $f_q^{(d)}\in\mathbb Q[\tau]$ for its first monomial $q$.
The partner monomial $\widetilde q$ has coefficients
\begin{equation}
f_{\widetilde q}^{(d)}(\tau)=\tau^{8-d}f_q^{(d)}(\tau^{-1}),\quad 0\le d\le5.
\label{eq:finite-partner}
\end{equation}
A monomial listed alone is its own partner.
Monomials not in either table have zero coefficients.
Equation~\eqref{eq:finite-partner} follows from the exchange identity
\begin{equation}
q_{E_6}(z;g)=\tau^{-4}
\left.q_{E_6}(z;g)\right|_{
\gamma_1\leftrightarrow\gamma_2,\tau\mapsto\tau^{-1},g\mapsto-g/\tau}.
\label{eq:t2-finite-exchange}
\end{equation}
When we reorder the Majorana fields, we get a sign factor $(-1)^{p_1p_2}=(-1)^d$.
This factor cancels the coupling sign and leaves $\tau^{8-d}$ after normalization.

\par\medskip
\begingroup
\noindent\begin{minipage}{\linewidth}
\centering
\small
\refstepcounter{table}\label{tab:finite-even}
\textbf{Table~\thetable.}
Even powers of $g$ in the spin-$5$ density of Eq.~\eqref{eq:finite-E6-table-def}.
Each entry gives the coefficient for the first monomial in its row.
\par\smallskip
\renewcommand{\arraystretch}{1.14}
\setlength{\tabcolsep}{5pt}
\begin{tabular}{@{}lccc@{}}
\hline
$q(z)$, partner below & $f_q^{(0)}(\tau)$
& $f_q^{(2)}(\tau)$ & $f_q^{(4)}(\tau)$\\
\hline
$\begin{aligned}
&\gamma_1''\gamma_1'''\\[-2pt]
&\leftrightarrow\ \gamma_2''\gamma_2'''
\end{aligned}$
& $(1-\tau)^4$
& $\begin{aligned}
&-\frac{\tau^6}{20}+\frac{\tau^5}{30}+\frac{17\tau^4}{60}\\
&+\frac{37\tau^3}{60}-11\tau^2+\frac{85\tau}{4}-\frac{16}{3}
\end{aligned}$
& $\begin{aligned}
&\frac{73\tau^4}{90}+\frac{463\tau^3}{180}-\frac{901\tau^2}{90}\\
&-\frac{2021\tau}{90}+\frac{349}{60}
\end{aligned}$\\
$\begin{aligned}
&\gamma_1\gamma_1'\gamma_2\gamma_2'''\\[-2pt]
&\leftrightarrow\ \gamma_1\gamma_1'''\gamma_2\gamma_2'
\end{aligned}$
& $0$
& $\begin{aligned}
&\tau^6-3\tau^5+3\tau^4-\tau^3\\
&+3\tau^2-3\tau+1
\end{aligned}$
& $\begin{aligned}
&-\frac{21\tau^4}{4}+\frac{63\tau^3}{4}+\frac{31\tau^2}{3}\\
&+\frac{63\tau}{4}-\frac{21}{4}
\end{aligned}$\\
$\begin{aligned}
&\gamma_1\gamma_1'\gamma_2'\gamma_2''\\[-2pt]
&\leftrightarrow\ \gamma_1'\gamma_1''\gamma_2\gamma_2'
\end{aligned}$
& $0$
& $\begin{aligned}
&-3\tau^6+11\tau^5-13\tau^4\\
&+3\tau^3+\tau^2-3\tau+1
\end{aligned}$
& $\begin{aligned}
&\frac{43\tau^4}{4}-\frac{487\tau^3}{12}-\frac{23\tau^2}{3}\\
&+\frac{13\tau}{12}+\frac{29}{12}
\end{aligned}$\\
$\begin{aligned}
&\gamma_1\gamma_1'j^4\\[-2pt]
&\leftrightarrow\ \gamma_2\gamma_2'j^4
\end{aligned}$
& $0$ & $0$ & $(\tau-1)(2\tau-1)(\tau^2-\tau+3)$\\
$\begin{aligned}
&\gamma_1\gamma_1'(j')^2\\[-2pt]
&\leftrightarrow\ \gamma_2\gamma_2'(j')^2
\end{aligned}$
& $0$ & $\tau^2(\tau-2)(\tau-1)(3\tau^2-\tau+1)$
& $-4(3\tau-1)(\tau^3-3\tau^2-\tau-2)$\\
$\begin{aligned}
&\gamma_1\gamma_1'''j^2\\[-2pt]
&\leftrightarrow\ \gamma_2\gamma_2'''j^2
\end{aligned}$
& $0$ & $-(\tau-2)(\tau-1)(\tau^4+\tau^2-2\tau+1)$
& $\begin{aligned}
&7\tau^4-\frac{50\tau^3}{3}-\frac{5\tau^2}{3}\\
&-\frac{115\tau}{3}+\frac{34}{3}
\end{aligned}$\\
$\begin{aligned}
&\gamma_1'\gamma_1''j^2\\[-2pt]
&\leftrightarrow\ \gamma_2'\gamma_2''j^2
\end{aligned}$
& $0$ & $(\tau-1)(\tau^2-2\tau+2)(\tau^2+\tau-1)$
& $\begin{aligned}
&-\frac{\tau^4}{3}-\frac{10\tau^3}{3}+15\tau^2\\
&+\frac{55\tau}{3}-\frac{14}{3}
\end{aligned}$\\
$\gamma_1\gamma_1'\gamma_2\gamma_2'j^2$
& $0$ & $0$ & $-10(\tau^2+1)(\tau^2-3\tau+1)$\\
$j^6$ & $0$ & $0$ & $-2\tau^2$\\
$j^2(j')^2$ & $0$ & $10\tau^3$
& $\begin{aligned}
&\frac{10\tau^4}{3}-10\tau^3+\frac{160\tau^2}{3}\\
&-10\tau+\frac{10}{3}
\end{aligned}$\\
$(j'')^2$ & $-\tau^4$
& $\begin{aligned}
&\frac{\tau^6}{4}-\frac{7\tau^5}{6}+2\tau^4-\frac{15\tau^3}{2}\\
&+2\tau^2-\frac{7\tau}{6}+\frac14
\end{aligned}$
& $-\dfrac{19(\tau-1)^2(\tau^2-\tau+1)}9$\\
\hline
\end{tabular}
\par
\end{minipage}
\par
\endgroup
\medskip

\par\medskip
\begingroup
\noindent\begin{minipage}{\linewidth}
\centering
\small
\refstepcounter{table}\label{tab:finite-odd}
\textbf{Table~\thetable.}
Odd powers of $g$ in the spin-$5$ density of Eq.~\eqref{eq:finite-E6-table-def}.
Multiply the last column by $(\tau+1)(\tau^2-5\tau+1)$ to get $f_q^{(5)}(\tau)$ for the first monomial in each row.
\par\smallskip
\renewcommand{\arraystretch}{1.14}
\setlength{\tabcolsep}{5pt}
\begin{tabular}{@{}lccc@{}}
\hline
$q(z)$, partner below & $f_q^{(1)}(\tau)$ & $f_q^{(3)}(\tau)$
& \shortstack{Multiplier in\\$f_q^{(5)}(\tau)$}\\
\hline
$\begin{aligned}
&\gamma_1\gamma_1'\gamma_1''\gamma_2j\\[-2pt]
&\leftrightarrow\ \gamma_1\gamma_2\gamma_2'\gamma_2''j
\end{aligned}$
& $0$
& $-2(\tau-1)(\tau^2-2\tau+2)(\tau^2+\tau-1)$
& $\dfrac{25}{3}$\\
$\begin{aligned}
&\gamma_1''\gamma_2j^3\\[-2pt]
&\leftrightarrow\ \gamma_1\gamma_2''j^3
\end{aligned}$
& $0$
& $\begin{aligned}
&\frac{4\tau^5}{3}-\frac{10\tau^4}{3}+\frac{10\tau^3}{3}\\
&+\frac{40\tau^2}{3}-\frac{34\tau}{3}+\frac{10}{3}
\end{aligned}$
& $-\dfrac{110}{9}$\\
$\begin{aligned}
&\gamma_1^{(4)}\gamma_2j\\[-2pt]
&\leftrightarrow\ \gamma_1\gamma_2^{(4)}j
\end{aligned}$
& $2(2\tau-1)(2\tau^2-2\tau+1)$
& $\begin{aligned}
&\frac{7\tau^5}{6}-\frac{7\tau^4}{2}+\frac{27\tau^3}{2}\\
&+\frac{131\tau^2}{6}-\frac{87\tau}{2}+\frac{67}{6}
\end{aligned}$
& $-\dfrac{427}{36}$\\
$\begin{aligned}
&\gamma_1'''\gamma_2'j\\[-2pt]
&\leftrightarrow\ \gamma_1'\gamma_2'''j
\end{aligned}$
& $2\tau(\tau^3+6\tau^2-4\tau+1)$
& $\begin{aligned}
&\frac{10\tau^5}{3}-\frac{50\tau^4}{3}+\frac{122\tau^3}{3}\\
&+\frac{182\tau^2}{3}-\frac{98\tau}{3}+\frac{22}{3}
\end{aligned}$
& $-\dfrac{212}{9}$\\
$\gamma_1''\gamma_2''j$
& $-2\tau^2(\tau+1)(\tau^2-5\tau+1)$
& $\begin{aligned}
&(\tau+1)(11\tau^4-51\tau^3\\
&\hspace{13mm}+112\tau^2-51\tau+11)
\end{aligned}$
& $-\dfrac{121}{3}$\\
$\gamma_1'\gamma_2'j^3$ & $0$
& $-\dfrac{4(\tau+1)(\tau^4-2\tau^3-3\tau^2-2\tau+1)}3$
& $-\dfrac{40}{9}$\\
$\gamma_1\gamma_2j(j')^2$ & $0$
& $-2(\tau+1)(2\tau^4-9\tau^3+19\tau^2-9\tau+2)$
& $\dfrac{80}{3}$\\
$\gamma_1\gamma_2j^5$ & $0$ & $0$ & $-2$\\
\hline
\end{tabular}
\par
\end{minipage}
\par
\endgroup
\medskip
For $g\ne0$, the undifferentiated current terms have nonzero coefficients
\begin{equation}
\operatorname{coeff}_{:j^4:}q_{E_4}=-\frac{g^2}{\tau(1-\tau)^2},\quad
\operatorname{coeff}_{:j^6:}q_{E_6}=-\frac{2g^4}{\tau^2(1-\tau)^4}.
\end{equation}
A total derivative differentiates at least one field in each monomial, so these coefficients show that $E_4(g)\ne0$ and $E_6(g)\ne0$.
At $g=0$, the residue of each free density in Eq.~\eqref{eq:t2-finite-input} against $j$ equals $-2\partial^{h-1}j/(1-\tau)^{h-2}$ for $h=4,6$.
A total derivative in the first argument has zero residue, so both classes are also nonzero at $g=0$.
We use Eq.~\eqref{eq:t2-finite-contractions} to calculate the two Hamiltonian brackets.
We calculate the mutual bracket of $E_4$ and $E_6$ independently.
We clear denominators and match monomial coefficients at each coupling order.
This matching gives fluxes of weights $4$, $6$, and $8$ over $\mathbb Q[g,\tau]$ that satisfy
\begin{equation}
\begin{aligned}
\tau^2(1-\tau)^2\operatorname*{Res}_{z=w}q_H(z;g)q_{E_4}(w;g)
 &=\partial_w q_{H,E_4}(w;g,\tau),\\
\tau^4(1-\tau)^4\operatorname*{Res}_{z=w}q_H(z;g)q_{E_6}(w;g)
 &=\partial_w q_{H,E_6}(w;g,\tau),\\
\tau^6(1-\tau)^6\operatorname*{Res}_{z=w}q_{E_4}(z;g)q_{E_6}(w;g)
 &=\partial_w q_{E_4,E_6}(w;g,\tau).
\end{aligned}
\label{eq:t2-flux-certificates}
\end{equation}
The sector symbol $\sigma$ records derivative orders as exponents of $x_i,y_i,z_i$.
This symbol alternates in each Majorana species and symmetrizes the current variables.
For fixed $\tau\ne0,1$, the product rule gives the derivative symbol, and Eq.~\eqref{eq:t2-flux-certificates} gives the residue inclusion
\begin{equation}
\begin{gathered}
R=\{\text{polynomials over }\mathbb C\text{ symmetric within each species}\},\quad \Delta_{\mathrm V}=\prod_{i<j}(x_j-x_i)\prod_{i<j}(y_j-y_i),\\
X=\sum_i x_i,\quad Y=\sum_i y_i,\quad Z=\sum_i z_i,\quad
\sigma(\partial q)=(X+Y+Z)\sigma(q),\\
\sigma_{(p_1,p_2,p_\rho)} \left(\operatorname*{Res}_{z=w}q(z;g)\widetilde q(w;g)\right)
\in(X+Y+Z)\Delta_{\mathrm V}R[g].
\end{gathered}
\label{eq:t2-finite-zero-remainders}
\end{equation}
Since the prefactors are nonzero and $H,E_4,E_6$ have degree bounds $1,3,5$, Table~\ref{tab:finite-certificates} verifies every coupling order in
\begin{equation}
[H(g),E_4(g)]=[H(g),E_6(g)]=[E_4(g),E_6(g)]=0.
\label{eq:t2-finite-termination}
\end{equation}
Section~\ref{sec:qMobius-CFT-derivation} uses these identities and the free terms in Eq.~\eqref{eq:t2-finite-input} to prove Theorem~1 of the main text.

\par\medskip
\begingroup
\noindent\begin{minipage}{\linewidth}
\centering
\small
\refstepcounter{table}\label{tab:finite-certificates}
{\raggedright\textbf{Table~\thetable.}
Number of Wick monomials in each cleared residue and its flux.
The last column lists the verified powers of $g$.
At each listed order, all coefficients are zero when we subtract the flux derivative.\par}
\smallskip
\renewcommand{\arraystretch}{1.2}
\setlength{\tabcolsep}{6pt}
\begin{tabular}{@{}lrrr@{}}
\hline
Density classes & Residue & Flux & Powers of $g$\\
\hline
$(H,E_4)$   & $25$  & $17$  & $0$-$4$ \\
$(H,E_6)$   & $82$  & $55$  & $0$-$6$\\
$(E_4,E_6)$ & $256$ & $163$ & $0$-$8$\\
\hline
\end{tabular}
\end{minipage}\par
\endgroup
\medskip

\section{Proof of Theorem~1}
\label{sec:qMobius-CFT-derivation}

For pairwise distinct velocities $v_1,v_2,v_{\rho}$, we use the three commuting classes from Sec.~\ref{sec:t2-finite} to construct a local integral at each even weight $h\ge2$. The Jacobi identity gives compatibility at each order, and cancellation of a scalar obstruction gives a nonzero formal solution. A rank argument gives a polynomial solution that is nonzero at every finite $g$. Any two such solutions commute because the free maps have zero common kernel at odd weight. Circle integration gives charges of spin $s=h-1$, and a diagonal subsequence gives the limits of these charges at coincident velocities (Fig.~\ref{fig:sm-theorem1-flowchart}).

\begin{figure*}[!t]
\centering
\begingroup
\definecolor{ink}{HTML}{273448}
\definecolor{grayband}{HTML}{F1F2F4}
\definecolor{blueband}{HTML}{E6EFF9}
\definecolor{goldline}{HTML}{B67916}
\definecolor{goldfill}{HTML}{FFF2DA}
\resizebox{.98\linewidth}{!}{%
\begin{tikzpicture}[>=stealth,
  x=1cm,y=1cm,text=ink,
  box/.style={draw=ink,fill=white,rounded corners=2pt,line width=.55pt,
    align=center,inner sep=3pt,minimum height=.93cm,minimum width=4.85cm},
  flow label/.style={inner sep=1.5pt,font=\small},
  arrow/.style={->,draw=ink,
    line width=.65pt,shorten >=.6pt,shorten <=.6pt}
]
\fill[grayband,rounded corners=3pt] (0,3.69) rectangle (17.4,5.37);
\node[anchor=west,inner sep=0pt,font=\small\bfseries] at (.28,5.08)
  {Pairwise distinct velocities};
\node[box,minimum width=4.45cm] (input) at (8.7,4.38)
  {\textbf{Commuting classes}\\[2pt]$H(g),\ E_4(g),\ E_6(g)$};
\node[box] (even) at (2.95,4.38)
  {\textbf{Even $h$, compatible sources}\\[2pt]
   Solvable $\Longleftrightarrow\mathcal O_h(F_{h+1})=0$};
\node[box] (odd) at (14.45,4.38)
  {\textbf{Odd weight}\\[2pt]Free common kernel $=\{0\}$};
\draw[arrow] (input.west) -- node[above,flow label,font=\footnotesize] {$g=0$} (even.east);
\draw[arrow] (input.east) -- node[above,flow label,font=\footnotesize] {$g=0$} (odd.west);

\fill[blueband,rounded corners=3pt] (0,1.9) rectangle (17.4,3.24);
\node[box] (formal) at (2.95,2.57)
  {\textbf{Formal solution}\\[2pt]$Q_h^{(0)}\ne0$};
\node[box] (poly) at (8.7,2.57)
  {\textbf{Polynomial class}\\[2pt]$[q_h(g)]\ne0$ for all $g\in\mathbb C$};
\node[box] (bracket) at (14.45,2.57)
  {\textbf{Mutual commutation}\\[2pt]Bracket weight $h+h'-1$};
\draw[arrow] (even.south) -- (formal.north);
\draw[arrow] ([xshift=-1.0cm]input.south) --
  node[midway,right=14pt,yshift=-1pt,flow label] {Jacobi identity} ([xshift=1.65cm]formal.north);
\draw[arrow] (formal.east) -- node[above,flow label] {rank} (poly.west);
\draw[arrow] (odd.south) -- (bracket.north);
\draw[arrow] (poly.east) -- (bracket.west);

\node[box,minimum width=5.65cm,minimum height=1.35cm] (circle) at (14.1,.85)
  {\textbf{Circle integrals}\\[2pt]
   Residues $\Rightarrow$ bracket identity\\
   Matrix elements $\Rightarrow$ injectivity};
\node[box,fill=goldfill,draw=goldline,line width=.8pt,minimum width=5.1cm,
  minimum height=1.12cm] (theorem) at (3.08,.85)
  {\textbf{Theorem 1}\quad $s=1,3,5,\ldots$\\[2pt]Linearly independent charges $Q_s$};
\draw[arrow] (bracket.south) -- (bracket.south |- circle.north);
\draw[arrow] ([yshift=4pt]circle.west)
  -- node[above,flow label] {Distinct velocities} ([yshift=4pt]theorem.east);
\draw[arrow] ([yshift=-4pt]circle.west)
  -- node[below,flow label,align=center] {Coincident velocities\\One diagonal subsequence}
  ([yshift=-4pt]theorem.east);
\end{tikzpicture}%
}
\endgroup
\caption{Summary of the proof of Theorem~1.}
\label{fig:sm-theorem1-flowchart}
\end{figure*}
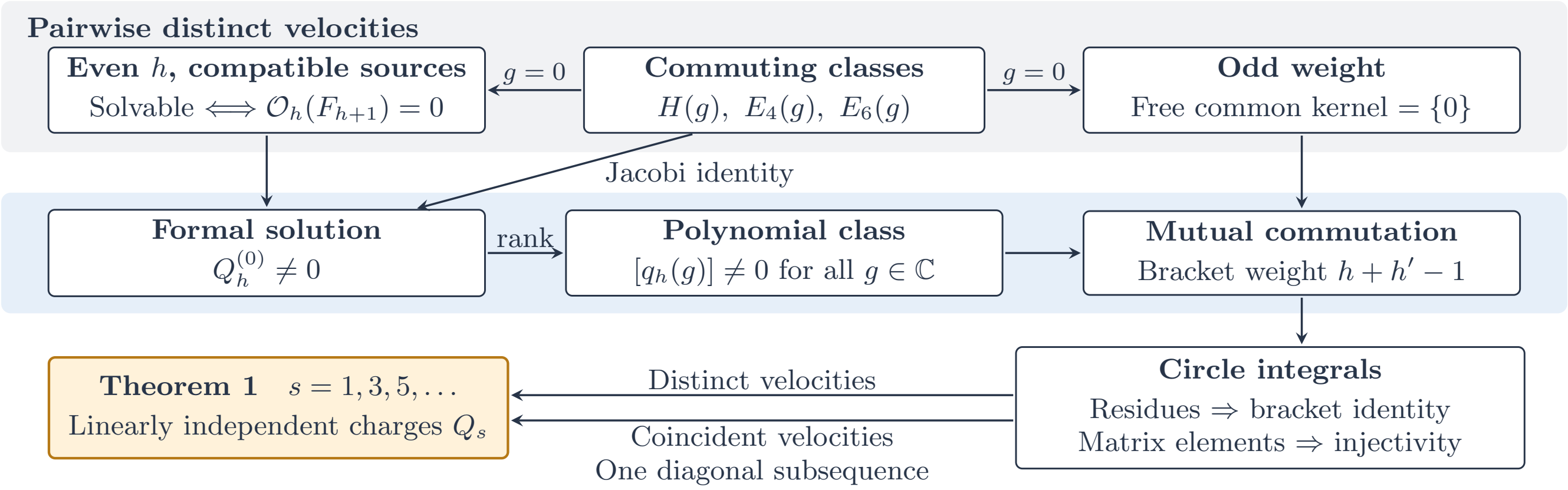

On a circle of circumference $L>0$, we assume the chirality condition of the main text and use the Wick ordering of Sec.~\ref{sec:t2-finite}.
When we differentiate the operator product of Wick polynomials $q$ and $\widetilde q$, we get
\begin{equation}
\operatorname*{Res}_{z=w}(\partial q)(z)\widetilde q(w)=0,\quad
\operatorname*{Res}_{z=w}q(z)(\partial\widetilde q)(w)
=\partial_w\operatorname*{Res}_{z=w}q(z)\widetilde q(w).
\label{eq:t2-residue-derivatives}
\end{equation}
An ordered monomial in $\mathcal V_h$ with nonnegative derivative orders $a_i,b_i,c_i$ has the form
\begin{equation}
q=:\prod_{i=1}^{p_1}\partial^{a_i}\gamma_1
     \prod_{i=1}^{p_2}\partial^{b_i}\gamma_2
     \prod_{i=1}^{p_\rho}\partial^{c_i}j:,
\quad
h=\tfrac12(p_1+p_2)+p_\rho+\sum_i a_i+\sum_i b_i+\sum_i c_i .
\label{eq:t2-wick-monomial}
\end{equation}
The classes in Eq.~\eqref{eq:exact-charge-definition} form the graded space
\begin{equation}
\mathcal I=\bigoplus_{h\ge0}\mathcal I_h,\quad \mathcal V_{-1}=\{0\}.
\label{eq:t2-local-quotient}
\end{equation}
By Eq.~\eqref{eq:t2-residue-derivatives}, the residue bracket is well defined on classes and inherits the Jacobi identity from field residues.
At positive weights, the simple pole gives
\begin{equation}
[\mathcal I_h,\mathcal I_{h'}]\subseteq\mathcal I_{h+h'-1}.
\label{eq:t2-bracket}
\end{equation}
The translation class
\begin{equation}
T=\left[-\tfrac12:\gamma_1\partial\gamma_1:-\tfrac12:\gamma_2\partial\gamma_2:+\tfrac12:j^2:\right]
\label{eq:t2-H}
\end{equation}
acts by $q\mapsto\partial q$, so $[T,[q]]=0$.
With $u$ from Sec.~\ref{sec:sm-gaudin} and a common vacuum-energy convention, bosonization gives
\begin{equation}
\mathscr H_{\mathrm{AGFT}}=v_\rho\widehat T+(v_1-v_\rho)\widehat{H(g)},
\label{eq:t2-AGFT-reduction}
\end{equation}
where a hat represents the circle integral in Eq.~\eqref{eq:exact-charge-circle}.
A change in the vacuum-energy convention adds a scalar to the Hamiltonian.
For $v_1\ne v_\rho$, conservation therefore reduces to $[H(g),[q]]=0$.

Fix $\tau\in\mathbb C\setminus\{0,1\}$.
The sector symbol of Eq.~\eqref{eq:t2-finite-zero-remainders} acts on the monomial in Eq.~\eqref{eq:t2-wick-monomial} by
\begin{equation}
\sigma_{(p_1,p_2,p_\rho)}(q)=
\operatorname{Alt}_x\operatorname{Alt}_y\operatorname{Sym}_z
\left(\prod_{i=1}^{p_1}x_i^{a_i}\prod_{i=1}^{p_2}y_i^{b_i}
      \prod_{i=1}^{p_\rho}z_i^{c_i}\right).
\label{eq:t2-symbol}
\end{equation}
Here $\operatorname{Alt}$ and $\operatorname{Sym}$ take the signed and unsigned permutation averages in each species.
The elementary symmetric polynomials $e_k$ freely generate the sector ring,
\begin{equation}
\begin{gathered}
R=\mathbb C[e_1(x),\ldots,e_{p_1}(x),e_1(y),\ldots,e_{p_2}(y),e_1(z),\ldots,e_{p_\rho}(z)],\\
e_0=1,\quad e_k=0\quad(k>p\text{ in }p\text{ variables}).
\end{gathered}
\label{eq:t2-coefficient-ring}
\end{equation}
Distinct ordered monomials have disjoint orbits, and their averages span all polynomials with the required symmetries.
Each such polynomial equals $\Delta_{\mathrm V}f$ for a unique $f\in R$.
The derivative rule in Eq.~\eqref{eq:t2-finite-zero-remainders} therefore gives the free $R/(X+Y+Z)$-module of classes generated by $\Delta_{\mathrm V}$,
\begin{equation}
\sigma([q])=\sigma(q)\bmod (X+Y+Z)\Delta_{\mathrm V}R .
\label{eq:t2-symbol-quotient}
\end{equation}
When we subtract $\deg\Delta_{\mathrm V}$ from the derivative order in Eq.~\eqref{eq:t2-wick-monomial}, we get
\begin{equation}
\deg f=h-\tfrac12(p_1^2+p_2^2)-p_\rho .
\label{eq:t2-symbol-degree}
\end{equation}
Equation~\eqref{eq:t2-symbol-degree} bounds the field counts and derivative orders at fixed $h$, so $\mathcal I_h$ has finite dimension.
For $E_4(g)$ and $E_6(g)$, Eq.~\eqref{eq:t2-finite-input} gives the free terms.
Only powers of $\tau$ and $1-\tau$ appear in the coefficient denominators.
Equation~\eqref{eq:t2-finite-termination} and the Jacobi identity give
\begin{equation}
[A,[B,Q]]=[B,[A,Q]],\quad A,B\in\{H(g),E_4(g),E_6(g)\},\quad Q\in\mathcal I[g].
\label{eq:t2-finite-commutators}
\end{equation}
At $g=0$, the multipliers of $Q\mapsto[A,Q]$ for $A=H(g)$, $E_4(g)$, and $E_6(g)$ are
\begin{equation}
X+\tau Y,\quad\mu_m=-2\left(\frac{\sum_i x_i^m}{\tau^{m-1}}+\sum_i y_i^m+\frac{\sum_i z_i^m}{(1-\tau)^{m-1}}\right),\quad m=3,5 .
\label{eq:t2-multipliers}
\end{equation}

\noindent\textbf{Lemma 1 (Free joint equations).}
For fixed $\tau\in\mathbb C\setminus\{0,1\}$ and integer $h>0$, the common kernel of the free maps is
\begin{equation}
\begin{aligned}
\{Q\in\mathcal I_h:[H_0,Q]=[E_4^{(0)},Q]=[E_6^{(0)},Q]=0\}=
\begin{cases}
\operatorname{span}_{\mathbb C}\{
[:\gamma_1\partial^{h-1}\gamma_1:],
[:\gamma_2\partial^{h-1}\gamma_2:],
[:j\partial^{h-2}j:]\},& h\ \text{even},\\
\{0\},& h\ \text{odd}.
\end{cases}
\end{aligned}
\label{eq:t2-free-kernel}
\end{equation}
For even $h\ge2$, let the sources $F_{h+m}\in\mathcal I_{h+m}$, $m=1,3,5$, satisfy
\begin{equation}
 [E_{m+1}^{(0)},F_{h+1}]=[H_0,F_{h+m}]\quad(m=3,5), \quad
 [E_6^{(0)},F_{h+3}]=[E_4^{(0)},F_{h+5}].
\label{eq:t2-compatible}
\end{equation}
The equations
\begin{equation}
 [H_0,[q_h]]=F_{h+1}, \quad [E_{m+1}^{(0)},[q_h]]=F_{h+m}
 \quad(m=3,5)
\label{eq:t2-source-equations}
\end{equation}
then have a solution $[q_h]\in\mathcal I_h$ if and only if
\begin{equation}
 \mathcal O_h(F_{h+1}):=
 \left.\sigma_{(1,1,1)}(F_{h+1})\right|_{(x_1,y_1,z_1)=(-\tau,1,\tau-1)}=0 .
\label{eq:t2-obstruction}
\end{equation}
Any two solutions differ by an element of the kernel in Eq.~\eqref{eq:t2-free-kernel}.

\begin{proof}
For positive odd $m$ and $a=1,2$, the single contractions give
\begin{equation}
\begin{aligned}
\operatorname*{Res}_{z=w}:\gamma_a(z)\partial_z^m\gamma_a(z):\gamma_a(w)
 &=-\operatorname*{Res}_{z=w}
 \left(\frac{\partial_z^m\gamma_a(z)}{z-w}
       +\frac{m!\gamma_a(z)}{(z-w)^{m+1}}\right)
 =-2\partial_w^m\gamma_a(w),\\
\operatorname*{Res}_{z=w}:j(z)\partial_z^{m-1}j(z):j(w)
 &=\operatorname*{Res}_{z=w}
 \left(\frac{\partial_z^{m-1}j(z)}{(z-w)^2}
       +\frac{m!j(z)}{(z-w)^{m+1}}\right)
 =2\partial_w^m j(w).
\end{aligned}
\label{eq:t2-quadratic-action}
\end{equation}
Only equal species contract.
Double contractions have poles of order at least two with coefficients independent of $z$, so their residues are zero.
The residue commutes with $w$ derivatives, so the single contractions act on each field and give
\begin{equation}
 \sigma([H_0,Q])=(X+\tau Y)\sigma(Q), \quad
 \sigma([E_{m+1}^{(0)},Q])=\mu_m\sigma(Q)\quad(m=3,5).
\label{eq:t2-free-symbol-actions}
\end{equation}
In a nonempty sector, we eliminate one first symmetric sum so that $R/(X+Y+Z)$ is a polynomial ring.
Each nonzero multiplier therefore acts injectively on the free symbol module.
As $1,\tau,0$ are distinct, $X+\tau Y\ne0$ in every mixed sector.
A pure sector has an even field count by parity.
At $e_1=0$, Newton's identity gives $\mu_3=-6e_3(x)/\tau^2$ for $\gamma_1$, $-6e_3(y)$ for $\gamma_2$, and $-6e_3(z)/(1-\tau)^2$ for $j$.
For four or more fields, $e_3$ is an independent generator, so the kernel is zero.
For two fields, opposite variables cancel every odd power sum.
The degree-$(h-2)$ part of $\mathbb C[e_2]$ has dimension $1$ only when $h$ is even.
The empty sector has weight zero, so the bilinear symbols $-x_1^{h-1},-y_1^{h-1},z_1^{h-2}$ give the kernel in Eq.~\eqref{eq:t2-free-kernel}.

For even $h\ge2$, we write $\sigma(F_{h+m})=\Delta_{\mathrm V}f_m$ and $\sigma([q_h])=\Delta_{\mathrm V}f$ in each sector.
The source and compatibility equations in $R/(X+Y+Z)$ become
\begin{equation}
 (X+\tau Y)f=f_1, \quad \mu_3 f=f_3, \quad \mu_5 f=f_5,
\label{eq:t2-source-coefficient-equations}
\end{equation}
and
\begin{equation}
 \mu_m f_1=(X+\tau Y)f_m\quad(m=3,5), \quad
 \mu_5 f_3=\mu_3 f_5 .
\label{eq:t2-source-coefficient-compatibility}
\end{equation}
In a mixed sector, $X+\tau Y=0$ eliminates a second degree-one generator.
The quotient $R/(X+Y+Z,X+\tau Y)$ is therefore a polynomial ring.
In this quotient, $\mu_3f_1=0$, and Newton's cubic identity at $X=-\tau Y$ and $Z=(\tau-1)Y$ gives
\begin{equation}
 \mu_3=-6\left[
 Y\left(\frac{e_2(x)}{\tau}-e_2(y)+\frac{e_2(z)}{1-\tau}\right)
 +\frac{e_3(x)}{\tau^2}+e_3(y)+\frac{e_3(z)}{(1-\tau)^2}\right].
\label{eq:t2-newton-mixed}
\end{equation}
A species with at least three fields contributes an independent $e_3$ with a nonzero coefficient.
In $(2,2,2)$, $\mu_3$ contains $-6Ye_2(x)/\tau$.
By field-count parity, the only remaining mixed sectors are $(1,1,1)$ and permutations of $(2,2,0)$, where $\mu_3=0$.
All other mixed sectors have $f_1=0$ in the second quotient.
In each mixed quartic sector, both first sums are zero.
The remaining generators have degree two, so there is no component of degree $h-3=\deg f_1$.
In $(1,1,1)$, the quotient is $\mathbb C[y_1]$ and $\Delta_{\mathrm V}=1$.
Homogeneity gives
\begin{equation}
 f_1(-\tau y_1,y_1,(\tau-1)y_1)
 = y_1^{h-1}\mathcal O_h(F_{h+1}).
\label{eq:t2-exceptional-remainder}
\end{equation}
As $X+Y+Z=0$ at the evaluation point, $\mathcal O_h(F_{h+1})$ depends only on the class.
Therefore, $X+\tau Y$ divides $f_1$ in every mixed sector if and only if $\mathcal O_h(F_{h+1})=0$.
For $f=f_1/(X+\tau Y)$, cancellation in Eq.~\eqref{eq:t2-source-coefficient-compatibility} gives $\mu_m f=f_m$ for $m=3,5$.
In a pure sector, $X+\tau Y=0$.
In a bilinear sector, all three sources are zero because their weights are odd, so we set $f=0$.
In a pure sector with four or more fields, Newton's identities at $e_1=0$ give the cubic power sum $3e_3$ and the quintic power sum $5(e_5-e_2e_3)$.
Therefore, $\mu_3$ is a nonzero scalar multiple of $e_3$, and $\mu_5$ is a nonzero scalar multiple of $e_5-e_2e_3$.
Compatibility gives $f_1=0$ and
\begin{equation}
  \mu_5 f_3=\mu_3 f_5
  \quad\Longrightarrow\quad e_5 f_3=0\pmod{e_3}.
\end{equation}
With at least six fields, $e_5$ stays a polynomial generator modulo $e_3$, so $e_3\mid f_3$.
With four fields, $\mathbb C[e_2,e_3,e_4]_{\rm odd}\subset(e_3)$ gives $e_3\mid f_3$ at degrees $h-5$ (for Majorana fields) and $h-1$ (for the current).
At negative degree, $f_3=0$.
We set $f=f_3/\mu_3$, and cancellation gives $\mu_5f=f_5$.
Homogeneous division gives the finite sum
\begin{equation}
 [q_h]=\sum_{\substack{p_1,p_2,p_\rho\ge0\\p_1\equiv p_2\equiv p_\rho\; (\mathrm{mod}2)\\(p_1^2+p_2^2)/2+p_\rho\le h}}
          \sigma_{(p_1,p_2,p_\rho)}^{-1}(\Delta_{\mathrm V}f),
  \quad f\in\bigl(R/(X+Y+Z)\bigr)_{h-(p_1^2+p_2^2)/2-p_\rho},
\end{equation}
which is unique with zero pure bilinear components by Eq.~\eqref{eq:t2-free-kernel}.
\end{proof}

\medskip
\noindent\textbf{Proposition (Polynomial conserved classes).}
For fixed $\tau\ne0,1$ and each even $h\ge2$, there is a class $[q_h(g)]\in\mathcal I_h[g]$ that satisfies
\begin{equation}
 [H(g),[q_h(g)]]=[E_4(g),[q_h(g)]]=[E_6(g),[q_h(g)]]=0,
  \quad [q_h(g_0)]\ne0\quad(g_0\in\mathbb C).
 \label{eq:t2-primitive-specialization}
\end{equation}
We can choose a primitive class whose coordinates in a fixed complex basis have greatest common divisor $1$.
Any two polynomial solutions of the three bracket equations at even weights $h,h'\ge2$ commute.

\begin{proof}
We look for a formal series in $\mathcal I_h[[g]]$ with coefficients $Q_h^{(d)}=[q_h^{(d)}]$.
We choose
\begin{equation}
 q_{h,\rho}^{(0)}=:j\partial^{h-2}j:,
  \quad
 q_h^{(0)}=:\gamma_2\partial^{h-1}\gamma_2:
             -\frac{q_{h,\rho}^{(0)}}{(1-\tau)^{h-1}} .
 \label{eq:t2-seed}
\end{equation}
By Lemma~1, $Q_{h,\rho}^{(0)}=[q_{h,\rho}^{(0)}]$ and $Q_h^{(0)}$ lie in the common free kernel.
The $(0,2,0)$ component gives $Q_h^{(0)}\ne0$.
Each species appears once in $H_1$, so single contractions and bracket antisymmetry give
\begin{equation}
 \begin{aligned}
 \sigma_{(1,1,1)}([H_1,Q_{h,\rho}^{(0)}])&=-2z_1^{h-1},\\
 \sigma_{(1,1,1)}([H_1,Q_h^{(0)}])
 &=2y_1^{h-1}+\frac{2z_1^{h-1}}{(1-\tau)^{h-1}} .
 \end{aligned}
 \label{eq:t2-seed-symbols}
\end{equation}
Since $h-1$ is odd, Eq.~\eqref{eq:t2-seed-symbols} at $(-\tau,1,\tau-1)$ gives
\begin{equation}
 \mathcal O_h([H_1,Q_h^{(0)}])=0, \quad
 \mathcal O_h([H_1,Q_{h,\rho}^{(0)}])=2(1-\tau)^{h-1}\ne0 .
 \label{eq:t2-transverse}
\end{equation}
Assume the three brackets of $Q_h^{<d}(g)=\sum_{k=0}^{d-1}g^k Q_h^{(k)}$ are zero through order $d-1$, as they are for $d=1$.
The order-$d$ coefficients of these brackets are
\begin{equation}
 F_{h+1}^{(d)}=[H_1,Q_h^{(d-1)}], \quad
 F_{h+m}^{(d)}=\sum_{k=1}^{\min(m,d)}
     [E_{m+1}^{(k)},Q_h^{(d-k)}],\quad m=3,5 .
 \label{eq:t2-residuals}
\end{equation}
At order $d$, only the outer free terms in Eq.~\eqref{eq:t2-finite-commutators} contribute for $Q=Q_h^{<d}$, so the sources satisfy Eq.~\eqref{eq:t2-compatible}.
Equation~\eqref{eq:t2-transverse} gives zero obstruction at $d=1$.
For $d\ge2$, Eq.~\eqref{eq:t2-transverse} gives zero obstruction after the correction
\begin{equation}
 Q_h^{(d-1)}\longmapsto Q_h^{(d-1)}
 -\frac{\mathcal O_h(F_{h+1}^{(d)})}{2(1-\tau)^{h-1}}Q_{h,\rho}^{(0)}.
 \label{eq:t2-adjust}
\end{equation}
The correction preserves the lower-order bracket equations, so the sources stay compatible.
Lemma~1 gives $Q_h^{(d)}$ with zero pure bilinear components and sector symbols that satisfy
\begin{align}
 (X+\tau Y)\sigma(Q_h^{(d)})
     &=-\sigma([H_1,Q_h^{(d-1)}]), \label{eq:t2-hamiltonian-divisibility}\\
 \mu_m\sigma(Q_h^{(d)})
     &=-\sum_{k=1}^{\min(m,d)}
        \sigma([E_{m+1}^{(k)},Q_h^{(d-k)}]), \quad m=3,5 .
 \label{eq:t2-joint-divisibility}
\end{align}
Only step $d+1$ can change $Q_h^{(d)}$ for $d\ge1$, so the coefficients stabilize to a formal solution with free term $Q_h^{(0)}\ne0$.

We choose bases in the finite-dimensional coefficient spaces and let $M_h(g)$ represent the map
\begin{equation}
 \begin{aligned}
 \mathcal I_h[g]&\longrightarrow
   (\mathcal I_{h+1}\oplus\mathcal I_{h+3}\oplus\mathcal I_{h+5})[g],\\
 [q]&\longmapsto\bigl([H(g),[q]],[E_4(g),[q]],[E_6(g),[q]]\bigr),
 \end{aligned}
 \label{eq:t2-polynomial-joint-map}
\end{equation}
The three blocks of $M_h(g)$ have degrees at most $1$, $3$, and $5$.
Laurent expansion $\mathbb C(g)\hookrightarrow\mathbb C((g))$ preserves all nonzero minors, so the nonzero formal solution gives
\begin{equation}
 \operatorname{rank}_{\mathbb C(g)} M_h(g)
 =\operatorname{rank}_{\mathbb C((g))} M_h(g)
 < \dim_{\mathbb C}\mathcal I_h .
 \label{eq:t2-rank-extension}
\end{equation}
We clear the denominators of a nonzero rational vector in the kernel.
We then divide by the monic greatest common divisor of its nonzero coordinates.
The target is free over $\mathbb C[g]$, so the primitive vector stays in the kernel.
A common zero $g_0$ would give the common factor $g-g_0$.
Finite Wick representatives give $q_h(g)$, whose class at $g=0$ can differ from the initial class in Eq.~\eqref{eq:t2-seed}.
For any two polynomial solutions, we take coefficient representatives $q_h^{(k)}$ and $\widetilde q_{h'}^{(k)}$, each zero beyond the corresponding degree.
By Eq.~\eqref{eq:t2-symbol-quotient}, the solutions commute if and only if each residue coefficient is a total derivative.
The equivalent condition in every sector is
\begin{equation}
 (X+Y+Z)\ \bigm|\;
 \sigma_{(p_1,p_2,p_\rho)}\left(
   \sum_{k=0}^{d}\operatorname*{Res}_{z=w}
   q_h^{(k)}(z)\widetilde q_{h'}^{(d-k)}(w)\right)
 \in\Delta_{\mathrm V}R, \quad d\ge0 .
 \label{eq:t2-mutual-divisibility}
\end{equation}
Here the symbol acts before we pass to the quotient.
This criterion extends to formal series because each coefficient sum is finite.
By the Jacobi identity, the bracket of the two solutions commutes with $H(g)$, $E_4(g)$, and $E_6(g)$.
If the bracket were nonzero, its lowest nonzero coefficient would lie in the common free kernel at odd weight $h+h'-1$.
This kernel is zero by Lemma~1, so
\begin{equation}
 [[q_h(g)],[\widetilde q_{h'}(g)]]=0
 \in\mathcal I_{h+h'-1}[g].
 \label{eq:t2-polynomial-commutativity}
 \qedhere
\end{equation}
\end{proof}

\noindent\textbf{Lemma 2 (Circle realization).}
At circumference $L>0$, the Neveu-Schwarz (NS) Fock space with zero charge has antiperiodic Majorana fields and a periodic current
\begin{equation}
\gamma_a(z)=\left(\frac{2\pi}{L}\right)^{1/2}
  \sum_{r\in\mathbb Z+1/2}\gamma_{a,r}e^{-2\pi rz/L},
 \quad j(z)=\frac{2\pi}{L}\sum_{n\in\mathbb Z}j_ne^{-2\pi nz/L},
 \quad a=1,2,
\label{eq:t2-ns-fields}
\end{equation}
where the modes satisfy
\begin{equation}
\begin{gathered}
\{\gamma_{a,r},\gamma_{b,s}\}=\delta_{ab}\delta_{r+s,0}, \quad
[j_m,j_n]=m\delta_{m+n,0}, \quad [\gamma_{a,r},j_n]=0,\\
\gamma_{a,r}^{\dagger}=\gamma_{a,-r}, \quad
j_n^{\dagger}=j_{-n}, \quad j_0=0 .
\end{gathered}
\label{eq:t2-ns-definition}
\end{equation}
Positive modes annihilate the normalized vacuum $|0\rangle$.
The finite negative-mode descendants of $|0\rangle$ with even Majorana parity span $\mathcal D$ in the sector $q_\rho=\eta=0$.
We use point splitting with Eq.~\eqref{eq:t2-finite-contractions} to extend the circle integral of Eq.~\eqref{eq:exact-charge-circle} to the linear map
\begin{equation}
\bigoplus_{h\ge2}\mathcal I_h\longrightarrow\operatorname{End}(\mathcal D),\quad [q]\longmapsto\widehat{[q]}.
\label{eq:t2-circle-definition}
\end{equation}
This map is injective and preserves the bracket,
\begin{equation}
\bigl[\widehat{[q]},\widehat{[\widetilde q]}\bigr]
=\widehat{\bigl[[q],[\widetilde q]\bigr]}\quad\text{on }\mathcal D .
\label{eq:t2-circle-requirements}
\end{equation}
For pairwise distinct real velocities and each even $h\ge2$, the three bracket equations have a polynomial solution that is nonzero at every finite coupling.
The circle integral of this solution is Hermitian on $\mathcal D$ for every real $u$.

\begin{proof}
At $L=2\pi$ and $\operatorname{Re}(z-w)>0$, the positive modes give
\begin{equation}
\langle0|\gamma_a(z)\gamma_b(w)|0\rangle
=\frac{\delta_{ab}}{2\sinh((z-w)/2)}, \quad
\langle0|j(z)j(w)|0\rangle=\frac{1}{4\sinh^2((z-w)/2)} .
\label{eq:t2-cylinder-contractions}
\end{equation}
The oscillator expansion $\mathcal Nq$ sums disjoint Wick pairings in each species with fermionic signs.
This expansion orders the unpaired fields with negative modes first and assigns each pair the corresponding factor
\begin{equation}
\left.\partial_z^k\partial_w^\ell
\left(\frac{1}{2\sinh((z-w)/2)}-\frac{1}{z-w}\right)\right|_{z=w},
 \quad
\left.\partial_z^k\partial_w^\ell
\left(\frac{1}{4\sinh^2((z-w)/2)}-\frac{1}{(z-w)^2}\right)\right|_{z=w}.
\label{eq:t2-ordering}
\end{equation}
The contractions depend only on $z-w$, and even Majorana parity makes the densities periodic, so
\begin{equation}
\mathcal N(\partial q)=\partial(\mathcal Nq), \quad
\widehat{[q]}=\frac{1}{2\pi}\int_0^{2\pi}\dd x(\mathcal Nq)(-ix), \quad \widehat{[\partial q]}=0.
\label{eq:t2-circle-Wick-realization}
\end{equation}
The integral selects total mode number zero.
Occupied momentum therefore bounds creation momentum in each finite-dimensional eigenspace of the vacuum-subtracted momentum
\begin{equation}
\widehat T-\langle0|\widehat T|0\rangle\mathbf1
=\sum_{a=1}^2\sum_{\substack{r\in\mathbb Z+1/2\\r>0}}
r\gamma_{a,-r}\gamma_{a,r}+\sum_{n=1}^\infty j_{-n}j_n .
\label{eq:t2-oscillator-momentum}
\end{equation}
The Wick expansions have identical pairings of singular and regular contractions.
The finite pole orders require only finitely many Taylor coefficients in the residue identity
\begin{equation}
\operatorname*{Res}_{z=w}(\mathcal Nq)(z)(\mathcal N\widetilde q)(w)
=\mathcal N\left(\operatorname*{Res}_{z=w}q(z)\widetilde q(w)\right).
\label{eq:t2-circle-residue-intertwining}
\end{equation}
Periodicity closes the right-minus-left commutator contour clockwise around $w$.
With $\dd x=i\dd z$, the contour gives $+\operatorname*{Res}_{z=w}$, and integration over $w$ gives Eq.~\eqref{eq:t2-circle-requirements}.
To prove injectivity, suppose $[q]\in\bigoplus_{h\ge2}\mathcal I_h$ has a scalar integral.
In a sector of maximal field count $p=p_1+p_2+p_\rho>2$, we take the modes $\gamma_{1,-x_i},\gamma_{2,-y_i},j_{-z_i}$ with
\begin{equation}
\begin{gathered}
x_i,y_i\in\mathbb Z+\tfrac12, \quad z_i\in\mathbb Z\setminus\{0\},
 \quad X+Y+Z=0,\\
x_i\ne\pm x_j, \quad y_i\ne\pm y_j, \quad z_i\ne\pm z_j
 \quad(i\ne j\text{ within each species}).
\end{gathered}
\label{eq:t2-injective-mode-tuples}
\end{equation}
The state $|-\rangle$ contains one excitation for each negative entry, and $|+\rangle$ contains one for each positive entry.
Each excitation has the absolute mode number of its entry.
The two states have equal momentum and parity.
If the parity is odd, we add the same unused Majorana mode to both states so that they lie in $\mathcal D$.
Only an uncontracted term of the selected sector can change all $p$ occupations.
When we antisymmetrize the Majorana entries and symmetrize the current entries, we get the sector symbol with a nonzero normalization $C$,
\begin{equation}
0=\langle+|\widehat{[q]}|-\rangle
=C\sigma_{(p_1,p_2,p_\rho)}(q)(x,y,z), \quad C\ne0 .
\end{equation}
On the unrestricted mode grid in $X+Y+Z=0$, all coordinates except one vary freely because $p_1+p_2$ is even.
The product $D$ of the factors $z_i$ and $t_i\pm t_j$ ($t=x,y,z$, $i<j$ in each species) is zero on the excluded tuples.
Therefore, $D\sigma(q)$ is zero on the grid and, by successive polynomial identities in one variable, on the hyperplane.
For $p>2$, no factor of $D$ is identically zero on the hyperplane, so
\begin{equation}
(D\sigma(q))|_{X+Y+Z=0}=0
\quad\Longrightarrow\quad
\sigma(q)\in (X+Y+Z)\Delta_{\mathrm V}R .
\end{equation}
Division by $X+Y+Z$ preserves the symmetries in each species, so homogeneity and Eq.~\eqref{eq:t2-symbol-quotient} give a total derivative at each weight.
We remove these sectors in decreasing order of field count.
At $h\ge2$, the two sign symmetries and Lemma~1 leave only even-weight bilinears.

For the remaining bilinears, vacuum subtraction gives
\begin{equation}
\begin{aligned}
\frac{1}{2\pi}\int_0^{2\pi}\dd x\left.:\gamma_a\partial^{h-1}\gamma_a:_{\rm osc}\right|_{z=-ix}
&=-2\sum_{\substack{r\in\mathbb Z+1/2\\r>0}}r^{h-1}\gamma_{a,-r}\gamma_{a,r},\\
\frac{1}{2\pi}\int_0^{2\pi}\dd x\left.:j\partial^{h-2}j:_{\rm osc}\right|_{z=-ix}
&=2\sum_{n=1}^\infty n^{h-2}j_{-n}j_n .
\end{aligned}
\label{eq:t2-bilinear-oscillator-actions}
\end{equation}
For coefficients $a_{h,b}$ of the Majorana bilinears ($b=1,2$) and $b_h$ of the current bilinears, we set $f_b(r)=-2\sum_h a_{h,b}r^{h-1}$.
The scalar hypothesis on $j_{-n}|0\rangle$ and $\gamma_{b,-r}\gamma_{b,-s}|0\rangle$ gives
\begin{equation}
2\sum_h b_h n^{h-1}=0\quad(n=1,2,\ldots),
 \quad f_b(r)+f_b(s)=0\quad(r,s\in\mathbb Z+\tfrac12,\ r,s>0,\ r\ne s).
\end{equation}
The first polynomial is zero at every positive integer, so each $b_h=0$.
For any triple of distinct positive half-integers, the three mode pairs give $2f_b(r)=0$, so each $a_{h,b}=0$.
Only the zero class therefore has a scalar integral.
For a weight-$h$ monomial $q$ with a real coefficient, we conjugate the derivatives and reverse the $p_1+p_2$ Majorana fields to get
\begin{equation}
\left.\widehat{[q]}^\dagger\right|_{\mathcal D}=
(-1)^{h-(p_1+p_2)/2-p_\rho}(-1)^{(p_1+p_2)(p_1+p_2-1)/2}
\left.\widehat{[q]}\right|_{\mathcal D}
=(-1)^{h-p_\rho}\left.\widehat{[q]}\right|_{\mathcal D}.
\label{eq:t2-circle-adjoint-sign}
\end{equation}
The regular Majorana contraction is odd, and the regular current contraction is even.
Therefore, each nonzero pairing removes even weight and preserves $p_\rho\bmod 2$.
Complex conjugation of the coefficients defines an antilinear involution modulo total derivatives.
We assume that the velocities are real and pairwise distinct.
For each monomial $c_d g^d q$ in $A(g)\in\{H(g),E_4(g),E_6(g)\}$, Sec.~\ref{sec:t2-finite} gives $c_d\in\mathbb R$ and $p_\rho\equiv d\pmod 2$.
For real $u$, we have $\overline g=-g$.
As $h$ is even, $(-1)^{h-p_\rho}\overline g^{ d}=(-1)^{h-p_\rho+d}g^d=g^d$, so
\begin{equation}
\left.\widehat{A(g)}^\dagger\right|_{\mathcal D}
=
\left.\widehat{A(g)}\right|_{\mathcal D}.
\end{equation}
We choose bases invariant under the involution.
In these bases, the matrices of the three commutator maps divided by $i$ are real for real $u$.
The entries of these matrices therefore belong to $\mathbb R[u]$.
The rank argument applied to a nonzero real or imaginary part of the formal solution gives a nonzero kernel vector over $\mathbb R(u)$.
We clear denominators and divide by the greatest common divisor of the coordinates to get a Hermitian solution for real $u$.
B\'ezout's identity excludes a common complex zero.
To restore $L$, we rescale each field, derivative, and contracted pair by its weight in the same oscillator basis.
Equation~\eqref{eq:t2-ns-fields} then gives
\begin{equation}
\left.\widehat{[q_h]}\right|_L=
\frac L{2\pi}\left(\frac{2\pi}{L}\right)^h
\left.\widehat{[q_h]}\right|_{2\pi}
=\left(\frac{2\pi}{L}\right)^{h-1}
\left.\widehat{[q_h]}\right|_{2\pi}.
\label{eq:t2-circle-weight-scaling}
\end{equation}
The nonzero real factors preserve injectivity and Hermiticity.
The product of these factors at $h$ and $h'$ equals the factor at bracket weight $h+h'-1$.
\end{proof}

\begin{proof}[Proof of Theorem~1]
Fix $u\in\mathbb R$ and $L>0$.
For pairwise distinct real velocities, the proposition, Lemma~2, and Eq.~\eqref{eq:t2-AGFT-reduction} give conserved, mutually commuting Hermitian charges.
At weights $4$ and $6$, we choose $E_4(g)$ and $E_6(g)$ from Sec.~\ref{sec:t2-finite}.
We approach each coincident velocity triple with pairwise distinct real triples.
When the target lies in the interior of the stable regime, we keep the approximating triples in that regime.
With the fields and vacuum fixed, all triples have the same $\mathcal I_h$ and circle representation, and the Hamiltonian classes converge in the original variables,
\begin{equation}
\left[-\tfrac12\sum_{a=1}^2 v_{a,n}:\gamma_a\partial\gamma_a:
       +\tfrac12 v_{\rho,n}:j^2:+iu:\gamma_1\gamma_2j:\right]
\xrightarrow[n\to\infty]{}
\left[-\tfrac12\sum_{a=1}^2 v_a:\gamma_a\partial\gamma_a:
       +\tfrac12 v_\rho:j^2:+iu:\gamma_1\gamma_2j:\right].
\label{eq:t2-approximating-conservation}
\end{equation}
At each even weight, we normalize the conserved classes in a Euclidean norm on the real space of classes with Hermitian circle integrals.
Compactness of the unit spheres gives nested subsequences and a common diagonal subsequence with limits
\begin{equation}
[q_h]=\lim_{k\to\infty}[q_{h,n_k}]\in\mathcal I_h, \quad
\|[q_h]\|_h=1, \quad h=2,4,6,\ldots ,
\label{eq:t2-diagonal-charge-limits}
\end{equation}
These limits can depend on the subsequence.
Each limit class has a finite representative as a Wick polynomial.
Matrix convergence preserves Hermiticity on each fixed-momentum subspace, and continuity of the brackets gives conservation and mutual commutation on $\mathcal D$ by Lemma~2.
For spin $1$, we take the vacuum-subtracted momentum $Q_1=P=\widehat T-\langle0|\widehat T|0\rangle\mathbf1$ from Eq.~\eqref{eq:t2-H}.
With the vacuum-subtracted density $\mathcal J_2$ of $Q_1$ and $\mathcal J_{s+1}(x)=q_{s+1}(-ix)$ for odd $s\ge3$, the charges satisfy
\begin{equation}
Q_s=\frac{1}{2\pi}\int_0^L\dd x\mathcal J_{s+1}(x)\ne0, \quad
[\mathscr H_{\mathrm{AGFT}},Q_s]=[Q_s,Q_{s'}]=0
\quad\text{on }\mathcal D,\quad s,s'=1,3,5,\ldots .
\label{eq:t2-conclusion}
\end{equation}
Any finite linear relation makes the integral of the corresponding sum of classes scalar.
The proof of Lemma~2 forces that sum to be zero.
The nonzero classes $T,[q_4],[q_6],\ldots$ have distinct weights, so all coefficients are zero.
\end{proof}

\section{Analytical results from the algebraic Bethe ansatz}
\label{sec:sm-aba-results}
In this section, we provide the analytical solutions from Bethe Ansatz of the integrable FQH edge.
We first fix the normalization of the Bethe eigen wavefunction.
The bilinear norm is expressed as a full Gaudin determinant using the canonical affine weight function.
Then in the density sector $q_\rho=\eta=0$, we use the descendant identification established below to relate this determinant to the physical Hermitian norm and normalize the confluent Slavnov formula.
Finally, we also briefly mention how to solve the Bethe equations numerically.

\subsection{Bethe wavefunction and norm as Gaudin determinants}
\label{sec:sm-bethe-wavefunctions}
We label a Neveu-Schwarz sector by $(q_\rho,\eta)$ on a circle of circumference $L$.
The charge $q_\rho$ is the eigenvalue of $(2\pi)^{-1}\int_0^L\dd x\partial_x\phi_\rho$, and the neutral parity is $(-1)^\eta$, with $\eta=0,1$.
The allowed pairs are fixed by the compactification lattice.
At nonnegative integer level $N$, the momentum is $P=2\pi k/L$, where
\begin{equation}
k=N+\frac{\eta+q_\rho^2}{2}.
\label{eq:sm-ba-sector-grade}
\end{equation}
The Bethe vector is parameterized by $N+\eta$ roots $x_i$ and $N$ roots $w_\alpha$.
We write the physical velocity differences as $\delta=J/\pi$ and $\Delta=v_\rho-v_n$, so $v_{1,2}=v_n\pm\delta$.
The auxiliary parameters and sites are
\begin{equation}
\Gamma^2=\delta^2-\Delta^2,~d=\frac{i\Gamma}{u},~\frac4{d^2}=(\kappa+2)(\kappa+4),~z_0=0,~z_{1,2}=\frac{\Gamma}{\Delta\mp i\Gamma}.
\label{eq:sm-ba-parameters}
\end{equation}
The highest-weight coefficients are
\begin{equation}
b_x=-1-\frac{2q_\rho}{d},~b_w=\kappa-b_x,
\label{eq:sm-ba-weight-parameters}
\end{equation}
as in the End Matter.
We take distinct roots away from all sites and assume $u\Gamma\delta\ne0$, so the three sites are distinct and finite.
The square-root branches are chosen consistently.

The Bethe construction introduces an auxiliary site at the origin alongside the two outer sites. The auxiliary space comprises the tensor product of three highest-weight $\widehat{\mathfrak{sl}}_2$ modules, assigning level $\ell_0=\kappa$ to the origin and levels $\ell_1=\ell_2=1$ to the outer sites.
At the two outer sites, the current algebras are defined by Eq.~\eqref{eq:sm-affine-algebra}.
At the origin site, the same relations are used with each central term multiplied by $\kappa$.
Currents at distinct sites commute.
For each site, set $F_1^{(r)}=J_0^{-(r)}$, $F_0^{(r)}=J_{-1}^{+(r)}$, $E_1^{(r)}=J_0^{+(r)}$, and $E_0^{(r)}=J_1^{-(r)}$.
The Cartan elements are $h_1^{(r)}=2J_0^{3(r)}$ and $h_0^{(r)}=\ell_r-2J_0^{3(r)}$.
Thus $[E_c^{(r)},F_{c'}^{(r)}]=\delta_{cc'}h_c^{(r)}$ and $[h_c^{(r)},F_{c'}^{(r)}]=-A_{cc'}F_{c'}^{(r)}$, where $A_{00}=A_{11}=2$ and $A_{01}=A_{10}=-2$.
For the tensor-product highest vector $|\Omega\rangle$, the simple-root weights are
\begin{equation}
(\lambda_1^{(0)},\lambda_1^{(1)},\lambda_1^{(2)})=(b_x,\eta,\eta),~
(\lambda_0^{(0)},\lambda_0^{(1)},\lambda_0^{(2)})=(b_w,1-\eta,1-\eta).
\label{eq:sm-ba-highest-weights}
\end{equation}
Here $h_c^{(r)}|\Omega\rangle=\lambda_c^{(r)}|\Omega\rangle$, and $b_x+b_w=\kappa$.
Order the roots as $\boldsymbol\zeta=(x_1,\ldots,x_{N+\eta},w_1,\ldots,w_N)$, with colors $c_i=1$ for $x$ roots and $c_i=0$ for $w$ roots.
For an ordered list $I=(i_1,\ldots,i_s)$, define
\begin{equation}
\mathcal W_r(I)=\frac{F_{c_{i_1}}^{(r)}\cdots F_{c_{i_s}}^{(r)}}{(\zeta_{i_s}-z_r)\prod_{a=1}^{s-1}(\zeta_{i_a}-\zeta_{i_{a+1}})},~\mathcal W_r(\varnothing)=1.
\label{eq:sm-ba-word}
\end{equation}
The canonical weight function is~\cite{FeiginFrenkel2011}
\begin{equation}
|\Phi(\boldsymbol\zeta)\rangle=\sum_{I_0\sqcup I_1\sqcup I_2}\mathcal W_0(I_0)\mathcal W_1(I_1)\mathcal W_2(I_2)|\Omega\rangle.
\label{eq:sm-ba-vector}
\end{equation}
Every assignment of the labeled roots to the three ordered lists is included in the sum, without factorial division.
The rightmost generator acts first.
The wavefunction normalization, and hence the scale of its determinant norm, is fixed by these conventions.
To evaluate the action of a diagonal raising generator, we move it through each word and use the partial fraction
\begin{equation}
\frac{a-b}{(a-z)(z-b)}=\frac1{a-z}+\frac1{z-b}.
\label{eq:sm-ba-word-fraction}
\end{equation}
Contributions from neighboring insertion positions cancel, leaving a site term and one term for each other root.
With the convention in Eq.~\eqref{eq:sm-ba-word}, this gives
\begin{equation}
\sum_{r=0}^2E_c^{(r)}|\Phi(\boldsymbol\zeta)\rangle
=\sum_{i:c_i=c}f_i(\boldsymbol\zeta)|\Phi(\boldsymbol\zeta\setminus\zeta_i)\rangle,~
f_i(\boldsymbol\zeta)
=\sum_{r=0}^2\frac{\lambda_{c_i}^{(r)}}{\zeta_i-z_r}-\sum_{j\ne i}\frac{A_{c_ic_j}}{\zeta_i-\zeta_j}.
\label{eq:sm-ba-raising-action}
\end{equation}
Upon substituting Eq.~\eqref{eq:sm-ba-highest-weights}, the conditions $f_i=0$ reduce to the Bethe equations presented in Eq.~\eqref{eq:gaudin-bethe-equations} of the End Matter.
An on-shell vector is therefore a diagonal highest-weight vector, with horizontal weight $b_x/2+\eta-(N+\eta)+N=b_x/2$ and affine grade $N$.

The contravariant bilinear dual ${}_{\mathrm{Sh}}\langle\Phi|$ is defined by reversing generator order and exchanging $F_c^{(r)}$ with $E_c^{(r)}$, without conjugating scalar coefficients.
We normalize ${}_{\mathrm{Sh}}\langle\Omega|\Omega\rangle=1$.
The pairing of two root configurations in the same sector is expressed through the mixed Gaudin matrix,
\begin{equation}
G_{ii}(\boldsymbol\zeta,\widetilde{\boldsymbol\zeta})
=\sum_{r=0}^2\frac{\lambda_{c_i}^{(r)}}{(\zeta_i-z_r)(\widetilde\zeta_i-z_r)}-\sum_{j\ne i}\frac{A_{c_ic_j}}{(\zeta_i-\zeta_j)(\widetilde\zeta_i-\widetilde\zeta_j)},~
G_{ij}(\boldsymbol\zeta,\widetilde{\boldsymbol\zeta})
=\frac{A_{c_ic_j}}{(\zeta_i-\zeta_j)(\widetilde\zeta_i-\widetilde\zeta_j)},~i\ne j.
\label{eq:sm-ba-mixed-gaudin}
\end{equation}
At coincident root configurations, Eq.~\eqref{eq:sm-ba-mixed-gaudin} becomes
\begin{equation}
G(\boldsymbol\zeta,\boldsymbol\zeta)=-\frac{\partial(f_1,\ldots,f_{2N+\eta})}{\partial(\zeta_1,\ldots,\zeta_{2N+\eta})}.
\label{eq:sm-ba-jacobian}
\end{equation}
Here $f=(f_1,\ldots,f_{2N+\eta})$, and all rapidities are differentiated independently before imposing $f_i=0$.
In the density sector, the diagonal entries are
\begin{equation}
\begin{aligned}
G^{xx}_{ii}&=-\frac1{x_i^2}-2\sum_{j\ne i}\frac1{(x_i-x_j)^2}+2\sum_\beta\frac1{(x_i-w_\beta)^2},\\
G^{ww}_{\alpha\alpha}&=\frac{\kappa+1}{w_\alpha^2}+\sum_{r=1}^2\frac1{(w_\alpha-z_r)^2}-2\sum_{\beta\ne\alpha}\frac1{(w_\alpha-w_\beta)^2}+2\sum_i\frac1{(w_\alpha-x_i)^2}.
\end{aligned}
\label{eq:sm-ba-density-diagonal}
\end{equation}
We evaluate the bilinear pairing through a hyperplane arrangement using the canonical-weight theorem~\cite{Varchenko2006}.
The site hyperplane $\zeta_i=z_r$ has normal $\boldsymbol e_i$ and weight $-\lambda_{c_i}^{(r)}$, while the pair hyperplane $\zeta_i=\zeta_j$ has normal $\boldsymbol e_i-\boldsymbol e_j$ and weight $A_{c_ic_j}$.
Here $\boldsymbol e_i$ is a coordinate unit vector.
Let $\ell_H$, $\boldsymbol n_H$, and $a_H$ denote the linear form, normal, and weight of a hyperplane $H$.
The arrangement pairing is then the Cauchy-Binet determinant
\begin{equation}
\det(-G)
=\det\left[\sum_H\frac{a_H\boldsymbol n_H\boldsymbol n_H^T}{\ell_H(\boldsymbol\zeta)\ell_H(\widetilde{\boldsymbol\zeta})}\right]
=\sum_{|\mathcal H|=2N+\eta}\left(\det[\boldsymbol n_H]_{H\in\mathcal H}\right)^2\prod_{H\in\mathcal H}\frac{a_H}{\ell_H(\boldsymbol\zeta)\ell_H(\widetilde{\boldsymbol\zeta})}.
\label{eq:sm-ba-arrangement-determinant}
\end{equation}
The sum is over unordered sets of hyperplanes.
Each ordered chain in Eq.~\eqref{eq:sm-ba-word} corresponds to a logarithmic differential form with coefficient one in the associated ordered coordinate volume form.
After normalized alternation within each color, the vacuum-normalized contravariant form is identified with $(-1)^{2N+\eta}(N+\eta)!N!$ times the arrangement form by the canonical-weight theorem.
Since the arrangement form is permutation invariant, alternation in both arguments can be reduced to alternation in one argument.
The sign of a color permutation in the ordered coordinate volume form is canceled by its sign in the alternating projector.
The projector denominator is canceled by the factor $(N+\eta)!N!$, while the remaining sign is canceled by $\det(-G)=(-1)^{2N+\eta}\det G$.
Consequently
\begin{equation}
{}_{\mathrm{Sh}}\langle\Phi(\boldsymbol\zeta)|\Phi(\widetilde{\boldsymbol\zeta})\rangle
=\sum_{\sigma_x\in S_{N+\eta},\sigma_w\in S_N}\det G(\boldsymbol\zeta,\widetilde{\boldsymbol\zeta}_{\sigma_x,\sigma_w}).
\label{eq:sm-ba-overlap}
\end{equation}
The canonical-weight theorem applies to symmetrizable Kac-Moody algebras, including $A_1^{(1)}$.
For on-shell roots, the overlap is simplified by the identity obtained from Eq.~\eqref{eq:sm-ba-mixed-gaudin},
\begin{equation}
G(\boldsymbol\zeta,\widetilde{\boldsymbol\zeta})(\boldsymbol\zeta-\widetilde{\boldsymbol\zeta})
=f(\widetilde{\boldsymbol\zeta})-f(\boldsymbol\zeta).
\label{eq:sm-ba-divided-difference}
\end{equation}
In a regular on-shell self-pairing, the root difference is a nonzero null vector of the mixed matrix for every nonidentity color permutation.
Only the identity alignment contributes, giving
\begin{equation}
{}_{\mathrm{Sh}}\langle\Phi(\boldsymbol\zeta_\alpha)|\Phi(\boldsymbol\zeta_\alpha)\rangle
=\det G(\boldsymbol\zeta_\alpha,\boldsymbol\zeta_\alpha).
\label{eq:sm-ba-gaudin-norm}
\end{equation}
The empty determinant equals one.
The auxiliary vector is therefore nonzero whenever its determinant norm is nonzero.
We construct $\mathcal U$ in the density sector $q_\rho=\eta=0$ to relate the bilinear norm to the physical norm.
In this sector, $N=k$, $b_x=-1$, and $b_w=\kappa+1$.
The physical fields, modes, and vacuum are defined in Eqs.~\eqref{eq:t2-ns-fields} and~\eqref{eq:t2-ns-definition}, with the fields evaluated at the additive coordinate $z=-ix$.
The dimensionless oscillator sum in Eq.~\eqref{eq:t2-oscillator-momentum} has eigenvalue $k$.
At circumference $L$, the corresponding physical momentum is $2\pi k/L$ by Eq.~\eqref{eq:t2-circle-weight-scaling}.
The vacuum energy is subtracted from the Hamiltonian in Eq.~\eqref{eq:t2-AGFT-reduction}, so $\mathscr H_{\mathrm{AGFT}}|0\rangle=0$ as in the main text.
The rotated Majorana fields $\psi,\chi$ are defined by
\begin{equation}
\begin{pmatrix}\psi\\\chi\end{pmatrix}
=\frac1{\sqrt{2\delta(\delta+\Delta)}}
\begin{pmatrix}\delta+\Delta&-\Gamma\\\Gamma&\delta+\Delta\end{pmatrix}
\begin{pmatrix}\gamma_1\\\gamma_2\end{pmatrix}
\equiv O\begin{pmatrix}\gamma_1\\\gamma_2\end{pmatrix}.
\label{eq:sm-ba-majorana-rotation}
\end{equation}
Using $\Gamma^2=(\delta-\Delta)(\delta+\Delta)$ gives $O^TO=1$, $\det O=1$, and
\begin{equation}
O\begin{pmatrix}\delta&0\\0&-\delta\end{pmatrix}O^T
=\begin{pmatrix}\Delta&\Gamma\\\Gamma&-\Delta\end{pmatrix}.
\label{eq:sm-ba-velocity-rotation}
\end{equation}
Under this rotation, the CAR and $:\gamma_1\gamma_2:=:\psi\chi:$ are preserved even for complex $O$.
The physical realization of the descendant algebra is
\begin{equation}
\begin{aligned}
G_r(d)&=\sum_mj_m\psi_{r-m}+dr\psi_r,~
L_n(d)=\frac12\sum_m:j_{n-m}j_m:+\frac12\sum_r\left(r-\frac n2\right):\psi_{n-r}\psi_r:+\frac{dn}{2}j_n-\frac{d^2}{8}\delta_{n,0},\\
L_n^\chi&=\frac12\sum_r\left(r-\frac n2\right):\chi_{n-r}\chi_r:.
\end{aligned}
\label{eq:sm-ba-descendant-realization}
\end{equation}
In particular,
\begin{equation}
\{G_r(d),G_s(d)\}=2L_{r+s}(d)+\left(\frac12-d^2\right)\left(r^2-\frac14\right)\delta_{r+s,0}.
\label{eq:sm-ba-supercurrent-algebra}
\end{equation}
In the anticommutator, $d(r+s)j_{r+s}$ is obtained from the cross terms, while $-d^2r^2\delta_{r+s,0}$ results from contracting the two background terms.
The background terms in $L_n(d)$ and the central charge $3/2-3d^2$ are fixed by these contributions.

The same descendant algebra can be realized in the auxiliary tensor product.
We represent its two level-one factors by four Majoranas $\xi^0,\xi^1,\xi^2,\xi^3$, normalized by $\xi^a(z)\xi^b(w)\sim\delta_{ab}/(z-w)$, and set $\chi=\xi^3$.
For cyclic $(a,b,c)$ in $(0,1,2)$, their Cartesian currents are
\begin{equation}
J^{a(1)}=-\frac{i}{2}:\xi^b\xi^c:+\frac{i}{2}:\xi^a\chi:,~
J^{a(2)}=-\frac{i}{2}:\xi^b\xi^c:-\frac{i}{2}:\xi^a\chi:.
\label{eq:sm-ba-four-majoranas}
\end{equation}
The Cartesian components are $J^0=(J^++J^-)/2$, $J^1=(J^+-J^-)/(2i)$, and $J^2=J^3$.
Their sum $\mathcal J^a=-i:\xi^b\xi^c:$ has level two.
The fields commuting with the diagonal affine currents include $\chi$ and
\begin{equation}
G^{\mathrm{aff}}=d\left[\sum_{a=0}^2:J^{a(0)}\xi^a:+\frac{i\kappa}{2}:\xi^0\xi^1\xi^2:\right],~
T^{\mathrm{aff}}=\frac{\sum_a:J^{a(0)}J^{a(0)}:}{\kappa+2}-\frac12\sum_a:\xi^a\partial\xi^a:
-\frac{\sum_a:(J^{a(0)}+\mathcal J^a)^2:}{\kappa+4}.
\label{eq:sm-ba-affine-coset}
\end{equation}
By Wick contraction, $G^{\mathrm{aff}}(z)G^{\mathrm{aff}}(w)\sim(1-2d^2)/(z-w)^3+2T^{\mathrm{aff}}(w)/(z-w)$.
The central charge is therefore the same as in Eq.~\eqref{eq:sm-ba-supercurrent-algebra}.
Subtracting the diagonal Sugawara weight from the origin weight gives
\begin{equation}
L_0^{\mathrm{aff}}|\Omega\rangle
=\left[\frac{(-1/2)(1/2)}{\kappa+2}-\frac{(-1/2)(1/2)}{\kappa+4}\right]|\Omega\rangle
=-\frac{d^2}{8}|\Omega\rangle.
\label{eq:sm-ba-coset-weight}
\end{equation}
Here $L_n^{\mathrm{aff}}$ and $G_r^{\mathrm{aff}}$ are the modes of $T^{\mathrm{aff}}$ and $G^{\mathrm{aff}}$.
For real couplings with $\Gamma^2>0$, the two descendant realizations are isomorphic at every grade.
To establish this identification, we first work in the full four-Majorana NS space, whose even subspace realizes the tensor product of the two outer level-one vacuum modules.
The common NS highest weight and central charge are $h=-d^2/8$ and $c=3/2-3d^2$.
Writing $t=(\kappa+2)/(\kappa+4)$ gives $d^2=(t-1)^2/t$.
The corresponding Verma module is reducible only when~\cite{CreutzigMcRaeOroszHunzikerYang2026}
\begin{equation}
h=\frac{(rt-s)^2-(t-1)^2}{8t},~ r,s\in\mathbb Z_{>0},\quad r-s\in2\mathbb Z.
\end{equation}
At $h=-d^2/8$, this condition reduces to $rt=s$, which would require $d^2\ge0$.
Since $d^2=-\Gamma^2/u^2<0$, the Verma module is irreducible.
Both descendant realizations are nonzero images of this module and are therefore isomorphic to it.
Tensoring with the spectator $\chi$ preserves this identification, after which we restrict the combined fermion parity of the NS and $\chi$ descendants to be even.

We next identify all diagonal highest-weight vectors of horizontal weight $-1/2$ in the original auxiliary tensor product.
The origin Verma module is irreducible because its affine singular-vector conditions require either $\kappa=-2$ or $m(\kappa+2)\in\mathbb Z_{>0}$ for some positive integer $m$~\cite{BershteinFeiginTrufanov2025}.
For $d^2<0$, the two choices $\kappa+2=-1\pm\sqrt{1+4/d^2}$ are negative real or nonreal, so neither condition holds.
At each grade, project a diagonal highest-weight vector onto the coefficient of the origin highest vector in its Poincar\'e-Birkhoff-Witt expansion.
This projection is injective.
Indeed, if that coefficient vanished, the terms with the smallest nonzero origin root height would be annihilated by both origin raising generators, since no term of lower origin height could cancel their images under the diagonal raising generators.
Expanding their outer factors in a basis would then produce a singular descendant in the origin Verma module, contradicting its irreducibility.

The image of this projection has zero total outer Cartan weight.
The grade character of that outer subspace equals the character of the even NS and $\chi$ descendants,
\begin{equation}
\frac{\displaystyle\sum_{m\in\mathbb Z}q^{2m^2}}{\displaystyle\prod_{n\ge1}(1-q^n)^2}
=\frac{\displaystyle\prod_{n\ge1}(1+q^{n-1/2})^2+\displaystyle\prod_{n\ge1}(1-q^{n-1/2})^2}{2\displaystyle\prod_{n\ge1}(1-q^n)}.
\end{equation}
Here $q$ records the grade.
The left-hand side follows from the charge decomposition of the two level-one vacuum modules, while the equality follows from the Jacobi triple-product identity.
The even auxiliary descendant space lies in the diagonal highest-weight space and attains this dimension at every grade.
It therefore exhausts that space.
The right-hand side also counts the charge oscillators and the two neutral Majoranas with even neutral parity, so the physical descendants exhaust the density sector as well.
In particular, every on-shell Bethe vector in this sector belongs to the auxiliary descendant space by Eq.~\eqref{eq:sm-ba-raising-action}.
The map $\mathcal U$ is consequently a grade-preserving isomorphism defined by
\begin{equation}
\mathcal U\left(L_{-n_1}^{\mathrm{aff}}\cdots
G_{-r_1}^{\mathrm{aff}}\cdots\chi_{-s_1}\cdots|\Omega\rangle\right)
=L_{-n_1}(d)\cdots G_{-r_1}(d)\cdots\chi_{-s_1}\cdots|0\rangle.
\label{eq:sm-ba-physical-map}
\end{equation}
The indices $n_i$ are positive integers, $r_i$ and $s_i$ are positive half-integers, and their sum determines the grade.
For each regular on-shell vector, its physical image $|\Psi_\alpha\rangle=\mathcal U|\Phi(\boldsymbol\zeta_\alpha)\rangle$ is thus independent of the descendant expansion and is nonzero whenever the auxiliary vector is nonzero.

To establish the Hamiltonian correspondence under $\mathcal U$, we use the affine invariant tensor, including its central and derivation terms.
Let $[D_r,J_n^{a(r)}]=nJ_n^{a(r)}$ and $D_r|\Omega_r\rangle=0$, and define
\begin{equation}
\Omega_{rs}=\sum_m\left[2J_{-m}^{3(r)}J_m^{3(s)}+J_{-m}^{+(r)}J_m^{-(s)}+J_{-m}^{-(r)}J_m^{+(s)}\right]+\ell_rD_s+D_r\ell_s,~
\mathcal H_r=\sum_{s\ne r}\frac{\Omega_{rs}}{z_r-z_s}.
\label{eq:sm-ba-affine-hamiltonians}
\end{equation}
Only finitely many terms act nontrivially on a state of fixed grade.
In the four-Majorana realization, $T^{(1)}+T^{(2)}=-(1/2)\sum_{a=0}^2:\xi^a\partial\xi^a:+T^\chi$ and $T^{(1)}-T^{(2)}=:\xi^0\xi^1\xi^2\chi:$.
Since $D_r=-L_0^{(r)}$ at the outer vacuum sites, the invariant tensors can be evaluated from these identities as
\begin{equation}
\Omega_{12}=-4L_0^\chi,~
\Omega_{01}-\Omega_{02}=\left[2i\sum_a:J^{a(0)}\xi^a\chi:-\kappa:\xi^0\xi^1\xi^2\chi:\right]_0
=\frac{2i}{d}\sum_rG_r^{\mathrm{aff}}\chi_{-r}.
\label{eq:sm-ba-invariant-reduction}
\end{equation}
The subscript $0$ selects the zero mode of the weight-two field.
Using $(z_1+z_2)/(z_1-z_2)=\Delta/(i\Gamma)$ and $-\Gamma/d=iu$ gives
\begin{equation}
v_\rho k+\frac{i\Gamma}{2}(z_1\mathcal H_1-z_2\mathcal H_2)
=v_\rho k-2\Delta L_0^\chi+iu\sum_rG_r^{\mathrm{aff}}\chi_{-r},~
\frac{L}{2\pi}\mathscr H_{\mathrm{AGFT}}
=v_\rho k-2\Delta L_0^\chi+iu\sum_rG_r(d)\chi_{-r}.
\label{eq:sm-ba-hamiltonian-map}
\end{equation}
In the physical Hamiltonian, the mixed kinetic term $-\Gamma\sum_r r\psi_r\chi_{-r}$ is obtained from Eq.~\eqref{eq:sm-ba-velocity-rotation}.
This term is combined with the interaction into $G_r(d)$ using $iud=-\Gamma$.
On the on-shell weight function, the Gaudin action is $\mathcal H_r|\Phi\rangle=-\sum_\beta(z_r-w_\beta)^{-1}|\Phi\rangle$ for $r=1,2$~\cite{FeiginFrenkel2011}.
At $q_\rho=\eta=0$, Eq.~\eqref{eq:sm-ba-hamiltonian-map} therefore yields the Bethe energy specified in Eq.~\eqref{eq:gaudin-bethe-energy} of the End Matter.

We obtain the physical Hermitian norm by comparing the Chevalley transpose with ordinary transpose in the oscillator basis.
The induced Chevalley transpose acts on the auxiliary descendants as $(G_r^{\mathrm{aff}})^\sharp=G_{-r}^{\mathrm{aff}}$, $(L_n^{\mathrm{aff}})^\sharp=L_{-n}^{\mathrm{aff}}$, and $\chi_r^\sharp=-\chi_{-r}$.
The four auxiliary Majoranas are assigned transpose signs $(+1,-1,+1,-1)$.
The Cartesian current signs $(+1,-1,+1)$, and hence the displayed descendant signs, are then obtained through Eq.~\eqref{eq:sm-ba-four-majoranas}.
Under ordinary transpose in the normalized oscillator basis,
\begin{equation}
G_r(d)^T=G_{-r}(-d),~L_n(d)^T=L_{-n}(-d),~\chi_r^T=\chi_{-r}.
\label{eq:sm-ba-transpose}
\end{equation}
At zero charge, $d$ is changed to $-d$ in every descendant by simultaneously reversing $j_m$ and $\psi_r$, while $\chi_r$ is left fixed.
On the even-fermion subspace, charge-oscillator parity is obtained by combining this reversal with the spectator transpose sign.
We denote this parity by $\mathsf Q$.
A Fock monomial with $m_n$ charge quanta at mode $-n$ has eigenvalue $(-1)^{\sum_{n>0}m_n}$.
For auxiliary descendants $|\Phi\rangle,|\widetilde\Phi\rangle$ within this subspace, let $\boldsymbol u,\widetilde{\boldsymbol u}$ denote the coefficient vectors of their physical images. Contravariance and vacuum normalization then yield
\begin{equation}
{}_{\mathrm{Sh}}\langle\Phi|\widetilde\Phi\rangle=\boldsymbol u^T\mathsf Q\widetilde{\boldsymbol u},~
\det G(\boldsymbol\zeta_\alpha,\boldsymbol\zeta_\alpha)=\boldsymbol u_\alpha^T\mathsf Q\boldsymbol u_\alpha.
\label{eq:sm-ba-bilinear-physical}
\end{equation}
Here $\boldsymbol u_\alpha$ is the coefficient vector of $|\Psi_\alpha\rangle$.
This identity remains valid under the complex orthogonal Majorana rotation.
On every fermion exterior power, the transpose pairing is preserved, and the rotation commutes with $\mathsf Q$.
For real physical couplings, the free Hamiltonian matrix is real in the ordered physical Fock basis, whereas the interaction is imaginary and connects states whose numbers of charge quanta differ by one.
Using these properties with $j_0=0$ gives
\begin{equation}
\mathsf Q\mathscr H_{\mathrm{AGFT}}^*\mathsf Q=\mathscr H_{\mathrm{AGFT}}.
\label{eq:sm-ba-antiunitary}
\end{equation}
Here $*$ is entrywise conjugation in that basis.
For an on-shell eigenline preserved by the antiunitary operation $\boldsymbol u_\alpha\mapsto\mathsf Q\boldsymbol u_\alpha^*$, write $\boldsymbol u_\alpha^*=e^{i\vartheta}\mathsf Q\boldsymbol u_\alpha$.
This property holds for a simple physical eigenvalue.
The phase has unit modulus, so Eq.~\eqref{eq:sm-ba-bilinear-physical} can be written as
\begin{equation}
\langle\Psi_\alpha|\Psi_\alpha\rangle
=\boldsymbol u_\alpha^\dagger\boldsymbol u_\alpha
=e^{i\vartheta}\det G(\boldsymbol\zeta_\alpha,\boldsymbol\zeta_\alpha)
=\left|\det G(\boldsymbol\zeta_\alpha,\boldsymbol\zeta_\alpha)\right|.
\label{eq:sm-ba-physical-norm}
\end{equation}
At a degeneracy, the identity applies to preserved eigenlines and to their regular limits whenever the physical vector and its normalization have finite limits.
Here $G$ is the full $2k\times2k$ matrix.
For instance, when $G^{xx}$ is invertible,
\begin{equation}
\det G=\det G^{xx}\det\left(G^{ww}-G^{wx}(G^{xx})^{-1}G^{xw}\right).
\label{eq:sm-ba-full-norm}
\end{equation}
The finite $x$-root norm at fixed $w$ roots is given by the first factor.
The variation of the affine roots is accounted for by the second factor, which is required for the physical norm.

\subsection{Slavnov determinant for the total charge-density operator}
\label{sec:sm-density-slavnov}
We evaluate the total charge-density form factor using the physical norm derived in Subsec.~\ref{sec:sm-bethe-wavefunctions}.
The numerator is obtained by projecting the same canonical Bethe vector onto a one-current state and evaluating the resulting confluent Slavnov overlap.
All calculations are performed in the sector $q_\rho=\eta=0$ at momentum $P=2\pi k/L$, with integer $k\ge1$ and regular Bethe states satisfying Eq.~\eqref{eq:sm-ba-physical-norm}.
The total charge density and its Fourier mode are
\begin{equation}
\rho(x)=\frac{e\sqrt\nu}{2\pi}\partial_x\phi_\rho(x),~
\rho_P=\int_0^L\dd xe^{-iPx}\rho(x)=e\sqrt\nu j_k.
\label{eq:sm-sv-density}
\end{equation}
Here $e$ is the unit of charge and $\nu$ is the total filling fraction.
Since $[j_k,j_{-k}]=k$ and $j_k|0\rangle=0$, the normalized source is
\begin{equation}
|\rho;k\rangle=\frac{j_{-k}}{\sqrt{k}}|0\rangle,~
\rho_{-P}|0\rangle=e\sqrt{\nu k}|\rho;k\rangle,~
\langle\rho;k|\rho;k\rangle=1.
\label{eq:sm-sv-source}
\end{equation}
For a canonical physical Bethe state, the normalized form factor is therefore
\begin{equation}
F_{\rho,\alpha}(P)=\frac{e\sqrt{\nu k}\langle\rho;k|\Psi_\alpha\rangle}{\sqrt{|\det G|}},~
G=G(\boldsymbol\zeta_\alpha,\boldsymbol\zeta_\alpha).
\label{eq:sm-sv-normalization}
\end{equation}
All roots below belong to the state $\alpha$.
The index $\beta$ labels its $w$ roots.
At fixed $w_\beta$, a finite $\mathfrak{sl}(2)$ Gaudin problem is defined by the $x$ equations at sites $0,w_1,\ldots,w_k$, with highest weights $-1,2,\ldots,2$.
Let $\mathsf e_A,\mathsf h_A,\mathsf f_A$ be its generators, with $[\mathsf e_A,\mathsf f_A]=\mathsf h_A$ and $[\mathsf h_A,\mathsf f_A]=-2\mathsf f_A$.
We normalize the finite highest vector $|\Omega_{\mathrm{fin}}\rangle$ to unit bilinear norm and define
\begin{equation}
\mathsf B(y)=\frac{\mathsf f_0}{y}+\sum_{\beta=1}^k\frac{\mathsf f_\beta}{y-w_\beta},~
\mathsf E(y)=\frac{\mathsf e_0}{y}+\sum_{\beta=1}^k\frac{\mathsf e_\beta}{y-w_\beta},~
|\boldsymbol x\rangle=\prod_{i=1}^k\mathsf B(x_i)|\Omega_{\mathrm{fin}}\rangle.
\label{eq:sm-sv-finite-vectors}
\end{equation}
For on-shell $x_i$ and generic off-shell $y_j$, the rational Slavnov identity is~\cite{Slavnov1989,Claeys2017}
\begin{equation}
{}_{\mathrm{Sh}}\langle\Omega_{\mathrm{fin}}|\prod_{j=1}^k\mathsf E(y_j)|\boldsymbol x\rangle
=\frac{\det\mathsf H}{\det\mathsf C},~
\mathsf C_{ij}=\frac1{x_i-y_j},~
\mathsf H_{ij}=\frac{-y_j^{-1}+2\sum_\beta(y_j-w_\beta)^{-1}-2\sum_{l\ne i}(y_j-x_l)^{-1}}{(x_i-y_j)^2}.
\label{eq:sm-sv-finite-overlap}
\end{equation}
Neither coefficients nor rapidities are conjugated in this pairing.
The identity can also be used for the origin module of highest weight $-1$ because it is rational in the highest weights.
Taking the coincident-root limit at fixed $w$ roots gives $\det G^{xx}$.
For the physical normalization in Eq.~\eqref{eq:sm-sv-normalization}, the full matrix $G$ is required, including both colors.

We reorganize the ordered affine vector to identify the finite covector for the density source.
For an ordered list of affine labels $I=(i_1,\ldots,i_s)$, write
\begin{equation}
c(I;z)=\frac1{(w_{i_s}-z)\prod_{a=1}^{s-1}(w_{i_a}-w_{i_{a+1}})},~c(\varnothing;z)=1.
\label{eq:sm-sv-affine-chain}
\end{equation}
Inserting a finite lowering generator $F$ with root $x$ into every position of a word gives
\begin{equation}
\sum_{\text{positions}}c(I\text{ with }x;z)Y_{i_1}\cdots F\cdots Y_{i_s}
=c(I;z)\left[\sum_{a=1}^s\frac{Y_{i_1}\cdots[F,Y_{i_a}]\cdots Y_{i_s}}{x-w_{i_a}}+\frac{Y_{i_1}\cdots Y_{i_s}F}{x-z}\right].
\label{eq:sm-sv-insertion}
\end{equation}
For an interior position, the scalar ratio is $(w_{i_a}-w_{i_{a+1}})/[(w_{i_a}-x)(x-w_{i_{a+1}})]=(x-w_{i_{a+1}})^{-1}-(x-w_{i_a})^{-1}$, so the displayed commutators are obtained by combining neighboring positions.
Under repeated insertion of $F=F_1^{(r)}$, each affine operator $F_0^{(r)}$ is replaced by its $m_\beta$-fold commutator with $F$, where $m_\beta=0,1,2$.
There may also be $n_0$ terminal lowering operators at the origin.
The three commutators, including the original operator at $m=0$, are
\begin{equation}
\left((\operatorname{ad}F_1^{(r)})^{m}F_0^{(r)}\right)_{m=0}^2=\left(J_{-1}^{+(r)},-2J_{-1}^{3(r)},-2J_{-1}^{-(r)}\right),
\label{eq:sm-sv-decorations}
\end{equation}
and higher commutators vanish by the Serre relation.
For each resulting word, the coefficient is that of $\upsilon_0^{n_0}\prod_\beta\upsilon_\beta^{m_\beta}$ in $\prod_{i=1}^k[\upsilon_0/x_i+\sum_{\beta=1}^k\upsilon_\beta/(x_i-w_\beta)]$, where $n_0+\sum_\beta m_\beta=k$.
The variables $\upsilon_A$ commute and are used only to extract these coefficients.
At the outer vacuum sites, the highest vector is annihilated by terminal $F_1^{(r)}$.

The one-current projection can be evaluated explicitly in a Wakimoto realization of the origin module.
Introduce auxiliary modes $[\beta_m,\gamma_n]=\delta_{m+n,0}$ and $[a_{r,m},a_{s,n}]=m\delta_{rs}\delta_{m+n,0}$, with $r,s=0,1,2$.
Their fields are $\beta(z)=\sum_m\beta_mz^{-m-1}$, $\gamma(z)=\sum_m\gamma_mz^{-m}$, and $a_r(z)=\sum_ma_{r,m}z^{-m-1}$.
The origin currents are
\begin{equation}
J^+=\beta,~
J^3=-:\gamma\beta:+\frac1d\sqrt{\frac2{\kappa+4}}a_0,~
J^-=-:\gamma^2\beta:+\frac2d\sqrt{\frac2{\kappa+4}}:\gamma a_0:+\kappa\partial\gamma.
\label{eq:sm-sv-wakimoto}
\end{equation}
The vacuum is annihilated by $\beta_m$ for $m\ge0$, $\gamma_m$ for $m>0$, and all positive boson modes.
The zero modes obey $a_{0,0}|\Omega\rangle=-(d/2)\sqrt{(\kappa+4)/2}|\Omega\rangle$ and $a_{1,0}|\Omega\rangle=a_{2,0}|\Omega\rangle=0$.
At the outer sites $J^{3(r)}=a_r/\sqrt2$.
To eliminate the diagonal raising current, retain the part with no $\gamma$ creators and substitute
\begin{equation}
\beta_{-s}\longmapsto-J_{-s}^{+(1)}-J_{-s}^{+(2)},~s>0.
\label{eq:sm-sv-beta-reduction}
\end{equation}
To obtain this rule, conjugate with $\exp\operatorname{Res}_z[\gamma(J^{+(1)}+J^{+(2)})]$, under which the diagonal raising current is mapped to $\beta$.
Positive $\gamma$ degree is preserved under the negative currents, while $(J_0^-)^{n_0}|\Omega_0\rangle=(-1)^{n_0}n_0!\gamma_0^{n_0}|\Omega_0\rangle$.
Thus only $n_0=0$ contributes to the source.
The normalized charge current orthogonal to the diagonal boson is
\begin{equation}
\jmath=\frac{d^{-1}\sqrt{2/(\kappa+4)}(a_1+a_2)/\sqrt2-a_0}{\sqrt{(\kappa+4)/2}},~[\jmath_m,\jmath_n]=m\delta_{m+n,0}.
\label{eq:sm-sv-radial-current}
\end{equation}
Its normalization follows from $2/[d^2(\kappa+4)]=(\kappa+2)/2$.
The two source contractions are
\begin{equation}
\langle0|\jmath_ka_{0,-k}|0\rangle=-k\sqrt{\frac2{\kappa+4}},~
\langle0|\jmath_ka_{r,-k}|0\rangle=\frac{k\sqrt2}{d(\kappa+4)},~r=1,2.
\label{eq:sm-sv-radial-contractions}
\end{equation}
The sign relating $\jmath$ to the physical current is fixed by the supercurrent.
With $\psi=-\xi^2$, projection of Eq.~\eqref{eq:sm-ba-affine-coset} gives $:\jmath\psi:+d\partial\psi$.
Since $\jmath_0=d/2$ and $(\partial\psi)_r=-(r+1/2)\psi_r$, its cylinder modes are $\sum_{m\ne0}\jmath_m\psi_{r-m}-dr\psi_r=G_r(-d)$.
The spectator is unchanged.
Under the reflection used in Eq.~\eqref{eq:sm-ba-transpose}, the coefficient of the one-current state is therefore reversed, while the affine descendant coefficients are left fixed.
The projected source is consequently $-\langle0|j_k\mathcal U=-\sqrt{k}\langle\rho;k|\mathcal U$.

We extract the one-current coefficient using two commuting variables $\xi,\epsilon$.
On the part without $\gamma$ creators, Eq.~\eqref{eq:sm-sv-wakimoto} is written as
\begin{equation}
\begin{aligned}
J^+_{-1}&=\beta_{-1},~
J^3_{-1}=\frac1d\sqrt{\frac2{\kappa+4}}a_{0,-1}+\sum_{s\ge1}\beta_{-(s+1)}\partial_{\beta_{-s}},\\
J^-_{-1}&=-\frac2d\sqrt{\frac2{\kappa+4}}\sum_{s\ge1}a_{0,-(s+1)}\partial_{\beta_{-s}}-\sum_{r,s\ge1}\beta_{-(r+s+1)}\partial_{\beta_{-r}}\partial_{\beta_{-s}}.
\end{aligned}
\label{eq:sm-sv-origin-action}
\end{equation}
At fixed total grade, replace every $\beta_{-s}$ by $\xi$ and every $d^{-1}\sqrt{2/(\kappa+4)}a_{0,-s}$ by $\epsilon$.
Exactly one charge creator is selected by the coefficient linear in $\epsilon$ and independent of $\xi$, with its mode fixed to $-k$ by the grade.
The three commutator operators then become
\begin{equation}
\mathfrak q_0=\xi,~\mathfrak q_1=-2(\xi\partial_\xi+\epsilon),~\mathfrak q_2=2\xi\partial_\xi^2+4\epsilon\partial_\xi.
\label{eq:sm-sv-scalar-decorations}
\end{equation}
For $m_\beta\in\{0,1,2\}$ with $\sum_\beta m_\beta=k$, define
\begin{equation}
\mathcal D_{\boldsymbol m}=[\epsilon\xi^0]\sum_{\pi\in S_k}c(\pi;0)\mathfrak q_{m_{\pi_1}}\cdots\mathfrak q_{m_{\pi_k}}1.
\label{eq:sm-sv-origin-coefficient}
\end{equation}
Here $[\epsilon\xi^0]$ extracts the indicated polynomial coefficient.
From Eq.~\eqref{eq:sm-sv-radial-contractions}, the all-origin contribution to the projected source is $-2k\mathcal D_{\boldsymbol m}/[d(\kappa+4)]$.
The contribution from an outer site $z$ is $\frac{\mathcal D_{\boldsymbol m}}{d(\kappa+4)}\sum_{\beta=1}^k\frac{w_\beta}{w_\beta-z}$.
To obtain this expression, commute the source current through the negative-current word and retain its final level-one central contraction.
The chain sum has simple poles at $z=w_\beta$ and vanishes at infinity.
Its residue is $-w_\beta\mathcal D_{\boldsymbol m}/[d(\kappa+4)]$, as follows from the ordered-word identity
\begin{equation}
w_\beta\sum_{\pi\in S_k}c(\pi;0)X_{\pi_1}\cdots X_{\pi_k}
=\sum_{\substack{I\sqcup T\ \mathrm{ordered}\\\operatorname{last}(T)=\beta}}
\frac{c(I;0)[X_{j_1},[\cdots,[X_{j_{s-1}},X_\beta]\cdots]]X_I}
{\prod_{a=1}^{s-1}(w_{j_a}-w_{j_{a+1}})}.
\label{eq:sm-sv-word-ward}
\end{equation}
Here $T=(j_1,\ldots,j_s)$, $X_I$ is the ordered product for $I$, and the nested commutator is $X_\beta$ when $s=1$.
The identity holds for arbitrary associative letters.
For a fixed word with $\beta$ in position $r$, its coefficients on the right sum to $[\sum_{s=r}^{k-1}(w_{\pi_s}-w_{\pi_{s+1}})+w_{\pi_k}]c(\pi;0)=w_\beta c(\pi;0)$.
The stated residue, and hence the outer-site contribution, is obtained by applying the coefficient functional in Eq.~\eqref{eq:sm-sv-origin-coefficient} to these commutator operators.
The complete projected coefficient is therefore
\begin{equation}
\ell_{\boldsymbol m}=-\frac{\mathcal D_{\boldsymbol m}}{d(\kappa+4)}\left(2k-\sum_{\beta=1}^k\sum_{r=1}^2\frac{w_\beta}{w_\beta-z_r}\right).
\label{eq:sm-sv-projected-coefficient}
\end{equation}
On shell, this coefficient can be simplified using both sets of Bethe equations.
Weighting each $x_i$ equation by its root and summing with $\sum_{i\ne j}x_i/(x_i-x_j)=k(k-1)/2$ gives
\begin{equation}
2\sum_{i,\beta}\frac{x_i}{x_i-w_\beta}=k^2,~
2\sum_{i,\beta}\frac{w_\beta}{w_\beta-x_i}=k^2.
\label{eq:sm-sv-mixed-sums}
\end{equation}
The second equality follows by adding the two mixed fractions for each pair.
For the $w_\beta$ equations, the corresponding weighted sum can be written as
\begin{equation}
0=k(\kappa+1)+\sum_{\beta,r}\frac{w_\beta}{w_\beta-z_r}-k(k-1)+k^2,~
2k-\sum_{\beta,r}\frac{w_\beta}{w_\beta-z_r}=k(\kappa+4),~\ell_{\boldsymbol m}=-\frac{k}{d}\mathcal D_{\boldsymbol m}.
\label{eq:sm-sv-source-prefactor}
\end{equation}
At a spin-one site, ${}_{\mathrm{Sh}}\langle\Omega_\beta|\mathsf e_\beta^m\mathsf f_\beta^m|\Omega_\beta\rangle=m!2^{\underline m}$ equals $1,2,4$ for $m=0,1,2$.
Here $2^{\underline m}=2(2-1)\cdots(2-m+1)$.
The product of these factors is $2^k$ for the allowed occupations.
The physical source is therefore related to its finite covector by
\begin{equation}
\mathcal P(\boldsymbol{\mathsf e})=\sum_{\substack{m_\beta=0,1,2,~
\sum_\beta m_\beta=k}}\mathcal D_{\boldsymbol m}\prod_\beta\mathsf e_\beta^{m_\beta},~
\sqrt{k}\langle\rho;k|\Psi_\alpha\rangle
=-\frac1{2^k}\sum_{\boldsymbol m}\ell_{\boldsymbol m}{}_{\mathrm{Sh}}\langle\Omega_{\mathrm{fin}}|\prod_\beta\mathsf e_\beta^{m_\beta}|\boldsymbol x\rangle
=\frac{k}{d2^k}{}_{\mathrm{Sh}}\langle\Omega_{\mathrm{fin}}|\mathcal P|\boldsymbol x\rangle.
\label{eq:sm-sv-source-bridge}
\end{equation}
The minus sign before the occupation sum is the physical reflection sign established above.
Each finite matrix element is a confluent Slavnov limit, since $\lim_{y\to w_\beta}(y-w_\beta)\mathsf E(y)=\mathsf e_\beta$.
For a labeled list $a_1,\ldots,a_k$ containing $m_\beta$ copies of $\beta$, the corresponding limit is
\begin{equation}
{}_{\mathrm{Sh}}\langle\Omega_{\mathrm{fin}}|\prod_\beta\mathsf e_\beta^{m_\beta}|\boldsymbol x\rangle
=\lim_{\epsilon_1,\ldots,\epsilon_k\to0}\left(\prod_j\epsilon_j\right)
\frac{\det\mathsf H(\boldsymbol x,\boldsymbol y)}{\det\mathsf C(\boldsymbol x,\boldsymbol y)},~y_j=w_{a_j}+\epsilon_j.
\label{eq:sm-sv-confluent-limit}
\end{equation}
The limits are taken independently.
No additional occupation factorial is needed because the current factors are labeled.
We combine the confluent limits into a single expression by writing the finite covector as a determinant.
Temporarily extend the scalar operators by
\begin{equation}
\mathfrak q_m=\frac{(-2)^m}{m!}\left(\xi\partial_\xi^m+\epsilon m\partial_\xi^{m-1}\right),~
\sum_{m\ge0}\upsilon^m\mathfrak q_m=(\xi-2\epsilon\upsilon)e^{-2\upsilon\partial_\xi},
\label{eq:sm-sv-translation}
\end{equation}
with the second term omitted at $m=0$.
This extension is used modulo $\mathsf e_\beta^3=0$, so only the three commutator operators are included in the finite covector.
Successive translations give
\begin{equation}
[\epsilon\xi^0]\prod_{a=1}^k{}^{\mathrm{ordered}}\left(\sum_{m\ge0}\mathsf e_{\pi_a}^{m}\mathfrak q_m\right)1
=(-2)^k\mathsf e_{\pi_1}\prod_{a=2}^k\left(\sum_{b<a}\mathsf e_{\pi_b}\right).
\label{eq:sm-sv-tree-expansion}
\end{equation}
For each factor in the product, an earlier label is selected as the parent.
The resulting graph is a rooted tree with every edge directed away from the root.
For a fixed tree rooted at $r$, summing chain factors over orders in which parents precede children gives
\begin{equation}
\sum_{\pi\in\operatorname{LE}(T)}c(\pi;0)
=\frac1{w_r}\prod_{p\to a\in T}\frac{w_p}{w_a(w_p-w_a)}.
\label{eq:sm-sv-tree-chain}
\end{equation}
To prove the identity, remove a leaf and sum over its allowed insertion positions.
The corresponding edge factor is obtained by telescoping their partial fractions.
Define the row-sum-zero matrix
\begin{equation}
\mathsf T_{ij}=-\frac{\mathsf e_jw_j}{w_i(w_j-w_i)}~(i\ne j),~
\mathsf T_{ii}=\sum_{j\ne i}\frac{\mathsf e_jw_j}{w_i(w_j-w_i)}.
\label{eq:sm-sv-tree-matrix}
\end{equation}
Let $\mathsf T^{[1]}$ replace its first column by $(\mathsf e_i/w_i)_i$.
Expanding its cofactors by the directed matrix-tree formula and using Eqs.~\eqref{eq:sm-sv-tree-expansion}-\eqref{eq:sm-sv-tree-chain} gives
\begin{equation}
\mathcal P(\boldsymbol{\mathsf e})\equiv(-2)^k\det\mathsf T^{[1]}\pmod{(\mathsf e_1^3,\ldots,\mathsf e_k^3)}.
\label{eq:sm-sv-source-tree}
\end{equation}
The root weight is supplied by the replacement column, while the outward trees at that root are summed in the corresponding principal cofactor.

We apply this covector to the Slavnov columns using the root polynomials $\mathsf X(y)=\prod_i(x_i-y)$ and $\mathsf W(y)=\prod_\beta(y-w_\beta)$.
By the finite Bethe equations, $(\mathsf e_0+\sum_\beta\mathsf e_\beta)|\boldsymbol x\rangle=0$.
Consequently,
\begin{equation}
\begin{aligned}
y\mathsf W(y)\mathsf E(y)|\boldsymbol x\rangle
&=\mathcal Q(y)|\boldsymbol x\rangle,\\
\mathcal Q(y)
&=\sum_\beta w_\beta\mathsf e_\beta
\prod_{\gamma\ne\beta}(y-w_\gamma).
\end{aligned}
\label{eq:sm-sv-charge-polynomial}
\end{equation}
The degree of the polynomial $\mathcal Q$ is bounded by $k-1$.
For polynomials of degree at most $2k-2$, introduce the value and derivative functionals
\begin{equation}
\mathcal B_\beta(f)=\frac{f'(w_\beta)}{\mathsf W'(w_\beta)^2}-\frac{\mathsf W''(w_\beta)f(w_\beta)}{\mathsf W'(w_\beta)^3},~
\mathcal B_*(f)=-\sum_\beta\frac{f(w_\beta)}{w_\beta\mathsf W'(w_\beta)^2}.
\label{eq:sm-sv-functionals}
\end{equation}
Primes denote differentiation with respect to the polynomial argument.
The first functional is the residue of $f/\mathsf W^2$ at $w_\beta$.
Applying these functionals to the Lagrange polynomials $\ell_i(y)=\mathsf W(y)/[(y-w_i)\mathsf W'(w_i)]$ gives
\begin{equation}
\mathcal B_\beta(\ell_i\mathcal Q)=-\frac{w_i}{\mathsf W'(w_i)}\mathsf T_{i\beta},~
\mathcal B_*(\ell_i\mathcal Q)=-\frac{w_i}{\mathsf W'(w_i)}\frac{\mathsf e_i}{w_i}.
\label{eq:sm-sv-lagrange-functions}
\end{equation}
For $i\ne\beta$, only $\ell_i'(w_\beta)\mathcal Q(w_\beta)$ contributes.
For $i=\beta$, the two terms containing $\mathsf W''(w_i)$ cancel.
We change the rows from the Lagrange basis to monomials and use $\prod_\beta\mathsf W'(w_\beta)=(-1)^{k(k-1)/2}\prod_{\beta<\gamma}(w_\gamma-w_\beta)^2$.
Equation~\eqref{eq:sm-sv-source-tree} then becomes
\begin{equation}
\mathcal P\equiv
\frac{(-1)^{k(k-1)/2}2^k\prod_{\beta<\gamma}(w_\gamma-w_\beta)}{\prod_\beta w_\beta}
\det_{0\le a\le k-1}\left[\mathcal B_*(y^a\mathcal Q),\mathcal B_2(y^a\mathcal Q),\ldots,\mathcal B_k(y^a\mathcal Q)\right]
\pmod{(\mathsf e_1^3,\ldots,\mathsf e_k^3)}.
\label{eq:sm-sv-source-functional}
\end{equation}
The factor converting the Lagrange rows to monomials is $\prod_{\beta<\gamma}(w_\gamma-w_\beta)$.
Multiplication by $y\mathsf W(y)\mathsf X(y)$ gives the polynomial Slavnov column
\begin{equation}
\mathcal V_i(y)=y\mathsf W(y)\mathsf X(y)\mathsf H_i(y)
=\frac{[-\mathsf W(y)+2y\mathsf W'(y)]p_i(y)-2y\mathsf W(y)p_i'(y)}{x_i-y},~p_i(y)=\prod_{l\ne i}(x_l-y).
\label{eq:sm-sv-polynomial-column}
\end{equation}
At $y=x_i$, the numerator divided by $x_i\mathsf W(x_i)p_i(x_i)$ is the left-hand side of the $i$th finite Bethe equation and hence vanishes.
Thus $\mathcal V_i$ is a polynomial of degree at most $2k-2$.
With the stated root ordering, the Cauchy determinant is
\begin{equation}
\det\mathsf C=\frac{(-1)^{k(k-1)/2}\prod_{i<j}(x_j-x_i)\prod_{a<b}(y_b-y_a)}{\prod_{i,j}(x_i-y_j)}.
\label{eq:sm-sv-cauchy-determinant}
\end{equation}
Substituting Eqs.~\eqref{eq:sm-sv-charge-polynomial} and~\eqref{eq:sm-sv-cauchy-determinant} into the finite overlap gives
\begin{equation}
\det[\mathcal V_i(y_j)]
=(-1)^{k(k-1)/2}\prod_{i<j}(x_j-x_i)
{}_{\mathrm{Sh}}\langle\Omega_{\mathrm{fin}}|\det[y_j^a\mathcal Q(y_j)]_{a=0}^{k-1}|\boldsymbol x\rangle.
\label{eq:sm-sv-polynomial-overlap}
\end{equation}
The functionals $\mathcal B_*$ on the first column and $\mathcal B_2,\ldots,\mathcal B_k$ on the others can be applied before or after the finite pairing.
Equations~\eqref{eq:sm-sv-source-functional} and~\eqref{eq:sm-sv-polynomial-overlap} are combined by multilinearity of the determinant, or equivalently by Cauchy-Binet applied to its monomial coefficients, to yield
\begin{equation}
{}_{\mathrm{Sh}}\langle\Omega_{\mathrm{fin}}|\mathcal P|\boldsymbol x\rangle
=\frac{2^k\prod_{\beta<\gamma}(w_\gamma-w_\beta)}{\prod_\beta w_\beta\prod_{i<j}(x_j-x_i)}
\det_i\left[\mathcal B_*(\mathcal V_i),\mathcal B_2(\mathcal V_i),\ldots,\mathcal B_k(\mathcal V_i)\right].
\label{eq:sm-sv-source-compression}
\end{equation}
The two factors $(-1)^{k(k-1)/2}$ have canceled.
The entries are evaluated from Eq.~\eqref{eq:sm-sv-polynomial-column} and its derivative at $w_\beta$,
\begin{equation}
\mathcal V_i(w_\beta)=\frac{2w_\beta\mathsf W'(w_\beta)\mathsf X(w_\beta)}{(x_i-w_\beta)^2},~
\mathcal B_\beta(\mathcal V_i)
=\frac{p_i(w_\beta)}{\mathsf W'(w_\beta)(x_i-w_\beta)}+
\frac{2w_\beta p_i(w_\beta)}{\mathsf W'(w_\beta)(x_i-w_\beta)^2}
=\frac{(x_i+w_\beta)\mathsf X(w_\beta)}{(x_i-w_\beta)^3\mathsf W'(w_\beta)}.
\label{eq:sm-sv-evaluated-columns}
\end{equation}
The derivative terms proportional to $p_i'$ cancel before applying the functional, and those proportional to $\mathsf W''$ cancel within it.
For the replacement column, differentiating the partial fraction of $\mathsf X(y)/\mathsf W(y)$ at $y=x_i$ gives
\begin{equation}
\mathcal B_*(\mathcal V_i)
=-2\sum_\beta\frac{\mathsf X(w_\beta)}{\mathsf W'(w_\beta)(x_i-w_\beta)^2}
=\frac{2\mathsf X'(x_i)}{\mathsf W(x_i)}
=-\frac{2\prod_{j\ne i}(x_j-x_i)}{\prod_\gamma(x_i-w_\gamma)}.
\label{eq:sm-sv-replacement-column}
\end{equation}
The kernel and replacement column can therefore be written as
\begin{equation}
\mathsf A_{i\beta}=\frac{(x_i+w_\beta)\prod_j(x_j-w_\beta)}{(x_i-w_\beta)^3\prod_{\gamma\ne\beta}(w_\beta-w_\gamma)},~
\mathsf b_i=-\frac{2\prod_{j\ne i}(x_j-x_i)}{\prod_\gamma(x_i-w_\gamma)}.
\label{eq:sm-sv-density-kernel}
\end{equation}
Let $\mathsf A^{[1]}$ denote $\mathsf A$ with its first column replaced by $\mathsf b$.
Combining Eqs.~\eqref{eq:sm-sv-normalization}, \eqref{eq:sm-sv-source-bridge}, and~\eqref{eq:sm-sv-source-compression} cancels $2^k$ and gives
\begin{equation}
F_{\rho,\alpha}(P)
=\frac{e\sqrt{\nu }k\prod_{\beta<\gamma}(w_\gamma-w_\beta)}{d\sqrt{|\det G|}\prod_{\beta=1}^kw_\beta\prod_{i<j}(x_j-x_i)}\det\mathsf A^{[1]}.
\label{eq:sm-sv-final-form-factor}
\end{equation}
The complete confluent source sum is included in this determinant with the canonical wavefunction normalization.
Under root permutations, the columns and Vandermonde factors are changed consistently, so the form factor is independent of root ordering.
The vacuum response is defined with the time and Fourier conventions
\begin{equation}
C_{\rho\rho}(P,t)=\langle0|\rho_Pe^{-i\mathscr H_{\mathrm{AGFT}}t}\rho_{-P}|0\rangle,~S_{\rho\rho}(P,\omega)=\int_{-\infty}^{\infty}\dd t e^{i\omega t}C_{\rho\rho}(P,t).
\label{eq:sm-sv-response-convention}
\end{equation}
For a complete orthonormal set of physical Bethe images at momentum $P$, the spectral representation is
\begin{equation}
S_{\rho\rho}(P,\omega)=2\pi\sum_\alpha|F_{\rho,\alpha}(P)|^2\delta(\omega-E_\alpha),~
\sum_\alpha|F_{\rho,\alpha}(P)|^2=e^2\nu k.
\label{eq:sm-sv-spectrum}
\end{equation}
The absolute normalization of the response is fixed by the sum rule, which follows from $\langle0|\rho_P\rho_{-P}|0\rangle=e^2\nu k$.

\subsection{Numerical solution of the Bethe equations}
\label{sec:sm-ba-numerics}
We solve Eq.~(A4) simultaneously for $k$ complex roots $x_i$ and $k$ complex roots $w_\alpha$ in the density sector $q_\rho=\eta=0$.
For the benchmark in Fig.~2(d), where $0<\Gamma^2<4u^2$, we first seek roots on a circle centered at the origin.
Its radius is fixed by the two nonzero poles $z_1,z_2$ defined in Eq.~\eqref{eq:sm-ba-parameters} as $R=|z_1|=|z_2|=\sqrt{\delta^2-\Delta^2}/|\delta|$.
With all root magnitudes fixed at $R$, multiplying each equation by its corresponding root cancels the constant real parts, leaving real equations for the $2k$ root angles.
We place $j$ and $k-j$ initial $w$ values at equal angular intervals inside the two arcs bounded by these poles, with each initial $x$ value at the angular midpoint between consecutive $w$ values.
For $j=0,\ldots,k$, the coupled angular equations are solved iteratively using their analytic Jacobian, followed by Newton refinement.
At $k=50$, we obtain $51$ states with roots on this circle, contributing $92.06\%$ of the spectral weight.

Further solutions with roots inside and outside the circle are obtained from additional complex initial values and parameter continuation.
During continuation, the parameters are varied in small steps along paths ending at the benchmark values, including closed paths returning to their starting values.
At each step, the coupled equations are solved using the preceding converged roots as initial values, allowing both root magnitudes and phases to vary.
We substitute the converged roots into the original Bethe equations and remove duplicates under permutations within either root set.
For each distinct solution, we calculate the excitation energy from Eq.~(A5) and the normalized density form factor from the Gaudin and Slavnov determinants in Eq.~\eqref{eq:sm-sv-final-form-factor}.
Summing the spectral peaks at these energies with the squared magnitudes of the form factors as weights, as in Eq.~\eqref{eq:sm-sv-spectrum}, we recover $93.7\%$ of the sum rule from $800$ distinct Bethe eigenstates.

\section{Threshold and continuum behavior of the density response spectrum}
\label{sec:sm-continuum}

In this section, we explain how charge-neutral mixing turns the single density peak at $\omega=v_\rho P$ ($u=0$) into a continuum, and we identify the excitations that set its two thresholds. We first consider $v_2<v_\rho<v_1$, where the dressed Majorana modes $\gamma_1$ and $\gamma_2$ set the upper and lower threshold velocities $v_r$ and $v_l$, respectively. Perturbation theory about $u=0$ explains why these velocities shift in opposite directions. The interaction couples each Majorana mode to a virtual state containing the other Majorana mode and a charge-density excitation. At fixed total momentum $p$, the density excitation carries momentum $m$ with $0<m<p$. For $\gamma_1$, this intermediate state has energy $v_2(p-m)+v_\rho m<v_1p$. For $\gamma_2$, it has energy $v_1(p-m)+v_\rho m>v_2p$.
The second-order energy correction therefore raises $v_r$ above $v_1$ and lowers $v_l$ below $v_2$. As a generalization, Section~\ref{sec:b3-density-thresholds} gives the thresholds for the remaining velocity orderings, including $v_\rho=v_1$ and $v_\rho=v_2$.

In momentum space, our affine Gaudin field theory Hamiltonian can be written as
\begin{equation}
    H_{\mathrm{AGFT}}= \frac{2\pi}{L}\Bigg[\sum_{a=1,2} v_a \sum_{r>0} r \gamma_{a,-r} \gamma_{a, r}+v_\rho\left(\sum_{m>0} j_{-m} j_m+\frac{1}{2} j_0^2\right)+i u \sum_{m \in \mathbb{Z}} \sum_{r \in \mathbb{Z}+\frac{1}{2}} \gamma_{1, r} \gamma_{2, m-r} j_{-m}\Bigg]
\end{equation}
with $v_{1,2} = v_n \pm J/\pi$. Each modes are defined as
\begin{equation}
\begin{aligned}
\gamma_a(x)&= \sqrt{\frac{2\pi}{L}}\sum_{r \in \mathbb{Z}+\frac{1}{2}} \gamma_{a, r} e^{i 2\pi rx/L},  \quad : c_\rho^{\dagger} c_\rho:(x)=\partial_x \varphi_\rho(x)= \frac{2\pi}{L}\sum_{m \in \mathbb{Z}} j_m e^{i 2\pi m x/L}, \\
\left\{\gamma_{a, r}, \gamma_{b, s}\right\}&=\delta_{a b} \delta_{r+s, 0}, \quad {\left[j_m, j_n\right]=m \delta_{m+n, 0}, \quad j_0=q_\rho .}
\end{aligned}
\end{equation}
In the above expression, $r$ is half-integer because we impose antiperiodic boundary conditions for the fermions. The momentum is given by
\begin{equation}
        P=\frac{2\pi}{L}\left[\sum_a\sum_{r>0}r\,\gamma_{a,-r}\gamma_{a,r}+\sum_{m>0}j_{-m}j_m+\frac12j_0^2\right].
\end{equation}
In the following, we will choose $L=2\pi$ when there is no confusion.

\subsection{Spectral Decomposition, solvable limit and continuous weights}
Inserting a complete set of eigenstates $|\alpha\rangle$ of $H_{\rm AGFT}$, with momentum $P=2\pi k/L$ and excitation energy $E_\alpha$ measured from $|0\rangle$, into Eq.~(10) gives
\begin{equation}
S_{\rho\rho}(k,\omega)=2\pi\sum_\alpha\big|\langle\alpha|\rho_{-k}|0\rangle\big|^2 \delta(\omega-E_\alpha).
\end{equation}
With the normalized density source $\rho_{-k}|0\rangle=e\sqrt{\nu k} |\rho;k\rangle$, this becomes
\begin{equation}
S_{\rho\rho}(k,\omega)=2\pi e^2\nu k\sum_\alpha p_\alpha(k) \delta(\omega-E_\alpha),
 \quad p_\alpha(k)\equiv\big|\langle\alpha|\rho;k\rangle\big|^2 ,
\end{equation}
which is Eq.~(12) with $|F_{\rho,\alpha}(k)|^2=e^2\nu k p_\alpha(k)$.
As $|\rho;k\rangle$ is normalized, $\sum_\alpha p_\alpha(k)=1$, which is the sum rule Eq.~(11).
Since $\rho_{-k}$ commutes with $Q_\rho$ and with the neutral fermion parity, only eigenstates in the sector $Q_\rho=0$, $(-1)^\eta=1$ at momentum $k$ contribute.
Equivalently, $S_{\rho\rho}$ is the imaginary part of the retarded density-density Green's function. We can also understand this from the perspective of linear response theory. Consider the following retarded Green's function
\begin{equation}
    \begin{aligned}
G_{\rho \rho}^R(k, t) & =-i \theta(t)\langle 0|\left[\rho_k(t), \rho_{-k}\right]|0\rangle =-i e^2 \nu k \theta(t)\langle\rho ; k| e^{-i H_{\text {AGFT }} t}|\rho ; k\rangle .
\end{aligned} 
\end{equation}
In this Fourier space, this is equivalent to
\begin{equation}
    \begin{aligned}
    \label{eq:def_retard}
G_{\rho \rho}^R(k, \omega) =e^2 \nu k\langle\rho ; k| \frac{1}{\omega-H_{\mathrm{AGFT}}+i 0}|\rho ; k\rangle=\frac{e^2 \nu k}{\omega-v_\rho P-\Sigma_\rho^R(k, \omega)+i 0},
\end{aligned}
\end{equation}
where $\Sigma_{\rho}^R$ is the self-energy correction. From this expression, we immediately see that
\begin{equation}
    S_{\rho \rho}(k, \omega)=-2 \operatorname{Im} G_{\rho \rho}^R(k, \omega) ~.
\end{equation}

Now, we are going to discuss the spectral weight $p_\alpha(k)$ at the two solvable limit. At $u=0$ the charged fermion decouples, $|\rho;k\rangle$ is itself an eigenstate with $E=v_\rho k$, and $S_{\rho\rho}=2\pi e^2\nu k \delta(\omega-v_\rho k)$; this is the single dot at each $k$ in Fig.~\ref{fig:sm-spectrum-limits}(a).
At $J=0$ the Hamiltonian is quadratic in $\varphi_n$ and $\varphi_\rho$, and the off-diagonal entry $u$ of the velocity matrix in Eq.~(6) mixes the two bosons.
At momentum $k$, it couples only the normalized one-phonon states $|\rho;k\rangle$ and $|n;k\rangle$, acting on them as $k\begin{pmatrix}v_\rho&u\\u&v_n\end{pmatrix}$.
The mixing repels the two velocities to
\begin{equation}
v_\pm=\frac{v_n+v_\rho\pm\sqrt{(v_\rho-v_n)^2+4u^2}}{2},
\end{equation}
with $v_+>v_\rho$ and $v_-<v_n$, and gives
\begin{equation}
S_{\rho\rho}(k,\omega)=2\pi e^2\nu k\left[\cos^2\theta \delta(\omega-v_+k)+\sin^2\theta \delta(\omega-v_-k)\right],
 \quad
\tan2\theta=\frac{2u}{v_\rho-v_n}.
\end{equation}
For the parameters of Fig.~1, $v_\pm\approx1.722, 0.778$ and $\cos^2\theta\approx0.765$; these are the two dots at each $k$ in Fig.~\ref{fig:sm-spectrum-limits}(b).

For generic $J$ and $u$ we start from the free-fermion point $u=0$, where $|\rho;k\rangle$ is an eigenstate with energy $v_\rho k$, and follow how the coupling $u$ connects it to other free-fermion states. This is equivalent to treating 
\begin{equation}
\label{eq:pert_operator}
    V = i u \sum_{m \in \mathbb{Z}} \sum_{r \in \mathbb{Z}+\frac{1}{2}} \gamma_{1, r} \gamma_{2, m-r} j_{-m} 
\end{equation}
as perturbations from free fermion theory.
Acting once, the vertex converts the charge phonon into a pair of neutral Majoranas,
\begin{equation}
V|\rho;k\rangle=iu\sqrt{k}\sum_{a=0}^{k-1}|n;r_1,r_2\rangle,
 \quad
|n;r_1,r_2\rangle\equiv\gamma_{1,-r_1}\gamma_{2,-r_2}|0\rangle,
\quad r_1=a+\tfrac12,\ \ r_2=k-a-\tfrac12 .
\end{equation}
Each state $|n;r_1,r_2\rangle$ contains one $\gamma_1$ with momentum $r_1$ and one $\gamma_2$ with momentum $r_2=k-r_1$, and has energy
\begin{equation}\label{app-eq:267}
E_a=v_1r_1+v_2r_2=v_2k+(v_1-v_2)\big(a+\tfrac12\big), \quad a=0,1,\dots,k-1 .
\end{equation}
These $k$ energies are equally spaced by $v_1-v_2$ between $v_2k$ and $v_1k$.

For $v_2<v_\rho<v_1$, the energy $v_\rho k$ of $|\rho;k\rangle$ lies among them, so the coupling $u$ does not merely shift $|\rho;k\rangle$ but spreads its weight over many eigenstates.
This eventually leads to the continuous spectral weight seen in Fig.~\ref{fig:sm-spectrum-limits}(c) and Fig.~\ref{fig:edge-density-limits}(d). It does not, however, explain where the continuum ends: the states $|n;r_1,r_2\rangle$ lie between $v_2k$ and $v_1k$, whereas the edges $v_lk$ and $v_rk$ lie outside this range (compare the dashed lines in Fig.~\ref{fig:sm-spectrum-limits}(a) and (c)).
To understand the edges, we need to see how the coupling $u$ changes the Majorana fermions themselves. Applying $V$ once more, each Majorana in $|n;r_1,r_2\rangle$ can turn into the other species by creating a charge-density excitation $|\rho;m\rangle$, namely $\gamma_1(r_1)\to\gamma_2(r_1-m)+\rho(m)$ or $\gamma_2(r_2)\to\gamma_1(r_2-m)+\rho(m)$.
These processes act on a single Majorana and shift its energy.
Near the edges of the continuum, almost all of the momentum $k$ is carried by $\gamma_2$ fermions near the bottom, as in the $a=0$ state $\gamma_{1,-1/2}\gamma_{2,-(k-1/2)}|0\rangle$, and by $\gamma_1$ fermions near the top, as in the states $\gamma_{1,-r_1}\gamma_{1,-r_2}|0\rangle\otimes|\rho;1\rangle$ with $r_1+r_2=k-1$.
The energy shifts of the individual Majoranas add up, so the edges are set by how these processes change the velocities of $\gamma_2$ and $\gamma_1$, which we compute next.

\begin{figure*}
\includegraphics[width=0.84\textwidth]{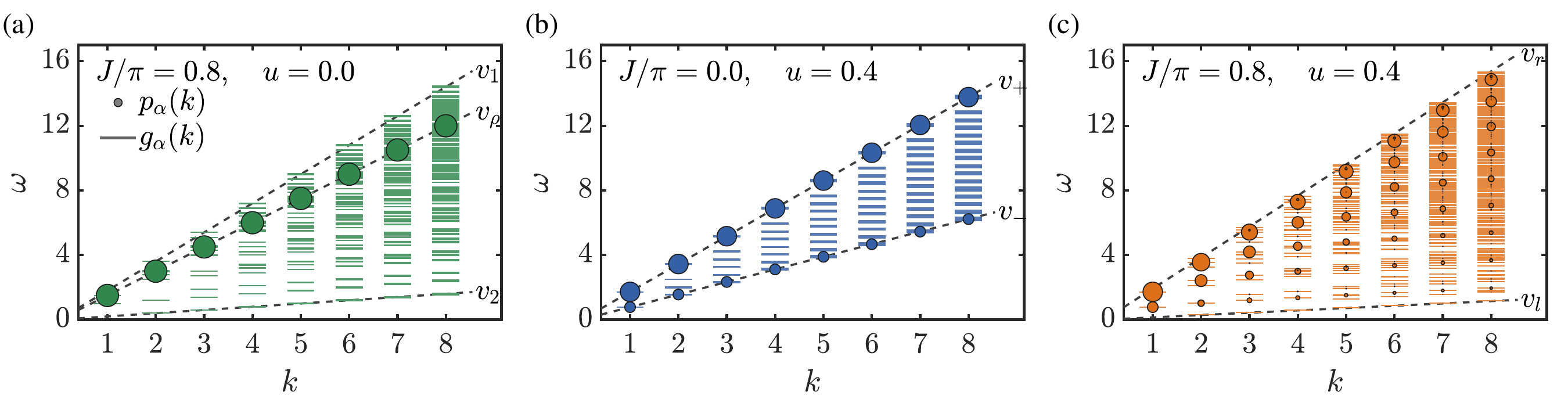}
\caption{
Energy levels and density weights in (a) the free-fermion limit, (b) the free-boson limit, and (c) the interacting case.
The calculations are performed in the sector $Q_\rho=0$, $(-1)^\eta=1$, with $v_n=1$, $v_\rho=1.5$, and $L=2\pi$.
The ED eigenenergies are marked by horizontal bars, with thicker bars for higher degeneracy $g_\alpha(k)$.
The area of each dot is proportional to the density weight $p_\alpha(k)$.
The dashed lines are drawn with the labeled velocities as their slopes.
}
\label{fig:sm-spectrum-limits}
\end{figure*}

\subsection{Second order correction to the spectral edge}
Consider the unperturbed state $|a\rangle=\gamma_{1,-p}|0\rangle$ of energy $v_1p$. In $V|a\rangle$, $j_{-m}$ creates a charge excitation for $m>0$, and the contraction of $\gamma_{1,r}$ with $\gamma_{1,-p}$ requires $r=p$. Moving $\gamma_{1,-p}$ past $\gamma_{2,m-p}$ gives a minus sign. The remaining Majorana mode $\gamma_{2,m-p}$ creates an excitation for $m<p$, giving
\begin{equation}
    V|a\rangle=-i u \sum_{m=1}^{p-1 / 2} \gamma_{2,-(p-m)} j_{-m}|0\rangle .
\end{equation}
Therefore, to compute the second order energy perturbation, we need to introduce the normalized intermediate state
\begin{equation}
    |m\rangle = \gamma_{2,-(p-m)} j_{-m}|0\rangle /\sqrt{m} ~,
\end{equation}
with unperturbed energy $E_m = v_2(p-m) + v_\rho m$. Then, we can get
\begin{equation}
    \Delta E_1(p)=\sum_m \frac{|\langle m| V| a\rangle\left.\right|^ 2}{E_a-E_m}=u^2 \sum_{m=1}^{p-1 / 2} \frac{m}{v_1 p-v_2(p-m)-v_\rho m} ~.
    \label{eq:sm-dE1}
\end{equation}
Similarly, we have
\begin{equation}
    \Delta E_2(p)=u^2 \sum_{m=1}^{p-1 / 2} \frac{m}{v_2 p-v_1(p-m)-v_\rho m} ~.
    \label{eq:sm-dE2}
\end{equation}
Setting $t=m/p$ in Eq.~\eqref{eq:sm-dE1}, we obtain the Riemann-sum limit
\begin{equation}
\lim_{p\to\infty}\frac{\Delta E_1(p)}{p}
=u^2\int_0^1\frac{t\,\dd t}{(v_1-v_2)-(v_\rho-v_2)t}.
\end{equation}
For $v_2<v_\rho<v_1$, the second-order velocity shift is therefore
\begin{equation}
\delta v_1\equiv\lim_{p\to\infty}\frac{\Delta E_1(p)}{p}
=u^2\left[-\frac{1}{v_\rho-v_2}
+\frac{v_1-v_2}{(v_\rho-v_2)^2}
 \log\frac{v_1-v_2}{v_1-v_\rho}\right].
\end{equation}
Interchanging $v_1$ and $v_2$ gives $\delta v_2$.
For the parameters of Fig.~1, this gives $v_r\approx v_1+\delta v_1\approx1.930$, and the same calculation for $\gamma_2$ gives $v_l\approx0.143$, close to the exact values $v_r\approx1.9213$ and $v_l\approx0.1435$.
Figure~\ref{fig:edge-velocity-limits} compares these second-order edges with ED as $J$ is varied.
For the upper edge, the expansion around the free-boson point works well at small $J$, while the expansion around the free-fermion point works well at large $J$ and breaks down as $v_1$ approaches $v_\rho$, where the denominators in Eq.~(\ref{eq:sm-dE1}) become small.
For the lower edge, the expansion around the free-fermion point is accurate over almost the whole range of $J$, since the denominators in Eq.~(\ref{eq:sm-dE2}) never become small, whereas the expansion around the free-boson point fails already at small $J$.

\begin{figure}[!t]
\includegraphics[width=0.4\columnwidth]{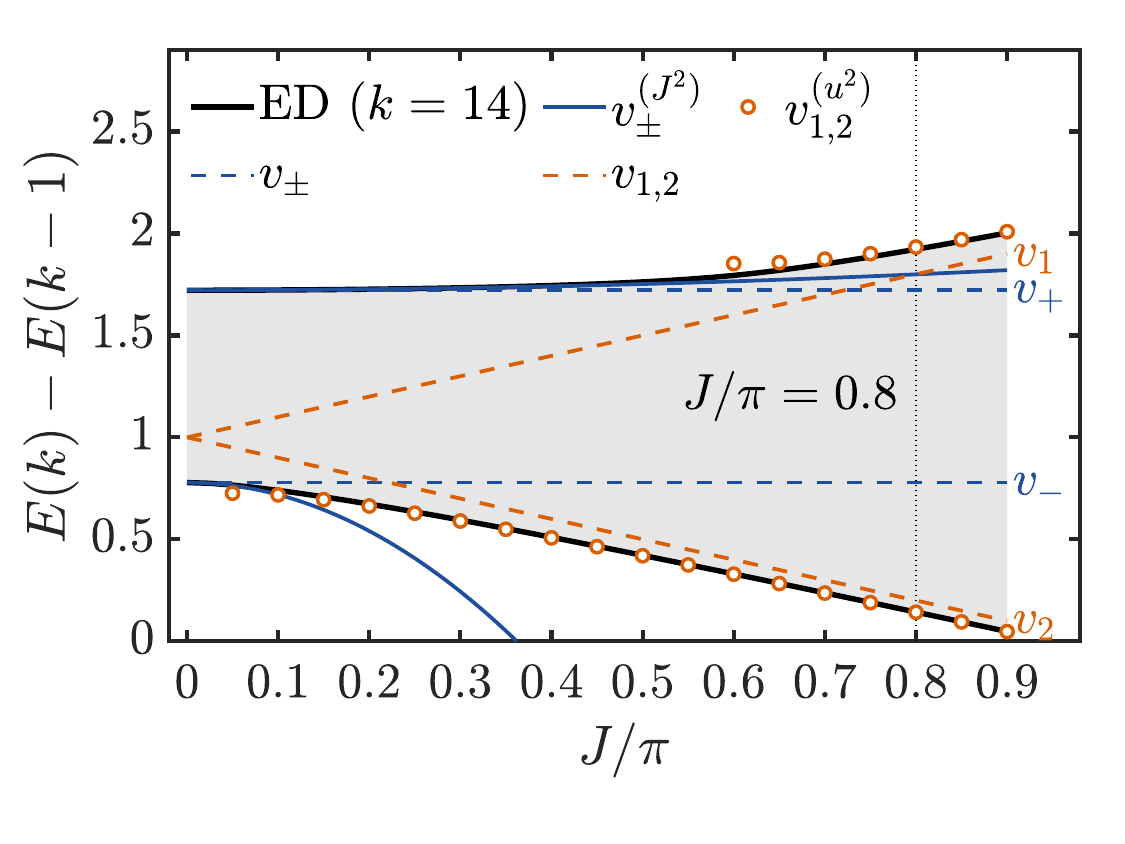}
\caption{
Edge velocities as functions of $J/\pi$ at $u=0.4$, $v_n=1$, $v_\rho=1.5$, and $L=2\pi$.
The differences $E(k)-E(k-1)$ are evaluated at $k=14$ for the highest and lowest levels in the sector $Q_\rho=0$, $(-1)^\eta=1$.
The ED results are plotted as black solid lines.
The free-boson velocities $v_\pm$ and their values through order $J^2$, $v_\pm^{(J^2)}$, are plotted as blue dashed and solid lines, respectively.
The free-fermion Majorana velocities $v_{1,2}=v_n\pm J/\pi$ are plotted as orange dashed lines.
Their values through order $u^2$, $v_{1,2}^{(u^2)}$, are plotted as orange open circles.
The order-$u^2$ energy shifts in Eqs.~\eqref{eq:sm-dE1} and~\eqref{eq:sm-dE2} are summed over the Majorana fermions in each edge state.
The upper-edge circles are plotted only for $J/\pi\ge0.6$, where $v_1>v_\rho$.
The parameters of Fig.~\ref{fig:edge-spectrum} are marked by the vertical dotted line.
}
\label{fig:edge-velocity-limits}
\end{figure}

\begin{figure}[!t]
\includegraphics[width=0.6\columnwidth]{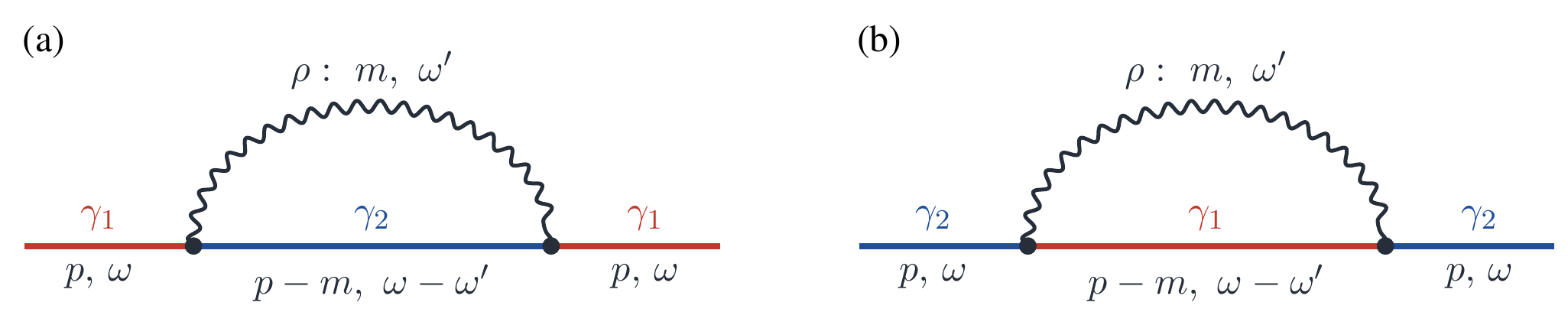}
\caption{Self-energy diagrams at order $u^2$ for (a) $\gamma_1$ and (b) $\gamma_2$.
Straight lines are the free retarded Majorana propagators and the wavy line is that of the density mode.
Each line is labeled by its momentum and frequency.}
\label{fig:sm-majorana-selfenergy}
\end{figure}

The same perturbation theory also gives the dressed Majorana state.
To first order in $u$, the eigenstate that continues $|a\rangle=\gamma_{1,-p}|0\rangle$ is
\begin{equation}
    |\tilde a\rangle=\gamma_{1,-p}|0\rangle-iu\sum_{m=1}^{p-1/2}\frac{\gamma_{2,-(p-m)} j_{-m}|0\rangle}{(v_1-v_2)p-(v_\rho-v_2)m}+O(u^2) ~,
    \label{eq:sm-dressed-gamma1}
\end{equation}
so $\gamma_1$ is accompanied by a cloud of virtual $\gamma_2$ fermions and charge-density excitations.
The weight of the fermion in the normalized state is
\begin{equation}
    Z_1=|\langle a|\tilde a\rangle|^2=1-u^2\sum_{m=1}^{p-1/2}\frac{m}{\big[(v_1-v_2)p-(v_\rho-v_2)m\big]^2}+O(u^4)
    \;\xrightarrow{ p\to\infty }\;
    1-u^2\int_0^1\frac{t dt}{\big[(v_1-v_2)-(v_\rho-v_2)t\big]^2} ~.
\end{equation}
It stays finite as $p\to\infty$, so the dressed $\gamma_1$ remains a sharp quasiparticle moving with velocity $v_1+\delta v_1$; the same holds for $\gamma_2$, and in the edge states of the even sector each Majorana carries its own cloud.
For the parameters of Fig.~1, this gives $Z_1\approx0.75$ and $Z_2\approx0.96$, compared with the exact endpoint weights $1/h_r\approx0.785$ and $1/h_l\approx0.960$ in Eq.~\eqref{eq:sm-cont-fermion-endpoint-atoms}.

The same results follow from the self-energy of the Majorana Green's function.
As for the density response above, we use the retarded function, which for the Majorana mode $\gamma_{a,p}$ with $p>0$ is
\begin{equation}
    G^{R}_a(p,t)=-i \theta(t) \langle0|\{\gamma_{a,p}(t),\gamma_{a,-p}(0)\}|0\rangle ,
     \quad
    G^{R}_a(p,\omega)=\langle0|\gamma_{a,p} \frac{1}{\omega-H_{\rm AGFT}+i0} \gamma_{a,-p}|0\rangle .
    \label{eq:sm-majorana-GR}
\end{equation}
The second term of the anticommutator vanishes because $\gamma_{a,p}|0\rangle=0$.
At $u=0$, this function and the corresponding one for the density mode $j_m$ with $m>0$, $D^{R}(m,t)=-i\theta(t)\langle0|[j_m(t),j_{-m}(0)]|0\rangle$, are
\begin{equation}
    G_a^{R(0)}(p,\omega)=\frac{1}{\omega-v_a p+i0},
     \quad
    D^{R(0)}(m,\omega)=\frac{m}{\omega-v_\rho m+i0} .
    \label{eq:sm-free-propagators}
\end{equation}
For $u\ne0$ we write $G^{R}_1(p,\omega)=[\omega-v_1p-\Sigma_1(p,\omega)]^{-1}$.
At order $u^2$, the self-energy is given by the diagram in Fig.~\ref{fig:sm-majorana-selfenergy}(a), in which $\gamma_1$ turns into $\gamma_2$ and a density excitation and back.
The two intermediate excitations propagate over the same time interval, so the diagram is the product of their propagators in time, which is a convolution in frequency,
\begin{equation}
    \Sigma_1(p,\omega)=iu^2\sum_{m=1}^{p-1/2}\int\frac{d\omega'}{2\pi} G_2^{R(0)}(p-m,\omega-\omega') D^{R(0)}(m,\omega')
    =u^2\sum_{m=1}^{p-1/2}\frac{m}{\omega-v_2(p-m)-v_\rho m+i0} ~.
    \label{eq:sm-sigma1}
\end{equation}
The sum runs over $1\le m\le p-1/2$ because both intermediate momenta must be positive.
The pole of $G^{R}_1$ is at $\omega=v_1p+\Sigma_1(p,v_1p)+O(u^4)$, and $\Sigma_1(p,v_1p)$ is $\Delta E_1(p)$ in Eq.~(\ref{eq:sm-dE1}).
The residue at the pole, $[1-\partial_\omega\Sigma_1]^{-1}$, reproduces $Z_1$ to order $u^2$.
For $v_2<v_\rho<v_1$, every denominator in Eq.~(\ref{eq:sm-sigma1}) is positive at $\omega=v_1p$, because the intermediate states are all slower than $\gamma_1$.
The self-energy is therefore positive and acquires no imaginary part as $p\to\infty$, so $\gamma_1$ remains sharp and its velocity is pushed up.
The self-energy $\Sigma_2$ of $\gamma_2$, shown in Fig.~\ref{fig:sm-majorana-selfenergy}(b), is obtained by exchanging $v_1$ and $v_2$.
Its intermediate states are all faster than $\gamma_2$, so $\Sigma_2(p,v_2p)=\Delta E_2(p)$ is negative, and the velocity of $\gamma_2$ is pushed down.

\subsection{Second order correction to the dynamical response function}
Now, we are going to calculate the second order correction to the dynamical response function. With the normalized source, Eq.~\eqref{eq:def_retard} reads
\begin{equation}
    G^{R}_{\rho\rho}(k,\omega)=e^2\nu k\,\langle\rho;k|\frac{1}{\omega-H_{\rm AGFT}+i0}|\rho;k\rangle\equiv\frac{e^2\nu k}{\omega-v_\rho k-\Sigma_\rho^R(k,\omega)} ~,
    \label{eq:sm-dyson-rho}
\end{equation}
which defines the self-energy $\Sigma_\rho^R$. The first order term $\langle\rho;k|V|\rho;k\rangle$ vanishes. Using Eqs.~\eqref{eq:pert_operator} and~\eqref{app-eq:267}, with $H_0=H_{\rm AGFT}-V$, we can evaluate the second order correction to the self-energy $\Sigma_{\rho}^R$ as
\begin{equation}
    \Sigma_\rho^{R(2)}(k, \omega)=\langle\rho ; k| V \frac{1}{\omega-H_0+i 0} V|\rho ; k\rangle =u^2 k \sum_{a=0}^{k-1} \frac{1}{\omega-v_2 k-\left(v_1-v_2\right)\left(a+\frac{1}{2}\right)+i 0} ~.
    \label{eq:sm-sigma-rho-sum}
\end{equation}
In the large $k$ limit, this expression can be re-written as an integral
\begin{equation}
    \begin{aligned}
\Sigma_\rho^{R(2)}(k, \omega) & =u^2 k \int_0^k \frac{d q}{\omega-v_2 k-\left(v_1-v_2\right) q+i 0} \\
& =\frac{u^2 k}{v_1-v_2} \log \frac{\omega-v_2 k+i 0}{\omega-v_1 k+i 0} \\
& =\frac{u^2 k}{v_1-v_2}\left(\log \left|\frac{\omega-v_2 k}{\omega-v_1 k}\right|-i \pi \Theta\left(\omega-v_2 k\right) \Theta\left(v_1 k-\omega\right)\right) ~.
\end{aligned}
    \label{eq:sm-sigma-rho-continuum}
\end{equation}
Eq.~\eqref{eq:sm-sigma-rho-continuum} does not contain $v_\rho$, so it holds for any ordering of $v_\rho$, $v_1$ and $v_2$.

Substituting Eq.~\eqref{eq:sm-sigma-rho-continuum} into Eq.~\eqref{eq:sm-dyson-rho} and taking the imaginary part gives
\begin{equation}
\begin{aligned}
\operatorname{Im}G_{\rho\rho}^R(k,\omega)
\approx-\pi e^2\nu k\left[\frac{
\dfrac{u^2k}{v_1-v_2}
\Theta(\omega-v_2k)\Theta(v_1k-\omega)
}{
\left(
\omega-v_\rho k
-\dfrac{u^2k}{v_1-v_2}
\log\left|\dfrac{\omega-v_2k}{\omega-v_1k}\right|
\right)^2
+
\left(\dfrac{\pi u^2k}{v_1-v_2}\right)^2
}+Z_-\delta(\omega-\omega_-)
+Z_+\delta(\omega-\omega_+)
\right].
\end{aligned}
\label{eq:sm-ImG-second-order}
\end{equation}
For $v_2k<\omega<v_1k$, the self-energy has the imaginary part $-\pi u^2k/(v_1-v_2)$, which gives the first term.
Outside this interval the self-energy is real, so the imaginary part comes from the zeros of $\omega-v_\rho k-\operatorname{Re}\Sigma_\rho^{R(2)}(k,\omega)$.
Its derivative,
\begin{equation}
1-\partial_\omega\operatorname{Re}\Sigma_\rho^{R(2)}(k,\omega)=1+\frac{u^2k^2}{(\omega-v_1k)(\omega-v_2k)} ~,
\end{equation}
is positive outside the interval, and the logarithm diverges at both ends, so there is exactly one zero $\omega_+>v_1k$ and one zero $\omega_-<v_2k$ for any $v_\rho$. Their weights are
\begin{equation}
Z_\pm=\left[1+\frac{u^2k^2}{(\omega_\pm-v_1k)(\omega_\pm-v_2k)}\right]^{-1} .
\label{eq:sm-Zpm}
\end{equation}
The continuum and the two weights $Z_\pm$ add up to one, consistent with the sum rule Eq.~(11).

For $v_\rho>v_1$ or $v_\rho<v_2$, the unperturbed level $v_\rho k$ lies outside the pair continuum.
The zero on the same side of the continuum, $\omega_+$ for $v_\rho>v_1$ and $\omega_-$ for $v_\rho<v_2$, continues this level.
To order $u^2$,
\begin{equation}
\frac{\omega_\pm}{k}-v_\rho\approx\frac{u^2}{v_1-v_2}\log\left|\frac{v_\rho-v_2}{v_\rho-v_1}\right|,
 \quad
1-Z_\pm\approx\frac{u^2}{(v_\rho-v_1)(v_\rho-v_2)} .
\label{eq:sm-charge-pole-u2}
\end{equation}
Both the shift of the pole and the loss of its weight scale as $u^2$, as shown in Fig.~\ref{fig:sm-pole-scaling}(a).
The pole moves continuously away from the unperturbed level, which is separated from the pair states by a finite gap, and its weight stays close to one.
It is therefore a stable charge mode.
For $v_\rho=2.0$ and $u=0.2$, Eq.~\eqref{eq:sm-ImG-second-order} gives $\omega_+\approx2.050k$ and $Z_+\approx0.920$, while the exact solution derived below gives $2.050k$ and $0.916$.
The zero on the other side of the continuum is exponentially close to the band end, as in the following case.

For $v_2<v_\rho<v_1$, the level $v_\rho k$ lies inside the continuum, and $|\rho;k\rangle$ decays into the pair states, which gives the broad peak of the first term in Eq.~\eqref{eq:sm-ImG-second-order}.
Both zeros now lie next to the ends of the continuum.
Near $\omega=v_1k$ the logarithm dominates, and
\begin{equation}
\frac{\omega_+}{k}-v_1\approx(v_1-v_2)\exp\left[-\frac{(v_1-v_\rho)(v_1-v_2)}{u^2}\right],
 \quad
Z_+\approx\frac{v_1-v_2}{u^2}\left(\frac{\omega_+}{k}-v_1\right),
\label{eq:sm-edge-zero-exp}
\end{equation}
with the same form for $v_2-\omega_-/k$ after $v_1-v_\rho$ is replaced by $v_\rho-v_2$, as shown in Fig.~\ref{fig:sm-pole-scaling}(b).
This distance vanishes faster than any power of $u$, so it is zero at every finite order of perturbation theory.
It comes entirely from the logarithmic divergence of Eq.~\eqref{eq:sm-sigma-rho-continuum} at the band ends, and whether the pole survives depends on how higher-order terms modify this logarithm.
The second-order calculation therefore cannot decide whether these poles are physical.

\begin{figure}[!t]
\includegraphics[width=0.8\columnwidth]{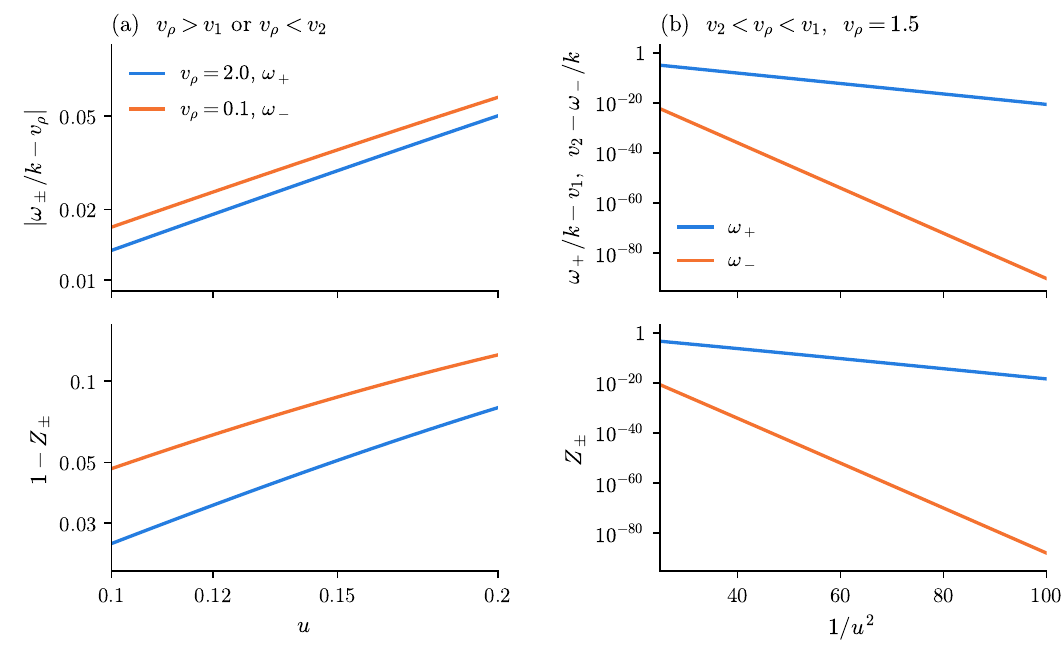}
\caption{
Zeros $\omega_\pm$ of Eq.~\eqref{eq:sm-ImG-second-order} as functions of $u$, with $v_n=1$ and $J/\pi=0.8$, so that $v_1=1.8$ and $v_2=0.2$.
(a) $v_\rho=2.0$ (blue) and $v_\rho=0.1$ (orange): shift $|\omega_\pm/k-v_\rho|$ (top) and loss of weight $1-Z_\pm$ (bottom) of the zero that continues the level $v_\rho k$, on logarithmic axes. The slopes approach $2$ as $u\to0$, so both quantities are proportional to $u^2$.
(b) $v_\rho=1.5$: distances $\omega_+/k-v_1$ and $v_2-\omega_-/k$ of the two zeros from the ends of the continuum (top) and their weights $Z_\pm$ (bottom), against $1/u^2$. The straight lines show that these quantities are exponentially small in $1/u^2$.
}
\label{fig:sm-pole-scaling}
\end{figure}

We have also considered first resumming the Majorana self-energies of Eq.~\eqref{eq:sm-sigma1}, $G^R_a(p,\omega)=[\omega-v_ap-\Sigma_a(p,\omega)]^{-1}$, and then using these dressed propagators for the two Majorana lines in Eq.~\eqref{eq:sm-sigma-rho-sum}, with the bare vertex,
\begin{equation}
\Sigma_\rho^R(k,\omega)=u^2k\int_0^k dq\int d\epsilon\, d\epsilon'\,\frac{A_1(q,\epsilon)A_2(k-q,\epsilon')}{\omega-\epsilon-\epsilon'+i0},
 \quad
A_a(p,\epsilon)=-\frac{1}{\pi}\operatorname{Im}G^R_a(p,\epsilon) .
\end{equation}
In the large $k$ limit, $\Sigma_a(p,\omega)$ is proportional to $p$ at fixed $\omega/p$, the $q$ integral can be done, and
\begin{equation}
\partial_\omega\Sigma_\rho^R(k,\omega)=-u^2k^2G_1^R(k,\omega)G_2^R(k,\omega),
\label{eq:sm-dressed-bubble}
\end{equation}
which reduces to the derivative of Eq.~\eqref{eq:sm-sigma-rho-continuum} for free Majoranas.
As shown in Fig.~\ref{fig:sm-dressed-loop}, this resummation moves the ends of the continuum from $v_1k$ and $v_2k$ to the poles of the dressed Majoranas, which lie close to the exact edges $v_rk$ and $v_lk$.
Since $G^R_1$ and $G^R_2$ have simple poles at the new ends, Eq.~\eqref{eq:sm-dressed-bubble} again gives a logarithmically divergent self-energy there, and the zeros $\omega_\pm$ reappear.
For $v_2<v_\rho<v_1$, their distances from the new ends are still exponentially small, with nearly the same exponent as in Eq.~\eqref{eq:sm-edge-zero-exp}: for $v_\rho=1.5$ and $0.1\le u\le0.2$, the coefficient of $1/u^2$ is $0.4793$, compared with $(v_1-v_\rho)(v_1-v_2)=0.48$. In the inset of Fig.~\ref{fig:sm-dressed-loop}(a), this zero appears as the sharp spike of the phase at the upper end of the continuum, which is absent in the exact result. For $v_\rho>v_1$, the continuum of this calculation ends near $v_\rho k$, while the exact continuum extends up to the charge pole, as shown in Fig.~\ref{fig:sm-dressed-loop}(b).
This resummation improves the edges, but it still cannot decide the stability of these poles.
The only way we have found to settle this question is the exact solution discussed below.

\begin{figure}[!t]
\includegraphics[width=0.8\columnwidth]{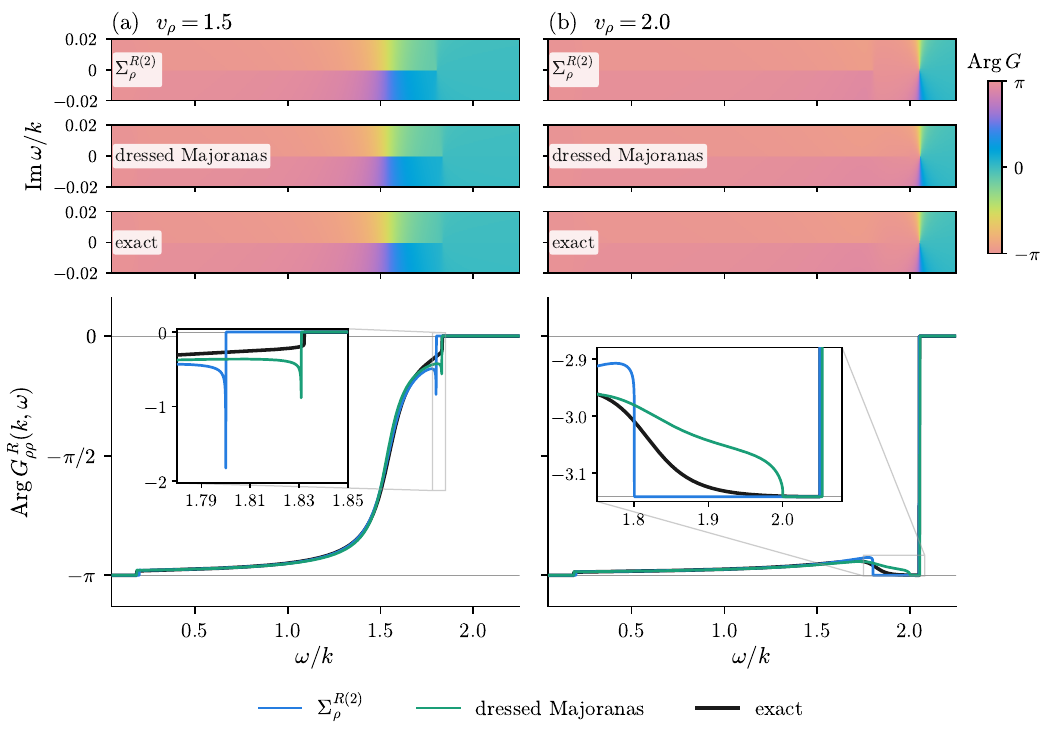}
\caption{
Phase of the density propagator $G^R_{\rho\rho}(k,\omega)$ near the real axis, for $v_n=1$, $J/\pi=0.8$, $u=0.2$, with (a) $v_\rho=1.5$ and (b) $v_\rho=2.0$.
Top: $\mathrm{Arg}\,G$ in the complex $\omega$ plane, where the continuum appears as a branch cut on the real axis.
Bottom: $\mathrm{Arg}\,G$ on the real axis; the insets enlarge the region near the upper end of the continuum.
Blue: Eqs.~\eqref{eq:sm-dyson-rho} and~\eqref{eq:sm-sigma-rho-continuum}; green: Eq.~\eqref{eq:sm-dressed-bubble} with dressed Majoranas; black: exact solution of Sec.~\ref{app-sec-crtb}.
}
\label{fig:sm-dressed-loop}
\end{figure}

In the rest of this section, we show how to express the finite circle density response as a probability measure in the velocity variable $s=E/P$.
We first establish two theorems for the two-site generalized affine $A_1^{(1)}$ Gaudin field theory at levels $(1,1)$, proving the Majorana scaling equations introduced by Ho and Coleman~\cite{HoColeman2000} especially in their so-called SO(2) case and deriving the exact relation between the charge-fermion and density resolvents.
Based on these theorems, the continuum response and its thresholds are then obtained.

\subsection{Continuum correlation functions}
We assume the oscillator vacuum constitutes a ground state, and evaluate the limit $k,L\to\infty$ at fixed $P=2\pi k/L>0$ within the zero-charge even-parity sector. Throughout this section, the real couplings satisfy the bounds $v_2<v_\rho<v_1$ and $4u^2>\Gamma^2$, following the parameter conventions of Eq.~\eqref{eq:sm-ba-parameters}.
For the normalized source in Eq.~\eqref{eq:sm-sv-source}, the finite-circle spectral measure is
\begin{equation}
d\mu_{\rho\rho,k}(s)=\sum_\alpha\frac{|F_{\rho,\alpha}(P)|^2}{\nu e^2k}\delta\left(s-\frac{E_\alpha}{P}\right)ds,
\label{eq:sm-cont-finite-measure}
\end{equation}
where $\{|\alpha\rangle\}$ is a complete orthonormal physical energy eigenbasis and $F_{\rho,\alpha}(P)=\langle0|\rho_P|\alpha\rangle$.
For normalized Bethe images, these form factors are given by Eq.~\eqref{eq:sm-sv-final-form-factor}.
The measure has unit mass by Eq.~\eqref{eq:sm-sv-source}.
Within the zero-charge, even-neutral-parity sector, the transformation
\begin{equation}\label{app-eq:280}
\gamma_1\mapsto-\gamma_1,\quad
\gamma_2\mapsto\gamma_2,\quad
c_\rho\mapsto c_\rho^\dagger
\end{equation}
preserves $\mathscr H_{\mathrm{AGFT}}$ and the oscillator vacuum, and maps $\rho$ to $-\rho$. Since $\rho_{-P}\vert{}0\rangle$ exhibits odd parity under this symmetry, its overlap with every even energy eigenstate vanishes. Consequently, the measure $d\mu_{\rho\rho,k}$ possesses a smaller support than the full finite-$k$ spectrum. Its weak limit alone fails to determine the limiting extrema of the complete spectrum.
We write the auxiliary charge fermion as $c_\rho=\normord{e^{i\phi_\rho}}=(\gamma_3+i\gamma_4)/\sqrt2$, with Klein factors understood.
The four Majoranas anticommute, with $v_3=v_4=v_\rho$.
Using $j=\partial_x\phi_\rho=i:\gamma_3\gamma_4:$, the interaction is written as $-u:\gamma_1\gamma_2\gamma_3\gamma_4:$.
For $A=1,2,3,4$, define $d\mu_{A,r}$ as the spectral measure of $\mathscr H_{\mathrm{AGFT}}/P$ in the normalized state $\gamma_{A,-r}|0\rangle$, with $r$ a positive half-integer and $P=2\pi r/L$.
These auxiliary measures are defined in the enlarged Neveu-Schwarz Fock space.
The sources with $A=1,2$ lie in $q_\rho=0,\eta=1$, while those with $A=3,4$ combine the $q_\rho=\pm1,\eta=0$ sectors.
The charge zero mode is restored as $j_0=q_\rho$ in these auxiliary sectors.
The continuum measures $d\mu_A$ and $d\mu_{\rho\rho}$ will be obtained in Theorem~\ref{thm:sm-cont-majorana}.
Their resolvents are
\begin{equation}
R_A(z)=\int\frac{d\mu_A(s)}{z-s},~R_{\rho\rho}(z)=\int\frac{d\mu_{\rho\rho}(s)}{z-s},~\operatorname{Im}z>0.
\label{eq:sm-cont-resolvent}
\end{equation}
By charge rotations and the symmetry $(\gamma_1,\gamma_3)\mapsto(-\gamma_1,-\gamma_3)$, $R_{c_\rho}=R_3=R_4$.
We write
\begin{equation}
R_A(z)=\frac{1}{zY_A(1/z)},~Y_3=Y_4=Y_\rho.
\label{eq:sm-cont-channel-functions}
\end{equation}
A prime on $Y_A$ denotes differentiation with respect to $\theta=1/z$. In the following, we are going to give the general theorem which extends the rests in \cite{HoColeman2000} in the SO(2) case.

\begingroup
\setcounter{theorem}{0}
\renewcommand{\thetheorem}{S\arabic{theorem}}
\renewcommand{\theHtheorem}{sm.cont.\arabic{theorem}}
\begin{theorem}
\label{thm:sm-cont-majorana}
The normalized Majorana and density spectral measures have unique continuum limits with compact support.
The Majorana functions satisfy
\begin{equation}
Y_A''(\theta)=-u^2\prod_{B\ne A}Y_B(\theta)^{-1},~Y_A(0)=1,~Y_A'(0)=-v_A,
\label{eq:sm-cont-self-energy-assumption}
\end{equation}
for $A=1,2,3,4$.
These relations hold in a convergent neighborhood of $\theta=0$ and continue to the physical resolvents in either open half-plane.
\end{theorem}
\begin{proof}
We calculate the moments in the plane coordinate $\zeta=e^{-2\pi ix/L}$, retaining the oscillator mode labels of Eq.~\eqref{eq:t2-ns-fields}.
In this proof, the field symbols denote plane fields and $\partial=\partial_\zeta$.
Let $T_A=-:\gamma_A\partial\gamma_A:/2$ be their stress tensors, $Q=:\gamma_1\gamma_2\gamma_3\gamma_4:$, and $L_m=\sum_A T_{A,m}$.
The weight-two modes are defined by $W(\zeta)=\sum_mW_m\zeta^{-m-2}$ for
\begin{equation}
W=\sum_Av_AT_A-uQ,~\mathscr H_{\mathrm{AGFT}}=\frac{2\pi}{L}W_0.
\label{eq:sm-cont-weight-two-field}
\end{equation}
The conformal grade $L_0$ is measured relative to the NS vacuum, with corresponding momentum $2\pi L_0/L$.
With $j_{\mathrm n}=i:\gamma_1\gamma_2:$, the current identities are $Q=-:j_{\mathrm n}j:$ and $\sum_AT_A=(:j_{\mathrm n}^2:+:j^2:)/2$.
The zero modes of $:(j_{\mathrm n}\pm j)^2:$ are positive, so $-L_0\le Q_0\le L_0$.
Each $T_{A,0}$ is positive, which gives
\begin{equation}
-CL_0\le W_0\le CL_0,~C=\max_A|v_A|+|u|.
\label{eq:sm-cont-support-bound}
\end{equation}
By this bound, every normalized finite-circle velocity measure is supported in the common compact interval $[-C,C]$.
The full spectrum satisfies bounds derived from the positivity conditions $T_{1,0},T_{2,0}\ge0$:
\begin{equation}\label{app-eq:286}
-|\delta|(T_{1,0}+T_{2,0})
\le\delta(T_{1,0}-T_{2,0})
\le|\delta|(T_{1,0}+T_{2,0}).
\end{equation}
Substituting the definitions $T_1+T_2=:j_{\mathrm n}^2:/2$, $T_3+T_4=:j^2:/2$, and $Q=-:j_{\mathrm n}j:$, the lower and upper comparison operators correspond to the zero modes of quadratic forms in $(j_{\mathrm n},j)$ with coefficient matrices
\begin{equation}
\begin{pmatrix}
v_n-|\delta|&u\\
u&v_\rho
\end{pmatrix},
~
\begin{pmatrix}
v_n+|\delta|&u\\
u&v_\rho
\end{pmatrix}.
\end{equation}
A quadratic current form possesses a nonnegative zero mode provided its coefficient matrix is positive semidefinite under the preceding vacuum subtraction. Bounding the first matrix by its smallest eigenvalue and the second by its largest eigenvalue yields
\begin{equation}\label{app-eq:288}
\underline v L_0\le W_0\le\overline v L_0,
\end{equation}
where
\begin{equation}
\begin{aligned}
\underline v&=
\frac{v_n-|\delta|+v_\rho
-\sqrt{(v_n-|\delta|-v_\rho)^2+4u^2}}{2},\\
\overline v&=
\frac{v_n+|\delta|+v_\rho
+\sqrt{(v_n+|\delta|-v_\rho)^2+4u^2}}{2}.
\end{aligned}
\end{equation}
Consequently, every energy eigenstate in the NS Fock space at momentum $P>0$ satisfies $\underline v\le E/P\le\overline v$. These bounds need not be saturated. For the parameters in Fig.~\ref{fig:edge-density-limits}(c), $\underline v\approx0.0868>0$ and $\overline v\approx2.0772$; hence, the oscillator vacuum constitutes a ground state within this representation.
The moments of each measure can be expressed through the global modes of $W$.
For a normalized primary $|O\rangle$ of weight $h>0$, the normalized translation descendants are $|O;n\rangle=L_{-1}^n|O\rangle/\sqrt{n!(2h)_n}$, where $(a)_n=\Gamma(a+n)/\Gamma(a)$.
For a Majorana source, $|O\rangle=\gamma_{A,-1/2}|0\rangle$ has $h=1/2$, and its descendants have $r=n+1/2$.
For the density source, $|O\rangle=|\rho;1\rangle$ has $h=1$, and its descendants have $k=n+1$.
Define $\mathcal B=W_{-1}+2W_0+W_1$.
For $\lambda\ge0$, set $U_\lambda=e^{\lambda(L_{-1}-L_1)}$ and $x=\tanh^2\lambda$.
Using the global conformal algebra gives
\begin{equation}
U_\lambda|O\rangle=(1-x)^h\sum_{n\ge0}\sqrt{\frac{(2h)_n}{n!}}x^{n/2}|O;n\rangle,~U_\lambda^\dagger W_0U_\lambda=\frac{(1+x)W_0+\sqrt{x}(W_{-1}+W_1)}{1-x}.
\label{eq:sm-cont-global-boost}
\end{equation}
Since $W_0$ preserves grade, its $m$th moment satisfies
\begin{equation}
\sum_{n\ge0}\frac{(2h)_n}{n!}x^n\langle O;n|W_0^m|O;n\rangle
=\frac{\langle O|[(1+x)W_0+\sqrt{x}(W_{-1}+W_1)]^m|O\rangle}{(1-x)^{2h+m}}.
\label{eq:sm-cont-descendant-moments}
\end{equation}
The numerator is a polynomial in $x$, since only terms with equal numbers of grade-raising and grade-lowering modes have nonzero expectations.
Its value at $x=1$ is $\langle O|\mathcal B^m|O\rangle$.
Extracting the coefficient of $x^n$ and using $[x^n](1-x)^{-a}\sim n^{a-1}/\Gamma(a)$ gives
\begin{equation}
\lim_{n\to\infty}\left\langle O;n\left|\left(\frac{W_0}{n+h}\right)^m\right|O;n\right\rangle
=\frac{\langle O|\mathcal B^m|O\rangle}{(2h)_m}.
\label{eq:sm-cont-moment-limit}
\end{equation}
Subsequential weak limits exist by the common compact support, and a unique measure on $[-C,C]$ is determined by the limiting moments.
The full weak limit therefore exists for each source and satisfies
\begin{equation}
\langle O|e^{\theta\mathcal B}|O\rangle=\int\frac{d\mu_O(s)}{(1-\theta s)^{2h}},~|\theta|C<1.
\label{eq:sm-cont-primary-dictionary}
\end{equation}
The matrix element is defined by its convergent moment series.
To evaluate the limiting moments, introduce a flow of weight-two fields,
\begin{equation}
W(\theta)=\sum_Ap_A(\theta)T_A-\mathfrak u(\theta)Q,~p_A(0)=v_A,~\mathfrak u(0)=u.
\label{eq:sm-cont-running-field}
\end{equation}
The running coefficients $p_A$ and $\mathfrak u$ have the units of velocity.
At fixed $\theta$, Wick contraction gives
\begin{equation}
W(\zeta)W(w)\sim\frac{\sum_Ap_A^2/4+\mathfrak u^2}{(\zeta-w)^4}+\frac{2\mathcal V(w)}{(\zeta-w)^2}+\frac{\partial_w\mathcal V(w)}{\zeta-w},
\label{eq:sm-cont-self-ope}
\end{equation}
where $\mathcal V=\sum_A(p_A^2+\mathfrak u^2)T_A-(\mathfrak u/2)(\sum_Ap_A)Q$.
In particular, the double poles of $T_AT_B$, $T_AQ+QT_A$, and $QQ$ are $2\delta_{AB}T_A$, $Q$, and $2\sum_AT_A$, respectively.
The simple pole is $\partial\mathcal V$, which gives $[W_m,W_n]=(m-n)\mathcal V_{m+n}$ for the global modes $m,n\in\{-1,0,1\}$.
Choose $W'=\mathcal V$, or equivalently
\begin{equation}
p_A'=p_A^2+\mathfrak u^2,~\mathfrak u'=\frac{\mathfrak u}{2}\sum_Ap_A.
\label{eq:sm-cont-running-couplings}
\end{equation}
For $\mathcal B(\theta)=W_{-1}(\theta)+2W_0(\theta)+W_1(\theta)$ and $K(\theta)=W_{-1}(\theta)+W_0(\theta)$, it follows that
\begin{equation}
\mathcal B'=[\mathcal B,K],~K+K^\dagger=\mathcal B.
\label{eq:sm-cont-lax-equation}
\end{equation}
Order the Fock space by increasing conformal grade and define the lower triangular matrix $\mathsf R$ by $\mathsf R'=\mathsf RK$ and $\mathsf R(0)=1$.
Each grade space is finite-dimensional, and only finitely many grades are connected by each coefficient in $\theta$.
The matrix equations and products are therefore defined as formal series coefficient by coefficient.
The adjoint is taken coefficient by coefficient, with $\theta$ left fixed.
From the Lax equation, $\mathcal B=\mathsf R^{-1}\mathcal B(0)\mathsf R$, and hence
\begin{equation}
(\mathsf R\mathsf R^\dagger)'=\mathsf R\mathcal B\mathsf R^\dagger=\mathcal B(0)\mathsf R\mathsf R^\dagger,~e^{\theta\mathcal B(0)}=\mathsf R\mathsf R^\dagger.
\label{eq:sm-cont-grade-factorization}
\end{equation}
In a sector of lowest grade $h$, the diagonal block satisfies $\mathsf R_{hh}'=\mathsf R_{hh}W_0|_h$, and the corresponding block of the exponential is $\mathsf R_{hh}\mathsf R_{hh}^\dagger$.
The parity sector containing $|A\rangle=\gamma_{A,-1/2}|0\rangle$ has a single state at grade $1/2$.
All four species parities are reversed by the quartic term, so the complementary three-fermion states start at grade $3/2$.
Consequently $W_0(\theta)|A\rangle=p_A(\theta)|A\rangle/2$, and the amplitude is obtained from the scalar lowest block as
\begin{equation}
F_A(\theta)=\langle A|e^{\theta\mathcal B(0)}|A\rangle=\exp\left[\int_0^\theta p_A(\vartheta)d\vartheta\right],~\mathfrak u(\theta)^2=u^2\prod_AF_A(\theta).
\label{eq:sm-cont-majorana-amplitude}
\end{equation}
At $h=1/2$, Eq.~\eqref{eq:sm-cont-primary-dictionary} becomes $R_A(z)=z^{-1}F_A(1/z)$, so $Y_A=1/F_A$.
Thus $Y_A''/Y_A=p_A^2-p_A'=-\mathfrak u^2$, which proves Eq.~\eqref{eq:sm-cont-self-energy-assumption} and its initial conditions.
The moment series converges near $\theta=0$ by the support bound.
Each physical Stieltjes transform has a nonzero imaginary part in either open half-plane.
Its reciprocal is therefore analytic there, so the differential identities hold throughout both half-planes by analytic continuation.
\end{proof}
The scaling equations associated with the skeleton construction of Ref.~\cite{HoColeman2000} are thus established in Theorem~\ref{thm:sm-cont-majorana}.
The charge-fermion resolvent is related to the density response by the same grade factorization, as stated in the following theorem.
\begin{theorem}
\label{thm:sm-cont-density}
The continuum density resolvent satisfies
\begin{equation}
R_{\rho\rho}(z)=-\frac{d}{dz}\log R_{c_\rho}(z)
\label{eq:sm-cont-density-assumption}
\end{equation}
in either open half-plane.
\end{theorem}
\begin{proof}
The equality $p_3=p_4=p_\rho$ is preserved by Eq.~\eqref{eq:sm-cont-running-couplings}.
The density source lies in a parity sector whose lowest conformal grade is one.
The lowest-grade subspace is spanned by the normalized basis states $|\mathrm n\rangle=i\gamma_{1,-1/2}\gamma_{2,-1/2}|0\rangle$ and $|\rho\rangle=|\rho;1\rangle=i\gamma_{3,-1/2}\gamma_{4,-1/2}|0\rangle$.
In this order, the lowest block is
\begin{equation}
M(\theta)=W_0(\theta)|_{h=1}=\begin{pmatrix}(p_1+p_2)/2&\mathfrak u\\\mathfrak u&p_\rho\end{pmatrix}.
\label{eq:sm-cont-current-block}
\end{equation}
Let $\boldsymbol r(\theta)$ be the density row of $\mathsf R_{11}$.
It satisfies $\boldsymbol r'=\boldsymbol rM$ and $\boldsymbol r(0)=(0,1)$.
Solving the flow equations gives
\begin{equation}
\boldsymbol r(\theta)=(\theta \mathfrak u,1+\theta p_\rho),~\langle\rho|e^{\theta\mathcal B(0)}|\rho\rangle=\boldsymbol r\boldsymbol r^\dagger=1+2\theta p_\rho+\theta^2p_\rho'.
\label{eq:sm-cont-density-amplitude}
\end{equation}
Indeed, the first component is obtained using $\mathfrak u'=\mathfrak u[(p_1+p_2)/2+p_\rho]$, and the second using $p_\rho'=p_\rho^2+\mathfrak u^2$.
Define the ordinary density moment series $D(\theta)=\int(1-\theta s)^{-1}d\mu_{\rho\rho}(s)$.
At $h=1$, Eq.~\eqref{eq:sm-cont-primary-dictionary} becomes $\langle\rho|e^{\theta\mathcal B(0)}|\rho\rangle=(\theta D)'$.
Using Eq.~\eqref{eq:sm-cont-density-amplitude} then gives
\begin{equation}
D(\theta)=1+\theta p_\rho(\theta)=1+\theta\frac{d}{d\theta}\log\frac1{Y_\rho(\theta)}.
\label{eq:sm-cont-density-generating-function}
\end{equation}
Since $R_{\rho\rho}(z)=z^{-1}D(1/z)$ and $R_{c_\rho}(z)=1/[zY_\rho(1/z)]$, this is Eq.~\eqref{eq:sm-cont-density-assumption} near infinity.
Both series converge near infinity by compact support.
Since $R_{c_\rho}$ is nonzero in each open half-plane, the identity holds throughout both half-planes by analytic continuation.
\end{proof}
\endgroup

\subsection{Continuum response and threshold behavior}\label{app-sec-crtb}
We obtain the continuum response from the two resolvent identities, with the source normalization already fixed.
The density moments are expressed through Eq.~\eqref{eq:sm-cont-density-generating-function} as
\begin{equation}
\int s^nd\mu_{\rho\rho}(s)=n[\theta^n]\log\frac1{Y_\rho(\theta)},~n\ge1,
\label{eq:sm-cont-density-moments}
\end{equation}
where $[\theta^n]$ denotes a Taylor coefficient.
Using the Lehmann representation with $k/L=P/(2\pi)$ gives
\begin{equation}
\frac{C_{\rho\rho}(P,t)}{L}=\frac{\nu e^2P}{2\pi}\int e^{-iPst}d\mu_{\rho\rho}(s),~\frac{S_{\rho\rho}(P,\omega)}{L}=\nu e^2P\int\delta(\omega-Ps)d\mu_{\rho\rho}(s).
\label{eq:sm-cont-response-measure}
\end{equation}
On an interval with $d\mu_{\rho\rho}(s)=\mathcal F(s)ds$, the response is $S_{\rho\rho}(P,\omega)/L=\nu e^2\mathcal F(\omega/P)$, with $\mathcal F(s)=-\operatorname{Im}R_{\rho\rho}(s+i0)/\pi$.

The four Majorana equations can be reduced to one scalar differential equation because the ratios $Y_A''/Y_A$ are equal.
Choose two solutions $A(\theta),B(\theta)$ of this common linear equation with $A(0)=B'(0)=1$ and $A'(0)=B(0)=0$.
From the initial conditions, $Y_A=A-v_AB$ and $AB'-A'B=1$.
Set $\xi=A/B$, $f(\xi)=1/B$, and $h(\xi)=\theta/B$.
Using the Wronskian gives
\begin{equation}
Y_A=\frac{\xi-v_A}{f},~\frac{d\xi}{d\theta}=-f^2,~f'h-fh'=1.
\label{eq:sm-cont-scalar-wronskian}
\end{equation}
Here and below, primes on $f,h$ denote differentiation with respect to $\xi$.
In particular, $f'=dB/d\theta$ and $f''=-(d^2B/d\theta^2)/f^2$, so the common equation for $A,B$ can be written as
\begin{equation}
\frac{f''}{f}=\frac{h''}{h}=\frac{u^2}{(\xi-v_1)(\xi-v_2)(\xi-v_\rho)^2}.
\label{eq:sm-cont-scalar-equation}
\end{equation}
Differentiating $h'=\theta f'-1/f$ cancels the two terms $f'/f^2$ and gives $h''=\theta f''$, proving the equation for $h$.
At $\theta=0$, the initial conditions require
\begin{equation}
f(\xi)=\xi+\frac{u^2}{2\xi}+O(\xi^{-2}),~h(\xi)=1+\frac{u^2}{6\xi^2}+O(\xi^{-3}).
\label{eq:sm-cont-infinity}
\end{equation}
The physical velocity variable and the fermion resolvents can therefore be expressed parametrically as
\begin{equation}
z(\xi)=\frac{f(\xi)}{h(\xi)},~\frac{dz}{d\xi}=h(\xi)^{-2},~R_A(z)=\frac{h(\xi)}{\xi-v_A}.
\label{eq:sm-cont-parametric-functions}
\end{equation}
By Theorem~\ref{thm:sm-cont-density}, the density resolvent is
\begin{equation}
R_{\rho\rho}(z)=-h^2\frac{d}{d\xi}\log\frac{h}{\xi-v_\rho}=\frac{h(\xi)^2}{\xi-v_\rho}-h(\xi)h'(\xi).
\label{eq:sm-cont-parametric-resolvents}
\end{equation}
These formulas hold initially near infinity.
The continuation is fixed through the physical resolvents by Theorems~\ref{thm:sm-cont-majorana} and~\ref{thm:sm-cont-density}, since the resolvents are holomorphic and nonzero in each open half-plane.
Where finite, the corresponding auxiliary coordinate is
\begin{equation}
\xi(z)=\frac{v_1R_1(z)-v_2R_2(z)}{R_1(z)-R_2(z)}.
\label{eq:sm-cont-physical-coordinate}
\end{equation}
The continued scalar solution is selected by this meromorphic coordinate.
At its poles, the solution is defined by continuation of the physical resolvents.
We solve the scalar equation explicitly in terms of hypergeometric functions by changing variables to
\begin{equation}
\mathfrak c=\frac{v_\rho-v_2}{v_\rho-v_1},~y=\mathfrak c\frac{\xi-v_1}{\xi-v_2},~y'=\frac{2\delta\mathfrak c}{(\xi-v_2)^2}.
\label{eq:sm-cont-mobius}
\end{equation}
Here $\mathfrak c<0$, and $\xi=v_1,v_\rho,v_2$ map to $y=0,1,\infty$.
Substituting $h=(\xi-v_2)W(y)$ cancels the first-derivative terms and gives
\begin{equation}
W''(y)=-\frac{u^2}{\Gamma^2y(1-y)^2}W(y).
\label{eq:sm-cont-hypergeometric-equation}
\end{equation}
The two independent solutions are
\begin{equation}
W_\pm(y)=(1-y)^{r_\pm}{}_2F_1(r_\pm,r_\pm-1;2r_\pm;1-y),~r_\pm=\frac{1\pm\sqrt{1-4u^2/\Gamma^2}}2.
\label{eq:sm-cont-hypergeometric-solutions}
\end{equation}
Setting $W=(1-y)^rF$ leads to $y(1-y)F''-2ryF'-r(r-1)F=0$ with $r(r-1)=-u^2/\Gamma^2$~\cite{DLMF}.
The principal branch is chosen for the square root.
The connection values at $\mathfrak c$ are approached from $\operatorname{Im}\xi>0$, corresponding to $\operatorname{Im}y<0$.
They are therefore evaluated at $\mathfrak c-i0$ and continued from there along the physical solution.
The constant Wronskian is $W_-W_+'-W_+W_-'=r_--r_+$, so the boundary conditions in Eq.~\eqref{eq:sm-cont-infinity} are satisfied by
\begin{equation}
\begin{aligned}
h(\xi)&=\frac{\xi-v_2}{2\delta\mathfrak c(r_+-r_-)}\left[W_-(\mathfrak c)W_+(y)-W_+(\mathfrak c)W_-(y)\right],\\
f(\xi)&=v_2h(\xi)+\frac{\xi-v_2}{r_+-r_-}\left[W_-'(\mathfrak c)W_+(y)-W_+'(\mathfrak c)W_-(y)\right].
\end{aligned}
\label{eq:sm-cont-connection-functions}
\end{equation}
Primes on $W_\pm$ differentiate $y$.
Using the Wronskian and $y-\mathfrak c=-2\delta\mathfrak c/(\xi-v_2)$ gives $h\to1$ and $f-\xi\to0$ at infinity.
All connection coefficients are fixed by these limits.

The thresholds are obtained by mapping the two neutral velocities along the outer real branches.
Define $h_l=h(v_2^-)$ and $h_r=h(v_1^+)$.
On $\xi>v_1$, integrating Eq.~\eqref{eq:sm-cont-scalar-equation} twice gives
\begin{equation}
h(\xi)=1+\int_\xi^\infty\frac{(\zeta-\xi)u^2h(\zeta)}{(\zeta-v_1)(\zeta-v_2)(\zeta-v_\rho)^2}d\zeta.
\label{eq:sm-cont-volterra}
\end{equation}
The kernel is positive.
Its ordered iterates are bounded by the exponential of $\int_{v_1}^\infty u^2d\zeta/[(\zeta-v_2)(\zeta-v_\rho)^2]$, so $h>1$ on this branch and $1<h_r<\infty$ by iteration.
By the corresponding integral from $-\infty$ to $\xi<v_2$, $1<h_l<\infty$.
The threshold positions then follow from Eq.~\eqref{eq:sm-cont-parametric-functions} as
\begin{equation}
v_l=\frac{\omega_l}{P}=\frac{f(v_2^-)}{h_l}=v_2-\int_{-\infty}^{v_2}[1-h(\zeta)^{-2}]d\zeta<v_2,~
v_r=\frac{\omega_r}{P}=\frac{f(v_1^+)}{h_r}=v_1+\int_{v_1}^{\infty}[1-h(\zeta)^{-2}]d\zeta>v_1.
\label{eq:sm-cont-threshold-positions}
\end{equation}
The integrands lie between zero and one and decay as $O(\zeta^{-2})$ at infinity, so both endpoints are finite.
Since $dz/d\xi=h^{-2}>0$, the two exterior branches map onto $z<v_l=\omega_l/P$ and $z>v_r=\omega_r/P$.
Near infinity, the physical resolvents are obtained from the local analytic inverses and are identified along each exterior branch by analytic continuation.
All resolvents therefore extend holomorphically with real values through these exterior intervals.
By Stieltjes inversion, the four Majorana spectral measures and the total charge-density spectral measure are supported in $[v_l,v_r]$.

The same velocities also bound the full finite-circle spectrum.
To establish this bound, we first relate the positivity of $W_0$ to that of $\mathcal B=W_{-1}+2W_0+W_1$.
Using the global conformal transformation in Eq.~\eqref{eq:sm-cont-global-boost} and averaging over rotations gives, as quadratic forms on finite-excitation states,
\begin{equation}
\lim_{\lambda\to\infty}e^{-2\lambda}U_\lambda^\dagger W_0U_\lambda=\frac{\mathcal B}{4},~
\frac{1}{2\pi}\int_0^{2\pi}e^{i\varphi L_0}\mathcal B e^{-i\varphi L_0}d\varphi=2W_0.
\label{eq:sm-cont-positivity-equivalence}
\end{equation}
Hence $W_0\ge0$ if and only if $\mathcal B\ge0$.
Along any regular real solution of Eq.~\eqref{eq:sm-cont-running-couplings}, the Lax equation can be written with $\mathcal A=(W_{-1}-W_1)/2$ as
\begin{equation}
\mathcal B'=[\mathcal B,\mathcal A],~ \mathcal A^\dagger=-\mathcal A.
\label{eq:sm-cont-unitary-lax-flow}
\end{equation}
We implement this flow by a unitary propagator on the common smooth domain $\bigcap_{m\ge0}\mathrm{Dom}[(L_0+1)^m]$.
Indeed, $[W_1,W_{-1}]=2\mathcal V_0$ and the zero-mode bound on $\mathcal V_0$ imply that the norm of $W_{-1}$ from grade $n$ to grade $n+1$ is $O(n+1)$.
The same bound holds for $W_1$ and $W_0$, locally uniformly along the flow.
Since these modes change the grade by at most one, finite-excitation states are analytic vectors for $\mathcal B$ and $i\mathcal A$, and $[(L_0+1)^m,\mathcal A](L_0+1)^{-m}$ is bounded for every positive integer $m$.
The resulting energy estimates allow finite-grade cutoffs to converge to a unitary propagator that preserves this smooth domain.
Differentiating the conjugated $\mathcal B$ on this domain establishes unitary equivalence of its self-adjoint closures, so the flow preserves its positivity.

We now choose a real $a<v_l$ and apply this flow to the shifted field $W-a\sum_AT_A$.
Its channel functions are obtained directly from the physical resolvents as
\begin{equation}
Y_A^{(a)}(\theta)=\frac{\theta}{R_A(a+1/\theta)},~ \theta<0.
\label{eq:sm-cont-shifted-channel-functions}
\end{equation}
Near $\theta=0$, they equal $(1+a\theta)Y_A(\theta/(1+a\theta))$ and therefore satisfy Eq.~\eqref{eq:sm-cont-self-energy-assumption} with initial velocities $v_A-a$.
Since $a+1/\theta<a<v_l$, each resolvent in the denominator is negative and real analytic.
The shifted functions are therefore positive and regular along the entire negative real $\theta$ axis.
Writing their running coefficients as $p_A^{(a)}=-(Y_A^{(a)})'/Y_A^{(a)}$ and $\mathfrak u^{(a)}=u/\sqrt{\prod_AY_A^{(a)}}$, we obtain
\begin{equation}
Y_A^{(a)}(\theta)=\frac{\theta}{R_A(a)}+O(1),~
p_A^{(a)}(\theta)=-\frac1\theta+O(\theta^{-2}),~
\mathfrak u^{(a)}(\theta)=O(\theta^{-2})
\label{eq:sm-cont-shifted-asymptotics}
\end{equation}
as $\theta\to-\infty$.
Using $T_{A,0}\ge0$ and $-L_0\le Q_0\le L_0$, the shifted running zero mode consequently satisfies
\begin{equation}
W_0^{(a)}(\theta)\ge
\left[\min_Ap_A^{(a)}(\theta)-|\mathfrak u^{(a)}(\theta)|\right]L_0\ge0
\label{eq:sm-cont-shifted-positivity}
\end{equation}
for sufficiently large negative $\theta$.
The positivity equivalence and the unitary flow then give $W_0-aL_0\ge0$ at $\theta=0$.
Taking $a\uparrow v_l$ proves the lower bound.
For $a>v_r$, the reflected field $a\sum_AT_A-W$ has Majorana spectral measures supported in $[a-v_r,a-v_l]$.
Applying the same positivity argument with the lower comparison velocity set to zero gives $aL_0-W_0\ge0$, and taking $a\to v_r$ proves the upper bound.
Thus, on the full NS Fock space,
\begin{equation}
v_lL_0\le W_0\le v_rL_0.
\end{equation}
Since $\mathscr H_{\mathrm{AGFT}}=2\pi W_0/L$ and $P=2\pi L_0/L$, every finite-circle energy eigenstate at momentum $P$ satisfies $v_lP\le E_\alpha\le v_rP$.
The positive endpoint coefficients are
\begin{equation}
F_l=\frac{u^2h_l^2}{2\delta(v_\rho-v_2)^2},~F_r=\frac{u^2h_r^2}{2\delta(v_1-v_\rho)^2}.
\label{eq:sm-cont-endpoint-heights}
\end{equation}
Logarithmic terms arise at both thresholds from the simple poles of the scalar equation.
At the right endpoint, set $\Delta\xi=\xi-v_1$ and $\Delta z=z-\omega_r/P$, initially positive outside the spectrum.
Using the scalar equation together with $dz/d\xi=h^{-2}$ gives
\begin{equation}
\frac{h''}{h}=\frac{F_r}{h_r^2\Delta\xi}+O(1),~
h=h_r+\frac{F_r}{h_r}\Delta\xi\log\frac{\Delta\xi}{2\delta}+O(\Delta\xi),~
\Delta z=\frac{\Delta\xi}{h_r^2}-\frac{F_r}{h_r^4}(\Delta\xi)^2\log\frac{\Delta\xi}{2\delta}+O((\Delta\xi)^2).
\label{eq:sm-cont-local-coordinate}
\end{equation}
The first correction is obtained using $(\Delta\xi\log\Delta\xi)''=1/\Delta\xi$.
Substitution into the scalar equation then fixes the coefficient of $(\Delta\xi)^2\log[\Delta\xi/(2\delta)]$ in $h$ to $F_r^2/(2h_r^3)$.
Integrating $h^{-2}$ gives the relation for $\Delta z$.
The local spectral map has nonzero limiting derivative $h_r^{-2}$.
Using the estimate $dz/d\xi=h_r^{-2}+O(\Delta\xi\log\Delta\xi)$, the inverse is constructed on a small slit sector by the argument principle, with its branch selected by the exterior solution.
The upper bank $\Delta\xi<0$ maps slightly below the real $z$ axis, since
\begin{equation}
\operatorname{Im}\Delta z=-\frac{\pi F_r}{h_r^4}(\Delta\xi)^2+o((\Delta\xi)^2)<0.
\label{eq:sm-cont-boundary-map}
\end{equation}
Thus the continued inverse from the upper physical half-plane reaches the nearby interior boundary.
Substitution into Eq.~\eqref{eq:sm-cont-parametric-resolvents} gives
\begin{equation}
R_{\rho\rho}(\omega_r/P+\Delta z)=-F_r\log\frac{\Delta z}{2\delta}+C_r-F_r^2\Delta z\log^2\frac{\Delta z}{2\delta}+B_r\Delta z\log\frac{\Delta z}{2\delta}+O(\Delta z),
\label{eq:sm-cont-local-resolvent}
\end{equation}
where $C_r$ and $B_r$ are finite real coefficients fixed by the connection functions.
The squared logarithm is obtained from the product $-hh'$, and its coefficient remains $-F_r^2$ after the change from $\Delta\xi$ to $\Delta z$.
Inside the right threshold, $\Delta z=-\epsilon_\omega/P+i0$ with $\epsilon_\omega=\omega_r-\omega>0$.
Thus $\log[\Delta z/(2\delta)]=\log[\epsilon_\omega/(2P\delta)]+i\pi$ and
\begin{equation}
-\frac1\pi\operatorname{Im}R_{\rho\rho}(\omega/P+i0)=F_r-2F_r^2\frac{\epsilon_\omega}{P}\log\frac{\epsilon_\omega}{2P\delta}+O(\epsilon_\omega/P).
\label{eq:sm-cont-right-threshold}
\end{equation}
At the left endpoint, the same calculation is performed with $\Delta\xi=v_2-\xi$, $\Delta z=\omega_l/P-z$, and $-R_{\rho\rho}$.
The physical boundary has $\Delta z=-\epsilon_\omega/P-i0$, where $\epsilon_\omega=\omega-\omega_l>0$.
After the two sign changes, the same inward expansion is obtained with $F_r$ replaced by $F_l$.
For $\nu=4/3$, both results become
\begin{equation}
\frac{3S_{\rho\rho}(P,\omega)}{4e^2L}=F_{l,r}-2F_{l,r}^{2}\frac{\epsilon_\omega}{P}\log\frac{\epsilon_\omega}{2P\delta}+O(\epsilon_\omega/P).
\label{eq:sm-cont-final-threshold}
\end{equation}
The response has finite positive one-sided limits $F_l,F_r$ and logarithmically divergent inward slopes.
The density resolvent has logarithmic endpoint singularities, so $(z-\omega_{l,r}/P)R_{\rho\rho}(z)\to0$ on the exterior branches.
Density atoms at both endpoints are excluded by the corresponding Stieltjes limits.

To determine the density throughout the interval, interior singular components must also be excluded.
The required bound is derived from a positive representation of the exact self-energy.
To use this representation, positive mass is needed near both endpoints of every fermion measure.
For the matching neutral channel, the endpoint atoms are given by Eq.~\eqref{eq:sm-cont-parametric-functions} and the local coordinate expansion,
\begin{equation}
\mu_1(\{\omega_r/P\})=\frac1{h_r}>0,~\mu_2(\{\omega_l/P\})=\frac1{h_l}>0.
\label{eq:sm-cont-fermion-endpoint-atoms}
\end{equation}
For the other channels, the inward boundary densities are determined by the same logarithmic terms,
\begin{equation}
-\frac1\pi\operatorname{Im}R_A(\omega_r/P-\varepsilon+i0)=\frac{F_rh_r}{v_1-v_A}\varepsilon+o(\varepsilon),~A\ne1,~
-\frac1\pi\operatorname{Im}R_A(\omega_l/P+\varepsilon+i0)=\frac{F_lh_l}{v_A-v_2}\varepsilon+o(\varepsilon),~A\ne2.
\label{eq:sm-cont-fermion-endpoint-densities}
\end{equation}
These coefficients are positive.
By this positivity and the endpoint atoms, every fermion measure has positive mass in each one-sided neighborhood of either endpoint.
For each $A$, choose independent random variables $X_B$ with laws $d\mu_B$ for $B\ne A$.
Independently choose $(\lambda_B)_{B\ne A}$ uniformly on the simplex $\lambda_B\ge0$, $\sum_{B\ne A}\lambda_B=1$.
Let $\sigma_A$ be the probability law of $V_A=\sum_{B\ne A}\lambda_BX_B$ and define
\begin{equation}
\Sigma_A(z)=\int\frac{d\sigma_A(s)}{z-s},~D_A(z)=\frac1{R_A(z)}=zY_A(1/z).
\label{eq:sm-cont-self-energy-measure}
\end{equation}
The simplex moments are $\mathbb E\prod_{B\ne A}\lambda_B^{n_B}=2\prod_{B\ne A}n_B!/(n+2)!$, where $n=\sum_{B\ne A}n_B$.
Expanding in powers of $\tau$ therefore gives
\begin{equation}
\mathbb E_\lambda(1-\tau V_A)^{-3}=\prod_{B\ne A}(1-\tau X_B)^{-1}.
\label{eq:sm-cont-simplex-identity}
\end{equation}
The expectation is taken over the simplex weights, with the three $X_B$ held fixed.
Integrating the equations of Theorem~\ref{thm:sm-cont-majorana} twice and then averaging over the $X_B$ yields
\begin{equation}
Y_A(\theta)=1-v_A\theta-u^2\int_0^\theta(\theta-\tau)\prod_{B\ne A}Y_B(\tau)^{-1}d\tau=1-v_A\theta-\frac{u^2\theta^2}{2}\int\frac{d\sigma_A(s)}{1-\theta s},
\label{eq:sm-cont-integrated-self-energy}
\end{equation}
where $\int_0^\theta(\theta-\tau)(1-\tau s)^{-3}d\tau=\theta^2/[2(1-\theta s)]$.
It follows that
\begin{equation}
D_A(z)=z-v_A-\frac{u^2}{2}\Sigma_A(z).
\label{eq:sm-cont-positive-self-energy}
\end{equation}
The expansions converge near infinity, and the identity holds in both half-planes by analytic uniqueness.
Each $\sigma_A$ is a positive probability measure supported in $[\omega_l/P,\omega_r/P]$.
A positive density contribution to $\sigma_A$ can be bounded from below on every compact interior interval.
Set $D=(\omega_r-\omega_l)/P$ and condition on three ordered samples $x_-<x_0<x_+$.
Their simplex average has density
\begin{equation}
q(s)=\begin{cases}
\dfrac{2(s-x_-)}{(x_0-x_-)(x_+-x_-)},&x_-<s<x_0,\\
\dfrac{2(x_+-s)}{(x_+-x_0)(x_+-x_-)},&x_0<s<x_+,\\
0,&\text{otherwise}.
\end{cases}
\label{eq:sm-cont-simplex-density}
\end{equation}
The same bound holds in its repeated-sample limits,
\begin{equation}
q(s)\ge\frac{2\min(s-x_-,x_+-s)}{D^2},~x_-<s<x_+.
\label{eq:sm-cont-simplex-lower-bound}
\end{equation}
Fix $0<\varepsilon<D/2$ and write $I_\varepsilon=[\omega_l/P+\varepsilon,\omega_r/P-\varepsilon]$.
Restrict one of the three samples to $[\omega_l/P,\omega_l/P+\varepsilon/2]$ and another to $[\omega_r/P-\varepsilon/2,\omega_r/P]$, leaving the third unrestricted.
This event has probability $\beta_A>0$ because there is positive mass near both endpoints.
On this event, both $s-x_-$ and $x_+-s$ are at least $\varepsilon/2$ for $s\in I_\varepsilon$.
Thus, as an inequality of measures,
\begin{equation}
d\sigma_A(s)\ge\kappa_A\mathbf1_{I_\varepsilon}(s)ds,~\kappa_A=\frac{\beta_A\varepsilon}{D^2}>0.
\label{eq:sm-cont-self-energy-lower-bound}
\end{equation}
Choose $\varepsilon$ small enough that a given compact interior interval $K$ lies in $I_{2\varepsilon}$.
For $\operatorname{Re}z\in K$ and $0<\operatorname{Im}z\le\varepsilon$, using the Poisson kernel in Eq.~\eqref{eq:sm-cont-positive-self-energy} gives
\begin{equation}
-\operatorname{Im}\Sigma_A(z)\ge\frac{\pi\kappa_A}{2},~|R_A(z)|\le\frac4{\pi u^2\kappa_A}.
\label{eq:sm-cont-interior-strip-bound}
\end{equation}
The lower bound follows by integrating the Poisson kernel over $I_\varepsilon$, whose ends are at distance at least $\varepsilon$ from $K$.
The exact Majorana equations for the reciprocal resolvents are
\begin{equation}
D_A''(z)=z^{-3}Y_A''(1/z)=-u^2\prod_{B\ne A}R_B(z)=-\frac{u^2}{\prod_{B\ne A}D_B(z)}.
\label{eq:sm-cont-reciprocal-equation}
\end{equation}
The second derivatives $D_A''$ are therefore uniformly bounded in each interior strip by Eq.~\eqref{eq:sm-cont-interior-strip-bound}.
Vertical integration from a fixed positive height then gives bounds on $D_A'$ and $D_A$ and continuous limits for both as $\operatorname{Im}z\to0$.
The limiting values of $D_A$ are also bounded away from zero by the estimate for $R_A$.
The retarded solution can then be continued holomorphically across every interior point by the analytic initial-value theorem for Eq.~\eqref{eq:sm-cont-reciprocal-equation}.
This continuation agrees with the upper-half-plane solution by local uniqueness.
In particular, $R_A=1/D_A$ and $R_{\rho\rho}=D_\rho'/D_\rho$, with $D_\rho=D_3=D_4$, have finite holomorphic continuations there.
By Stieltjes inversion, all interior atoms and singular-continuous components are excluded, and a nonnegative real-analytic density $\mathcal F$ is obtained throughout $(\omega_l/P,\omega_r/P)$.
Since the threshold limits are positive, $\mathcal F$ is not identically zero.
Its interior zeros are therefore isolated, so the density has support on the full interval $[\omega_l/P,\omega_r/P]$.
For $\nu=4/3$, the full continuum response is
\begin{equation}
\frac{3S_{\rho\rho}(P,\omega)}{4e^2L}=\begin{cases}
-\dfrac1\pi\operatorname{Im}\left[\dfrac{h(\xi)^2}{\xi-v_\rho}-h(\xi)h'(\xi)\right]_{\xi=\xi(\omega/P+i0)},&\omega_l<\omega<\omega_r,\\
0,&\omega<\omega_l\ \text{or}\ \omega>\omega_r.
\end{cases}
\label{eq:sm-cont-full-density}
\end{equation}
The coordinate, and hence the branches of the scalar functions, is fixed by Eq.~\eqref{eq:sm-cont-physical-coordinate}.

\subsection{Density response for the other velocity orderings}
\label{sec:b3-density-thresholds}
We extend the results of Sec.~\ref{app-sec-crtb} to all orderings of the velocities $v_1$, $v_2$, and $v_\rho$.
We keep the oscillator vacuum as a ground state and take $k,L\to\infty$ at fixed $P=2\pi k/L>0$ in the sector $q_\rho=\eta=0$.
We assume $uJ\ne0$ and order the neutral modes such that $v_1>v_2$, so $\delta=J/\pi>0$, $\Delta=v_\rho-v_n$, and $\Gamma^2=\delta^2-\Delta^2$.
The bound in Eq.~\eqref{eq:sm-cont-support-bound} ensures compact support for every ordering.
The moment calculation in Eqs.~\eqref{eq:sm-cont-global-boost}-\eqref{eq:sm-cont-majorana-amplitude} holds for all real velocities, and the density calculation in Eqs.~\eqref{eq:sm-cont-current-block}-\eqref{eq:sm-cont-density-generating-function} requires only $v_3=v_4=v_\rho$.
Theorems S1 and S2 therefore still give $R_{c_\rho}=h/(\xi-v_\rho)$ and $R_{\rho\rho}=-\partial_z\log R_{c_\rho}$, with $z=f/h$.
The first pole of Eq.~\eqref{eq:sm-cont-scalar-equation} reached from $\xi=+\infty$ determines the upper threshold, and the first pole reached from $\xi=-\infty$ determines the lower threshold.
For distinct velocities, $\xi=\infty$ maps to the ordinary point $y=c$ of Eq.~\eqref{eq:sm-cont-mobius}.
Since $y-c=-2\delta c/(\xi-v_2)$, Eq.~\eqref{eq:sm-cont-infinity} fixes $f$ and $h$ through
\begin{equation}
 \bigl(W(c),W'(c)\bigr)=
 \begin{cases}
 (0,-1/(2\delta c)), & W=h/(\xi-v_2),\\
 (1,-v_2/(2\delta c)), & W=f/(\xi-v_2),
 \end{cases}
 \label{eq:b3-connection-data}
\end{equation}
where $W'=dW/dy$.
Equation~\eqref{eq:b3-connection-data} determines $f$ and $h$ even when the two functions in Eq.~\eqref{eq:sm-cont-hypergeometric-solutions} do not form a basis.
Near physical infinity, $\operatorname{Im}y=2\delta c \operatorname{Im}\xi/|\xi-v_2|^2$.
Approaching from $\operatorname{Im}\xi>0$ thus gives $c-i0$ for $c<0$ and $c+i0$ for $c>0$.
Inside the band, we continue from $\operatorname{Im}z>0$ as in Eq.~\eqref{eq:sm-cont-physical-coordinate}.
For $v_2<v_\rho<v_1$, both exterior poles are simple, and the positive kernel in Eq.~\eqref{eq:sm-cont-volterra} yields finite $h_l$ and $h_r$ for all $u\ne0$.
Consequently, the threshold positions in Eq.~\eqref{eq:sm-cont-threshold-positions} and the finite steps in Eqs.~\eqref{eq:sm-cont-endpoint-heights}-\eqref{eq:sm-cont-final-threshold} hold for all values of $4u^2-\Gamma^2$, including zero.
At $4u^2=\Gamma^2$, the two indices in Eq.~\eqref{eq:sm-cont-hypergeometric-solutions} coincide at $r=1/2$.
Let $W(y;r)$ denote the solution of Eq.~\eqref{eq:sm-cont-hypergeometric-equation} with variable index $r$.
As $d[r(r-1)]/dr=0$ at $r=1/2$, differentiating Eq.~\eqref{eq:sm-cont-hypergeometric-equation} with respect to $r$ yields the same homogeneous equation.
At $y=1$, the leading terms of $W(y;1/2)$ and $\partial_rW(y;r)|_{r=1/2}$ are $(1-y)^{1/2}$ and $(1-y)^{1/2}\log(1-y)$, respectively, forming two independent solutions.
This degeneracy lies at $\xi=v_\rho$, between the two exterior poles, so neither endpoint carries a density peak.

Consider next the ordering $v_\rho>v_1>v_2$.
The simple pole at $v_2$ determines $v_l$ and $F_l$ via the left-endpoint expressions in Eqs.~\eqref{eq:sm-cont-threshold-positions} and \eqref{eq:sm-cont-endpoint-heights}.
On the right, the first pole is the double pole at $v_\rho$, where $\Gamma^2<0$ and $\alpha=r_+-r_-=\sqrt{1-4u^2/\Gamma^2}>1$.
We define
\begin{equation}
 X=\frac{y+1}{y-1}=X_0-\frac{\Gamma^2}{\delta(\xi-v_\rho)},
 \quad X_0=\Delta/\delta>1 .
\end{equation}
Along the right exterior branch, $X$ increases from $X_0$ to $+\infty$.
Substituting $h=(\xi-v_\rho)R_{c_\rho}$ into Eqs.~\eqref{eq:sm-cont-scalar-equation}-\eqref{eq:sm-cont-parametric-functions} gives
\begin{equation}
 \frac{d^2R_{c_\rho}}{dX^2}=
 -\frac{u^2 R_{c_\rho}}{\Gamma^2(X^2-1)},\quad
 \left.R_{c_\rho}\right|_{X_0}=0,\quad
 \left.\frac{dR_{c_\rho}}{dX}\right|_{X_0}=-\frac{\delta}{\Gamma^2},
 \quad \frac{dz}{dX}=\frac{\delta}{\Gamma^2 R_{c_\rho}^{2}} .
\end{equation}
Here and below, derivatives of $R_{c_\rho}$ with respect to an auxiliary coordinate act on its composition with $z$.
The solution with leading behavior $X^{r_-}$ at infinity is
\begin{equation}
 U(X)=X^{r_-} {}_2F_1 \left(-\frac{r_-}{2},\frac{1-r_-}{2};
                         \frac32-r_-;X^{-2}\right).
\end{equation}
Its expansion in $X^{-2}$ has positive coefficients.
Since $r_-<0$ and $X>1$, we have $U>0$ and $U'<0$, where $U'=dU/dX$.
Reduction of order and the initial conditions give
\begin{align}
 R_{c_\rho}(z(X))=-\frac{\delta}{\Gamma^2}U(X_0)U(X)\int_{X_0}^{X}\frac{dX'}{U(X')^2},\quad
  z-v_r=\frac{U(X)}{U(X_0)R_{c_\rho}(z(X))},\quad v_r=v_\rho+\frac{\Gamma^2}{\delta}\frac{U'(X_0)}{U(X_0)}>v_\rho .
 \label{eq:b3-outer-location}
\end{align}
The Wronskian yields the derivative $dz/dX$ for the ratio in Eq.~\eqref{eq:b3-outer-location}, and matching its expansion at $X_0$ to $z=\xi+O(\xi^{-1})$ fixes $v_r$.
This parametrization determines the full continuous density through $F(s)=-\operatorname{Im}R_{\rho\rho}(s+i0)/\pi$.
To compute the peak weight at $v_r$, we define $V_r=(-\Gamma^2)\alpha/[\delta U(X_0)^2]$ and $q=(z-v_r)/V_r$.
Equation~\eqref{eq:b3-outer-location} then gives $q^{-1}=\alpha\int_{X_0}^X dX'/U(X')^2$.
Since $U=X^{r_-}[1+O(X^{-2})]$, we obtain $q=X^{-\alpha}[1+o(1)]$.
The ratio $R_{c_\rho}=U/[V_r U(X_0)q]$ therefore scales as $q^{-r_+/\alpha}$, and Eq.~\eqref{eq:sm-cont-density-assumption} gives the density weight as the pole residue,
\begin{equation}
 \mu_{\rho\rho}(\{v_r\})=\lim_{z\to v_r}(z-v_r)R_{\rho\rho}(z)
 =\frac{r_+}{r_+-r_-}=\frac12(1+\alpha^{-1}).
 \label{eq:b3-outer-weight}
\end{equation}

The subleading term of $U$ fixes the adjacent continuous density.
We expand $U=X^{r_-}(1+a_2X^{-2}+O(X^{-4}))$, where $a_2=(-u^2/\Gamma^2)/[2(\alpha+2)]$.
For $\alpha\ne2$, integrating $U^{-2}$ yields the leading terms $X^\alpha/\alpha$ and $-2a_2X^{\alpha-2}/(\alpha-2)$.
Substituting these terms into $q^{-1}$ and using $R_{c_\rho}=U/[V_r U(X_0)q]$ gives the coefficient $a_2[1+2r_-/(\alpha-2)]=a_2/(2-\alpha)$ for $q^{2/\alpha}$ in $\log R_{c_\rho}$.
The integration constant adds an analytic correction of order $q$, which precedes $q^{2/\alpha}$ for $1<\alpha<2$ and follows it for $\alpha>2$.
For even $\alpha>2$, a logarithm first enters at relative order $X^{-\alpha}$, after the $X^{-2}$ term.
We continue this convergent expansion from $q>0$ through $0<\arg q<\pi$.
Evaluating the imaginary part of $-\partial_z\log R_{c_\rho}$ at $q=-\epsilon/V_r+i0$, with $\epsilon=\epsilon_\omega/P=v_r-\omega/P\to0$, yields
\begin{equation}
 F(v_r-\epsilon)=
 \frac{(-u^2/\Gamma^2)\sin(2\pi/\alpha)}
 {\pi\alpha(\alpha^2-4)V_r}
 \left(\frac{\epsilon}{V_r}\right)^{2/\alpha-1}[1+o(1)] .
 \label{eq:b3-outer-shoulder}
\end{equation}
At $\alpha=2$, the integral contains $X^2/2-2a_2\log X$, which contributes $(a_2/2)q\log q$ to $\log R_{c_\rho}$.
Consequently, $F(v_r-\epsilon)=-u^2/(16\Gamma^2 V_r)+o(1)$ and the peak weight is $3/4$.
The continuous density therefore vanishes at the charge threshold for $1<\alpha<2$, approaches a finite positive limit for $\alpha=2$, and diverges integrably for $\alpha>2$.
For $v_\rho<v_2$, the reflection $W_0\mapsto aL_0-W_0$ maps $s=E/P$ to $a-s$ and preserves the density weights at fixed momentum.
Choosing $a$ large enough to keep the reflected vacuum stable and interchanging the neutral labels gives the lower threshold $v_l=v_\rho-(\Gamma^2/\delta)U'(|\Delta|/\delta)/U(|\Delta|/\delta)$.
Its peak carries the weight in Eq.~\eqref{eq:b3-outer-weight}, and the inward threshold law takes the same form with $V_l=(-\Gamma^2)\alpha/[\delta U(|\Delta|/\delta)^2]$ and $\epsilon=\omega/P-v_l$.
The right-endpoint expressions in Eqs.~\eqref{eq:sm-cont-threshold-positions} and \eqref{eq:sm-cont-endpoint-heights} determine $v_r$ and $F_r$.

At $v_\rho=v_1>v_2$, the coefficient in Eq.~\eqref{eq:sm-cont-scalar-equation} has a third-order pole at $\xi=v_\rho$.
In place of $y$, we introduce the dimensionless Bessel argument $b$ and its value $b_0$ at physical infinity,
\begin{equation}
 b=b_0\sqrt{\frac{\xi-v_2}{\xi-v_\rho}},\quad b_0=\frac{|u|}{\delta}.
\end{equation}
Substituting $h=(\xi-v_\rho)R_{c_\rho}$ into Eq.~\eqref{eq:sm-cont-scalar-equation} and using $db/d\xi=-\delta b_0^2/[b(\xi-v_\rho)^2]$ transforms Eqs.~\eqref{eq:sm-cont-scalar-equation}-\eqref{eq:sm-cont-parametric-functions} into
\begin{equation}
 \frac{d^2 R_{c_\rho}}{db^2}-\frac1b\frac{dR_{c_\rho}}{db}=R_{c_\rho},\quad
 \left.R_{c_\rho}\right|_{b_0}=0,\quad
 \left.\frac{dR_{c_\rho}}{db}\right|_{b_0}=\frac1{|u|},\quad
 \frac{dz}{db}=-\frac{b}{\delta b_0^2R_{c_\rho}^{2}} .
\end{equation}
The two independent solutions are $b I_1(b)$ and $b K_1(b)$, where $I_j$ and $K_j$ are modified Bessel functions.
The initial conditions and their Wronskian give
\begin{align}
 &R_{c_\rho}(z(b))=\frac{b}{\delta b_0}\bigl[K_1(b_0)I_1(b)-I_1(b_0)K_1(b)\bigr], \\
 &z-v_r=\frac{b K_1(b)}{b_0K_1(b_0)R_{c_\rho}(z(b))},
 \quad R_{\rho\rho}=\frac{\delta b_0^2}{b}R_{c_\rho}\frac{dR_{c_\rho}}{db}.
 \label{eq:b3-bessel-profile}
\end{align}
The ratio in Eq.~\eqref{eq:b3-bessel-profile} satisfies the equation for $dz/db$, and matching its expansion at $b_0$ to $z=\xi+O(\xi^{-1})$ fixes $v_r$.
The upper and lower thresholds correspond to $b\to\infty$ and $b\to0$, respectively.
Using $I_0(b_0)K_1(b_0)+I_1(b_0)K_0(b_0)=1/b_0$, we obtain
\begin{equation}
 v_l=v_\rho-|u|\frac{I_0(b_0)}{I_1(b_0)},\quad
 v_r=v_\rho+|u|\frac{K_0(b_0)}{K_1(b_0)},\quad
 F_l=\frac{I_1(b_0)^2}{2\delta}.
 \label{eq:b3-bessel-edges}
\end{equation}
Here $h_l=2I_1(b_0)/b_0$ yields the finite step at the simple lower endpoint via Eq.~\eqref{eq:sm-cont-endpoint-heights}.
At the upper endpoint, we set $\Delta z=z-v_r$ and $v_{\log}=\pi\delta/K_1(b_0)^2$.
For large $b$, Eq.~\eqref{eq:b3-bessel-profile} gives $\Delta z=v_{\log}e^{-2b}[1+O(b^{-1})]$ and $\Delta z R_{c_\rho}^2=b[1+O(b^{-2})]/(2\delta b_0^2)$, where the second estimate uses $I_1(b)K_1(b)=(2b)^{-1}[1+O(b^{-2})]$.
As $\log(v_{\log}/\Delta z)=2b+O(b^{-1})$, these estimates also fix the leading correction to the pole.
Taking the logarithmic derivative in Eq.~\eqref{eq:sm-cont-density-assumption} yields
\begin{equation}
 R_{\rho\rho}(z)=\frac{1}{2\Delta z}
 +\frac{1}{2\Delta z\log(v_{\log}/\Delta z)}
 +O \left(\frac{1}{\Delta z\log^3(v_{\log}/\Delta z)}\right).
\end{equation}
These Bessel expansions and their derivatives hold for large $\operatorname{Re} b$ and bounded $\operatorname{Im}b$.
Inside the band, $\Delta z=-\epsilon_\omega/P+i0$, so $\log(v_{\log}/\Delta z)=\log(Pv_{\log}/\epsilon_\omega)-i\pi$.
The pole residue and continuous density are therefore
\begin{equation}
 \mu_{\rho\rho}(\{v_r\})=\frac12,\quad
 F(v_r-\epsilon_\omega/P)=
 \frac{1+o(1)}{2(\epsilon_\omega/P)\log^2(Pv_{\log}/\epsilon_\omega)},
 \quad \epsilon_\omega=\omega_r-\omega\to0 .
 \label{eq:b3-bessel-threshold}
\end{equation}
For $v_\rho=v_2<v_1$, reflection gives $v_l=v_\rho-|u|K_0(b_0)/K_1(b_0)$ and $v_r=v_\rho+|u|I_0(b_0)/I_1(b_0)$.
The lower endpoint carries half the spectral weight, and Eq.~\eqref{eq:b3-bessel-threshold} gives its continuous density after replacing $v_r-\epsilon_\omega/P$ with $v_l+\epsilon_\omega/P$ and setting $\epsilon_\omega=\omega-\omega_l$.
The upper endpoint has a finite step of height $F_r=I_1(b_0)^2/(2\delta)$.

We now determine the support of the density measure.
On both exterior branches, $h>0$ and $dz/d\xi=h^{-2}>0$, so the physical resolvents extend analytically with real values across $z<v_l$ and $z>v_r$.
All four Majorana measures and the density measure therefore have zero mass on these intervals.
At a simple neutral endpoint, Eqs.~\eqref{eq:sm-cont-fermion-endpoint-atoms}-\eqref{eq:sm-cont-fermion-endpoint-densities} ensure positive mass in every neighborhood of the endpoint for each Majorana measure.
At an outer or coincident charge endpoint, $h\to+\infty$, so Eq.~\eqref{eq:sm-cont-parametric-functions} gives $|R_A|\to\infty$ for every $A$.
If $\mu_A$ had zero mass near that endpoint, its exterior resolvent would remain bounded there.
The hypothesis of Eq.~\eqref{eq:sm-cont-self-energy-lower-bound} thus holds for every ordering.
Equations~\eqref{eq:sm-cont-interior-strip-bound}-\eqref{eq:sm-cont-reciprocal-equation} then bound $R_A$ and $D_A''$ above each compact interval in $(v_l,v_r)$.
As in Sec.~V D, the retarded solution extends holomorphically across each interior point, and Stieltjes inversion yields an absolutely continuous measure with nonnegative real-analytic density $F$.
Since every ordering has at least one simple neutral endpoint with a positive one-sided density, $F$ has at most isolated interior zeros and has full support $[v_l,v_r]$.
For either Halperin family, Eq.~\eqref{eq:sm-cont-response-measure} gives the full response as a distribution, with $\omega_{l,r}=Pv_{l,r}$,
\begin{equation}
 \frac{S_{\rho\rho}(P,\omega)}{\nu e^2 L}
 =\mathbf{1}_{(\omega_l,\omega_r)}(\omega) F(\omega/P)
 + P\sum_{v\in\{v_l,v_r\}}\mu_{\rho\rho}(\{v\}) \delta(\omega-Pv).
 \label{eq:b3-full-spectrum}
\end{equation}
At every simple neutral endpoint, the delta-function weight vanishes, and the local expansion in Eqs.~\eqref{eq:sm-cont-local-coordinate}-\eqref{eq:sm-cont-final-threshold} yields a finite step with a logarithmically divergent inward slope across all five orderings.
For $v_2<v_\rho<v_1$ and $\nu=4/3$, Eq.~\eqref{eq:b3-full-spectrum} reduces to Eq.~\eqref{eq:sm-cont-full-density} in the regime of Sec.~V D.
The free limits $u=0$ and $J=0$ are given in Sec.~V A.

\begin{table*}[!htbp]
\centering
\caption{Continuous density and normalized peak weights at the two thresholds for $uJ\ne0$ and $v_1>v_2$, with $\epsilon=\epsilon_\omega/P\to0$. For $v_\rho<v_2$ and $v_\rho>v_1$, the power-law density at the charge threshold vanishes for $1<\alpha<2$, approaches a finite positive limit for $\alpha=2$, and diverges for $\alpha>2$.}
\label{tab:b3-density-thresholds}
\begingroup
\renewcommand{\arraystretch}{1.35}
\begin{tabular}{@{}lccc@{}}
\hline\hline
Velocities & $F(v_l+\epsilon)$ & $F(v_r-\epsilon)$ &
 $\bigl(\mu_{\rho\rho}(\{v_l\}),\mu_{\rho\rho}(\{v_r\})\bigr)$ \\
\hline
$v_\rho<v_2$ & $\propto (\epsilon/V_l)^{2/\alpha-1}$ & $F_r$ &
 $\bigl(\tfrac12(1+\alpha^{-1}),0\bigr)$ \\
$v_\rho=v_2$ & $[2\epsilon\log^2(v_{\log}/\epsilon)]^{-1}$ & $F_r$ &
 $(\tfrac12,0)$ \\
$v_2<v_\rho<v_1$ & $F_l$ & $F_r$ & $(0,0)$ \\
$v_\rho=v_1$ & $F_l$ & $[2\epsilon\log^2(v_{\log}/\epsilon)]^{-1}$ &
 $(0,\tfrac12)$ \\
$v_\rho>v_1$ & $F_l$ & $\propto (\epsilon/V_r)^{2/\alpha-1}$ &
 $\bigl(0,\tfrac12(1+\alpha^{-1})\bigr)$ \\
\hline\hline
\end{tabular}
\endgroup
\end{table*}

The same thresholds bound the finite-circle energies.
For $a<v_l$ and $\theta<0$, all four resolvents $R_A(a+1/\theta)$ are real and strictly negative, so the shifted functions in Eq.~\eqref{eq:sm-cont-shifted-channel-functions} are positive and regular.
As $R_A(a)$ is finite and nonzero, Eq.~\eqref{eq:sm-cont-shifted-asymptotics} gives $p_A^{(a)}=-1/\theta+O(\theta^{-2})$ and $u^{(a)}=O(\theta^{-2})$.
Equation~\eqref{eq:sm-cont-shifted-positivity} ensures positivity for sufficiently large negative $\theta$, and the flow in Eqs.~\eqref{eq:sm-cont-positivity-equivalence}-\eqref{eq:sm-cont-unitary-lax-flow} preserves this property down to $\theta=0$, yielding $W_0-aL_0\ge0$.
For $a>v_r$, the four measures of $aL_0-W_0$ are supported in $[a-v_r,a-v_l]$, and the same argument gives $aL_0-W_0\ge0$.
Taking $a\uparrow v_l$ and $a\to v_r$ proves $v_lL_0\le W_0\le v_rL_0$ for every interacting ordering considered here. Figure~\ref{fig:velocity-orderings-insets} compares the finite-circle spectra with Eq.~\eqref{eq:b3-full-spectrum} for the five velocity orderings in Table~\ref{tab:b3-density-thresholds}. In the continuum limit, a delta peak appears at the lower threshold in panels~(a) and (b), and at the upper threshold in panels~(d) and (e). By contrast, all spectral weight in panel~(c) lies in the continuum.

\begin{figure}
    \centering
    \includegraphics[width=1\linewidth]{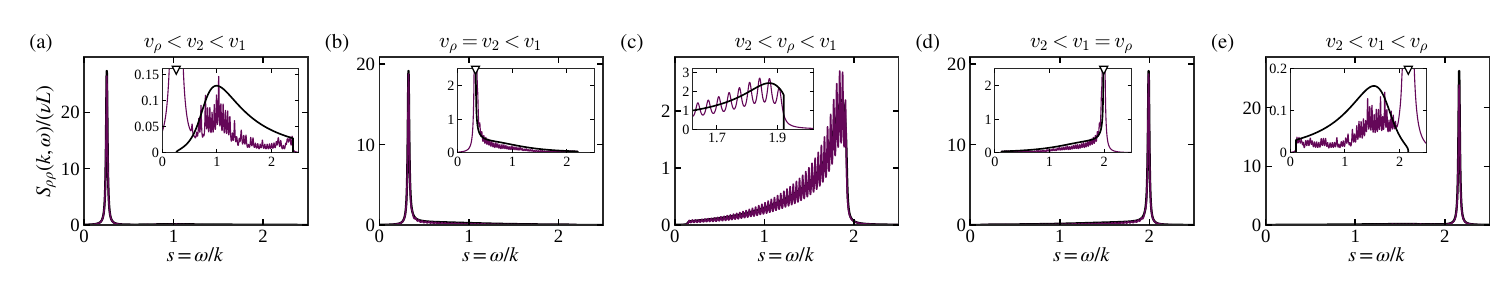}
    \caption{Total charge-density structure factor of the $\nu=4/3$ edge for five bare-velocity orderings. The main panels compare the result from 800 Bethe eigenstates at $k=50$ (purple) with the continuum limit (black). Both curves use Lorentzian broadening of half-width $\sigma=0.5$ in $\omega$. The insets show the same purple curves alongside the unbroadened continuous density $F(s)$ (black), where $s=\omega/k$. Open triangles mark the delta-peak positions. We set $L=2\pi$, $e=1$, $J/\pi=0.8$, $u=0.4$, and $v_2v_\rho=0.30$. Panels (a)--(e) use $v_\rho=0.4$, $\sqrt{0.30}$, $1.5$, $0.8+\sqrt{0.94}$, and $2$, respectively.}
    \label{fig:velocity-orderings-insets}
\end{figure}

At $u=0$, the state $\rho_{-P}|0\rangle$ describes a charge-density wave with momentum $P>0$ and energy $v_\rho P$.
To interpret the threshold weights in Table~\ref{tab:b3-density-thresholds}, we determine when a neutral Majorana pair with total momentum $P$ can match this energy.
The interaction proportional to $u$ couples this excitation to a pair of neutral Majorana fermions $\gamma_1$ and $\gamma_2$ with momenta $q$ and $P-q$, respectively. Chirality requires $0<q<P$, so the pair energy $v_1q+v_2(P-q)$ lies between $v_2P$ and $v_1P$. For $v_2<v_\rho<v_1$, the pair energy equals $v_\rho P$ at $q=P(v_\rho-v_2)/(v_1-v_2)$. In this regime, the exact interacting structure factor $S_{\rho\rho}(P,\omega)$ carries all its weight in the continuum between the dressed thresholds $\omega_l=Pv_l$ and $\omega_r=Pv_r$.
The pair energy approaches $v_\rho P$ only as $q\to0$ for $v_\rho=v_2$, and only as $P-q\to0$ for $v_\rho=v_1$.
In these two cases, a delta peak carries half the total spectral weight at $\omega_l$ or $\omega_r$, respectively.
The remaining half lies in the continuous band.
As $\omega$ approaches the peak from inside the band, the continuous density $F(\omega/P)$ grows without bound.
However, the area under the continuous curve in a frequency window adjacent to the peak vanishes as the window shrinks.
By contrast, the delta peak contributes its full weight of $1/2$ to every window containing the threshold.
For $v_\rho<v_2$ or $v_\rho>v_1$, the bare charge energy $v_\rho P$ lies outside the pair-energy interval $[v_2P,v_1P]$.
The delta peak then carries more than half the total weight at $\omega_l$ or $\omega_r$, respectively. On the infinite edge at fixed $P>0$, a delta peak at $\omega_{l,r}=Pv_{l,r}$ contributes a term proportional to $e^{-i\omega_{l,r}t}$ to $\langle0|\rho_P(t)\rho_{-P}(0)|0\rangle$. The amplitude of this oscillation remains constant.
By contrast, the continuum spans the frequency interval $\omega_l<\omega<\omega_r$. As the phase factors $e^{-i\omega t}$ evolve at different rates, their integrated contribution to the density correlation vanishes as $t\to\infty$.

\end{widetext}

\end{document}